\documentclass[11pt,letterpaper]{article}
\usepackage[margin=1in]{geometry}
\usepackage[T1]{fontenc}
\usepackage{lmodern,amsmath,amssymb,amsthm,mathtools,microtype}
\usepackage{booktabs,needspace,tikz}
\usetikzlibrary{arrows.meta}
\usepackage[round,authoryear]{natbib}
\usepackage{xurl}
\usepackage[hidelinks]{hyperref}
\hypersetup{hidelinks,pdftitle={Optimal Sampling and Nonconvex Recovery for Matrix Completion},
  pdfauthor={Emaan Hariri},pdfsubject={Optimal sampling designs and nonconvex recovery of low-rank matrices},
  pdfkeywords={nonconvex optimization, nonadaptive sampling, matrix completion, minimax sample complexity, leverage scores, nuclear-norm minimization, product sampling, success probability, rank one, rank two, balanced masks, Borel kernels, formal verification, Bernoulli sampling, fixed-size masks, incoherence, CUR decomposition},
  pdfdisplaydoctitle=true}
\providecommand{\doi}[1]{\mbox{\href{https://doi.org/#1}{doi:~\nolinkurl{#1}}}}
\newcommand{\R}{\mathbb R}
\newcommand{\E}{\mathbb E}
\newcommand{\Prob}{\mathbb P}
\newcommand{\tr}{\mathsf T}
\newcommand{\norm}[1]{\lVert #1\rVert}
\newcommand{\ceil}[1]{\lceil #1\rceil}
\newcommand{\law}{\pi}

\newcommand{\dec}{\mathcal A}
\definecolor{ink}{HTML}{1F4255}
\definecolor{teal}{HTML}{007A78}
\definecolor{ochre}{HTML}{A65021}
\newtheorem{theorem}{Theorem}
\newtheorem{lemma}[theorem]{Lemma}
\newtheorem{proposition}[theorem]{Proposition}
\newtheorem{corollary}[theorem]{Corollary}

\newcommand{\op}{\mathrm{op}}
\newcommand{\F}{_{\mathrm F}}
\newcommand{\NCtrace}{\operatorname{tr}}
\newcommand{\rank}{\operatorname{rank}}

\newcommand{\Obs}{P_\Omega}

\newcommand{\dil}{\operatorname{dil}}
\newcommand{\D}{\mathcal D}
\newcommand{\mM}{\mathcal M}
\newcommand{\cT}{\mathcal T}
\newcommand{\one}{\mathbf 1}
\newcommand{\Span}{\operatorname{range}}
\newcommand{\Nrm}[1]{\mathopen{|\mkern-1.5mu|\mkern-1.5mu|}#1\mathclose{|\mkern-1.5mu|\mkern-1.5mu|}}
\theoremstyle{remark}

\title{Optimal Sampling and Nonconvex Recovery for Matrix Completion}
\author{Emaan Hariri\thanks{Independent researcher. Email \href{mailto:ehariri@berkeley.edu}{\texttt{ehariri@berkeley.edu}}.}}
\date{December 2026}

\begin{document}
\maketitle
\vspace{-1.65em}
\begin{abstract}
In 2014, Jain and Netrapalli asked whether an efficient algorithm could recover
a rank-\(r\), \(n\times n\) matrix of bounded incoherence from \(O(nr\log n)\)
uniformly sampled entries, the information-theoretic limit. That same year, Xu,
Jin and Zhou showed that coordinating observations could reduce the sample
count to \(O(nr\log r)\). We attain the first bound with a nonconvex algorithm
and prove the optimality of the second among all nonadaptive randomized
sampling designs.

Under standard \(\mu\)-incoherence, our algorithm converges geometrically to
the exact matrix from \(O(\mu nr\log n)\) uniformly sampled entries with high
probability, even when the rank grows with the dimension. It reuses the same
observations throughout and achieves relative Frobenius error \(\varepsilon\)
in \(O(\mu nr^2\log^2 n\log(2r/\varepsilon))\) exact-real operations at the
sampling threshold. Neither the sampling bound nor the runtime depends on the
condition number.

We also close a logarithmic gap in leverage-based matrix completion dating back
to Chen et al. (2014). With exact leverage scores, rank \(r\ge2\) and constant
error, we improve the \(O(nr\log^2 n)\) independent-inclusion guarantee to the
optimal \(\Theta(\min\{n^2,nr\log n\})\). Arbitrary randomized sampling
patterns achieve \(\Theta(\min\{n^2,nr\log r\})\), and our matching lower bound
holds even for an expected observation budget. Deterministic patterns require
\(\Theta(n^2)\).

We establish corresponding results for rectangular matrices of arbitrary aspect
ratio, characterize the effects of imperfect leverage information, and identify
separations between expected and fixed sampling budgets. The principal results
are formally verified in Lean.
\end{abstract}

\section{Sampling and recovery}\label{sec:results}

Consider real \(n\times n\) matrices of rank two and bounded
incoherence. We choose the positions before seeing any values and
require success probability at least \(9/10\) on every fixed input.
A deterministic pattern needs order \(n^2\) entries. Independent
inclusion needs order \(n\log n\), even with optimally chosen
probabilities. A random union of rows and columns needs only order \(n\).

Two questions emerge. Can a fast algorithm attain the uniform
sampling limit? When do correlations between observations improve
that limit? We answer the first with an iteration that reuses the
same entries at every scale, and the second with a lower bound
that applies to every nonadaptive sampling law.

On November~4, 2014, two groups submitted preprints on these
questions. \citet[Section~5]{jn} asked for efficient recovery at the
uniform sampling limit. \citet[Theorem~1]{curplus} used rows, columns
and extra entries to attain the rank logarithm. Both papers appeared
in conference proceedings in 2015. We compare the two rates at
fixed error for \(r\ge2\), capping distinct observations at \(n^2\).
Theorem~\ref{thm:main} gives the separate rank-one rates.

\clearpage
\subsection{Optimal sampling with known leverage scores}\label{sec:design-main}
Write \(M\in\R^{n_1\times n_2}\) with known rank \(1\le r\le s\).
We use the notation
\[
 L=\max\{n_1,n_2\},\quad s=\min\{n_1,n_2\},\quad
 D=L+s,\quad N=Ls,\quad R=rL .
\]
Logarithms are natural unless indicated. For a compact SVD
\(M=U\Sigma V^\tr\), the sampler and decoder receive the labeled
leverage scores
\begin{equation}\label{eq:scores}
 u_i=\norm{U_{i,:}}_2^2,\qquad v_j=\norm{V_{j,:}}_2^2,\qquad
 \sum_i u_i=\sum_j v_j=r .
\end{equation}
These are the diagonals of the orthogonal projections onto the column
and row spaces. They depend only on \(M\), even for repeated singular
values. Standard \(\mu\)-incoherence means \(u_i\le\mu r/n_1\)
and \(v_j\le\mu r/n_2\). We relax the information available to both
parties in Sections~\ref{sec:envelopes} and
\ref{sec:delta-imperfect}--\ref{sec:impentry}.

For each score profile, the plan draws a record from a finite set
before seeing any entry values.
The record specifies a mask \(\Omega\subseteq[n_1]\times[n_2]\),
where \([n]=\{1,\ldots,n\}\), and may report draw order or multiplicities.
The decoder receives the scores, the record and the values on
\(\Omega\). A \emph{pointwise} decoder specifies an output law
separately at each observation. Unless stated otherwise we impose
no measurability across observations. The same plan and decoder
must work for every target with the given scores. We require
\[
 \Prob\{\dec\ne M\}\le\delta
 \quad\text{for every fixed rank-\(r\) input } M .
\]
Probability includes sampling and decoder randomness.
The minimax cost is the infimum of feasible budgets.
An expected budget holds at each profile. A fixed count is
common to all profiles. Both rules may use the coordinate labels.

\paragraph{The six sampling laws.}
For i.i.d.\ draws we charge all \(k\) positions, including repeats.
A single score-dependent law \(\law\) governs each draw.
The probability of observing position \(e\) is \(1-(1-\law_e)^k\).
The inclusion indicators are generally dependent.
Independent inclusion assigns each entry its own Bernoulli
probability in \([0,1]\) and charges \(\E|\Omega|\).
Successive sampling takes \(k\) distinct positions, drawing each in
proportion to its remaining weight. The scores fix these weights
in advance, with at least \(k\) positive. Mixing over a random
choice of weights shared across draws could introduce dependence
outside these models.

Two further models allow arbitrary distributions on masks.
One charges \(\E|\Omega|\), the other requires \(|\Omega|=k\)
almost surely. In the deterministic model the scores specify a
single mask, and we charge the maximum size over profiles.
The decoder may still randomize.
In Theorem~\ref{thm:main} and Sections~\ref{sec:upper}--\ref{sec:envelopes} take \(0<\delta\le1/10\).
Put \(A_\delta=R\log(D/\delta)\) and \(J_\delta=R\log(r/\delta)\).

\begin{theorem}[Nonadaptive minimax classification with exact scores]\label{thm:main}
For \(r\ge2\) let \(B\) be the following benchmark for the indicated law,
\[
 B=\begin{cases}
 A_\delta & \text{for i.i.d.\ draws},\\
 \min\{N,A_\delta\} & \text{for independent inclusion or successive draws},\\
 \min\{N,J_\delta\} & \text{for random masks with either budget},\\
 N & \text{for deterministic masks}.
 \end{cases}
\]
For \(r=1\) use \(B=L\log(D/\delta)\) for i.i.d.\ draws and \(B=L\)
for all other models. The minimax cost lies in
\([2^{-20}B,2^{50}B]\), except that the i.i.d.\ cost for a single
entry is exactly one.
\end{theorem}

\clearpage
\subsection{Nonconvex recovery from uniform observations}\label{sec:main}
Unlike the score-based designs above, the algorithm needs only the
rank, dimensions, sampling rate and observed entries.
Fix \(M=U\Sigma V^\top\in\R^{n_1\times n_2}\) before sampling, with a
compact singular value decomposition and
\(\sigma_1\ge\cdots\ge\sigma_r>0\). Write
\[
 L=\max\{n_1,n_2\},\quad s=\min\{n_1,n_2\},\quad N=n_1n_2,
 \quad \kappa=\sigma_1/\sigma_r .
\]
Suppose \(L\ge2\), \(1\le r\le s\) and \(\mu\ge1\).
For an orthonormal frame \(A\) write \(\ell_i(A)=\|e_i^\top A\|_2^2\),
with zero scores for the empty frame. Assume only
\begin{equation}\label{eq:inco}
 \max_i\ell_i(U)\le\mu r/n_1,\qquad \max_j\ell_j(V)\le\mu r/n_2 .
\end{equation}
Write \(P_\Omega\) for entry masking, \(m=|\Omega|\), and
\(\|\cdot\|_{\op},\|\cdot\|\F\) for operator and Frobenius norms.

\begin{theorem}[Rectangular recovery]\label{thm:nonconvex}
There is an absolute constant \(C\) for which either of the following
sampling rules suffices.
\begin{equation}\label{eq:rate}
\begin{aligned}
 &\text{Independent inclusion}&& p\ge\min\{1,C\mu r\log(2L)/s\}.\\
 &\text{Uniform subset}&&
 m\ge\min\{N,\lceil C\mu rL\log(2L)\rceil\},\quad p=m/N .
\end{aligned}
\end{equation}
Given the dimensions, rank, \(p\) and observed entries, the algorithm
of Section~\ref{sec:algorithm} has the following guarantees on a
single event of probability at least \(1-L^{-10}\) over the mask and
its independent internal randomness. We have \(m\le 2pN\).
For every \(t\ge1\), the estimate \(Z_t\) has rank at most \(r\) and
\begin{equation}\label{eq:target}
 \|Z_t-M\|_{\op}\le15\,2^{-t}\|M\|\F,\qquad
 \|Z_t-M\|\F\le15\sqrt{2r}\,2^{-t}\|M\|\F .
\end{equation}
Its compact singular frames \(U_t,V_t\) satisfy, for all \(i,j\),
\begin{equation}\label{eq:rectscores}
 \ell_i(U_t)\le4\max\{1/L,\ell_i(U)\}\le4\mu r/n_1,\qquad
 \ell_j(V_t)\le4\max\{1/L,\ell_j(V)\}\le4\mu r/n_2 .
\end{equation}
Thus \(Z_t\to M\). Simultaneously for \(0<\varepsilon<1\), relative
Frobenius accuracy \(\varepsilon\) holds after
\(T_\varepsilon=\lceil\log_2(24\sqrt r/\varepsilon)\rceil\) steps using
\begin{equation}\label{eq:time}
 O\big((mr+Lr^2)\log L\log(2r/\varepsilon)\big)
 \quad\text{operations and}\quad O(m+Lr)\quad\text{words}.
\end{equation}
The work at either threshold is
\(O(\mu Lr^2\log^2 L\log(2r/\varepsilon))\).
At \(p=1\) return the data immediately.
\end{theorem}

We use \(\log L\) in order estimates since
\(\log L\le\log(2L)\le2\log L\) for \(L\ge2\).
We count exact real arithmetic, comparisons, square roots and
independent standard normal draws at unit cost. Section~\ref{sec:num}
includes the cost of the spectral and scalar approximations.
Exact recovery means convergence. The finite operation bound applies to
positive tolerances. Requiring error relative to \(\sigma_r\) instead
introduces \(\|M\|\F/\sigma_r\) inside a logarithm. The proof gives
large numerical constants and makes no bit complexity or floating
point stability claim.

\paragraph{Square specialization and optimality.}
At \(n_1=n_2=n\), the budget is \(O(\mu nr\log n)\) up to saturation,
and both maximum scores are at most \(4\mu r/n\). For \(L\ge16\) and
either law, Theorem~\ref{thm:rect-lower} bounds worst-case success at budget
\(\min\{N,\mu rL\log(2L)\}/128\) by \(48(2L)^{-7/8}\), already for
\(\kappa=1\). Here budget denotes \(pN\) for independent sampling and
\(m\) for a uniform subset. Thus the claimed order is minimax optimal.
The target in the lower bound may depend on the decoder and is chosen
before sampling.

\clearpage
\subsection{What can a better design save?}\label{sec:comparison-main}

Suppose the only information about the singular spaces is the
incoherence bound \(\mu\). Optimizing entry probabilities gives no
improvement in minimax order over uniform sampling. Allowing dependence
between the observations can change the answer.

\begin{corollary}[Uniform sampling among nonadaptive designs]\label{cor:uniform-design}
Let \(2\le r\le s\), \(\mu\ge1\), and require error probability at most
\(1/10\) for each fixed matrix satisfying \eqref{eq:inco}.
Given only the dimensions, rank and incoherence bound,
the minimax costs up to absolute constants are
\[
\begin{array}{ll}
 \min\{N,\mu rL\log L\}
     & \text{independent inclusion or successive draws},\\
 \min\{N,\mu rL\log r\}
     & \text{arbitrary randomized masks},\\
 N   & \text{deterministic masks}.
\end{array}
\]
The algorithm of Theorem~\ref{thm:nonconvex} attains the first rate
with equal inclusion probabilities or equal successive weights.
The second rate holds with either an expected or a fixed budget.
\end{corollary}

\begin{proof}
Apply Theorem~\ref{thm:over} with \(\alpha=\mu\) and
\(\delta=1/10\) to the first experiment there. In
Theorem~\ref{thm:main}, \(R\) then becomes \(L\min\{\mu r,s\}\).
Since \(L\le D\le2L\) and \(r\ge2\), we have
\(\log(10D)\asymp\log L\) and \(\log(10r)\asymp\log r\). When \(\mu r\ge s\), both capped costs
have order \(N\).
Equal successive weights give a uniform subset. For this law and for
uniform Bernoulli inclusion, Theorem~\ref{thm:nonconvex} gives failure
probability at most \(L^{-10}\le1/10\). Use the limit of the iterates
as the exact decoder, as in the proof of Corollary~\ref{cor:minimax}.
\end{proof}

\paragraph{What changes when scores are supplied?}
Take \(r=2\) and \(\delta=1/10\) on an \(n\times n\) matrix. All three
entrywise rules cost order \(n\log n\). A random set of whole rows and
columns brings the cost down to order \(n\). Fixing the pattern from
the scores alone raises it to order \(n^2\). Thus both the ability to
coordinate entries and the freedom to randomize the pattern matter.

For general \(r\ge2\), the change from \(\log(D/\delta)\) to
\(\log(r/\delta)\) comes from spanning the two singular spaces with
sampled rows and columns. The converse applies to every distribution
on patterns, including patterns with no row or column structure.
Avoiding repeats alone can help near full rank. When \(r=s\ge2\),
i.i.d.\ sampling costs order \(N\log(D/\delta)\) and every distinct-entry
model costs~order~\(N\).

\paragraph{Reading guide.}
The proofs of the two main theorems start in Sections~\ref{sec:upper} and~\ref{sec:algorithm}.
\begin{center}
\small
\begin{tabular*}{\linewidth}{@{\extracolsep{\fill}}llr@{}}
\toprule
Sections & Question & Page\\
\midrule
\ref{sec:upper}--\ref{sec:envelopes} & Which sampling laws attain the minimax bounds? & \pageref{sec:upper}\\
\ref{sec:algorithm}--\ref{sec:rect-lower} & How does the nonconvex algorithm reuse the observations? & \pageref{sec:algorithm}\\
\ref{sec:delta}--\ref{sec:impentry} & How do budgets change as success becomes rare? & \pageref{sec:delta}\\
\ref{sec:outlook}--\ref{sec:verification} & What remains open and what has been verified in Lean? & \pageref{sec:outlook}\\
\ref{sec:smallcase}--\ref{sec:prox} & Rank-two examples, finite search and a restart obstruction & \pageref{sec:smallcase}\\
\bottomrule
\end{tabular*}
\end{center}

\clearpage
\subsection{Which logarithms are necessary?}
\paragraph{The uniform benchmark.}
Can nuclear-norm minimization attain the information-theoretic
rate under standard incoherence alone? This longstanding question
concerns the sampling rate identified by \citet{ct}. For a rank-\(r\) matrix of size \(n\times n\)
and incoherence at most \(\mu\), \citet[Theorem~2]{dc} gave an
upper bound of \(O(\mu rn\log n\log(2\mu r))\) expected uniform
Bernoulli observations. They singled out the extra \(\log(2\mu r)\)
relative to the lower bound. \emph{Optimal Matrix Completion}
\citep{hariri} removes it, giving the minimax rate
\(\Theta(\mu rn\log n)\) when \(\mu r\log n=o(n)\).

\paragraph{Designing the law.}
How much can we save if we know the row and column leverage scores
and choose where to look? In our \emph{nonadaptive} experiment the sampler commits to the
entire pattern before seeing any values. For an \(n\times m\) matrix, \(R=rL\) and \(N=nm\). No incoherence bound is required.
\citet{cbsw}, in work first presented at ICML 2014, and \citet{kundu} gave leverage-based guarantees
using \(O(R\log^2 D)\) independently included entries.

We close the gap to a single dimension logarithm for designed
entry sampling. At error \(1/10\), for every
\(1\le r\le\min\{n,m\}\), the minimax count with replacement is
\[
                    K_{\rm iid}\asymp R\log D .
\]
On each draw choose the row and column independently, with weights
\(\max\{1,\lceil nu_i/r\rceil\}\) and
\(\max\{1,\lceil mv_j/r\rceil\}\), where \(u_i,v_j\) are their
leverage scores. Ordinary nuclear-norm minimization suffices.
The converse covers every score-based i.i.d.\ law and randomized
decoder, even at flat scores with unit nonzero singular values
(Corollary~\ref{cor:leverage}).

\paragraph{Independent inclusion.}
Each entry has its own independent Bernoulli indicator and we
charge the expected number of distinct observations.
Poissonizing the product law gives the sharp \(\min\{N,R\log D\}\)
order for \(r\ge2\), again with the ordinary nuclear norm.
At rank one a cross through a known nonzero pivot costs \(n+m-1\),
of optimal order \(L\). We leave open the single-logarithm
guarantee for the classical additive rule of \citet{cbsw}.

\paragraph{Coordinating the observations.}
\citet{curplus} showed that under bounded incoherence, sampling
whole rows and columns plus extra entries can replace the dimension
logarithm by a rank logarithm. With exact scores, \citet{hh}
give this upper bound using a cross alone. We prove the matching lower bound for
\emph{every nonadaptive mask law}. With exact scores,
\(r\ge2\) and error \(1/10\), the minimax expected size satisfies
\[
 B_{\rm joint}\asymp\min\{N,R\log r\}.
\]
The lower bound holds on one flat score profile for every randomized
decoder. A random union of rows and columns attains this order
with a fixed count after padding. A deterministic mask chosen
from the scores costs order \(N\) (Theorem~\ref{thm:main}).

\clearpage
\noindent
Table~\ref{tab:prior} compares sampling designs at a common target
error. Table~\ref{tab:progress} fixes the uniform Bernoulli law and
compares recovery methods. The designed laws in the first
table may use leverage scores. The algorithms in the second work
without them.
\par\medskip
\begin{table}[!ht]
\centering
\caption{Logarithmic factors in exact recovery. The right column
gives minimax orders at error \(1/10\). The uniform benchmark in the first row is from \citet{hariri}.}\label{tab:prior}
\smallskip
\small
\setlength{\tabcolsep}{4pt}
\begin{tabular*}{\linewidth}{@{\extracolsep{\fill}}p{.295\linewidth}p{.35\linewidth}p{.30\linewidth}@{}}
\toprule
\textbf{Experiment} & \textbf{Earlier guarantee} & \textbf{Sharp comparison}\\
\midrule
\raggedright Uniform Bernoulli, square, standard incoherence \(\mu\),
\(\mu r\log n=o(n)\) &
\raggedright \citet{dc}\par \(O(\mu rn\log n\log(2\mu r))\) expected entries &
\raggedright \(\Theta(\mu rn\log n)\) expected entries \citep{hariri}\tabularnewline
\addlinespace[6pt]
\raggedright I.i.d.\ draws, repeats charged, \(r\ge1\), incoherence at most \(\mu\) &
\raggedright Uniform, no scores \citep{haririExt}\par
\(\Theta(L\min\{\mu r,s\}\log D)\) &
\raggedright Designed law with exact scores\par
\(\Theta(R\log D)\)\tabularnewline
\addlinespace[6pt]
\raggedright Independent inclusion, exact scores, \(r\ge2\) &
\raggedright \citet{cbsw}, \citet{kundu}\par \(O(R\log^2 D)\) expected entries &
\raggedright \(\Theta(\min\{N,R\log D\})\) expected entries\tabularnewline
\addlinespace[6pt]
\raggedright Random patterns, \(r\ge2\), arbitrary dependence &
\raggedright \(O(nr\log r)\) on a square with bounded incoherence \citep{curplus} or scores \citep{hh} &
\raggedright \(\Theta(\min\{N,R\log r\})\) with exact scores, fixed or expected size\tabularnewline
\bottomrule
\end{tabular*}
\par\smallskip
\begin{minipage}{\linewidth}\footnotesize
Here \(s=\min\{n,m\}\). All entrywise upper bounds in the table
use the ordinary nuclear norm. The cross constructions use rank
information. The last lower bound holds even at incoherence one.
\end{minipage}
\end{table}

\begin{table}[!ht]
\centering
\caption{Exact recovery under uniform Bernoulli sampling. For a fixed
\(n\times n\) matrix with \(1\le r<n\) and standard incoherence
\(1\le\mu\le n/r\), write \(B=\mu nr\log n\).}\label{tab:progress}
\smallskip
\small
\setlength{\tabcolsep}{3pt}
\begin{tabular*}{\linewidth}{@{\extracolsep{\fill}}llll@{}}
\toprule
\textbf{Method} & \textbf{Source} & \textbf{Expected entries} & \textbf{Guarantee}\\
\midrule
Nuclear norm & \citet[Thm.~2]{dc}
  & \(O(B\log(2\mu r))\) & Unique minimizer\\
Nuclear norm & \citet[Thm.~1.1]{hariri}
  & \(O(B)\) & Unique minimizer\\
\addlinespace[4pt]
Riemannian gradient & \citet[Thm.~3.1]{cly}
  & \(O(B\log(n\kappa))\) & Linear convergence\\
Riemannian Gauss--Newton & \citet[Thm.~3.2]{cly}
  & \(O(B\log(2\mu r\kappa))\) & Eventually quadratic\\
\midrule
Smooth continuation & This paper, Thm.~\ref{thm:nonconvex}
  & \(O(B)\) & Geometric convergence\\
Any decoder & This paper, Thm.~\ref{thm:rect-lower}
  & \(\Omega(B)\) & Necessary even at \(\kappa=1\)\\
\bottomrule
\end{tabular*}
\par\smallskip
\begin{minipage}{\linewidth}\footnotesize
The first five rows give sufficient counts \(n^2p\) for recovery with
high probability when the required \(p\) is at most one. The two
Riemannian rates describe convergence after initialization.
The last row gives a worst-case lower bound before saturation.
The full minimax order is \(\Theta(\min\{n^2,B\})\)
by Corollary~\ref{cor:minimax}.
\end{minipage}
\end{table}

\clearpage
\paragraph{Three budgets for the same task.}
The expected and fixed costs of random masks agree in order at
high confidence. The budget choice matters at low success.
Take an unrestricted rank-one \(n\times n\) matrix with \(n\ge2\),
supply no leverage scores and require success \(q=1/n\).
Corollary~\ref{cor:fix-gap} gives
\[
 \underbrace{n}_{\text{expected size}}
 \qquad
 \underbrace{\Theta(n^{3/2})}_{\text{fixed size}}
 \qquad
 \underbrace{n^2}_{\text{deterministic mask}} .
\]
For the mean budget, read the entire matrix on a fraction \(1/n\)
of trials. With a fixed count, choose independent uniform sets of \(\lceil\sqrt n\rceil\)
rows and as many columns. Their intersection contains any particular
nonzero pivot with probability at least \(1/n\). The observed row
and column through that pivot determine the matrix.
A deterministic mask must cover every possible location of a single
nonzero entry.

\subsection{How the rates change with the required success probability}

Write \(n=L\), \(m=s\), \(0<q=1-\delta<1\) and \(\lambda=-\log q\).
For \(r\ge2\) with exact scores, the fixed count for arbitrary masks
falls to order \(R\) once \(\lambda\ge r\). Successive sampling and
i.i.d.\ draws reach that order by \(\lambda=R\).
Under a mean budget, a general mask law can concentrate its
observations on a fraction of trials. At rank two on a square,
success \(1/n\) costs order one in expectation, order \(n\) at
fixed size and order \(n^2/\log n\) with a deterministic design
(Theorems~\ref{thm:delta-joint} and~\ref{thm:delta-fixed}).

Table~\ref{tab:all} gives matching rates for all six laws at rank
one. For higher ranks it gives matching rates for five laws at every
\(0<q<1\). For independent inclusion with a pointwise decoder the
bounds match up to constants for \(\lambda\le R\).
Beyond this range we give a logarithmic comparison and a sharp
asymptotic at fixed dimensions.

\paragraph{A threshold for measurable decoding.}
For each fixed profile and record,
require the output distribution to be a Borel kernel in the
observed values. The least fixed number of observations permitting
positive uniform success is exactly
\[
 D_*=r^2+(r-1)\big[(n-r-1)_++(m-r-1)_+\big],
 \qquad x_+=\max\{x,0\}.
\]
For \(r\ge2\) and \(0<q\le e^{-R}\), the optimal expected cost
of independent inclusion is \(\asymp Rq^{1/D_*}\), with constants
independent of the dimensions (Theorem~\ref{thm:bor}).
The lower bound uses measurability to rule out success on a
common target for all smaller masks. For the matching count, random observations
place the target on a bounded list with positive probability.
The decoder then guesses uniformly from the list.

For a pointwise decoder, a finite-family criterion determines the
first positive count \(d\) and the leading coefficient \(H_*\).
At fixed \(n,m,r\), the independent-inclusion budget satisfies
\(K_{\rm Bern}(q)\sim(q/H_*)^{1/d}\) as \(q\downarrow0\)
(Theorem~\ref{thm:delta-rare}). We know \(r^2\le d\le D_*\). Whether
strict inequality \(d<D_*\) can occur remains open.

\paragraph{Imperfect scores.}
Table~\ref{tab:slack} treats an incoherence bound and coordinatewise
score overestimates of total mass at most \(\alpha r\) per side.
For \(r\ge2\) and \(\alpha>1\) the two experiments have matching
rates for arbitrary fixed and expected masks, deterministic masks
and both draw models. In particular, the threshold for positive
Borel success with fixed-size random masks rises to the full
rank-\(r\) dimension \(r(n+m-r)\) whenever the latter exceeds \(D_*\).
The last panel records the remaining gap for Bernoulli budgets.

\clearpage
\begin{table}[!ht]
\centering
\caption{Optimal nonadaptive budgets with exact scores for \(0<q=1-\delta<1\).
Equalities give exact costs and \(\asymp\) gives matching bounds
with absolute constants.}\label{tab:all}
\smallskip
\begin{minipage}{\linewidth}\small
Write \(n=L\ge m=s\), \(h=n+m-1\), \(t=1+\lambda\),
\(\lambda=-\log q\), \(R=nr\), \(N=nm\) and
\(\log^+x=\max\{0,\log x\}\).
\[
\begin{aligned}
 F&=\max\{1,\lceil h+\log_2 q\rceil\},&
 T&=R(1+\log^+(R/\lambda)),\\
 J&=\min\{N,R\log(r/\delta)\},&
 P&=\min\{N,R(1+\log^+(r/\lambda))\}.
\end{aligned}
\]
\end{minipage}
\small
\renewcommand{\arraystretch}{1.19}
\setlength{\tabcolsep}{3pt}
\begin{tabular*}{\linewidth}{@{\extracolsep{\fill}}lll@{}}
\toprule
Sampling law and budget & Rank one & Rank \(r\ge2\)\\
\midrule
\multicolumn{3}{@{}l}{\emph{Exact leverage scores}}\\
I.i.d.\ draws, repeats charged & \(\asymp\max\{1,h\log(h\log(2)/\lambda)\}\) & \(\asymp T\)\\
Independent inclusion, mean & \(\asymp\log(1+2^h q)\) & \(\asymp\min\{N,T\}\) for \(\lambda\le R\)\\
Successive draws, fixed & \(=F\) & \(\asymp\min\{N,T\}\)\\
Random mask, mean & \(=qh\) & \(\asymp qJ\)\\
Random mask, fixed & \(=F\) & \(\asymp P\)\\
Deterministic, worst case & \(=F\) & \(\asymp N\) for \(r\ge3\)\\
\multicolumn{2}{@{}l}{\quad Deterministic at rank two} &
\(\asymp\min\{N,N/t+n(1+\log^+(n/t))\}\)\\
\midrule
\multicolumn{3}{@{}l}{\emph{Independent inclusion with exact scores, \(r\ge2\), \(\lambda>R\)}}\\
Exact test & \multicolumn{2}{l@{}}{All finite families must pass \eqref{eq:delta-cuts}.}\\
Matching logarithmic bounds & \multicolumn{2}{l@{}}{\(\log(1+R/K_{\rm Bern})\asymp\lambda/R\).}\\
Fixed dimensions & \multicolumn{2}{l@{}}{\(K_{\rm Bern}\sim(q/H_*)^{1/d}\) as \(q\downarrow0\), with \(d\) given by \eqref{eq:first-positive}.}\\
Borel decoders & \multicolumn{2}{l@{}}{\(K_{\rm Bor}\asymp Rq^{1/D_*}\). The least fixed size for positive success is \(D_*\) in \eqref{eq:score-dimension}.}\\
Rank two, pointwise & \multicolumn{2}{l@{}}{\(D_*-d=O(\min\{m,(n+m)^{1/3}\})\). See Corollary~\ref{cor:window} for a matching rate.}\\
First open shape & \multicolumn{2}{l@{}}{\(d(4,2,2)=d(4,3,2)\in\{4,5\}\). See Appendix~\ref{sec:smallcase}, \eqref{eq:fourcore}.}\\
Open for pointwise decoders & \multicolumn{2}{l@{}}{A uniform multiplicative rate and a general formula for \(d\).}\\
\bottomrule
\end{tabular*}
\par\smallskip
\begin{minipage}{\linewidth}\footnotesize
The rank-one i.i.d.\ formula is for \(h>1\). For \(h=1\) the cost is exactly one.
All six models admit the exact test in Section~\ref{sec:delta-rare}.
The default decoder assigns a probability law at each observation.
The Borel row additionally requires measurable dependence on values.
\end{minipage}
\end{table}

\paragraph{Reading the comparisons.}
At \(r\ge2\), allowing a general fixed-size pattern in place of
successive sampling saves a factor of order \(\min\{N,T\}/P\).
Randomizing a deterministic pattern saves the deterministic rate
divided by \(P\). Allowing a mean budget in place of a fixed one
saves \(P/(qJ)\). Each change improves the order precisely
when the corresponding ratio diverges.
Against independent inclusion the mean-budget gain is of order
\(\min\{N,T\}/(qJ)\) for \(\lambda\le R\). For \(\lambda>R\),
\eqref{eq:power-all} and Proposition~\ref{prop:delta-exponent} give
a gain of at least order \(d q^{1/d}/(qJ)\gtrsim e^{3\lambda/4}/\log r\),
since \(d\ge\max\{4,R/8\}\). This diverges whenever \(\lambda\to\infty\)
in that regime.
At rank one the three fixed mask counts coincide. The mean-budget
gains over fixed masks and independent inclusion are \(F/(qh)\)
and order \(\log(1+2^h q)/(qh)\), respectively.

\clearpage
\begin{table}[!ht]
\centering
\caption{Imperfect information with strict slack \(\alpha>1\).
The bounds apply to both experiments. The first three panels give orders up
to absolute constants for \(0<q<1\). The last panel gives bounds.}\label{tab:slack}
\smallskip
\begin{minipage}{\linewidth}\small
Write \(n\ge m\ge r\), \(N=nm\), \(R=nr\), \(\lambda=-\log q\),
\(\beta_j=\min\{\alpha r,j\}\), \(A=m\beta_n\), \(B=n\beta_m\).
Put \(t=q^{1/r}\) and define
\[
 C=\max\{R,tB,\sqrt{tAB}\},\qquad
 P=B(1+\log(R/\lambda)),\qquad V=Bq^{1/R}.
\]
Here \(P\) is used only for \(\lambda\le R\). For rank one set
\(\gamma=1-1/\alpha\) and
\(W=1+\min\{m\gamma,\log(2/\delta)/(-\log\gamma)\}\).
\end{minipage}
\par\medskip
\small
\renewcommand{\arraystretch}{1.34}
\setlength{\tabcolsep}{3pt}
\begin{tabular*}{\linewidth}{@{\extracolsep{\fill}}lll@{}}
\toprule
Rank one & \(q\le9/10\) & \(q\ge9/10\)\\
\midrule
Random mask, mean & \(qB\) & \(nW\)\\
Random mask, fixed & \(C\) & \(nW\)\\
Deterministic & \multicolumn{2}{l}{\(n(m-\lceil m/\alpha\rceil+1)\)}\\
\midrule
Rank \(r\ge2\) & \(\lambda\le r\) & \(\lambda\ge r\)\\
\midrule
Random mask, mean & \multicolumn{2}{l}{\(q\min\{N,B\log(r/\delta)\}\)}\\
Random mask, fixed & \(\min\{N,B(1+\log(r/\lambda))\}\) & \(C\)\\
Deterministic & \(N\) & \(N\)\\
\midrule
Rank \(r\ge2\) & \(\lambda\le R\) & \(\lambda\ge R\)\\
\midrule
I.i.d.\ draws & \(P\) & \(\max\{R,V\}\)\\
Successive draws & \(\min\{N,P\}\) & \(\max\{R,V\}\)\\
Independent inclusion & \(\min\{N,P\}\) & \(V\) if \(V\ge R\)\\
\midrule
\multicolumn{3}{@{}l}{\emph{Independent inclusion, \(r\ge2,\ \lambda\ge R,\ V<R\), with \(d_0=r(n+m-r)\)}}\\
Pointwise and Borel & \multicolumn{2}{l@{}}{\(V\lesssim K_{\rm Bern}\le K_{\rm Bor}\lesssim R(V/R)^{R/d_0}\)}\\
Additional Borel bound & \multicolumn{2}{l@{}}{\(K_{\rm Bor}\gtrsim R q^{1/d_0}\)}\\
Logarithmic rates & \multicolumn{2}{l@{}}{\(\log(1+B/K_{\rm Bern})\asymp\log(1+B/K_{\rm Bor})\asymp\lambda/R\)}\\
\bottomrule
\end{tabular*}
\par\smallskip
\begin{minipage}{\linewidth}\footnotesize
The matching fixed-size and draw rates at higher ranks hold for both
pointwise and Borel decoding. For the first positive Borel success the exact
count is \(d_0\) for all three fixed-count experiments.
Theorems~\ref{thm:delta-imperfect}, \ref{thm:imp-one},
\ref{thm:fix-one}, \ref{thm:fixed} and~\ref{thm:impentry} give the
comparisons. For rank-one i.i.d.\ draws at high confidence
see Theorem~\ref{thm:over}. At rank one with \(\alpha=1\), the
mean and fixed random-mask costs are \(q(n+m-1)\) and \(F\)
from Table~\ref{tab:all}.
\end{minipage}
\end{table}

\paragraph{Why the two transitions differ.}
A random cross must span \(r\) directions on each side. An entry
sampler must instead resolve order \(nr\) unknown coefficients.
On an unrestricted square with \(r\ge2\), the small-success fixed
mask rate is \(\max\{nr,n^2 q^{1/(2r)}\}\), while independent draws
require \(\max\{nr,n^2 q^{1/(nr)}\}\) once \(\lambda\ge nr\).
Both experiments have a positive count floor. Independent inclusion
can go below this floor because it pays for observations in expectation.

\clearpage
\subsection{How the bounds compare}

\paragraph{From uniform draws to a product law.}
\citet{cr} established recovery by nuclear-norm minimization
under uniform sampling and incoherence assumptions. \citet{ct}
identified missed rows of blocks as an obstruction.
The extra logarithm in the square Bernoulli guarantee is discussed
in \citet[Sections~3.3.1 and~4.3]{dc}.
For the Bernoulli comparison in Table~\ref{tab:prior} see
\citet[Theorem~1.1 and Appendix~D]{hariri}.
\citet[Theorem~1]{yan} give another proof of the single-logarithm
upper bound for square matrices and discuss leverage sampling
as a further question in their Section~6.
For rectangular matrices under standard incoherence, the nonconvex
algorithm of Theorem~\ref{thm:nonconvex} attains the minimax sampling
order under both Bernoulli sampling and uniform sampling without
replacement (Corollary~\ref{cor:minimax}).

For the draw comparison we use the extended companion paper
\citep[Theorems~1 and~2]{haririExt}. On the standard incoherence
class, the optimal count for uniform draws with replacement is
\(\asymp L\min\{\mu r,s\}\log D\) at constant error.
With exact scores, choosing the common law saves a factor
of order \(\min\{\mu,s/r\}\). The converse in
Corollary~\ref{cor:leverage} needs only incoherence one.
The upper bound splits each coordinate into equally weighted
copies, applies the uniform theorem and projects the samples back.
The splitting preserves the nuclear norm of \emph{every} competitor.

\paragraph{Why the inclusion rule matters.}
\citet[Theorem~2 and Corollary~3]{cbsw} use independent inclusion
with probabilities based on the sum of the normalized scores
\(n_1u_i/r\) and \(n_2v_j/r\).
\citet[Theorem~1 of the full version]{kundu} uses
\(u_i+v_j-u_iv_j\). With their respective truncations and probability
floors these prescriptions give sufficient expected counts
\(O(R\log^2 D)\) and \(O((rD-r^2)\log^2 D)\).
Our inclusion probabilities are \(1-\exp(-t\law_{ij})\), where
\(\law\) is the product of the two normalized lists of positive
integer weights in \eqref{eq:counts}--\eqref{eq:law}.
The program itself uses no weights.

Theorem~6 of \citet{cbsw} gives nonuniqueness for location-invariant
probabilities on certain square classes defined by leverage bounds.
Their Section~5 also discusses product probabilities and weighted
nuclear norms. In our lower bound the alternatives have identical
\emph{exact} scores. A rule may use the labels to break ties and
the decoder may randomize. We obtain a fixed hard input for each
rule. Learning leverage scores in a preliminary sampling phase,
as in \citet{mc2}, is outside the nonadaptive model.

\paragraph{Whole rows and columns.}
A \emph{cross} is the union of selected rows and columns.
\citet[Theorem~1]{curplus} use uniform rows and columns plus
uniformly sampled entries. At bounded incoherence on both sides
and constant error their sample sizes are of orders \(r\log r\)
on each side and \(r^2\log r\) additional entries for \(r\ge2\),
when these counts fit. For a cross alone, the approximation
bound of \citet[Corollary~1(i)]{ccz} gives exact recovery when
the singular-value tail vanishes. Their converse concerns
approximation error for a given cross.

For CUR recovery, \citet[Corollary~6.2]{hh} allow sampling
probabilities at least \(\beta\) times the normalized leverage
probabilities. Their bound gives exact recovery with
\(O(\beta^{-1}r\log(r/\delta))\) full rows and as many columns.
Exact leverage sampling permits \(\beta=1\) and uniform sampling
under incoherence permits \(\beta=1/\mu\).
Section~\ref{sec:cross} gives a direct span argument.
The new lower bound in Section~\ref{sec:joint} applies even if no
realization of the random mask contains a full row or column.
Theorem~\ref{thm:over} also gives matching rates at ranks at least
two when only an incoherence bound is available.

\paragraph{Deterministic patterns.}
For even \(n\), \citet[Claim~5.2]{bj} show that every fixed set of
\(n^2/4\) observations can leave a rank-two matrix unidentified.
Here the sampler may choose a different mask for every score profile.
Order \(N\) observations remain necessary at constant error for every
\(r\ge2\), even with a randomized decoder.

\paragraph{Verification and scope.}
Section~\ref{sec:verification} identifies the Lean declarations for
the recovery guarantees, minimax bounds and thresholds. The historical
comparisons use the cited papers. Only the asymptotic refinement for
pointwise decoding at rank two in Section~\ref{sec:exponent} uses an
external arithmetic hypothesis in Lean. The finite search in
Appendix~\ref{sec:foursearch} is separate from the proofs.
This article supersedes \emph{Optimal Matrix Completion with Leverage
Scores}. Corollary~\ref{cor:leverage} retains its numerical constants.

\subsection{Where the extra logarithms arose}
Table~\ref{tab:progress} compares the sample counts for square matrices.
Our algorithm matches the nuclear norm bound of \citet{hariri}
while using the same mask at every scale. The proof uses a related
trace contraction. Each update takes a spectral step on a sparse
correction of two thin factors.

The factor \(\log(2\mu r)\) has the same order as
\(\max\{1,\log(\mu r)\}\) in Section~6.1 of Ding and Chen.
The Gauss--Newton sampling bound also has order \(B\) when
\(\mu r\kappa\) stays bounded.

\Needspace{7\baselineskip}
For the nonconvex comparison set \(h=\mu r/n\).
For \(0<\varepsilon\le1/4\), \citet*{cly} give the
following work bound for Riemannian gradient descent in Theorem~F.1.
\[
 O\big(\mu nr^2\log n\log(n\kappa)
              [\log n+\log(1/\varepsilon)]\big).
\]
Our bound at threshold is at most this order since \(r\le n\)
and \(\kappa\ge1\). The extra sampling cost in their argument comes
from the multiscale initialization in Algorithm 4. Theorems 4.3
and 4.4 reduce the bound on a row-sensitive error by a factor of four at each
scale. Section 6.4 uses \(K=\lceil5+\log_4(\kappa\sqrt{nr})\rceil\)
to enter the gradient basin in (13a). For Gauss--Newton, (13b)
requires error at most \(\sigma_r/(1000\mu r)\), giving
\(K=\lceil6+\log_4(\mu r^{3/2}\kappa)\rceil\).
The factor \(\mu r\) also appears in the quadratic recurrence (46).

Cai, Lu and You reuse a single observation mask in their numerical
implementation (Remark 2.3). Their analysis uses \(B_0=K+1\) or \(K+2\)
independent mask components, each of probability
\(q=1-(1-p)^{1/B_0}\). The residual test (40) and the conditioning
preceding (45) use fresh randomness. Section 7.5 also reserves a component
for the Gauss--Newton argument. Requiring
\(q\gtrsim h\log n\) gives the two losses
\(\log(n\kappa)\) and \(\log(2\mu r\kappa)\).
Even unequal independent component probabilities with the same floor
satisfy \(\sum q_j\le-\log(1-p)\le 2p\) when \(p\le1/2\).
Our smooth spectral update lets us prove that a single event controls
all scales with the same mask. Whether their original iteration
admits the same guarantee under full reuse remains open.

\Needspace{10\baselineskip}
\subsection{From hard cuts to smooth continuation}
Consider a hard spectral cutoff at scale \(a\), separated from
the singular values by at least \(\gamma a\). A proof based on
resolvent expansions at this cutoff would need to control four
sources of dependence on \(\gamma\).
\begin{enumerate}
\item The normalized resolvent on the cutting circle costs
\(O(1/\gamma)\) per slot. The radius and the constant term can be
of order \(1/\gamma\) as well.
\item The nested-mask bound itself is uniform for contraction slots.
Normalizing the resolvents and summing over grid histories costs
\(C_\gamma^d\) at degree \(d\). The Taylor tail also needs the
perturbation smaller than the contour distance.
\item The projector expansion has the same cost. Its use on a true
subframe requires agreement of the cut ranks.
\item Derivative, projection and numerical estimates use a separated
circle. A Schur complement compares two outputs of the same rank.
A hard cut between \(1-u\) and \(1+u\) has a divided difference
of order \(1/u\), so those estimates cannot be uniform as \(u\downarrow0\).
\end{enumerate}
We use one fixed smooth transition and a finite expansion in powers
of the mask. Its coefficients grow slightly faster than exponentially.
Section~\ref{sec:moments} proves the stronger count needed for this
growth. Section~\ref{sec:comparison} bounds entire singular spaces
above a lower threshold by expanding the singular equations. The two
output ranks may differ. Section~\ref{sec:stability} handles their
difference using the left space of one output and the right space of
the other. Appendix~\ref{sec:prox} gives an example showing why
shortening a clipped proximal restart can fail even with exact
spectral computations.

\section{Upper bounds for sampling entries}\label{sec:upper}

\paragraph{A product plan.}
Define positive integer multiplicities and their totals by
\begin{equation}\label{eq:counts}
 c_i=\max\{1,\ceil{n_1u_i/r}\},\quad
 d_j=\max\{1,\ceil{n_2v_j/r}\},\qquad
 C=\sum_i c_i,\quad F=\sum_j d_j .
\end{equation}
Choose a row and a column independently on each draw, giving the joint law
\begin{equation}\label{eq:law}
                 \law_{ij}=\frac{c_i}{C}\frac{d_j}{F}.
\end{equation}
Only two lists of weights are needed. Let \(\Omega\) be the set of
distinct sampled positions and solve
\begin{equation}\label{eq:nnp}
     \min_{X\in\R^{n_1\times n_2}}\ \norm X_*
     \qquad\text{subject to}\qquad
     X_{ij}=M_{ij}\quad ((i,j)\in\Omega).
\end{equation}
Here \(\norm X_*\) is the sum of the singular values. The decoder
returns the unique minimizer when it exists and zero otherwise.
It uses neither the leverage scores nor the sampling weights.

\Needspace{6\baselineskip}
\paragraph{A concentrated profile.}
Consider an \(n\times n\) rank-one target with just one nonzero entry.
A uniform draw finds it with probability \(1/n^2\). Under
\eqref{eq:counts} its row and column each receive \(n\) copies, and all
other coordinates receive one. The hit probability is therefore
\(n^2/(2n-1)^2>1/4\). The scores identify its location, so a rule tailored to this
profile can read that entry with certainty.
The optimality of \eqref{eq:law} concerns the worst case over profiles.

\paragraph{Uniform sampling as an input.}
We use the following result from \emph{Optimal Matrix Completion}
\citep[Theorem~1]{haririExt}. We need its
with-replacement statement even when the draw count exceeds the
number of positions. The Lean development includes this proof.

\begin{proposition}[Uniform draws]\label{prop:uniform}
Let \(Y\in\R^{a\times b}\) be a fixed rank-\(r\) matrix with
leverage scores at most \(\mu r/a\) on the left and \(\mu r/b\)
on the right, where \(\mu\ge1\).
With \(k\ge 2^{40}\mu r\max(a,b)\log(a+b)\) independent uniform
draws, \(Y\) uniquely minimizes the nuclear norm subject to the
observations with probability at least \(1-(a+b)^{-3}\).
\end{proposition}

\paragraph{Why the with-replacement bound has no cap.}
Here is the transfer used in the companion theorem. Write
\(D'=a+b\) and let \(t=2^{39}\mu r\log D'/\min\{a,b\}\).
Its intensity estimate bounds the probability of failure under
independent inclusion at \(1-e^{-t}\) by \((D')^{-3}/2\).
This is the estimate \texttt{recovery\_at\_intensity} in the
included Lean proof. It applies also when \(t>1\).
A Poisson number of uniform draws with mean \(tab\) produces
exactly these indicators by \eqref{eq:poisson}.
The count is at most \(k\) with probability at least \(1/2\)
by Markov's inequality. Failure decreases with the number of
draws, so its probability at \(k\) is at most twice its Poisson
average. This proves the stated transfer.

\subsection{Splitting coordinates}

Splitting rows to bound their influence is standard in randomized
linear algebra. For example, the case \(p=2\) of the sensitivity
construction in \citet[Lemma~A.4]{wy} gives the one-sided operation
below. We apply it to both frames in \eqref{eq:scores} and use the
same maps on every competitor in \eqref{eq:nnp}.

Index the new rows by \((i,a)\) with \(1\le a\le c_i\), and the new
columns by \((j,b)\) with \(1\le b\le d_j\). Define
\(A\in\R^{C\times n_1}\) and \(G\in\R^{F\times n_2}\) by
\[
 A_{(i,a),i'}=\frac{\mathbf 1_{\{i=i'\}}}{\sqrt{c_i}},
 \qquad
 G_{(j,b),j'}=\frac{\mathbf 1_{\{j=j'\}}}{\sqrt{d_j}}.
\]
Both maps have orthonormal columns. For \(X\in\R^{n_1\times n_2}\),
let \(\mathcal L(X)=AXG^\tr\). Then
\begin{equation}\label{eq:lift}
 \mathcal L(X)_{(i,a),(j,b)}=\frac{X_{ij}}{\sqrt{c_id_j}},
 \qquad A^\tr\mathcal L(X)G=X,\qquad
 \norm{\mathcal L(X)}_*=\norm X_* .
\end{equation}
Indeed, multiplying the two frames of a compact SVD by \(A\) and \(G\)
preserves their column Gram matrices and all positive singular values.
The zero matrix satisfies the identity directly.

\begin{figure}[!b]
\centering
\begin{tikzpicture}[font=\small,draw=ink,text=ink,line cap=round]
  \node[font=\small\bfseries] at (1.8,3.54) {Uniform draws on copies};
  \node[font=\small\bfseries] at (9.15,3.54) {Original entry masses};
  \begin{scope}[x=.72cm,y=.50cm]
    \fill[ink!4] (0,0) rectangle (5,6);
    \fill[teal!14] (0,3) rectangle (5,6);
    \fill[teal!9] (0,0) rectangle (2,3);
    \fill[teal!78!ink] (0,3) rectangle (2,6);
    \foreach \x in {0,...,4}
      \foreach \y in {0,...,5} {
        \ifnum\x<2
          \ifnum\y>2
            \fill[white] (\x+.5,\y+.5) circle (1.6pt);
          \else
            \fill[ink!65] (\x+.5,\y+.5) circle (1.25pt);
          \fi
        \else
          \fill[ink!65] (\x+.5,\y+.5) circle (1.25pt);
        \fi
      }
    \draw[white,thin] (1,0)--(1,6);
    \foreach \y in {4,5} \draw[white,thin] (0,\y)--(5,\y);
    \draw[ink,line width=.65pt] (0,0) rectangle (5,6);
    \foreach \x in {2,3,4} \draw[ink!80] (\x,0)--(\x,6);
    \foreach \y in {1,2,3} \draw[ink!80] (0,\y)--(5,\y);
    \foreach \x/\j in {1/1,2.5/2,3.5/3,4.5/4}
      \node[font=\footnotesize] at (\x,-.5) {\(\j\)};
    \foreach \y/\i in {4.5/1,2.5/2,1.5/3,.5/4}
      \node[font=\footnotesize] at (-.38,\y) {\(\i\)};
  \end{scope}
  \draw[-{Stealth[length=5pt]},teal,thick] (3.95,1.5)--(6.45,1.5);
  \node[font=\small] at (5.20,1.86) {Forget labels};
  \node[font=\small] at (5.20,1.12) {\(\displaystyle \frac{c_i d_j}{30}\)};
  \begin{scope}[shift={(7.15,0)},x=1cm,y=.75cm]
    \fill[ink!4] (0,0) rectangle (4,4);
    \fill[teal!14] (0,3) rectangle (4,4);
    \fill[teal!9] (0,0) rectangle (1,3);
    \fill[teal!78!ink] (0,3) rectangle (1,4);
    \draw[ink!80,step=1] (0,0) grid (4,4);
    \draw[ink,line width=.65pt] (0,0) rectangle (4,4);
    \node[white] at (.5,3.5) {\(6/30\)};
    \foreach \x in {1,2,3} \node at (\x+.5,3.5) {\(3/30\)};
    \foreach \y in {0,1,2} {
      \node at (.5,\y+.5) {\(2/30\)};
      \foreach \x in {1,2,3} \node at (\x+.5,\y+.5) {\(1/30\)};
    }
    \foreach \i in {1,...,4} {
      \node[font=\footnotesize] at (\i-.5,-.333) {\(\i\)};
      \node[font=\footnotesize] at (-.28,4.5-\i) {\(\i\)};
    }
  \end{scope}
\end{tikzpicture}
\caption{A rank-one example with \(u=(3/4,1/4,0,0)\) and
\(v=(1/2,1/4,1/4,0)\). Each original position stands for a block of
\(c_id_j\) equally likely lifted positions. The highlighted block has
six of the thirty positions, so the first entry has probability \(1/5\)
on each draw. Each dot on the left has mass \(1/30\).}
\label{fig:split}
\end{figure}
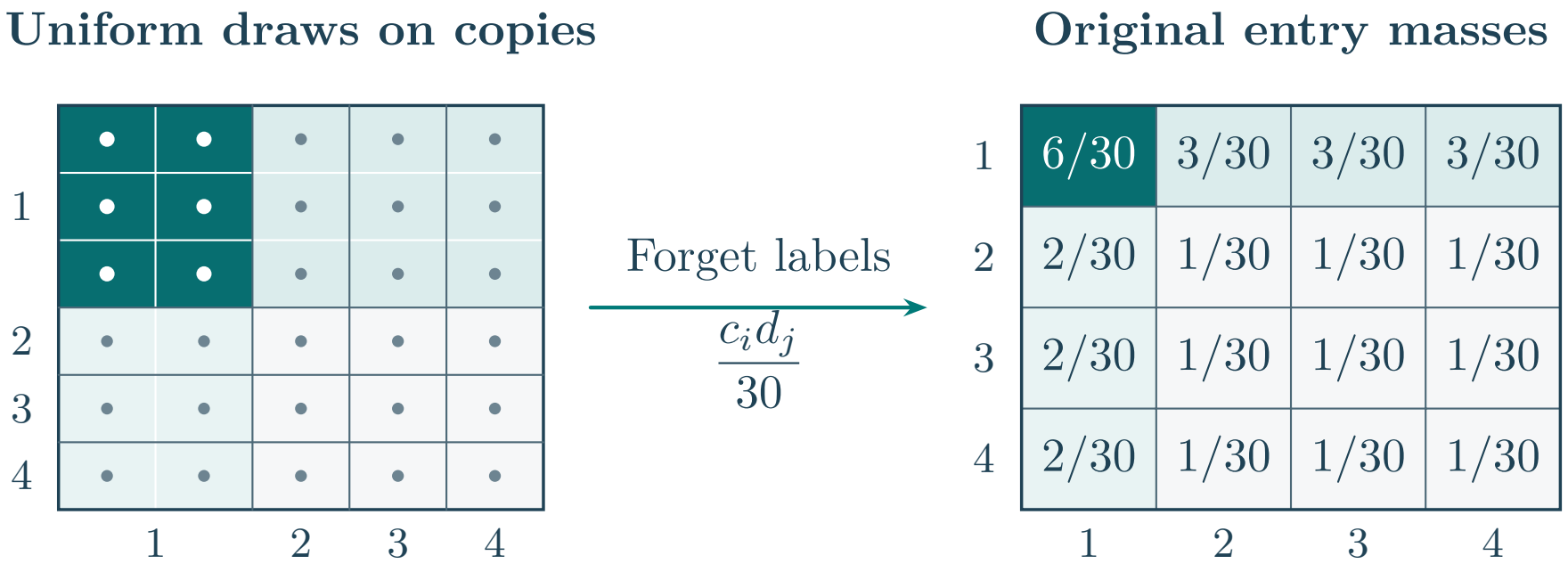

\begin{lemma}\label{lem:split}
The matrix \(\mathcal L(M)\) has rank \(r\) and standard incoherence
at most two. Its dimensions satisfy \(n_1\le C\le2n_1\) and
\(n_2\le F\le2n_2\).
\end{lemma}
\begin{proof}
We have \(1\le c_i\le 1+n_1u_i/r\), so summing gives the two bounds
on \(C\). The left singular frame \(AU\) has squared row norms
\[
 \norm{(AU)_{(i,a),:}}_2^2=\frac{u_i}{c_i}
 \le\frac r{n_1}\le\frac{2r}C .
\]
The same argument for \(d_j\) and \(GV\) gives the stated bounds on
\(F\) and the right leverage scores. Rank follows from \eqref{eq:lift}.
\end{proof}

\subsection{Projecting the observations}

\begin{proposition}[A batch of product draws]\label{prop:batch}
For \(k\ge2^{43}R\log D\), the probability that \(M\) uniquely minimizes
\eqref{eq:nnp} under \eqref{eq:law} is at least \(1-\min\{D^{-3},1/10\}\).
\end{proposition}
\begin{proof}
Draw \(k\) independent uniform positions on the \(C\times F\) grid
and, as in Figure~\ref{fig:split}, forget the copy labels \(a,b\). Each original pair \((i,j)\)
has \(c_id_j\) preimages. The projected record therefore has the
product law \eqref{eq:law} at each draw and remains independent
across draws.

Fix any such record for which \(\mathcal L(M)\) uniquely minimizes
the nuclear norm in the lifted problem. Every feasible \(X\) in
\eqref{eq:nnp} gives a feasible \(\mathcal L(X)\) by the first
identity in \eqref{eq:lift}. If \(X\ne M\), injectivity and the
remaining identities give
\[
 \norm M_*=\norm{\mathcal L(M)}_*<
          \norm{\mathcal L(X)}_*=\norm X_* .
\]
This implication holds for competitors of every rank. The decoder
can solve \eqref{eq:nnp} without constructing the larger matrix.

Since \(D\ge2\), we have \(\log(C+F)\le\log(2D)\le2\log D\).
Lemma~\ref{lem:split} bounds the threshold in Proposition~\ref{prop:uniform}
by \(2^{40}\cdot2r\cdot2L\cdot2\log D=2^{43}R\log D\).
The failure probability is at most \((C+F)^{-3}\le D^{-3}\), which
is below \(1/10\) for \(D\ge3\). When \(D=2\), the budget ensures at
least one draw of the only entry.
\end{proof}

\paragraph{Arbitrary confidence.}
Use \(T=\ceil{\log(1/\delta)/\log D}\) independent batches of
\(b=\ceil{2^{43}R\log D}\) draws each. Unique recovery on one batch implies
unique recovery on their union, since additional data only shrink the feasible
set and preserve the target. The failure probability is at most
\(D^{-3T}\le\delta\), and \(bT\le2^{44}A_\delta\) since \(R\log D\ge\log 2\).
Extra draws preserve the guarantee. This proves the i.i.d.\ upper bound
with \(\ceil{2^{44}A_\delta}\) draws. One draw suffices when \(N=1\).

\subsection{From draws to independent inclusions}\label{sec:poisson}

Let \(S_j\) be the set of distinct positions in \(j\) i.i.d.\ draws from
any law \(\law\). If \(Y\) is independent and Poisson with mean \(t\),
then \(S_Y\) is a mask with independent inclusion probabilities
\begin{equation}\label{eq:poisson}
       p_e=1-\exp(-t\law_e), \qquad
       \E |S_Y|=\sum_e p_e\le\min\{N,t\}.
\end{equation}
Indeed, for any set \(B\) of entries, the probability of missing it is
\(\E(1-\law(B))^Y=e^{-t\law(B)}=\prod_{e\in B}(1-p_e)\), where
\(\law(B)=\sum_{e\in B}\law_e\). These probabilities determine the
law by inclusion-exclusion.

\Needspace{8\baselineskip}
Take \(\law\) from \eqref{eq:law}, \(t=2^{50}A_\delta\) and
\(k_0=\ceil{2^{45}A_\delta}\). At every count at least \(k_0\), the i.i.d.\
bound at error \(\delta/2\) applies since
\(\log(2D/\delta)\le2\log(D/\delta)\). For the remaining counts,
\[
 \Prob(Y<k_0)\le e^{k_0}\E e^{-Y}
    = \exp(k_0-t(1-e^{-1}))\le e^{-t/4}\le\delta/2 .
\]
Here \(4k_0\le t\) and \(t/4\ge\log(2/\delta)\). This proves the
Bernoulli upper bound with the ordinary nuclear norm.

\subsection{A comparison for successive sampling}\label{sec:compare}

Call a property \(E\) of a mask increasing if every superset preserves it.
Two examples will be used in opposite directions. Unique recovery is
increasing, as is hitting every member of a prescribed list of rectangles.

\begin{lemma}\label{lem:successive}
Let \(W_k\) be the mask obtained by \(k\) successive weighted draws from
weights \(\law\) summing to one, with at least \(k\) positive weights.
There exists an independent Bernoulli mask \(V\) with \(\E|V|\le8k\)
such that every increasing property \(E\) satisfies
\[
 \Prob(S_k\in E)\le\Prob(W_k\in E)
       \le\Prob(V\in E)+e^{-3k}.
\]
\end{lemma}
\begin{proof}
For \(S\) contained in the support, let \(f(S)\) be the probability of
\(E\) after filling \(S\) to size \(k\) by the successive rule.
Set \(f(S)=\mathbf 1_E(S)\) for \(|S|\ge k\). For an independent position
\(X\) of law \(\law\) and \(|S|<k\),
\[
 \E f(S\cup\{X\})
   =\law(S) f(S)+\sum_{e\notin S}\law_e f(S\cup\{e\})=f(S).
\]
The last equality is the recursion for the first fresh position. For
\(|S|\ge k\) the expectation is at least \(f(S)\) by monotonicity.
Thus \(\E f(S_j)\ge f(\varnothing)=\Prob(W_k\in E)\) for all \(j\),
with equality for \(j\le k\). Also,
\[
 \mathbf 1_E(S)\le f(S)\le\mathbf 1_E(S)+\mathbf 1_{\{|S|<k\}} .
\]
This gives the first inequality at \(j=k\).

For the second, use the entire support if its size is at most \(8k\).
Otherwise choose \(t\ge0\) so that \(\sum_e(1-e^{-t\law_e})=8k\).
This is possible by continuity and the limit as \(t\to\infty\).
With \(V=S_Y\) as in \eqref{eq:poisson}, averaging over \(Y\) gives
\(\Prob(W_k\in E)\le\E f(V)\le\Prob(V\in E)+\Prob(|V|<k)\).
Independence gives
\[
 \Prob(|V|<k)\le e^k\prod_e(1-p_e(1-e^{-1}))
 \le\exp(k-8k(1-e^{-1}))\le e^{-3k}.\qedhere
\]
\end{proof}

Use the positive weights in \eqref{eq:law} with
\(k=\min\{N,\ceil{2^{44}A_\delta}\}\). At \(k=N\) we observe everything.
Otherwise the first inequality of Lemma~\ref{lem:successive} transfers
the i.i.d.\ recovery guarantee. The second inequality will transfer a
lower bound even when \(\delta\) is smaller than \(e^{-3k}\).

\section{Upper bounds from whole rows and columns}\label{sec:cross}
Draw \(t=\ceil{r\log(2r/\delta)}\) row indices independently with
probabilities \(u_i/r\) and \(t\) column indices independently with
probabilities \(v_j/r\). Observe the entire rows and columns in the two
lists. The resulting cross has size at most \(\min\{N,tD\}\).
Adding arbitrary unobserved entries up to this common size gives the
fixed-size version.

\Needspace{8\baselineskip}
\begin{lemma}[Spanning the two singular spaces]\label{lem:span}
With probability at least \(1-\delta\), the selected rows of \(U\)
span \(\R^r\) and the selected rows of \(V\) span \(\R^r\).
On this event the observations determine \(M\) uniquely among rank-\(r\)
matrices.
\end{lemma}
\begin{proof}
If the rows of \(U\) already chosen span a subspace of codimension \(d\),
let \(Q\) project onto its orthogonal complement. The conditional
probability that the next row increases the span is at least
\[
 \frac1r\sum_i\norm{QU_{i,:}^{\tr}}_2^2
   =\frac1r\operatorname{tr}(QU^\tr U)=\frac dr .
\]
Indeed, the summand vanishes on the current span and is at most \(u_i\)
elsewhere. The expected codimension after \(t\) draws is at most
\(r(1-1/r)^t\le r e^{-t/r}\le\delta/2\). A positive codimension is
at least one. Apply the same argument to \(V\) and take a union bound.

On this event, the observed intersection has rank \(r\). Choose any
nonsingular \(r\times r\) minor \(M_{I,J}\) there. The columns with
indices in \(J\) form a basis, and restriction to \(I\) determines the
coordinates of every other column. Thus
\begin{equation}\label{eq:cur}
               M=M_{:,J}(M_{I,J})^{-1}M_{I,:}.
\end{equation}
Every rank-\(r\) competitor has the same minor and the same factors
on the right, proving~uniqueness.\qedhere
\end{proof}

The cost is at most \(32\min\{N,J_\delta\}\) with the notation of Theorem~\ref{thm:main}.
The rule can return the unique rank-\(r\) completion when one exists,
with any fallback on failure. Equation~\eqref{eq:cur} gives explicit
reconstruction on the spanning event. We make no nuclear-norm claim for
this budget. A deterministic sampler can always read all \(N\) entries.

\paragraph{Rank one.}
Select any positive-score row and positive-score column. Their intersection
is nonzero, so \eqref{eq:cur} recovers \(M\) from \(L+s-1\) positions
with certainty. This mask can also be realized by setting Bernoulli
probabilities to zero or one, or by using positive weights only on the
cross and sampling until it is exhausted. It works for every distinct-entry
model, including profiles with zero scores.

\section{What the observations must reveal}\label{sec:lower}

We now turn to lower bounds. Transpose if necessary so \(M\) has \(L\)
rows and \(s\) columns. Transposition exchanges the two score vectors
and preserves the sampling restrictions and costs.

The same family of matrices will serve all six lower bounds. Each
designated sign can be read only inside a small rectangle. For a
deterministic pattern it suffices to move one rectangle off the observed
entries. For a randomized pattern we need a single placement that defeats
a substantial fraction of the possible masks. Independence lets us count
misses across many rectangles at once. For arbitrary patterns we instead
expose a group of disjoint column blocks in sequence.

\subsection{Matrices with indistinguishable scores}
We use the rectangular construction of \citet[Appendix~D]{haririExt}
at incoherence one. The details below
explain why every member gives the same oracle answers even when
neither dimension is divisible by \(r\).

\Needspace{10\baselineskip}
\begin{lemma}[Flat scores and local changes]\label{lem:family}
There is a finite family \(M_\epsilon\) of rank-\(r\) matrices
indexed by sign vectors, with \(K\ge L/4\) designated signs and
pairwise disjoint rectangles \(R_1,\ldots,R_K\), such that
\begin{enumerate}
\item every \(M_\epsilon\) has scores \(u_i=r/n_1,\ v_j=r/n_2\)
and all its positive singular values equal one,
\item the designated signs form \(g=\lfloor L/r\rfloor\) groups of
\(h=\ceil{r/2}\) signs. Their rectangles have the form
\(I_{aj}\times B_j\) with \(|I_{aj}|\le2\), \(|B_j|\le w=\ceil{s/r}\).
All \(K=gh\) row sets are mutually disjoint and the \(h\) column
blocks are mutually disjoint. Each group uses the same column blocks,
\item flipping a designated sign changes the matrix only inside its
rectangle and changes at least one entry.
\end{enumerate}
\end{lemma}
\begin{proof}
Put \(h=\ceil{r/2}\). We first describe a \(d\times r\) frame \(W\)
for any \(d\ge r\) with orthonormal columns, every squared row
norm \(r/d\), and each of its first \(h\) columns supported on its
own block of \(b=\ceil{d/r}\) rows, the blocks being disjoint.

For use in this construction, any list of row energies in \([0,1]\)
summing to an integer \(j\) can be realized by a frame with \(j\)
orthonormal columns. An integral list gives coordinate columns.
Otherwise two fractional entries have sum \(z\). Replace them by
\(\max(0,z-1)\) and \(\min(1,z)\), reducing the number of fractional
entries. Realize this new list by induction. A rotation through a
quarter turn exchanges the two row energies continuously. An
intermediate angle restores the first target energy, and preservation
of their sum restores the second.

If \(b=1\), take \(W=I_r\). Otherwise \(d\ge(b-1)r+1\ge b(r+1)/2\),
so the \(h\) blocks fit. Start with one coordinate column per block,
reserving a single row in each. Use the preceding construction for
the remaining \(r-h\) columns with row energies zero on reserved
rows, \((br/d-1)/(b-1)\) on the other rows inside the blocks, and
\(r/d\) elsewhere. These numbers are in \([0,1]\) and sum to
\(h(br/d-1)+(d-hb)r/d=r-h\). All columns are now orthonormal.
Each block has total energy \(br/d\). Rotate pairs of rows within a
block, one below and one above the mean, fixing one row at the mean
at each step. This equalizes the energies without enlarging the
designated supports.

Use such a frame \(V\) with \(d=s\) on the short side. Partition the
long side into \(g=\lfloor L/r\rfloor\) groups of sizes \(r\le d_a<2r\)
by placing all remaining rows in the first group. For each group take
a frame \(W_a\) with \(d_a\) rows and set
\[
 U_a=\sqrt{d_a/L}\ W_a\operatorname{diag}(\epsilon_{a1},\ldots,\epsilon_{ar}),
 \qquad U=\begin{bmatrix} U_1\\ \vdots\\ U_g\end{bmatrix},
 \qquad M_\epsilon=UV^\tr .
\]
Then \(U^\tr U=\sum_a(d_a/L)I_r=I_r\) and every row has squared
norm \(r/L\). Thus the scores and singular values are as claimed.

Designate the first \(h\) signs of each group. There are
\(K=gh\ge (L/(2r))(r/2)=L/4\) of them. Changing sign \((a,j)\)
changes only group \(a\), by a nonzero multiple of
\((W_a)_{:,j}V_{:,j}^\tr\). The corresponding rectangle has size
at most \(2\ceil{s/r}\le4s/r\). Within each group the designated
columns of \(W_a\) use disjoint row sets. Different groups lie in disjoint
rows, and \(V\) supplies the same \(h\) blocks to each group.
\end{proof}

\Needspace{7\baselineskip}
\subsection{Pairing indistinguishable inputs}\label{sec:pair}
Choose all signs independently and uniformly. The distribution of the
record is independent of the signs. If some rectangle is missed, pair
the sign vectors by flipping the first missed designated sign. This
involution preserves every revealed value and the scores, and changes
the target. The decoder has the same output distribution on both
members of a pair, so their success probabilities sum to at most one.
Consequently, every plan with worst-case error at most \(\delta\) satisfies
\begin{equation}\label{eq:necessary}
  \Prob\{\text{every designated rectangle is hit}\}\ge1-2\delta .
\end{equation}
This holds for every fixed permutation of the rows and columns of the
family. The pairing can depend on the record. Averaging over records
and signs still gives a fixed hard input whenever \eqref{eq:necessary} fails.

For another application of the same argument, take one flat-score target
from Lemma~\ref{lem:family} and multiply each row by its own sign.
All rows are nonzero, and changing their signs preserves both score
vectors. Every row must be observed simultaneously with probability
at least \(1-2\delta\). In particular,
\begin{equation}\label{eq:rows}
                  \E|\Omega|\ge(1-2\delta)L .
\end{equation}
This proves the distinct-entry lower bounds for rank one.

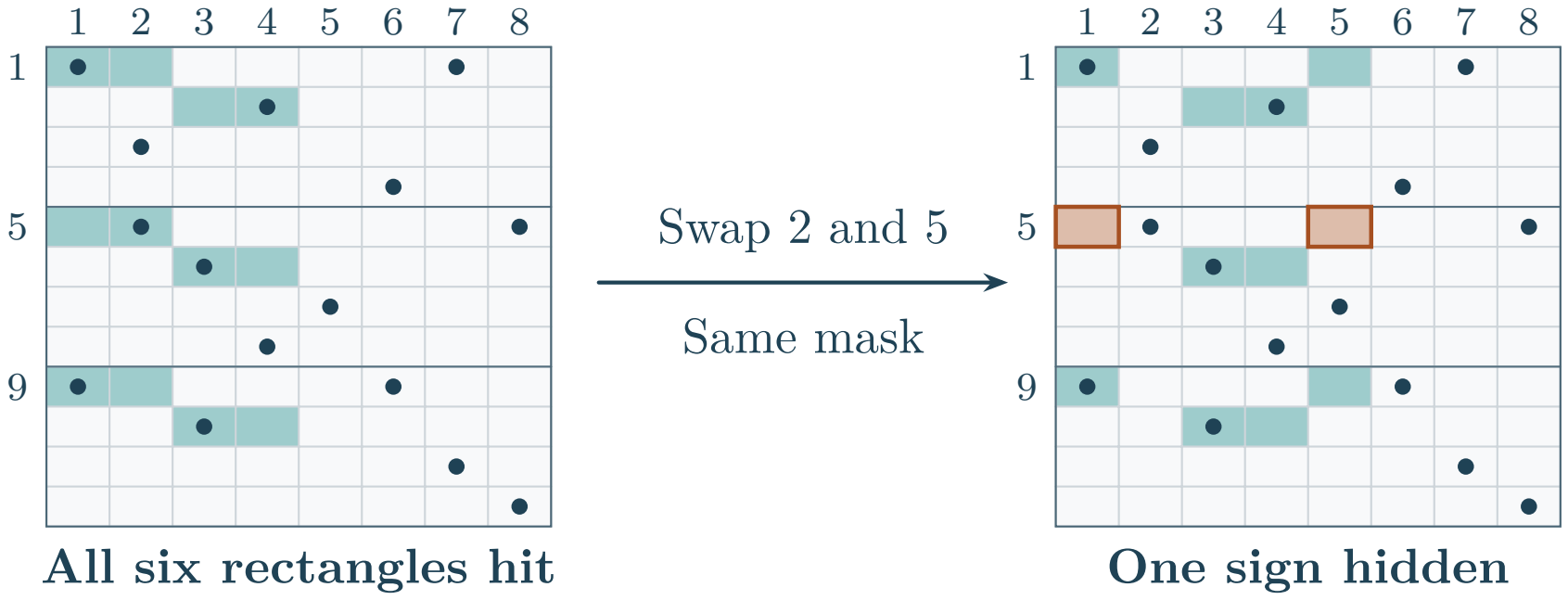
\begin{figure}[t]
\centering
\begin{tikzpicture}[font=\small,text=ink,line cap=round]
\foreach \off/\c/\side in {0/2/0,7.2/5/1}{
 \begin{scope}[shift={(\off,0)},x=.45cm,y=-.285cm]
   \fill[ink!3] (0,0) rectangle (8,12);
   \foreach \i in {1,5,9}{
     \foreach \j in {1,\c}{
       \fill[teal!38] (\j-1,\i-1) rectangle (\j,\i);
     }
     \fill[teal!38] (2,\i) rectangle (4,\i+1);
   }
   \ifnum\side=1
     \foreach \j in {1,\c}{
       \fill[ochre!38] (\j-1,4) rectangle (\j,5);
     }
   \fi
   \draw[ink!22,thin] (0,0) grid[xstep=.45cm,ystep=.285cm] (8,12);
   \foreach \i in {4,8} \draw[ink!75] (0,\i)--(8,\i);
   \draw[ink!80] (0,0) rectangle (8,12);
   \ifnum\side=1
     \foreach \j in {1,\c}{
       \draw[ochre,line width=.85pt] (\j-1,4) rectangle (\j,5);
     }
   \fi
   \foreach \i/\j in {1/1,1/7,2/4,3/2,4/6,5/2,5/8,6/3,7/5,8/4,9/1,9/6,10/3,11/7,12/8}{
      \fill[ink] (\j-.5,\i-.5) circle (1.65pt);
   }
   \foreach \j in {1,...,8} \node[font=\scriptsize] at (\j-.5,-.64) {\j};
   \foreach \i in {1,5,9} \node[font=\scriptsize] at (-.46,\i-.5) {\i};
   \ifnum\side=0
      \node[font=\small\bfseries] at (4,13.1) {All six rectangles hit};
   \else
      \node[font=\small\bfseries] at (4,13.1) {One sign hidden};
   \fi
 \end{scope}
}
\draw[-{Stealth[length=5pt]},ink,thick] (3.94,-1.68)--(6.86,-1.68);
\node[font=\small] at (5.4,-1.31) {Swap 2 and 5};
\node[font=\small] at (5.4,-2.06) {Same mask};
\end{tikzpicture}
\caption{A fixed observation mask (dots) on a \(12\times8\) rank-four
family. The shaded cells are six designated rectangles. A permutation
of the target moves the first column block from \(\{1,2\}\) to \(\{1,5\}\)
in all three groups. In row five both new positions are unobserved,
so the corresponding sign can be flipped without changing any data.
Hitting all rectangles is only a necessary condition.}\label{fig:signs}
\end{figure}

\paragraph{Deterministic patterns at rank at least two.}
For a mask of size at most \(N/8\), the sum over signs of the numbers
of distinct columns observed in \(I_{aj}\) is at most \(N/8\).
Since \(K\ge L/4\), one sign sees at most \(s/2\) columns. Permute
the short coordinates to place its column block in the complement,
which has size at least \(\ceil{s/2}\ge w\). The mask remains unchanged
because the scores are flat, as illustrated in Figure~\ref{fig:signs}. This contradicts \eqref{eq:necessary}
and proves the order \(N\) lower bound.

\Needspace{9\baselineskip}
\section{The lower bound for arbitrary randomized masks}\label{sec:joint}
Let \(r\ge2\). Choose a uniform permutation of the \(s\) columns of
Lemma~\ref{lem:family}, independently of the signs. This changes neither
score vector. Thus the sampled mask is independent of the permutation
and signs. We first work conditionally on any realized mask, allowing
arbitrary dependence among its entries.

\begin{lemma}\label{lem:perm}
For every mask of size \(a\le T_0=2^{-10}\min\{N,J_\delta\}\), the probability
over the column permutation of missing at least one designated rectangle is
at least \(7\delta/2\).
\end{lemma}
\begin{proof}
For each sign let \(S_{ij}\) denote the set of columns observed within
its row set \(I_{ij}\) in group \(i\).
The row sets are disjoint, so the sum of the sizes of the \(S_{ij}\)
is at most the mask size. At least half of the \(K\) signs see at
most \(8a/L\) columns each, since \(K\ge L/4\). Some group therefore
contains at least \(h/2\) such signs.

Choose \(H=\max\{1,\lfloor r/4\rfloor\}\) of them in this group.
Their column blocks are disjoint. Expose the images of these blocks
one after another, revealing the column labels within a block in any
fixed order. At each step at least \(s/2\) labels are available. For
\(r\ge4\) this follows from \(Hw\le(r/4)(2s/r)=s/2\).
For \(r=2,3\) there is only one block and \(s-w+1\ge s/2\).

Whatever was exposed in previous blocks, each new label is uniform
among the remaining labels. The conditional probability that the next
whole block avoids its own observed set is at least
\begin{equation}\label{eq:pzero}
 p_0=(1-16a/N)^w\ge \exp(-64a/R)\ge(\delta/r)^{1/16}.
\end{equation}
Indeed the forbidden set has size at most \(8a/L\), and
\(\log(1-x)\ge-2x\) for \(0\le x\le1/2\). The sets of forbidden
labels for different blocks may overlap arbitrarily.

The probability of hitting all \(H\) selected rectangles is at most
\((1-p_0)^H\le e^{-Hp_0}\) by successive conditioning. Since \(H\ge1\)
and \(8H\ge r\), we have
\((Hp_0)^{16}\ge\delta/8\ge(7\delta)^{16}\), where the second inequality
uses \(\delta\le1/10\). Hence the miss probability is at least
\(1-e^{-7\delta}\ge7\delta/2\).
\end{proof}

If the expected size is at most \(T_0/4\), the probability of a mask
of size at most \(T_0\) is at least \(3/4\). Averaging the lemma gives
miss probability at least \(21\delta/8>2\delta\). Some fixed permutation
therefore violates \eqref{eq:necessary}. This proves the lower bound
\(2^{-12}\min\{N,J_\delta\}\) even for an expected budget. The formal proof
uses the equivalent affine lower bound
\((7\delta/2)(1-|\Omega|/T_0)\) on the conditional miss probability.

\section{The dimension logarithm for entry sampling}\label{sec:entries}
Two observations explain the larger logarithm here. First, a column
permutation can make the \emph{expected number} of missed signs large,
using all \(K\) signs at once. Second, when misses have nonpositive
pairwise covariance, a large mean forces a substantial chance of at
least one miss. Specifically, for a count \(Z\) of such misses with
\(a=\E Z>0\), we have \(\E Z^2\le a^2+a\). Cauchy--Schwarz gives
\begin{equation}\label{eq:second}
          \Prob(Z>0)\ge\frac{a^2}{\E Z^2}\ge\frac{a}{1+a}
                          \ge\tfrac12\min\{1,a\}.
\end{equation}
A joint choice of entire rows and columns can correlate the misses,
so this last step needs a restriction on the sampling law.

\Needspace{9\baselineskip}
\subsection{Independent draws with replacement}\label{sec:iidlower}
Evaluate the sampling plan at the two constant score vectors to obtain
\(\law\). Write \(\law(B)=\sum_{e\in B}\law_e\). Identify the grid
with the product of cyclic groups of orders \(n_1,n_2\). Translate
each rectangle and every matrix in Lemma~\ref{lem:family} by the
same pair of shifts \(t\). This permutes rows and columns and leaves
the scores unchanged. Under the same law \(\law\), averaging over shifts gives
\[
  \E_t\sum_{i=1}^K\law(t+R_i)
  =\sum_{i=1}^K\frac{|R_i|}{n_1n_2}
  \le \frac{4K}{rL}.
\]
The equality holds because each position visits each point of the grid
once as the shift varies. Before taking any samples, choose a shift
attaining at most the average. For the rest of the proof let \(R_i\) denote the translated
rectangles, \(q_i=\law(R_i)\), and \(\bar q=K^{-1}\sum_iq_i\).
We have obtained
\begin{equation}\label{eq:mean}
                   \bar q\le 4/(rL).
\end{equation}
Only the average mass is controlled. This is enough because the
probability of missing a set is convex in its mass.

For \(k\le R\log D/1024\), the probability of missing at least one rectangle
is at least \(1/3\). This is immediate at \(k=0\). For \(k>0\)
the bound on \(k\) forces \(R\ge8\), since \(D\le2R\).
Write \(Z\) for the number of missed rectangles. Jensen's inequality
and \eqref{eq:mean} give
\[
 \E Z=\sum_i(1-q_i)^k\ge K(1-\bar q)^k\ge K e^{-8k/R}
 \ge KD^{-1/128}\ge 1/2 .
\]
Here \(D\le8K\) and \(K\ge1\). The miss probability for rectangles
\(i\ne j\) together is \((1-q_i-q_j)^k\le(1-q_i)^k(1-q_j)^k\).
The middle bound of \eqref{eq:second} now gives the claim.

To see the confidence dependence, suppose \(N>1\). If \(R\ge8\)
then some rectangle has mass \(q\le4/R\le1/2\). If \(R<8\), take a
least-sampled row in the row-sign construction. Its mass is at most
\(1/L\le1/2\) and also at most \(4/R\), since \(r\le L\) and \(rL<8\).
For \(k\le R\log(1/\delta)/16\), the probability of missing this set
is at least \(e^{-8k/R}\ge\sqrt\delta>2\delta\). Together the two
obstructions exclude all \(k\le2^{-11}A_\delta\) by \eqref{eq:necessary}.
For \(N=1\) the two possible signs of a unit entry already exclude
zero draws.

\begin{corollary}[Leverage sampling at constant error]\label{cor:leverage}
Let \(B_0=rL\log D\) and let \(k_\star\) denote the minimax number of
i.i.d.\ draws at error \(1/10\). For every \(1\le r\le s\),
\[
                  2^{-10}B_0\le k_\star\le(2^{43}+2)B_0 .
\]
For \(k\ge2^{43}B_0\), the product law \eqref{eq:law} makes every fixed
target the unique minimizer of \eqref{eq:nnp} with probability at least
\(1-\min\{D^{-3},1/10\}\). For \(k\le2^{-10}B_0\), every score-based
draw law and randomized decoder incur error at least \(1/6\) on some
fixed target with \(u_i=r/n_1\), \(v_j=r/n_2\) and all nonzero singular
values equal to one.
\end{corollary}
\begin{proof}
Proposition~\ref{prop:batch} gives the upper bound on failure. Rounding
the draw count up adds at most \(2B_0\) since \(B_0\ge\log 2\).
For the lower bound the translated family above has miss probability
at least \(1/3\). Pairing signs as in Section~\ref{sec:pair} gives
average error at least \(1/6\), attained or exceeded by a fixed member
of that family. Since \(1/6>1/10\), taking the infimum gives the claim.
\end{proof}

\Needspace{9\baselineskip}
\subsection{Independent inclusion and successive weights}
Assume \(r\ge2\) and a budget
\begin{equation}\label{eq:small}
                  b\le 2^{-20}\min\{N,A_\delta\}.
\end{equation}
Consider any independent Bernoulli mask \(V\) of mean size at most \(8b\)
on the flat profile. This covers independent inclusion directly and
allows the comparison mask of Lemma~\ref{lem:successive}.

\begin{lemma}\label{lem:bern}
There is a fixed column permutation such that \(V\) misses at least one
designated rectangle with probability at least \(3\delta\).
When \(b\ge1\) the bound improves to \(3\delta+e^{-3b}\).
\end{lemma}
\begin{proof}
First permute the columns uniformly. Fix \(V\) and let \(d_i\) count the
columns observed in the row set of sign \(i\). A block of width at most
\(w\) avoids these columns with probability at least
\((1-2d_i/s)_+^w\), where \(x_+=\max\{0,x\}\). This follows by exposing
that block alone, with at least \(s-w+1\ge s/2\) columns available at
each step. Since \(\sum_i d_i\le |V|\), Jensen's inequality over both
the random mask and the uniform sign index gives a fixed permutation
for which the expected number of misses satisfies
\begin{align}
 a=\E Z&\ge K(1-16b/(Ks))_+^w
       \ge K(1-64b/N)^w
       \ge K\exp(-256b/R)=:a_0 .\label{eq:meanmiss}
\end{align}
The last inequality uses \(w\le2s/r\) and \(64b/N\le1/2\).
For this fixed permutation the rectangles are disjoint, so their miss
indicators under \(V\) are independent.

By \eqref{eq:small}, \(256b/R\le\log(D/\delta)/4096\). Since
\(D\le8K\) and \(K\ge1\),
\[
     a_0\ge K\bigl(\delta/(8K)\bigr)^{1/4096}
                  \ge 8\delta .
\]
For the last inequality one can use \(K\ge1\) and check the smallest
ratio at \(\delta=1/10\). Thus \eqref{eq:second} gives at least
\(4\delta\). When \(b\ge1\), \eqref{eq:small} implies \(L\ge1024\),
so \(R\ge2048\). Hence \(a_0\ge e^{-b/8}\ge8e^{-3b}\).
We have \(3\delta\le(3/8)\min\{1,a_0\}\) and
\(e^{-3b}\le(1/8)\min\{1,a_0\}\). Their sum is covered by
\eqref{eq:second}.
\end{proof}

The Bernoulli lower bound follows from \eqref{eq:necessary}. For
successive draws let \(b=k\). Equation~\eqref{eq:rows} allows us to
assume \(k\ge1\). First choose \(V\) as in Lemma~\ref{lem:successive},
then choose the permutation from Lemma~\ref{lem:bern}. Apply the
comparison to the increasing property of hitting every rectangle.
It leaves miss probability at least \(3\delta\) under the successive
rule, again violating \eqref{eq:necessary}. This completes the proof
of Theorem~\ref{thm:main} by taking infima over the feasible budgets.

\section{Imperfect leverage information}\label{sec:envelopes}

Consider two variants, with a known number \(\alpha\ge1\).
In the first, the only side information is the incoherence bound
\[
              u_i\le\alpha r/n_1,\qquad v_j\le\alpha r/n_2 .
\]
One sampler and decoder must work for this entire class. In the second,
there is no incoherence restriction. Instead, both rules receive vectors
\(\tilde u,\tilde v\) satisfying
\begin{equation}\label{eq:over}
  \tilde u_i\ge u_i,\qquad \tilde v_j\ge v_j,\qquad
  \sum_i\tilde u_i\le\alpha r,\qquad \sum_j\tilde v_j\le\alpha r .
\end{equation}
These inequalities are the only guarantees on the estimates. We require
success for every compatible pair of vectors and every corresponding
target. At \(\alpha=1\), both inequalities on total mass force the
estimates to be exact.

\Needspace{12\baselineskip}
\begin{theorem}[Incoherence and score overestimates]\label{thm:over}
Put \(\rho=\min\{\alpha r,s\}\) and \(R_\alpha=L\rho\).
For \(2\le r\le s\), both experiments have the minimax rates in
Theorem~\ref{thm:main} with \(R_\alpha\) in place of \(R\) and the same
absolute constants. In particular, the randomized mask rate is
\[
                  \min\{N,\alpha rL\log(r/\delta)\}.
\]
The i.i.d.\ rate \(R_\alpha\log(D/\delta)\) also holds at rank one
when \(N>1\).
\end{theorem}

\begin{proof}
The constant vectors \(\tilde u_i=\alpha r/n_1\),
\(\tilde v_j=\alpha r/n_2\) are admissible for every matrix of incoherence
at most \(\alpha\). Thus upper bounds for \eqref{eq:over} imply bounds
for the first experiment, and lower bounds for the first experiment
apply to \eqref{eq:over}.

\paragraph{Upper bounds.}
Use \(\tilde u/\alpha,\tilde v/\alpha\) in \eqref{eq:counts}.
The totals are still at most \(2n_1,2n_2\), and
\(u_i/c_i\le\alpha r/n_1\le 2\alpha r/C\), with the same argument
on the right. The lifted incoherence is at most \(2\alpha\).
The entry-sampling proofs now apply with \(\alpha R\) in place
of \(R\). For the two distinct-entry rules the cap at \(N\) absorbs
all \(\alpha r\ge s\). For i.i.d.\ draws in this range, use the
uniform law. The chance of any unseen entry is at most
\(Ne^{-k/N}\), which is at most \(\delta\) for \(k\ge2N\log(D/\delta)\).

For a cross, normalize each supplied vector by its own sum. The probability
of increasing the span in Lemma~\ref{lem:span} is at least
\(d/(\alpha r)\) because every row has probability at least
\(u_i/(\alpha r)\). Thus \(\ceil{\alpha r\log(2r/\delta)}\) draws on
each side suffice. The bound holds for every realized cross, so the
fixed-size extension still applies. Full observation handles the
deterministic model.

\paragraph{Lower bounds.}
Use the long frame from Lemma~\ref{lem:family}. On the short side
construct a flat frame on \(d=\max\{r,\ceil{s/\alpha}\}\) coordinates,
then pad with zeros to length \(s\). Each leverage score is at most
\(r/d\le\alpha r/s\). Since \(d\le r\ceil{s/\rho}\), the designated
column blocks now have width at most \(w_\alpha=\ceil{s/\rho}\).
The long row sets and the grouping of the signs are unchanged.
Column permutations can change the true scores. In the first experiment
the record law is independent of all such permutations, so the pairing
argument still applies.

For \(r\ge2\) we have \(w_\alpha\le w\) and
\(w_\alpha\le2s/\rho\). In Lemma~\ref{lem:perm} the same \(H\) blocks
fit, and the exponential in \eqref{eq:pzero} becomes
\(\exp(-64a/R_\alpha)\). This gives the desired rank logarithm.
In Lemma~\ref{lem:bern} the last exponential in \eqref{eq:meanmiss}
becomes \(\exp(-256b/R_\alpha)\), and all subsequent inequalities
hold with \(R_\alpha\). The deterministic lower bound already holds
on the flat subclass. For i.i.d.\ draws, the shifted rectangles have
mean mass at most \(4/R_\alpha\) because their areas are at most
\(4s/\rho\). The proof of Section~\ref{sec:entries} therefore applies
with \(R_\alpha\), including at rank one. In the small case
\(R_\alpha<8\) and \(N>1\), a least-sampled row of a flat target has
mass at most \(1/L\le\min\{1/2,4/R_\alpha\}\).
\end{proof}

\paragraph{Comparing designs on the same matrix class.}
Consider \(n\times n\) matrices with incoherence at most one, rank
\(r=\ceil{\log n}\) and error tolerance \(1/10\). All leverage scores
are fixed by the dimensions and rank. The uniform threshold in
\emph{Optimal Matrix Completion} \citep{hariri} is
\(\Theta(n\log^2 n)\) as \(n\) grows. By Theorem~\ref{thm:over}, optimizing
the independent entry probabilities or using successive weights leaves
this order unchanged. A joint randomized pattern reduces the cost to
\(\Theta(n\log n\log\log n)\), and a deterministic pattern requires
\(\Theta(n^2)\). The three budgets differ even though the sampler has
exactly the same information in all three cases.

\paragraph{Rank one.}
The rank-one cross in Theorem~\ref{thm:main} uses the ability to certify
a nonzero pivot. An upper estimate alone need not provide that information.
Section~\ref{sec:delta-imperfect} compares deterministic masks with
random masks of fixed or expected size at every positive success level.

\clearpage
\begingroup
\allowdisplaybreaks[1]
\section{Nonconvex recovery with one update per scale}\label{sec:algorithm}

For the proof of Theorem~\ref{thm:nonconvex}, write \(m=|\Omega|\) and \(n=L\). 

Let \(\alpha=1/1000\), and define
\[
 b(u)=\begin{cases}\exp(-u^{-1000})&u>0,\\0&u\le0,\end{cases}
 \qquad \psi(s)=\frac{b(2s)}{b(2s)+b(2-2s)},\qquad
 f(x)=x\psi(|x|-1).
\]
Thus \(f\) is odd, vanishes on \([-1,1]\) and equals \(x\) for
\(|x|\ge2\). Write \(H_a(Y)\) for applying \(a f(\sigma/a)\)
to the singular values. This function specifies the ideal update.
The finite routine below approximates it and supplies supporting
spaces for the next step.

If \(p=1\), return the data. Rank zero and the scalar case have
the immediate solutions zero and full observation, respectively.
For \(p<1\) use \(n=L\) for all precision parameters. The dimensions
of the operators \(Z_t,Y_t\) are \(n_1\times n_2\). By increasing
\(C\) in \eqref{eq:rate} we can assume \(n\) exceeds any fixed
numerical constant, \(2r<s\) and \(1/p\le n\).
Set \(e=\max_\Omega |M_{ij}|\), taking the empty maximum to be zero.
If \(e=0\) set \(a_0=0\) and keep the zero state.
Otherwise take the first number
\(a_0\) in \(e,2e,4e,\ldots\) at least
\(2\|P_\Omega M\|\F/\sqrt p\). Set
\[
 a_t=2^{-t}a_0,\quad Z_0=0,\quad R_0\text{ empty},\qquad
 l=100\lceil\log_2 n\rceil .
\]
Here \(R_t\) has \(n_2\) rows and orthonormal columns spanning a space containing
the row space of \(Z_t\).

\Needspace{21\baselineskip}
\medskip
\hrule
\smallskip
\noindent\textbf{Step \(t=1,2,\ldots\).}
\begin{enumerate}\setlength{\itemsep}{2pt}\setlength{\parskip}{0pt}\setlength{\parsep}{0pt}
\item Form the linear operator
\[
 Y_t=Z_{t-1}+p^{-1}P_\Omega(M-Z_{t-1}).
\]
Store the correction only at observed entries.
\item Draw an independent standard Gaussian \(n_2\times r\) matrix \(G_t^0\).
Let \(G_t\) be its entrywise rounding by
\[
 g\longmapsto
 \begin{cases}
   n^{-61}\lfloor n^{61}g\rfloor & |g|\le n^{19},\\
   0 & \text{otherwise}.
 \end{cases}
\]
Write \(T=Y_t/a_t\). Form the bases
\[
 Q=\operatorname{orth}\big((TT^\top)^lT[\,G_t,\ R_{t-1}\,]\big),
 \qquad J=\operatorname{orth}(T^\top Q).
\]
Use ordered thin Gram--Schmidt, discarding dependent columns.
Here \(Q\) has \(n_1\) rows and \(J\) has \(n_2\) rows.
\item With \(C_t=(T^\top Q)^\top J\), use the small matrix routine in
Section~\ref{sec:core} to obtain \(D_t\) approximating \(H_1(C_t)\)
and orthonormal supporting frames \(L',R'\).
If both supporting widths are at most \(r\), set
\(Z_t=a_t QD_t J^\top\) and \(R_t=JR'\). Otherwise reset both
factors to width zero. No reset occurs on the success event.
\end{enumerate}
\hrule
\medskip
The finite rounding grid makes the state at each fixed time a function
of finitely many possible starting histories for a given mask. The floor
is evaluated by binary search on the integer interval
\([-n^{80},n^{80}]\) using \(O(\log n)\) comparisons.
Empty spaces give zero products of the indicated sizes. The
output can be stored using \(QL'\), \(R_t\) and a small middle
matrix. The iteration count for a target accuracy depends only on
that accuracy and the rank. There is no test involving a spectral gap.

\paragraph{Why keep the previous right space?}
We cannot sum a fixed Gaussian failure bound over infinitely many scales.
At most \(8r\) scales have a true singular value in the wider transition
interval of Section~\ref{sec:num}. At all other scales the previous right
space gives a deterministic start, so a fixed power count suffices.
\citet[Algorithm~4.3]{bbpp} also combine prior right singular vectors
with a Gaussian sketch for singular value thresholding.

\subsection{The square estimate used in the proof}
We first work with \(n_1=n_2=n\). The next proposition supplies the
error estimates for the rectangular theorem. The coordinate refinement
and the return to physical dimensions are in Section~\ref{sec:rectangular}.

\begin{proposition}\label{prop:square}
For a square target satisfying \eqref{eq:inco} put \(h=\mu r/n\).
If \(p\ge\min\{1,Ch\log(2n)\}\), the rank and error guarantees
of Theorem~\ref{thm:nonconvex}, the count bound and \eqref{eq:time}
hold, and all leverage scores are at most \(4h\).
Under independent inclusion the probability of failure is at most
\((3+8r)n^{-20}\). For a uniform subset at \(p=m/n^2\) it is at
most \(n^{-10}\).
\end{proposition}

\paragraph{Notation.}
Write \(\D=p^{-1}P_\Omega-I\), so the input error is
\(Y_t-M=-\D(Z_{t-1}-M)\). On symmetric dilations
\(\dil(X)=\left(\begin{smallmatrix}0&X\\X^\top&0\end{smallmatrix}\right)\)
and more generally on all complex \(2n\times2n\) matrices,
we apply the same centered multiplier to both orientations of each
cross entry and zero the diagonal blocks. Put
\[
 \mM=\dil(M),\qquad W=\operatorname{diag}(U,V),\qquad
 K=\lceil100\log_2 n\rceil .
\]
The dilation of \(H_a(X)\) is \(a f(\dil(X)/a)\) by oddness.
All constants denoted by \(C\) or \(c\) are numerical and may change
between occurrences. We prove probability bounds for Bernoulli
observations first.
\section{Finite expansions of the cutoff}\label{sec:filter}
The filter is exactly zero near zero. Consequently all derivatives
of a positive order at zero vanish. This removes terms that would
otherwise apply the mask repeatedly with no intervening singular
spaces. Analyticity would be incompatible with such a cutoff.

\begin{lemma}\label{lem:filter}
Let \(N=W N_* W^\top\) be real symmetric, with no bound on
\(\|N_*\|_{\op}\). There are homogeneous polynomials \(P_{N,q}\)
of degree \(q\) on matrices, starting with \(P_{N,0}=f(N)-N\),
such that for real symmetric \(B\) and \(m\ge0\),
\begin{align}
 f(N+B)-N&=\sum_{q=0}^{m}P_{N,q}(B)+\mathcal R_{m+1},\nonumber\\
 \|\mathcal R_{m+1}\|_{\op}
 &\le C^{m+2}((m+1)!)^\alpha\|B\|_{\op}^{m+1}.
 \label{eq:duhamel}
\end{align}
Each \(P_{N,q}\) is a sum of integrals of
\[
                     A_0 B A_1 \cdots B A_q
\]
with slots \(A_i=I\) or \(A_i=W D W^\top\) for deterministic complex
contractions \(D\). At least one slot is of the latter type, called
active. The total absolute weight is at most
\(C^{q+1}(q!)^\alpha\), including the normalization of all slots.
\end{lemma}
\begin{proof}
Set \(g=f-\mathrm{id}\). This function has compact support in
\([-2,2]\) and
\begin{equation}\label{eq:gevrey}
             \|g^{(j)}\|_\infty\le C^{j+1}(j!)^{1+\alpha}.
\end{equation}
Indeed, on \(|z-u|\le c u\), \(u>0\), choosing \(c\) sufficiently
small gives \(\operatorname{Re} z^{-1000}\ge u^{-1000}/2\).
Cauchy's estimate for \(b^{(j)}(u)\) gives
\(j!(cu)^{-j}\exp(-u^{-1000}/2)\).
This tends to zero at the left endpoint. Maximizing over \(u>0\)
and using \(j!\ge(j/\mathrm e)^j\) gives the asserted derivative
growth. Products obey the same type of bound by Leibniz's rule.
For a denominator \(d\ge\mathrm e^{-1}\) as in \(\psi\), put
\(a_j=\|(1/d)^{(j)}\|_\infty/(j!)^{1+\alpha}\).
Differentiating \(d(1/d)=1\) gives
\(a_j\le\mathrm e\sum_{i=1}^j C^{i+1}a_{j-i}\), since the
remaining binomial factors have exponent \(-\alpha\).
This gives an exponential bound by induction. The absolute value
at zero introduces no singularity since \(f\) vanishes there on a
neighborhood. These facts prove \eqref{eq:gevrey}.

Normalize the Fourier transform by \(g(x)=\int\widehat g(u)e^{iux}\,du\).
Integration by parts \(j+2\) times on the frequency range \(|u|>1\)
and the trivial bound at smaller frequencies give
\begin{equation}\label{eq:fourier}
       \frac{1}{j!}\int |u|^j|\widehat g(u)|\,du
          \le C^{j+1}(j!)^\alpha .
\end{equation}
For \(q\ge1\), the degree \(q\) contribution from \(g\) is
\[
 \int\widehat g(u)(iu)^q
 \int_{\substack{s_i\ge0\\s_0+\cdots+s_q=1}}
 e^{ius_0N}B e^{ius_1N}\cdots B e^{ius_qN}\,ds\,du .
\]
Here \(ds\) is Lebesgue measure in the first \(q\) coordinates,
of total mass \(1/q!\). To see the formula, use
\[
 e^{iv(N+B)}-e^{ivN}
 =iv\int_0^1 e^{iv(1-s)N}B e^{ivs(N+B)}\,ds
\]
recursively on the last exponential, rescaling each time interval.
The remainder has the same form at order \(m+1\) with \(N+B\)
in the last exponential. Unitarity and \eqref{eq:fourier}
prove \eqref{eq:duhamel}. The identity function contributes \(B\)
at degree one.

Each exponential \(e^{i\lambda N}\) is \(I+W(e^{i\lambda N_*}-I)W^\top\)
with the inner difference of norm at most two for real \(\lambda\). In the product expansion the all-identity part,
including the degree-one correction, is \(f^{(q)}(0)B^q/q!=0\).
At degree zero, \(g(N)=Wg(N_*)W^\top\) has norm at most two.
Absorbing the slot choices and factors of two proves the weight bound.
\end{proof}

For orthonormal frames \(L,R\), possibly of different widths, write
\[
 \cT(L,R)=\{LX^\top+YR^\top\},\qquad
 \Pi_{L,R}E=LL^\top E+(I-LL^\top)ERR^\top .
\]
This is the Frobenius orthogonal projection onto the indicated
space. The true tangent is \(\cT=\cT(U,V)\), with projection \(\Pi\).

\begin{lemma}\label{lem:linear}
The map \(H_a\) is globally \(C\)-Lipschitz in Frobenius norm.
For singular frames \(L,R\) of \(Y\) at all singular values
\(\ge a/4\), its derivative \(\mathcal L\) at \(Y\) satisfies
\[
 \|\mathcal L E\|\F\le C\|\Pi_{L,R}E\|\F,\qquad
 \|H_a(Y+E)-H_a(Y)-\mathcal L E\|\F
       \le C\|E\|\F^2/a .
\]
\end{lemma}
\begin{proof}
Apply the first two orders of the integral formula on dilations
with one perturbation in Frobenius norm. The formula applies at an
arbitrary symmetric base by using a full orthogonal basis. Scaling
back gives the two norm bounds, initially with \(\|E\|\F\)
in the derivative estimate. A perturbation in the orthogonal
complement of \(\cT(L,R)\) changes only the smaller diagonal block
in singular coordinates. For small enough multiples its norm there
stays below \(a\), where the filter vanishes. This proves the projection
in the derivative bound, including when there is a tie at \(a/4\).
\end{proof}
\section{Repeated observations in nested products}\label{sec:moments}
For each physical entry \(e=(i,j)\) write
\(\xi_e=p^{-1}\one_{\{e\in\Omega\}}-1\). The row and column
index sets are disjoint copies of \([n]\). A diagonal matrix \(S\)
associated with a fixed row \(i\) has entries
\(1+\xi_{ij}\) on the column side and zero on the row side.
Include also the analogous matrices for fixed columns. For a
\(2n\)-row matrix \(F\) define
\[
 \Nrm F=\max\left\{\|F\|_{\op},\
 h^{-1/2}\max_i\|e_i^\top F\|_2,\
 \max_S\|S^{1/2}F\|_{\op}\right\}.
\]
We use the same notation for matrices supported on one side
by padding the other side with zeros. This norm is submultiplicative
under right multiplication by a matrix measured in operator norm.
It is at most \(\sqrt n\|F\|_{\op}\). The sampled terms use the
same \(\xi_e\) as the products.

\subsection{Contraction with exact equalities}
We will count exact coincidences of index labels. This allows
one to use the fact that each centered variable needs a partner
without paying for permutations inside large cumulant blocks.

\begin{lemma}[Cycle contraction]\label{lem:cycle}
Let \(P_x\) be positive semidefinite matrices of size \(D\) with
\(\sum_x P_x\preceq I\), \(\|P_x\|_{\op}\le b\). Consider a trace of
\(v\) factors \(P_x\) interspersed with fixed contractions. Each
position is pinned to a fixed label or belongs to one of \(u\) free
classes, each used at least once. Sum the trace over labels of the
free classes with arbitrary individual domain restrictions.
The modulus of this sum is at most \(D b^{v-u}\). If distinct
free classes must have distinct labels, the bound is
\(D(2\mathrm e)^u b^{v-u}\).
\end{lemma}
\begin{proof}
For the first assertion use the auxiliary matrix construction
of \citet{ajz}. Give each free class its own coordinate with an empty
state \(*\) and states for the allowed labels. On its first,
intermediate and last visits in written order insert respectively
\[
 \sum_x E_{*x}\otimes P_x,\qquad
 \sum_x E_{xx}\otimes P_x,\qquad
 \sum_x E_{x*}\otimes P_x ,
\]
acting trivially on the other coordinates. At a singleton insert
\(E_{**}\otimes\sum_xP_x\). The all-empty block of the product
sums the desired matrix products. The first and last visits have
norm at most \(\sqrt b\) since \(\sum_x P_x^2\preceq b I\).
Intermediate and pinned visits cost \(b\), and a singleton costs
at most one. Taking the trace gives the first assertion.

For \(u>0\), color all labels independently and uniformly with
\(u\) colors. Require the assignment to use every color.
Inclusion-exclusion over the absent colors gives at most \(2^u\)
sums with individual domain restrictions. An injective assignment
survives with probability \(u!/u^u\ge\mathrm e^{-u}\), and every
other assignment has probability zero. Average and divide by this
common probability. Exclusions of pinned labels can be made directly
in the domains. This argument takes absolute values only after
summing the labels.
\end{proof}

As a first application, for any fixed \(0<\delta<1/2\) and a
sufficient sampling constant, with failure probability at most
\(n^{-20}\),
\begin{equation}\label{eq:rip}
                \|\Pi\D\Pi\|_{\mathrm F\to\mathrm F}\le\delta .
\end{equation}
Indeed, on the true tangent this operator is
\(\sum_e\xi_e P_e\) with \(P_e=z_e z_e^\top\) in orthonormal
coordinates and \(z_e=\Pi(e_i e_j^\top)\).
These \(P_e\) sum to identity and have norm at most \(2h\) by
the formula for \(\Pi\). Expand the trace of the even power \(s=2K\).
For an exact partition into \(u\) distinct entries, singletons give
zero and otherwise \(u\le s/2\). For \(a\ge2\),
\(\mathbb E|\xi_e|^a\le p^{1-a}\), using
\(\mathbb E\xi_e^2\le1/p\) and \(|\xi_e|\le1/p\).
Thus the expectation factor is constant on this partition and at
most \(p^{u-s}\) in modulus. At most \(2^s s^{s-u}\) partitions
arise, by marking first visits and choosing earlier classes on
repeats. Lemma~\ref{lem:cycle} gives an expected trace at most
\(n^2 C^s\sum_{u\le s/2}(sh/p)^{s-u}\).
Markov's inequality proves \eqref{eq:rip}.

\subsection{How a matching saves choices}
Graphs here are bipartite with ordered row and column endpoints
and may have parallel edges. Their vertices are index
\emph{symbols}, before identifying them by labels. Each belongs to
one of two sides. Some are pinned. We only need one fixed label,
and may identify all its pinned symbols at the outset. A pattern
is a partition of the other \(g\) symbols into \(u\) unpinned classes
and possibly a class assigned to the pin, respecting sides. Write
\(E=g-u\). A repeated edge means two distinct occurrences with the
same pair of classes, including any pinned class.

\begin{lemma}[Matching count]\label{lem:matching}
Suppose there are \(s\ge1\) edges and \(g\le 3s\). Fix a matching
of \(Q\) edges with unpinned endpoints, none having a parallel edge
before identification. For a given \(E\), the number of patterns
in which each of these edges is repeated is at most
\begin{equation}\label{eq:count}
                   C^s s^E \max(1,Q)^{-Q/10}.
\end{equation}
\end{lemma}
\begin{proof}
With a fixed exposure order, mark each symbol as a new free class
or a repeat, including hits on the pin as repeats. There are \(E\)
repeats with at most \(3s+1\) choices each. This covers \(Q=0\).

For \(Q>0\) first discard matched edges with an endpoint of degree
greater than \(4s/Q\). The sum of degrees is \(2s\) and the endpoints
are distinct, so at least \(Q/2\) edges remain. For each of these
choose another occurrence with the same ordered row and column
labels, called its witness. Draw arrows from the matched edge to each
\emph{other} remaining matched edge touched by its witness, using
symbol incidence before identification. Outdegree is at most two.
Every induced undirected graph of these conflicts has average degree
at most four. Greedily taking a vertex of degree at most four and
deleting it and its neighbors gives an independent set of
\(j\ge Q/10\) edges.

Encode this subset and, for each selected edge, whether the witness
shares its row symbol, shares its column symbol, or is disjoint.
The cost is at most \(C^s\) choices. Sharing both is impossible.
Expose all symbols outside the selected pairs first, then the
pairs in fixed order, with a shared symbol first when applicable.
Mark the new classes and repeats in this order. For a disjoint witness
both endpoints are repeats, and the ordered pair of their classes
has at most \(s\) choices among edges with both symbols already
exposed. For a shared symbol, first encode it normally. Its partner
is a repeat with at most \(4s/Q\) choices among the already exposed
neighbors of the shared symbol. In both cases the required outside
symbols were exposed in the first group by independence. No index
of a witness needs to be encoded. Each pair therefore saves a factor
at least \(Q/C\) against the ordinary repeat bound, even when extra
endpoints coincide in the final partition. Absorb \(C^j\) in
\(C^s\) and use \(j\ge Q/10\).
\end{proof}

\subsection{Trees and frames}
A tree is a product with nested masks
\begin{equation}\label{eq:tree}
 T=\D(A_0T_1 A_1\cdots T_q A_q),
\end{equation}
where the \(T_i\) are trees and the slots are as in
Lemma~\ref{lem:filter}, with at least one active slot at each
vertex, including a leaf (\(q=0\)). A frame expression is
\(F=T_1\cdots T_j W\) with \(j\ge1\). Degree \(d\) counts all
mask vertices, and \(q_v\) counts the children of a mask vertex.
Define
\[
      H=\sum_{v:q_v\ge4}q_v,\qquad w(H)=\max(1,H)^{-H/80}.
\]
There is no term for the outer product in a frame expression.

\begin{lemma}[Nested moments]\label{lem:tree}
For \(1\le d\le K\), \(k=\lceil K/d\rceil\), \(0<\theta\le1\),
and \(p\ge C\theta^{-2}hK\), the following estimates hold.
\begin{align}
 \big\|\|T\|_{\op}\big\|_{L^{2k}}
      &\le (2n)^{1/(2k)}(C\theta)^d w(H) k^{-1/40},\label{eq:treebound}\\
 \|X\|_{L^{2k}}
      &\le (2n)^{1/(2k)}(C\theta)^d w(H) .\label{eq:forestbound}
\end{align}
In \eqref{eq:forestbound}, \(X\) is any individual norm
\(\|F\|_{\op}\), \(h^{-1/2}\|e_i^\top F\|_2\) or
\(\|S^{1/2}F\|_{\op}\), before taking any maximum.
\end{lemma}
\begin{proof}
Use \(\NCtrace((T^*T)^k)\) or \(\NCtrace((F^* S F)^k)\), allowing
\(S=I\) and \(S=e_i e_i^\top\) in addition to a sampled diagonal.
In the pinned case \(S=e_i e_i^\top\) multiply by \(h^{-k}\).
These nonnegative traces dominate the desired powers. Expand each
sampled diagonal as a side projection plus the centered diagonal
on that side. Mark the \(\ell\) centered positions, adding one
edge from the shared diagonal symbol at each such position to the
same fixed anchor. In the two other cases \(\ell=0\).
There are \(s=2kd+\ell\le6K\) centered factors in the term.
Choose an orientation for every ordinary mask occurrence. These
and the marked subsets cost at most \(C^s\) choices.

\paragraph{Symbols before coincidences.}
Draw each mask occurrence as an edge between its two endpoint
symbols. At the top of the tree trace there is a cycle of \(2k\)
root edges joined end to end. In the frame trace combine the terminal
\(W\)'s into \(k\) active slots \(WW^\top\) around the trace.
Cutting these slots leaves \(k\) root paths, each with \(2j\)
edges and one central diagonal position. In the pinned case fix all
\(k\) centers to the designated index. For a marked diagonal the
center stays free and its extra edge goes to the anchor.

At each vertex of \eqref{eq:tree}, join its endpoints by the
ordered path of \(q\) child edges with \(q+1\) slots, identifying
across identity slots and drawing a connector across each active
slot. All new internal symbols of this path are fresh. In fact if
\(v_i\) slots are active, the path has \(q+v_i\) steps and
\(q+v_i-1\) internal symbols. It never identifies the two parent
endpoints because \(v_i\ge1\). Adjoint products use the reversed
order with adjoint slots. Ignore choices with inconsistent sides.
If \(v\) counts all active slots, including the terminal slots, the
number of free symbols before coincidences is
\[
             g=v \quad\text{or}\quad g=v-k\ \text{in the pinned case}.
\]
This follows by summing the internal counts above, starting with
\(2k\) symbols or \(k(2j+1)\) symbols on the root paths before
pinning. In particular \(g\le3s\). The extra anchor is never free.

\paragraph{One exact pattern.}
Partition the free symbols according to exact label equality,
including hits on the fixed index. Let \(u\) count free classes,
\(E=g-u\), and \(b\) count distinct physical edges. We need only
patterns with every edge repeated, hence \(b\le s/2\). Independence
gives a factor of modulus at most \(p^{b-s}\), constant over all
injective assignments of this pattern.

After substitution of all the child products, the deterministic
coefficient is a single cyclic product of \(v\) factors
\(w_x^\top D w_y\), \(w_x=W^\top e_x\). Indeed each mask simply
multiplies a product entry by a scalar, and identities collapse
the corresponding indices. Every symbol occurs at a junction of
active slots in this cycle, except possibly the fixed external
anchor. Equivalently write the product as a trace with
\(P_x=w_x w_x^\top\) at those junctions. These matrices sum to
identity and have norm at most \(h\). Lemma~\ref{lem:cycle} bounds
the coefficient summed over the exact pattern by
\(2r C^s h^{v-u}\) in modulus. After any pin normalization this
is at most \(2n C^s h^{E+1}\), since \(r\le nh\).

We verify that the powers of \(h\) suffice. Keep one edge per
physical entry after identification. At each mask vertex its own
edge together with the child path forms a closed walk. Adding
connectors for all active slots there except one connects the
whole walk. This remains true after all coincidences. Starting at
the root cycle gives a connected graph with at most \(b+v-2kd\)
edges, so \(u\le1+b+v-s\) for the tree trace.
For a frame trace leave the terminal slots cut. The paths and their
descendants require at most \(v-k-2kd\) connectors. With the anchor
included, isolated if necessary, there are at most \(1+k-\ell\)
components, since the marked paths meet through it. Subtracting one
pinned vertex gives \(u\le b+v-s\). In the pinned center case all
paths already meet through their common center, giving
\(u\le b+v-k-s\). Thus in all cases
\begin{equation}\label{eq:excess}
                 E+1\ge s-b\ge s/2 .
\end{equation}
The bound per pattern including its expectation is consequently
at most \(2n C^s (h/p)^{E+1}\).

\begin{figure}[ht]
\centering
\begin{tikzpicture}[x=1.65cm,y=1cm,font=\small]
  \draw[black!65,line width=.8pt] (0,0) .. controls (1.1,1.1) and (5.9,1.1) ..
    node[above,text=black] {parent mask entry} (7,0);
  \foreach \i/\j/\labeltext in {0/1/1,3/4/3,6/7/5}
    \draw[line width=.8pt] (\i,0) -- node[below=3pt] {\(T_{\labeltext}\)} (\j,0);
  \foreach \i/\j/\labeltext in {2/3/2,4/5/4}
    \draw[ink,line width=2.3pt] (\i,0) -- node[below=3pt] {\(\boldsymbol T_{\labeltext}\)} (\j,0);
  \foreach \i/\j/\labeltext in {1/2/1,5/6/4}
    \draw[black!70,densely dashed,line width=.9pt] (\i,0) -- node[below=3pt,text=black] {\(A_{\labeltext}\)} (\j,0);
  \foreach \i in {0,...,7}
    \filldraw[fill=white,draw=black] (\i,0) circle[radius=2pt];
  \node[left] at (0,0) {\(x\)};
  \node[right] at (7,0) {\(y\)};
\end{tikzpicture}
\caption{A vertex with five children. Dashed connectors are active
slots, and identity slots have collapsed. The heavy child edges use
four fresh symbols. Neither end touches the parent endpoints \(x,y\).
All descendants make their own selections using new internal symbols.}
\label{fig:path}
\end{figure}
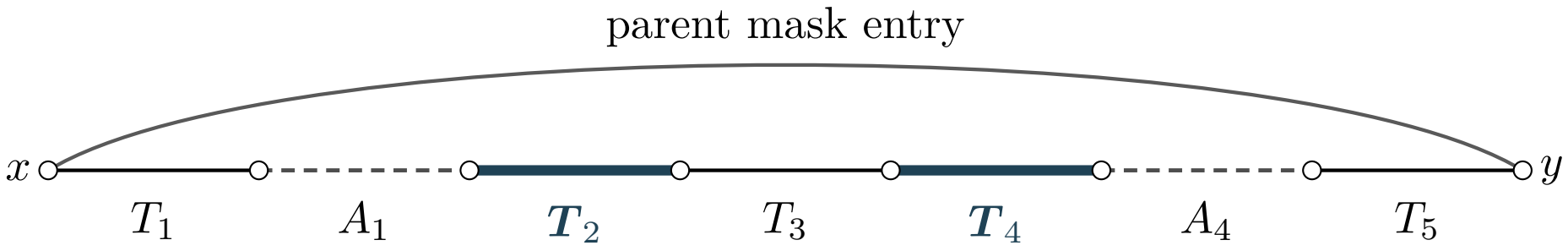
\paragraph{Finding the matching.}
At each vertex with \(q\ge4\), take the child edges in positions
\(2,4,\ldots\) strictly less than \(q\). At least \(q/4\) are
chosen, as in Figure~\ref{fig:path}. Both ends are internal to that path and all the chosen
ends are distinct. Descending into any child uses fresh internal
symbols for its own choices. No chosen edge has a parallel occurrence
before label identifications. Indeed each inserted child path uses
fresh interior symbols, and an inserted edge can never directly
duplicate its parent since there is an active connector. The chosen
ends are away from the centers and anchors. This gives a matching
of size at least \(2kH/4\). In the tree trace with \(k\ge2\) add
\(k\) alternating edges from the root cycle, which is simple before
identification. For \(k=1\) omit the two parallel roots.

Let \(Q\) be the size of this matching. Apply Lemma~\ref{lem:matching}
to the mask edges alone, without the connectors. For a given \(E\)
the total bound becomes
\[
  2n C^s (sh/p)^{E+1}\max(1,Q)^{-Q/10}.
\]
Use \eqref{eq:excess}, \(s\le6K\), then sum over \(E\),
orientations and marks.

This gives at most
\(2n(C\theta)^{2kd}\max(1,Q)^{-Q/10}\), using \(s\le3kd\)
to absorb exponential constants. After taking the \(2k\)-th
root, devote half the matching exponent to \(Q\ge kH/2\),
and the other half in the tree case to \(Q\ge k\) for \(k\ge2\).
As \(Q\ge H/2\), replacing \(H/2\) by \(H\) in the base costs
at most \(2^{H/80}\le 2^d\). This gives the two stated bounds.
\end{proof}
\section{A finite comparison valid at all scales}\label{sec:comparison}
Assume \eqref{eq:rip} with \(\delta\le1/4\). Since \(M\in\cT\),
rounding the observed norm as in Section~\ref{sec:algorithm} gives
\begin{equation}\label{eq:initial}
            \sigma_1\le\|M\|\F\le a_0\le 5\|M\|\F .
\end{equation}
Moreover, \(\|P_\Omega M\|\F\le n e\) and \(p\ge1/n\).
Thus \(a_0\) belongs to a deterministic list of \(O(n^2\log n)\)
values, namely the positive entry magnitudes of \(M\) doubled at
most \(\lceil\log_2(2n^{3/2})\rceil\) times. We use just the
members satisfying \eqref{eq:initial}. This discretization avoids
conditioning the mask on the starting norm.

\subsection{Coefficients}
Fix one such starting scale. Write \(N_t=\mM/a_t\) and
\(P_t(B)=\sum_{q=0}^K P_{N_t,q}(B)\) from Lemma~\ref{lem:filter}.
Using a formal variable \(x\), define
\begin{align}
 B_1(x)&=x\D(\mM/a_1),\qquad
 B_{t+1}(x)=[-2x\D P_t(B_t(x))]_{\le K},\label{eq:poly}\\
 F_{t,j}(x)&=[B_t(x)^jW]_{\le K},\qquad 1\le j\le K .\nonumber
\end{align}
Brackets retain only the indicated degrees. The polynomials are
for analysis only. All \(B_t\) have constant term zero. We justify
the dilation property by induction. If \(B_t(x)\) is a real symmetric
dilation for real \(x\), then \(f(N_t+B_t(x))-N_t\) is one by oddness.
Apply the linear map \(L(Z)=\dil(Z_{12})-Z\) to the Taylor expansion
along this curve. By \eqref{eq:duhamel}, the polynomial
\(L(P_t(B_t(x)))\) is \(O(|x|^{K+1})\) at zero. Each coefficient
through degree \(K\) therefore vanishes. The two-sided mask preserves
dilations, giving the induction step from the evident base \(B_1\).
The conclusion applies to each complete coefficient. Individual
ordered words in its expansion may lack this symmetry.

\begin{lemma}\label{lem:coeff}
Fix a sufficiently small numerical \(\eta>0\). For a sufficiently
large sampling constant, except with probability \(n^{-20}\) or less,
simultaneously for all starting scales in the list, \(t\ge1\) and
\(1\le d\le K\), with \(k=\lceil K/d\rceil\),
\begin{equation}\label{eq:coeff}
 \|[x^d]B_t\|_{\op}\le\eta^d k^{-1/40},\qquad
 \Nrm{[x^d] F_{t,j}}\le\eta^d \quad (1\le j\le d).
\end{equation}
\end{lemma}
\begin{proof}
For fixed scales and degree, expand \eqref{eq:poly}. A term for
\(B_t\) has an ordered rooted tree of \(d\) mask vertices.
A term for \(F_{t,j}\) has an ordered forest with \(j\) roots
and \(d\) vertices. Each vertex uses a term of order its number
of children in the filter expansion, with time determined by depth.
At the initial boundary \(\|\mM/a_1\|_{\op}\le2\), and this matrix
also gives an active slot. Truncations at earlier times cannot
affect any retained term, since all degrees are nonnegative.

For a fixed shape Lemma~\ref{lem:filter} bounds the product of
absolute weights, including the factors of two, by
\[
 C^d\prod_v(q_v!)^\alpha
 \ \le\ C^d\max(1,H)^{\alpha H}.
\]
Here \(\sum q_v\le d\) and the vertices with \(q_v\le3\) cost
at most a constant each. Lemma~\ref{lem:tree} absorbs this growth
since \(\alpha<1/80\). There are at most \(4^{d+1}\) shapes by
the depth-first parenthesis encoding, adding a root for a forest.
The integral triangle inequality in \(L^{2k}\) therefore gives
\((2n)^{1/(2k)}(C\theta)^d\) for each individual frame norm,
and the same times \(k^{-1/40}\) for the tree coefficient.
No independence between subtrees was used.

To make the bound uniform, work in physical units
\(\widetilde B_t=a_tB_t\). The recursion in these units expands
\[
    -x\D\big(a_t f((\mM+\widetilde B_t)/a_t)-\mM\big)
\]
at zero perturbation. Each level contributes a factor \(x\).
Thus the coefficient of degree \(d\) at time \(t>d+1\)
uses only the last \(d\) filters, at times \(t-d,\ldots,t-1\).
The same is true for \([x^d]\widetilde B_t^j W\).
For a fixed initial scale at most \(2r\) times have some
\(\sigma_i/a_t\in[1,2]\). Count the \(O(rd)\) windows meeting
these times separately, as well as the first \(d+1\) times.

At every other time in a window, the physical spectral map in a
neighborhood of \(\mM\) keeps the largest singular values unchanged
and zeros the rest. Its Taylor coefficients in physical units
depend only on the number retained. Even an arbitrarily small
open neighborhood suffices for this equality of coefficients.
The \(d\)-tuple of these ranks is coordinatewise nondecreasing
over the remaining windows, so takes at most \(1+rd\) values.
Within each tuple the physical coefficients are identical.
The normalized coefficients divide these by \(a_t\) or \(a_t^j\).
Take the last occurrence of the tuple for the strongest test.
An unbounded set of occurrences is possible only for the tuple
retaining all \(r\) throughout. There every leaf is zero because
the filter fixes \(\mM\), and the initial boundary is absent.

This leaves only polynomially many tests, at most \(n^{10}\)
for large \(n\) including the starting scales, rows, columns,
powers and degrees. Each has failure probability at most
\(2n(C\theta/\eta)^{2kd}\) by Markov's inequality. Since \(kd\ge K\),
taking \(\theta\) sufficiently small proves the lemma.
\end{proof}

\subsection{Remainder and weighted powers}
From now on work on the simultaneous event.
Let \(\overline Y_t\) have dilation \(\mM+a_t B_t(1)\) and put
\(A_t=H_{a_t}(\overline Y_t)\), \(A_0=0\).
By \eqref{eq:coeff} and \(k\ge K/d\), for complex \(|x|\le2\)
we have
\begin{equation}\label{eq:shrink}
   \|B_t(x)\|_{\op}\le K^{-1/40}
        \sum_{d\ge1}(2\eta)^d d^{1/40}\le C\eta K^{-1/40}.
\end{equation}
In particular this is at most \(1/200\) for small enough \(\eta\).

\begin{lemma}\label{lem:tail}
Uniformly over \(t\ge1\),
\begin{align}
 \|M-\D(A_{t-1}-M)-\overline Y_t\|\F
      &\le n^{-70}a_t,\label{eq:residual}\\
 \sum_{j\ge1}4^j\Nrm{B_t(1)^j W}
      &\le C\eta .\label{eq:weighted}
\end{align}
\end{lemma}
\begin{proof}
The first error is zero at \(t=1\). For the transition from \(t\)
to \(t+1\) we must control two remainders. By
\eqref{eq:duhamel} and \eqref{eq:shrink}, replacing the true
normalized output error at \(x=1\) by \(P_t(B_t(1))\) costs at most
\[
 C\big(C (K+1)^\alpha \eta K^{-1/40}\big)^{K+1}
 \le C 2^{-K}
\]
in operator norm. Here \(B_t(1)\) is real symmetric. On the complex
disk \(|x|\le2\) use only the finite polynomial \(P_t(B_t(x))\).
Its norm is bounded by an absolute constant by summing the
weight bounds in Lemma~\ref{lem:filter}, since
\(C K^\alpha \|B_t(x)\|_{\op}\le1/2\).
Cauchy's bound gives a tail at \(x=1\) of at most \(C2^{-K}\)
from degrees \(\ge K\), allowing for the extra \(x\) in
\eqref{eq:poly}. The mask costs at most \(1/p\le n\) in Frobenius
norm and conversion to this norm costs at most \(\sqrt{2n}\).
Using \(a_t=2a_{t+1}\) proves \eqref{eq:residual}.

For \(1\le j\le K\), the retained terms in \(B_t^jW\) contribute
at most \(\sum_{d=j}^K\eta^d\) to the frame norm. On the disk the
operator norm is at most \(200^{-j}\). The discarded tail at one
therefore costs at most \(\sqrt n\,200^{-j}2^{-K}\) in frame norm.
Use \(\sqrt n\,200^{-j}\) for \(j>K\) and sum with weights \(4^j\).
This proves \eqref{eq:weighted}.
\end{proof}

\subsection{Singular frames without rank agreement}
Call an orthonormal left frame \(L\) close to the true space
with error \(\tau\) if there exists a matrix \(D\) such that
\(\Nrm{L-U D}\le\tau\). This implies \(\|D\|_{\op}\le1+\tau\)
and maximum row norm at most \((1+2\tau)\sqrt h\). Use \(V\)
on the right. Subframes and isometric combinations inherit the
same error.

\begin{lemma}\label{lem:frame}
For \(Y\) with \(\|Y-\overline Y_t\|_{\op}\le n^{-18}a_t\),
the full left and right spaces at singular values \(\ge a_t/4\)
have dimension at most \(r\) and are close with error \(C\eta\).
\end{lemma}
\begin{proof}
Write \(\dil(Y)/a_t=N_t+B\), \(B=B_t(1)+\Delta\).
Then \(\|\Delta\|_{\op}\le n^{-18}\) and
\(\|B\|_{\op}\le1/100\). Weyl's inequality gives the dimension.
The bound \eqref{eq:weighted} holds also with \(B\), since the
extra cost is at most
\(\sqrt n\sum_{j\ge1}4^j j(1/100)^{j-1} n^{-18}\).
For an orthonormal eigenbasis \(L_*\) of the dilation at
\(|\lambda|\ge1/4\), with diagonal eigenvalue matrix \(\Lambda\),
write
\[
 L_*=W D+B L_*\Lambda^{-1},\qquad
 D=W^\top N_t L_*\Lambda^{-1}
   =W^\top(L_*-B L_*\Lambda^{-1}).
\]
In particular \(\|D\|_{\op}\le1+4\|B\|_{\op}\), independently of
\(\|N_t\|_{\op}\). Iterating this identity gives the convergent
series \(L_*=\sum_{j\ge0} B^j W D\Lambda^{-j}\).
The terms with \(j\ge1\) cost \(O(\eta)\) in frame norm by
\eqref{eq:weighted}. The positive and negative eigenvectors together
span the direct sum of the left and right singular spaces. Taking
orthonormal combinations supported on either side and restricting
to that side proves the claim.
\end{proof}
\section{Finite spectral computations}\label{sec:num}
We prove that the implemented step approximates the smooth map and
has supporting frames of controlled leverage. In particular, small
numerical singular values outside the target spaces cannot add
uncontrolled directions to the output.

\subsection{The small matrix routine}\label{sec:core}
Use \(C_0\) for the normalized matrix \(C_t\) in the algorithm,
of dimensions at most \(2r\). Its norm can be arbitrarily large.
Form
\[
       B_R=(I+C_0^\top C_0)^{-1},\qquad
       B_L=(I+C_0C_0^\top)^{-1},\qquad \zeta=n^{-100}.
\]
For each \(B=B_R,B_L\) compute an orthogonal \(O\) with
\(\widetilde B=O\operatorname{diag}(d_i)O^\top\), where \(d_i\)
are the diagonal entries of \(O^\top B O\) and
\(\|B-\widetilde B\|\F\le\zeta\). Keep columns of \(O\) with
\(d_i\le4/5\), calling these frames \(Q_R,Q_L\) respectively.
Use as supporting frames
\begin{equation}\label{eq:support}
        L'=\operatorname{orth}(C_0Q_R),\qquad
        R'=\operatorname{orth}(C_0^\top Q_L).
\end{equation}
Use ordered thin Gram--Schmidt for \(\operatorname{orth}\).
Embedding in the ambient space by \(Q\) or \(J\) preserves each inner
product and residual norm in this procedure, so the corresponding
embedded output is obtained by multiplying the resulting basis by
the same isometry.

Define the fixed scalar function
\[
 k(z)=\frac{1-\psi(\sqrt{1/z-1}-1)}{z},\qquad 0<z\le1,\qquad
 k(0)=0 .
\]
It vanishes on \([0,1/5]\) and equals \(1/z\) on \([1/2,1]\).
Approximate \(k(\widetilde B_R)\) by \(\widehat K\) in its computed
orthogonal basis to scalar error \(\zeta\). Return the matrix
\begin{equation}\label{eq:core}
        D_t=L'L'^\top(C_0-C_0 B_R\widehat K)R'R'^\top .
\end{equation}
Use the \emph{exact} inverse \(B_R\) in the product next to \(C_0\).

\paragraph{Arithmetic details.}
A Jacobi rotation diagonalizing a symmetric two-by-two pivot
requires only arithmetic and square roots (solve the quadratic
and normalize, or skip a diagonal pivot). For a matrix of order
\(b\ge2\), choose the row of largest off-diagonal squared sum and
a largest off-diagonal entry there in modulus, breaking ties by
the smallest index. Its square is at
least the total squared off-diagonal norm divided by \(b(b-1)\).
The rotation decreases that total by twice the pivot square.
Maintain row sums and the eigenvector array, updating two columns
and two rows in \(O(b)\) work including the pivot search. The starting
total is at most \(b\), so \(O(b^2\log n)\) rotations suffice.
To specify one schedule, use \(201(2r)^2\lceil\log_2 n\rceil\)
rounds per Gram matrix, with no change once diagonal. Indeed
\(1-2/(b(b-1))\le \exp(-2/(2r)^2)\) for \(2\le b\le 2r\),
so the final squared error is at most \(b n^{-402}\le n^{-200}\).
The cases \(b\le1\) require no rotation.

On the transition interval compute the exponentials in \(\psi\)
as follows. For \(L=\lceil\log_2 n\rceil\), use zero for
\(e^{-x}\) when \(x>200L\), and its Taylor polynomial at zero of
degree \(4000L\) otherwise. The Lagrange bound is \(x^{j}/j!\)
for first omitted order \(j\), at most \((200\mathrm e L/j)^j\).
The denominator in \(\psi\) is at least \(\mathrm e^{-1}\), and
\(1/z\le5\) in the transition. This suffices for the stated scalar
precision. All integer powers here have fixed exponents. Thus the
whole routine, including inversions, costs \(O(r^3\log n)\)
operations and \(O(r^2)\) space.

\begin{lemma}\label{lem:core}
Suppose \(\sigma_{r+1}(C_0)\le1/100\), padding with zeros.
Both supporting widths are at most \(r\), and
\[
       \|D_t-H_1(C_0)\|\F\le n^{-90}.
\]
Each supporting frame has projection of operator norm at most
\(n^{-90}\) onto the corresponding singular space of \(C_0\)
below \(3/8\), including the null space.
\end{lemma}
\begin{proof}
A scalar Lipschitz function on \([0,1]\) is Lipschitz with the
same constant in Frobenius norm on symmetric matrices with spectra
there. In mixed eigenbases, the two differences have entries
\((k(\lambda_i)-k(\nu_j))\langle u_i,v_j\rangle\) and
\((\lambda_i-\nu_j)\langle u_i,v_j\rangle\), respectively.
Apply this to the smooth \(k\) above. The unprojected matrix in
\eqref{eq:core} differs from
\[
       C_0-C_0 B_R k(B_R)=H_1(C_0)
\]
by at most \(C\sqrt n\,\zeta\) in Frobenius norm, because
\(\|C_0 B_R\|_{\op}\le1/2\). This estimate never multiplies an
approximation error by \(\|C_0\|_{\op}\).

For the right inverse Gram matrix, let \(V_1\) denote a frame
at singular values of \(C_0\) at least \(1\), and \(V_0\) a frame
below \(3/8\). The two separated comparisons with \(4/5\) give
\begin{equation}\label{eq:slack}
    \|(I-Q_RQ_R^\top)V_1\|_{\op}\le 20\zeta,\qquad
    \|V_0^\top Q_R\|_{\op}\le20\zeta.
\end{equation}
Indeed the eigenvalues at \(V_1\) are \(\le1/2\), those at \(V_0\)
are \(>64/73\), and the off-diagonal residual has Frobenius norm
at most \(\zeta\). Divide each mixed-basis entry of
\(B_R-\widetilde B_R\) by its eigenvalue difference and sum
squares. In particular \(Q_R\) has at most \(r\) columns, by
injectivity of its projection onto the space at \(\ge3/8\).
Also \(\|C_0 Q_R x\|_2\ge\|x\|_2/3\), and its component below
\(3/8\) on the left is bounded by \((3/8)20\zeta\|x\|_2\).
This proves the left support assertion. Transposition proves the
right one.

For the error of the left projection we must capture even very
large singular values to small \emph{absolute} error. By
\eqref{eq:slack}, \(V_1^\top Q_R\) has a right inverse \(J_1\)
of norm at most two, and
\(Q_R J_1=V_1+E\), \(V_1^\top E=0\), \(\|E\|_{\op}\le40\zeta\).
For example take \(J_1=Q_R^\top V_1(V_1^\top Q_R Q_R^\top V_1)^{-1}\).
Since \(\|C_0 E\|_{\op}\le\|E\|_{\op}\), the projection off
\(L'\) of \(C_0 V_1\) has norm at most \(40\zeta\).
The same bound holds for \(H_1(C_0)\), which only attenuates
these columns and zeros the others. Transpose for the right
projection and use the triangle inequality in Frobenius norm.
This gives the result, with empty frames interpreted throughout
by zero projections.
\end{proof}

\subsection{Power iteration with a recycled space}
Call \(t\) occupied if some \(\sigma_i(M)\in[a_t/8,16a_t]\).
Each singular value occupies at most eight steps. This definition
uses only the mask through the initial scale, and the algorithm
never tests occupancy.

\begin{lemma}\label{lem:power}
At a step with \(a=a_t\), suppose
\[
 \|Y_t-M\|_{\op}\le a/100,\qquad
 \|Z_{t-1}-M\|_{\op}\le6a .
\]
At \(t=1\) assume also \eqref{eq:initial}. Write \(Y=Y_t\) and
\(Y_+=U_+\Sigma_+V_+^\top\) for its part at singular values
at least \(a/4\), \(Y_-=Y-Y_+\). For \(P=QQ^\top\) from the
algorithm,
\begin{equation}\label{eq:power}
            \|(I-P)U_+\Sigma_+\|_{\op}\le n^{-60}a
\end{equation}
holds deterministically at unoccupied steps. At an occupied
step its conditional failure probability, given the mask and
all previous draws, is at most \(n^{-20}\).
\end{lemma}
\begin{proof}
For an orthonormal pair of leading singular frames \(U_b,V_b\)
of width \(b\) including all the plus directions, let a starting
block \(S\) have \(V_b^\top S\) admitting a right inverse \(J_b\).
If the remaining singular values are at most \(\beta\), then
\[
 \|(I-P)U_+\Sigma_+\|_{\op}
     \le \beta(4\beta/a)^{2l}\|S\|_{\op}\|J_b\|_{\op}.
\]
Indeed, multiply \((YY^\top)^lYS\) by \(J_b\), followed by
the coordinate columns of the plus directions scaled by
\(\sigma_i(Y)^{-2l}\). The leading block equals \(U_+\Sigma_+\)
in those directions and the remaining block gives the bound.
It suffices that \(S\) be one of the two starting blocks.

At an occupied step use \(b=r\), \(\beta=a/100\) and
\(S=G_t\). Conditional on the past, \(V_b^\top G_t^0\) is standard
square Gaussian. The probability of \(\|G_t^0\|_{\op}>n^{19}\)
is at most \(n^{-36}\) by its expected squared Frobenius norm \(nr\).
The probability of \(\sigma_{\min}(V_b^\top G_t^0)<n^{-29}\)
is at most \(2r^{3/2}n^{-29}\). Indeed a unit minimizing vector has
a coordinate of modulus at least \(1/\sqrt r\). The corresponding
column has distance below \(\sqrt r\,n^{-29}\) from the span of the
others. Condition on those columns, project onto a unit vector
perpendicular to them, use the bounded standard normal density, and
sum over the column index. The two probabilities sum to at most \(n^{-20}\).
Outside these exceptions every entry survives the range test, hence
\(\|G_t-G_t^0\|\F\le\sqrt{nr}\,n^{-61}\le n^{-60}\).
It follows that \(\|S\|_{\op}\le n^{20}\) and
\(\sigma_{\min}(V_b^\top S)\ge n^{-30}\).
This proves \eqref{eq:power} by our choice of \(l\).

At an unoccupied step Weyl's inequality puts all plus singular
values above \(15a\) and the rest below \(0.14a\). If the plus
space is empty we are done, which includes the first unoccupied
step if \(t=1\), since \(\sigma_1\le2a_1\).
Otherwise use \(V_b=V_+\) and \(S=R_{t-1}\). Since the old
estimate vanishes on the orthogonal complement of \(S\),
\[
 \|(I-SS^\top)V_+\|_{\op}
 \le \|(Y-Z_{t-1})^\top U_+\Sigma_+^{-1}\|_{\op}
 \le 6.01/15 < 1/2.
\]
The right inverse has norm at most two. Use \(\beta=0.14a\)
and \(4\beta/a=0.56\) in the bound above.
\end{proof}

\subsection{The implemented response}
\begin{lemma}\label{lem:response}
Under the hypotheses and conclusion of Lemma~\ref{lem:power},
\begin{equation}\label{eq:response}
              \|Z_t-H_{a_t}(Y_t)\|\F\le n^{-50}a_t .
\end{equation}
The two supporting widths are at most \(r\). If in addition
\(\|Y_t-\overline Y_t\|_{\op}\le n^{-18}a_t\) on the comparison
event, both supporting frames are close to the true spaces with
error \(C\eta\) in the sense of Lemma~\ref{lem:frame}.
\end{lemma}
\begin{proof}
Keep the notation of Lemma~\ref{lem:power}. Set
\(P_+=U_+U_+^\top\) and
\[
              Y'=Y_++(I-P_+)P Y_- .
\]
The two terms are orthogonal on both sides and the latter has norm
at most \(a/4\). Thus \(H_a(Y')=H_a(Y)\).
Since \(P_+Y_-=0\) and \(\|(I-P)U_+\|_{\op}\le4n^{-60}\),
\[
 \|PY-Y'\|_{\op}
 \le\|(I-P)Y_+\|_{\op}+\|P_+P Y_-\|_{\op}\le 2n^{-60}a .
\]
Now \(PY=a Q C_t J^\top\) exactly, and
\(\sigma_{r+1}(PY)\le\sigma_{r+1}(Y)\le a/100\). Apply
Lemmas~\ref{lem:linear} and~\ref{lem:core}, converting the last
operator error to Frobenius norm, to obtain \eqref{eq:response}
and the width bounds.

For the frame assertion let \(L,R\) be singular frames of \(PY\)
at singular values \(\Sigma\ge(3a/8)I\). Set
\(x=\|(I-P_+)L\|_{\op}\) and
\(y=\|(I-V_+V_+^\top)R\|_{\op}\).
The two singular equations, replacing \(PY\) by \(Y'\) with
the error just proved, give
\[
         (3/8)x\le y/4+2n^{-60},\qquad
         (3/8)y\le x/4+2n^{-60}.
\]
Hence \(\max(x,y)\le16n^{-60}\). By Lemma~\ref{lem:core},
the actual supports \(QL',JR'\) have projections off the plus
spaces of norm at most \(17n^{-60}\). Decompose \(QL'\) into
\(U_+(U_+^\top QL')\) plus this leakage, and likewise on the
right. The coefficient is a contraction, the leakage costs at
most \(17\sqrt n\,n^{-60}\) in frame norm, and the plus frames
are close by Lemma~\ref{lem:frame}. This proves the assertion.
\end{proof}
\section{Stability on the original observations}\label{sec:stability}
The operator norm of \(\D\) on the full Frobenius space can be
of order \(1/p\). We pay this factor only on the polynomial
remainder and in a quadratic term. The linear error sees a
different operator.

\begin{lemma}[Transport]\label{lem:transport}
Assume \eqref{eq:rip}. If \(L,R,L',R'\) are close to their
respective true spaces with error \(\tau\le1/2\), then
\[
 \|\Pi_{L',R'}\D\Pi_{L,R}\|_{\mathrm F\to\mathrm F}
                   \le\delta+C\tau .
\]
There is no rank or independence condition on these four frames
beyond orthonormality and the stated closeness.
\end{lemma}
\begin{proof}
Write \(\|X\|_\Omega=p^{-1/2}\|P_\Omega X\|\F\).
For a unit Frobenius vector \(X\in\cT(L,R)\), use the decomposition
\[
 X=L C_1^\top+C_2 R^\top,\quad
 C_1=X^\top L,\quad C_2=(I-LL^\top)X R,\qquad
 \|C_1\|\F^2+\|C_2\|\F^2=1.
\]
Replace \(L,R\) by their approximants in the true spaces, giving
\(X_0\in\cT\). Then
\[
    \|X-X_0\|\F,\ \|X-X_0\|_\Omega\le\sqrt2\,\tau .
\]
For the sampled estimate, the squared norm of the first difference
is the sum over columns \(j\) of
\(\|S_j^{1/2}(L-UD) C_1^\top e_j\|_2^2\) for the corresponding
column masks and left approximant \(UD\). This is at most
\(\tau^2\|C_1\|\F^2\). Use the row masks for the other difference.
For \(X_0\), \eqref{eq:rip} gives
\(\|X_0\|_\Omega\le\sqrt{1+\delta}\|X_0\|\F\).
Make the same replacements for a unit \(X'\in\cT(L',R')\).
The bilinear form of \(\D\) is the difference of sampled and
ordinary inner products. Cauchy--Schwarz in each shows that
replacing both arguments costs at most \(C\tau\).
The remaining form is bounded by
\(\delta(1+\sqrt2\tau)^2\) by \eqref{eq:rip}. Taking the supremum
proves the lemma.
\end{proof}

\begin{proof}[Proof of Proposition~\ref{prop:square}]
Work first with \(p<1\), Bernoulli sampling, on the events
\eqref{eq:rip} and \eqref{eq:coeff}. Choose \(\delta,\eta\)
sufficiently small numerical constants, then the sampling constant
large enough. We show that for all \(t\ge1\)
\begin{equation}\label{eq:ind}
 \|Z_t-A_t\|\F\le n^{-20}a_t,\qquad
 \|Z_t-M\|_{\op}\le3a_t ,
\end{equation}
and that both computed supporting frames have width at most \(r\)
and are close with error \(C\eta\). For \(A_t\) one may use the
frames of \(\overline Y_t\) at singular values \(\ge a_t/4\)
as supports, by definition of \(f\). Denote the associated
projection onto the two-sided space by \(\Pi_t\). These frames
already satisfy the bounds by Lemma~\ref{lem:frame}.

At \(t=1\) the actual and comparison inputs coincide. For \(t>1\)
assume the assertions through \(t-1\). Let \(E=Z_{t-1}-A_{t-1}\).
Use the left support \(L\) of \(A_{t-1}\) and the right support
\(R\) of \(Z_{t-1}\). Then
\[
            E=LL^\top E+(I-LL^\top)E RR^\top .
\]
Indeed \((I-LL^\top)A_{t-1}=0\) and \(Z_{t-1}(I-RR^\top)=0\).
This exact inclusion is useful when a smooth response has small
nonzero singular values. No inverse of those values is needed.
By \eqref{eq:residual}, \(D=Y_t-\overline Y_t\) equals
\(-\D E\) up to Frobenius error \(n^{-70}a_t\).
Since \(a_{t-1}=2a_t\), Lemma~\ref{lem:transport} gives
\begin{align}
 \|D\|\F&\le 3n^{-19}a_t,\nonumber\\
 \|\Pi_t D\|\F&\le
   \big(2(\delta+C\eta)n^{-20}+n^{-70}\big)a_t .\label{eq:projected}
\end{align}
These inequalities hold at \(t=1\) as well.

By \eqref{eq:shrink} we have \(\|Y_t-M\|_{\op}\le a_t/100\).
The old estimate is within \(6a_t\) of \(M\), also at \(t=1\)
by \eqref{eq:initial}. Apply Lemmas~\ref{lem:power}
and~\ref{lem:response}, excluding the indicated numerical
failure. This gives the required support bounds. By
Lemma~\ref{lem:linear} at \(\overline Y_t\), \eqref{eq:projected}
and \eqref{eq:response},
\[
 \frac{\|Z_t-A_t\|\F}{a_t}
 \le n^{-50}+C\big(2(\delta+C\eta)n^{-20}+n^{-70}+9n^{-38}\big)
 \le n^{-20}.
\]
The constants can be chosen in the stated order since all filter
bounds are numerical. Finally
\(\|A_t-\overline Y_t\|_{\op}\le 2a_t\) by the scalar cutoff and
\(\|\overline Y_t-M\|_{\op}\le a_t/200\), proving \eqref{eq:ind}.
The row bound for close frames gives leverage at most \(4h\)
by decreasing \(\eta\) if needed. The compact singular frames
of \(Z_t\) are subframes of the computed supports.

Conditional on the good mask, the first numerical failure can
only occur at one of at most \(8r\) fixed occupied steps, each
with conditional probability at most \(n^{-20}\) given prior
success. Thus the probability of any failure is at most
\((2+8r)n^{-20}\) including the mask exceptions. We may include
\(m\le2pn^2\) at additional cost at most \(n^{-20}\), since
\(\mathbb E 2^m=(1+p)^{n^2}\le\exp(pn^2)\).
For uniform size, condition on the Bernoulli count at its integer
mean, a mode by the ratio of successive probabilities. Its mass
is at least \(1/(n^2+1)\), so the total failure probability still
does not exceed \(n^{-10}\). The algorithm uses that same \(p\).

Equation~\eqref{eq:target} follows from \eqref{eq:initial},
\eqref{eq:ind} and \(\rank(Z_t-M)\le2r\). The claimed stopping
length follows from \(15\sqrt2<24\). At each step first absorb the small
middle matrix into the left factor in \(O(nr^2)\) work. Forming the
observed correction then costs \(O(mr)\). Multiplying by \(Y_t\)
or its transpose on at most \(2r\) columns costs \(O(mr+nr^2)\).
There are \(O(\log n)\) such products. Drawing and rounding a block
costs \(O(nr\log n)\). Thin bases and the
small matrix routine cost \(O(nr^2+r^3\log n)\) more.
The algorithm keeps the observations, the sparse correction
and a constant number of thin arrays. Counts involving logarithms
may be obtained by doubling. This gives \eqref{eq:time}.

At \(p=1\) use \(Z_t=M\) for \(t\ge1\). Thin factors, if desired,
can be returned by incremental column orthogonalization in
\(O(n^2r)\) work with \(O(nr)\) additional space. At saturation
\(n\le C\mu r\log(2n)\), so this also fits the advertised cost.
\end{proof}

\begin{corollary}[Resolving the last singular direction]\label{cor:last-direction}
On the same event, if \(0<\nu<1\), then after
\(\lceil\log_2(15\sqrt r\,\kappa/\nu)\rceil\) steps the estimate
has rank \(r\), and its left and right spaces have largest sine
of principal angle at most \(\nu\) to the respective true spaces.
The step count here describes the trajectory and need not be
supplied to the algorithm.
\end{corollary}
\begin{proof}
Since \(\|M\|\F\le\sqrt r\,\sigma_1\),
\eqref{eq:target} gives \(\|Z_t-M\|_{\op}\le\nu\sigma_r\).
Weyl's inequality gives rank \(r\). Project \(MV=U\Sigma\)
off the column space of \(Z_t\) and use
\(\|\Sigma^{-1}\|_{\op}=1/\sigma_r\). This bounds the norm of
the projected frame by \(\nu\). Transpose for the other assertion.
\end{proof}

This distinction matters for a spectrum with a very small last
singular value. A prescribed relative Frobenius accuracy can permit
discarding that direction entirely. The geometric bound holds through
the later scales where the direction must enter. The algorithm keeps
halving the scale, and the observations used before its entry are still
the observations used afterward.
\section{From square estimates to rectangular recovery}\label{sec:rectangular}

If we use only the maximum row norm of a padded frame, we obtain
the correct sampling rate and the bound \(4\mu r/s\) on \emph{both}
sides. This loses a factor \(L/s\) on the longer side. We first
prove the stronger individual estimates in the square argument.
In the next two subsections \(n,\mu\) refer to the square problem.

\subsection{A separate scale for each pinned coordinate}\label{sec:pin-refinement}

Padding a rectangle by zeros gives a square frame whose two sides
can have quite different row lengths. We sharpen the coordinate
part of Lemma~\ref{lem:coeff} on the square before restricting
the estimates to the rectangle. Keep \(h=\mu r/n\) in the
sampling condition. For \(i\in[2n]\) define
\begin{equation}\label{eq:pin-scale}
 w_i=W^\top e_i,\qquad P_i=w_iw_i^\top,\qquad
 h_*=\max_{x\in[2n]}\|w_x\|_2^2,\qquad
 h_i=\max\{1/n,\|w_i\|_2^2\}.
\end{equation}
The first \(n\) labels refer to \(U\) and the last \(n\) to \(V\).
Since \(\sum_x P_x=I_{2r}\), taking traces gives
\(1/n\le r/n\le h_*\le h\). In particular \(h_i\le h_*\)
even at a zero row. These scales are used only in the proof.

\begin{lemma}[Individual coordinate tests]\label{lem:pin-coeff}
Under Bernoulli sampling and the hypotheses of Lemma~\ref{lem:coeff},
with failure probability at most \(n^{-20}\),
\begin{equation}\label{eq:pin-coeff}
 h_i^{-1/2}\big\|e_i^\top [x^d]F_{t,j}(x)\big\|_2\le\eta^d
\end{equation}
simultaneously for all starting scales in the deterministic list,
\(t\ge1\), \(1\le j\le d\le K\) and \(i\in[2n]\).
\end{lemma}
\begin{proof}
Fix a frame expression \(F=T_1\cdots T_jW\) of degree \(d\)
from Lemma~\ref{lem:tree}, with \(k=\lceil K/d\rceil\).
We first prove \eqref{eq:forestbound} for
\(X=h_i^{-1/2}\|e_i^\top F\|_2\). The trace to estimate is
\[
 X^{2k}=h_i^{-k}\NCtrace\big((F^*e_ie_i^\top F)^k\big).
\]
Here the Gram matrix has rank at most one. Use the pinned expansion
in Lemma~\ref{lem:tree}, with \(s=2kd\) mask occurrences and \(v\)
active slots, including the \(k\) terminal slots. There are
\(g=v-k\) free symbols before coincidences. In the cyclic product
mark every visit to the symbol fixed at \(i\). There are at least
\(k\) such visits. Indeed, each of the \(k\) central positions
separates two arms of \(j\ge1\) edges on a root path.
Replacing a mask edge by its child product preserves
the endpoints and leaves at least one active slot, even at a leaf.
Thus each center remains a junction of active slots, counted once
per occurrence around the cycle even when all centers have the
same label.

Choose \(y\) attaining \(h_*\) and put \(\rho=h_*/h_i\ge1\).
The fixed matrix
\[
 R=\sqrt{\rho}\,w_iw_y^\top/h_*
 \quad\text{satisfies}\quad
 \|R\|_{\op}^2=\|w_i\|_2^2/h_i\le1,\qquad
 R P_y R^*=\rho P_i .
\]
This construction works also for \(w_i=0\). Write the deterministic
coefficient as \(\NCtrace\prod_{\nu=1}^v(P_{x_\nu}D_\nu)\) in cyclic
order. At each marked visit set \(R_\nu=R\) and \(z_\nu=y\).
Elsewhere take \(R_\nu=I\) and \(z_\nu=x_\nu\).
With \(R_{v+1}=R_1\), cyclicity gives
\[
 \NCtrace\prod_{\nu=1}^v
   \big(P_{z_\nu}R_\nu^*D_\nu R_{\nu+1}\big)
   =\rho^a\,\NCtrace\prod_{\nu=1}^v(P_{x_\nu}D_\nu),
\]
where \(a\ge k\) counts marked visits. Each new slot
\(R_\nu^*D_\nu R_{\nu+1}\) has norm at most one, including when
both adjacent visits are marked. Only the deterministic factors
change. The mask still sees label \(i\) at each center.

Now fix an exact equality pattern with \(u\) free classes and
\(b\) distinct physical entries. A free symbol identified with
the anchor by this pattern may be left as a fixed \(P_i\), or all
its visits may be marked as well. In either case \(a\) is constant
over assignments of this pattern. The free classes still exclude
\(i\) and may use \(y\) if originally allowed. Such coincidences
with the auxiliary pin impose no new restrictions. Apply
Lemma~\ref{lem:cycle} with bound \(h_*\) to the transformed trace
and divide by \(\rho^a\). The modulus of the sum of deterministic
coefficients, including the normalization, is at most
\[
 h_i^{-k}\rho^{-a}\,2r(2\mathrm e)^u h_*^{v-u}
 \le 2r(2\mathrm e)^u h_*^{v-u-k}
 \le 2n C^s h^{E+1},\qquad E=(v-k)-u .
\]
The last inequality uses \(r\le nh_*\) and \(E\ge0\).
In particular the pin normalization has cost no extra factor.
All absolute values here are taken after summing the free labels.

The mask graph is unchanged, so only repeated patterns contribute,
with expectation factor at most \(p^{b-s}\) and
\(E+1\ge s-b\ge s/2\) by \eqref{eq:excess}. The matching of size
\(Q\ge kH/2\) is unchanged as well. Lemma~\ref{lem:matching}
therefore gives the same bound
\(2n C^s(sh/p)^{E+1}\max(1,Q)^{-Q/10}\) for each \(E\).
Summing as in Lemma~\ref{lem:tree} and taking roots proves
\[
 \|X\|_{L^{2k}}\le (2n)^{1/(2k)}(C\theta)^d w(H).
\]

For a fixed coefficient in \eqref{eq:pin-coeff}, apply this estimate
inside the ordered forest expansion of \eqref{eq:poly}. The row map
\(A\mapsto h_i^{-1/2}e_i^\top A\) is fixed and linear. By Lemma~\ref{lem:filter}, the total
absolute weight of each shape, including the initial boundary and
update factors, is at most
\(C^d\prod_v(q_v!)^\alpha\le C^d\max(1,H)^{\alpha H}\).
Apply the integral triangle inequality in \(L^{2k}\).
The weight \(w(H)\) absorbs the factorial growth since \(\alpha<1/80\). Summing at most \(4^{d+1}\) shapes leaves
an \(L^{2k}\) bound of \((2n)^{1/(2k)}(C\theta)^d\).

The same finite comparison windows as in Lemma~\ref{lem:coeff}
suffice. Within a clean rank tuple the physical coefficient is
constant and the normalized row divides it by \(a_t^j\sqrt{h_i}\).
The last occurrence gives the strongest test, and an unbounded
tuple has zero coefficient. Including the initial and transition
windows, the starting scales, both sides and all \(i,j,d\) gives
at most \(n^{10}\) tests for large \(n\). Markov's inequality bounds
failure for each by \(2n(C\theta/\eta)^{2kd}\). Since \(kd\ge K\),
the union bound is at most \(n^{-20}\) for sufficiently small
\(\theta\) and a sufficiently large sampling constant. This bound
uses the original mask throughout.
\end{proof}
\subsection{Coordinate leverage of the computed iterates}\label{sec:det-refinement}

\begin{proposition}\label{prop:det-refinement}
Let \(U_t,V_t\) be compact singular frames of \(Z_t\).
For \(p<1\) assume the success event in the proof of
Proposition~\ref{prop:square} and the event of Lemma~\ref{lem:pin-coeff}.
Then, also allowing full observation, we have simultaneously
for all \(t\ge1\) and \(i\in[n]\),
\begin{equation}\label{eq:det-leverage}
\begin{aligned}
 \|e_i^\top U_t\|_2^2 &\le 4\max\{1/n,\|e_i^\top U\|_2^2\},\\
 \|e_i^\top V_t\|_2^2 &\le 4\max\{1/n,\|e_i^\top V\|_2^2\}.
\end{aligned}
\end{equation}
The same inequalities hold for the computed supports \(QL'\)
and \(JR'\) in the sparse case. The algorithm uses no leverage scores.
\end{proposition}

\begin{proof}
Full observation gives \(Z_t=M\) directly. Otherwise, with \(h_i\)
as in \eqref{eq:pin-scale}, test a matrix \(F\) with \(2n\) rows by
\[
 \rho_i(F)=h_i^{-1/2}\|e_i^\top F\|_2,\qquad i\in[2n].
\]
We have \(\rho_i(W)\le1\), \(\rho_i(F)\le\sqrt n\|F\|_{\op}\)
and \(\rho_i(FD)\le\rho_i(F)\|D\|_{\op}\).
Take the fixed \(\eta\) in the comparison small enough that
\(\eta\le1/100\). As in Section~\ref{sec:algorithm}, we may assume
\(n^{-17}\le\eta\) by increasing the sampling constant.

Fix the realized starting scale and any step \(t\).
The tests \eqref{eq:pin-coeff} apply because the scale belongs to
the deterministic list by \eqref{eq:initial}. Write \(B_0=B_t(1)\).
For \(1\le j\le K\), the retained part of \(B_t(x)^jW\) at \(x=1\)
costs at most \(\sum_{d=j}^K\eta^d\) in \(\rho_i\).
On \(|x|=2\) its untruncated operator norm is at most \(200^{-j}\)
by \eqref{eq:shrink}. Cauchy's coefficient bound and the geometric
sum over \(d>K\) therefore give
\[
 \rho_i(B_0^jW)\le \sum_{d=j}^K\eta^d+
                  \sqrt n\,200^{-j}2^{-K}.
\]
For \(j>K\) use \(\sqrt n\,200^{-j}\) directly. Consequently
\[
 \sum_{j\ge1}4^j\rho_i(B_0^jW)
 \le \frac{4\eta}{(1-\eta)(1-4\eta)}
       +\frac{\sqrt n}{49}(2^{-K}+50^{-K})\le 10\eta .
\]

For the actual input write \(\dil(Y_t)/a_t=N_t+B\).
The Frobenius estimate preceding \eqref{eq:projected} gives
\[
 \|B-B_0\|_{\op}\le \|Y_t-\overline Y_t\|\F/a_t
 \le 3n^{-19}\le n^{-18},\qquad \|B\|_{\op}\le1/100.
\]
This use of stability requires only the original sampled frame tests
in Lemma~\ref{lem:transport}. The additional coordinate tests leave
that argument unchanged. Telescoping the powers gives
\[
 \sum_{j\ge1}4^j\rho_i\big((B^j-B_0^j)W\big)
 \le \sqrt n\,n^{-18}\sum_{j\ge1}4^j j(1/100)^{j-1}\le 5\eta .
\]
In particular these estimates hold for the adaptive \(Y_t\)
without any probability estimate conditional on that matrix.

Let \(L_*\) be an orthonormal eigenbasis of \(N_t+B\) for
\(|\lambda|\ge1/4\), with eigenvalue matrix \(\Lambda\).
Since \(N_t\) has range in \(\Span(W)\),
\[
 D=W^\top(L_*-BL_*\Lambda^{-1}),\qquad
 L_*=WD+BL_*\Lambda^{-1},\qquad \|D\|_{\op}\le1+4/100 .
\]
Iteration converges in operator norm since \(4\|B\|_{\op}<1\).
Testing \(L_*=\sum_{j\ge0}B^jWD\Lambda^{-j}\) gives
\(\rho_i(L_*)\le(1+15\eta)(1+4/100)\le3/2\).
The two signs of the eigenvalues together give the direct sum of the
left and right plus spaces of Lemma~\ref{lem:power}. Taking orthonormal
combinations supported on one side gives
\(\|e_i^\top U_+\|_2\le(3/2)\sqrt{h_i}\) and
\(\|e_i^\top V_+\|_2\le(3/2)\sqrt{h_{n+i}}\) for \(i\in[n]\).

Finally, the proof of Lemma~\ref{lem:response} bounds the leakage of
\(QL'\) off \(U_+\) and of \(JR'\) off \(V_+\) in operator norm by
\(17n^{-60}\le n^{-18}\). This includes both the power iteration and
the small matrix computation. Since \(U_+^\top QL'\) is a contraction,
\[
 \|e_i^\top QL'\|_2
 \le \|e_i^\top U_+\|_2+n^{-18}
 \le 2\sqrt{h_i}.
\]
The same decomposition gives \(\|e_i^\top JR'\|_2\le2\sqrt{h_{n+i}}\).
By \eqref{eq:core} the compact frames are isometric combinations
of the respective supports, so squaring proves \eqref{eq:det-leverage}.
Empty spaces give zero row norms throughout.
\end{proof}

\subsection{Coupling the entire computation}\label{sec:couple}

Return to \(n_1,n_2,L,s,N,\mu\) of Section~\ref{sec:main}.
Let \(A:\R^{n_1}\to\R^L\), \(B:\R^{n_2}\to\R^L\) insert coordinates
into the first positions, and write \(\iota X=AXB^\top\).
Then \(\iota M=(AU)\Sigma(BV)^\top\) is a compact SVD.
Padding preserves rank, every positive singular value, and hence
both norms. The square incoherence parameter can be taken to be
\(\widetilde\mu=\mu L/s\), giving
\[
              \widetilde\mu r/L=\mu r/s .
\]
The sampling hypothesis for Proposition~\ref{prop:square} follows
with no further loss. We now identify the algorithm to which that
proposition applies.

\begin{lemma}[Physical iteration]\label{lem:coupling}
Let \(\Theta\) be any square mask restricting to \(\Omega\).
Use any sequence of square starting blocks whose first \(n_2\)
rows are the physical draws. With the same \(p\), the square
estimates on \(\iota M\) equal \(\iota Z_t\) for all \(t\).
On the iterative branch the two stored factors are the embeddings
of the physical factors, including their widths.
\end{lemma}
\begin{proof}
At \(p=1\) this follows by masking the padded array.
Otherwise \(P_\Theta\iota X=\iota P_\Omega X\) for every \(X\).
The maximum absolute observed value (with zero for the empty mask)
and the observed Frobenius norm are identical, so the scales agree.
The initial state has width zero. If the peak is zero the two
states remain zero.

Suppose the assertion holds at step \(t-1\). The square input
is \(\iota Y_t\) and its normalization is \(ATB^\top\), with
\(T=Y_t/a_t\). Rounding uses \(L\) even on the physical rectangle,
so \(B^\top\widetilde G_t=G_t\). The first multiplication removes
every auxiliary row of the draw. More precisely,
\[
 ((ATB^\top)(ATB^\top)^\top)^l ATB^\top
      [\,\widetilde G_t,BR_{t-1}\,]
 =A(TT^\top)^lT[\,G_t,R_{t-1}\,].
\]
Ordered Gram--Schmidt commutes with an isometry. Induct over the
columns, using preservation of each inner product, residual norm and
zero test. Consequently the bases are \(AQ\) and \(BJ\), respectively,
and the normalized small matrix \(C_t\) is identical. Both Gram
inverses, Jacobi pivot choices including ties, diagonal tests and
scalar approximations now agree. The same isometry argument for the
two supporting bases gives the same widths, so the reset decisions
agree as well. On acceptance the stored factors are
\[
 F_t=a_t QD_t R',\qquad R_t=JR',\qquad Z_t=F_tR_t^\top,
\]
by \eqref{eq:core}. Their square versions are \(AF_t,BR_t\).
This proves the induction without a success assumption on the draws.
\end{proof}

\subsection{Probability on the physical rectangle}\label{sec:rectlaw}

Write \(L=\max(n_1,n_2)\), \(s=\min(n_1,n_2)\) and
\(N=n_1n_2=Ls\). The work bound uses the actual number
\(m=|\Omega|\) of observed entries in the rectangle.

\begin{proposition}\label{prop:rectlaw}
Under the rectangular sampling condition
\(p\ge\min\{1,C\mu r\log(2L)/s\}\), there is a measurable event
of probability at least \(1-L^{-10}\) on which \(m\le 2pN\) and the
recovery and coordinate bounds hold simultaneously at every step.
This holds for independent observations and for a uniform subset
of size \(m\) with \(p=m/N\).
\end{proposition}

\begin{proof}
At \(p=1\) the algorithm returns the observed matrix. Otherwise
we may assume \(L\ge4096\) by the choice of \(C\).
First draw a Bernoulli mask \(\widetilde\Omega\) on the square and
independently draw the entire sequence of standard Gaussian blocks
\(\widetilde G_t^0\in\R^{L\times r}\). Restrict the mask to the
physical entries and each block to the \(n_2\) physical input
coordinates. These restrictions have the independent Bernoulli
and independent standard Gaussian laws on the rectangle. This follows
on every finite set of coordinates by summing or integrating out
the omitted variables, hence also for the whole sequence.
Restrict the draws before rounding and use the same grid determined
by \(L\) on both sides.

Section~\ref{sec:stability} bounds the square failure probability
by \((3+8r)L^{-20}\), including two mask exceptions, the square
count test and the first possible numerical failure at each of at
most \(8r\) occupied steps. The additional coordinate test on the
same square mask costs at most \(L^{-20}\). For the physical count
we have \(pN\ge C\mu r L\log(2L)\ge60\log L\), so
\[
 \Pr\{m>2pN\}\le 2^{-2pN}\E 2^m
 =2^{-2pN}(1+p)^N\le \exp(-pN/3)\le L^{-20}.
\]
Thus a union bound gives total failure probability at most
\begin{equation}\label{eq:rectfailure}
                      (5+8r)L^{-20}.
\end{equation}

We make explicit why this bound holds on a measurable event
involving only the physical mask and draws. For each square mask
\(\Theta\), let \(A_\Theta\) consist of the unrounded Gaussian
sequences passing all the tests just imposed, taking the empty
set if a mask test fails. This is Borel since every finite stage
depends on only finitely many rounded codes for the fixed mask,
and there are countably many stages. The Gaussian law on the
countable product of Euclidean spaces is inner regular. Choose
compact sets \(K_{\Theta,j}\subset A_\Theta\) whose probabilities
tend to that of \(A_\Theta\), and let \(\pi\) restrict the sequence
to its physical coordinates. For a physical mask \(\Omega\), set
\[
 E_\Omega=
 \bigcup_{\Theta\,\text{restricting to }\Omega}
 \ \bigcup_{j\ge1}\pi(K_{\Theta,j}).
\]
Each image is compact by continuity, so \(E_\Omega\) is Borel.
For every such \(\Theta\), the physical Gaussian probability of
\(E_\Omega\) is at least the square Gaussian probability of
\(A_\Theta\), since \(\pi^{-1}(E_\Omega)\) contains every
\(K_{\Theta,j}\). Averaging over the square mask gives
\eqref{eq:rectfailure} as a bound on physical failure. Each sequence
in \(E_\Omega\) has a single successful square extension for the
entire trajectory. The coupling and coordinate estimates therefore
apply at all times on this event.

Finally fix \(0<m<N\), take \(p=m/N\), and let \(K\) be the physical
Bernoulli count. The ratio
\[
 \frac{\Pr\{K=k+1\}}{\Pr\{K=k\}}
       =\frac{N-k}{k+1}\frac{p}{1-p}
\]
is at least one for \(k<m\) and at most one for \(k\ge m\).
Hence \(\Pr\{K=m\}\ge1/(N+1)\). Conditional on this count all
physical masks of size \(m\) have equal mass, and the independent
Gaussian stream retains its law. The same algorithm uses the same
\(p\). Conditioning the entire event above bounds failure by
\[
 (N+1)(5+8r)L^{-20}\le 22L^{-17}\le L^{-10}.
\]
This argument requires no monotonicity in the observation set.
\end{proof}

\begin{proof}[Proof of Theorem~\ref{thm:nonconvex}]
For the fixed-size law the integer threshold in \eqref{eq:rate}
implies the rate in Proposition~\ref{prop:rectlaw} after division
by \(N=Ls\). For either law take its single event. On a successful
lift, Proposition~\ref{prop:square} and Lemma~\ref{lem:coupling}
give the rank and both errors, and hence convergence and the
stated stopping length. The compact frames embed by \(A,B\),
so the individual bounds of Proposition~\ref{prop:det-refinement}
restrict to the physical coordinates. Since
\(1/L\le\mu r/n_i\) for \(i=1,2\), this proves \eqref{eq:rectscores}.
The full observation case is immediate from \eqref{eq:inco}.

For clarity, the following schedule uses only the rectangle.
Compute the peak and sum of squares in one pass. If the peak is
positive, the ratio of the doubling target to the peak is at most
\(2\sqrt{m/p}\le2L^{3/2}\). Store the two factors above and
form the \(m\) residual entries by inner products. To multiply
by \(T\) on at most \(2r\) columns, apply the right factor first,
then the left factor, and accumulate one contribution per observed
entry and column. Reverse the two factors and interchange row and
column indices for \(T^\top\). Either operation costs
\(O(mr+(n_1+n_2)r^2)\). The \(2l+1\) power products and the
product \(T^\top Q\), reused to form \(C_t\), suffice.
Only \(n_2r\) independent draws are made per step.
Rounding costs \(O(n_2r\log L)\), thin operations cost
\(O((n_1+n_2)r^2)\), and the small routine costs
\(O(r^3\log L)\). Reuse the previous buffer at each step.
This proves \eqref{eq:time} since \(r\le s\). No artificial entry,
mask bit, draw or padded array is generated or traversed. The
reported output for a partial mask is a factorization.

At the independent threshold \(m\le2pN\le2C\mu rL\log(2L)\).
At the fixed-size threshold rounding up costs at most one more
entry. Substitution gives the asserted work at threshold, including
the case \(p=1\) where copying the data costs \(O(N)\).
\end{proof}
\section{A matching lower bound for rectangular matrices}\label{sec:rect-lower}

Write \(L=\max\{n_1,n_2\}\), \(s=\min\{n_1,n_2\}\) and \(N=Ls\).
For a compact singular value decomposition \(M=U\Sigma V^\top\),
the rectangular incoherence conditions are
\[
 \max_i\|e_i^\top U\|_2^2\le\mu r/n_1,\qquad
 \max_j\|e_j^\top V\|_2^2\le\mu r/n_2 .
\]
A decoder may assign any output distribution on real
\(n_1\times n_2\) matrices to each record \((\Omega,\Obs M)\).
For an iterative decoder we allow any probability law on sequences
of such matrices with the product Borel structure.

\begin{theorem}\label{thm:rect-lower}
Suppose \(1\le r\le s\), \(L\ge16\) and \(\mu\ge1\).
Use independent inclusion with probability \(p\in[0,1]\) and budget
\(b=pN\), or a uniform subset of \(m\) entries and budget \(b=m\).
If
\begin{equation}\label{eq:rect-lower-budget}
 b\le \tfrac1{128}\min\{N,\mu rL\log(2L)\},
\end{equation}
then for every randomized decoder there is a fixed \(\mu\)-incoherent
matrix \(M\) of rank \(r\), with all \(r\) positive singular values
equal to one, for which
\[
 \Pr\{\widehat M=M\}\le \frac{48}{(2L)^{7/8}} .
\]
For an algorithm producing a sequence \(Z_t\) from the same record,
the conclusion holds with success defined by
\(\lim_{t\to\infty}\|Z_t-M\|\F=0\).
\end{theorem}

The upper bound on success tends to zero uniformly in the aspect
ratio, rank and incoherence parameter. In the saturated regime this
proves necessity of order \(N\) samples. It does not determine the
smallest sufficient fraction of all entries.

The missed-row argument of \citet[Section~2]{ct}
underlies the square Bernoulli lower bound in \citet{hariri}.
We adapt the localized frames and sign rectangles
of \citet[Appendix~D]{haririExt} and count all missing signs as
in Section~\ref{sec:missing-signs}. We give the construction and a common
quantitative estimate for both sampling laws.

\begin{lemma}\label{lem:rect-frame}
For \(d\ge r\ge1\) there is a real \(d\times r\) matrix with
orthonormal columns and squared row norms \(r/d\) whose first
\(k=\lceil r/2\rceil\) columns are supported in disjoint blocks
of \(w=\lceil d/r\rceil\) rows each.
\end{lemma}

\begin{proof}
First consider prescribed squared row norms in \([0,1]\) with
integer sum \(j\). They can be realized by \(j\) orthonormal columns.
For a list of zeros and ones take the coordinate vectors at the ones,
allowing \(j=0\). Otherwise at least two entries \(u,v\) are fractional.
With \(z=u+v\), replace them by \(\max\{0,z-1\}\) and \(\min\{1,z\}\).
The sum is unchanged and there are fewer fractional entries. Realize
this list by induction. Rotate the corresponding two rows from angle
zero to \(\pi/2\). The first squared norm varies continuously between
values bracketing \(u\). When it reaches \(u\), the second is \(v\)
since the pair's total is preserved. The column Gram matrix is unchanged.

Set \(a=r/d\). If \(w=1\) take the identity. For \(w\ge2\) we have
\(d\ge(w-1)r+1\ge w(r+1)/2\ge wk\), so the blocks fit.
Take one coordinate vector from each block as the first \(k\) columns.
For the other \(r-k\) columns prescribe squared row norms
\[
 \begin{cases}
 0 & \text{at the chosen coordinates},\\
 (wa-1)/(w-1) & \text{elsewhere in the blocks},\\
 a & \text{outside the blocks}.
 \end{cases}
\]
These lie in \([0,1]\) and sum to \(k(wa-1)+(d-kw)a=r-k\).
The preceding construction gives orthonormal columns vanishing
at the chosen coordinates, hence orthogonal to the first \(k\).

Each block now has total squared row norm \(wa\). If its rows
have unequal squared norms, rotate a row below \(a\) with one above
\(a\) until the first attains \(a\). Set this row aside. The remaining
rows still average \(a\), so repeating this operation finishes in
finitely many steps. Rotations within each block preserve the required
column supports.
\end{proof}

\begin{lemma}\label{lem:rect-signs}
Put \(h=\min\{\mu r,s\}\). Under the hypotheses on \(n_1,n_2,r,\mu\)
in Theorem~\ref{thm:rect-lower}, there are
\(J=\lfloor L/r\rfloor\lceil r/2\rceil\ge L/4\) pairwise disjoint
rectangles of at most \(4s/h\) entries each and \(2^J\) distinct
matrices satisfying the target conditions. Each matrix is indexed by
\(J\) signs. Flipping a sign changes entries only in its rectangle.
\end{lemma}

\begin{proof}
We may work with \(L\) rows and \(s\) columns, since transposition
exchanges the leverage conditions and preserves both sampling laws.
Use Lemma~\ref{lem:rect-frame} on \(d_*=\max\{r,\lceil s/\mu\rceil\}\le s\)
rows and pad by zero rows to obtain \(V\in\R^{s\times r}\). Its
squared row norms are at most \(r/d_*\le\mu r/s\). The first \(k\)
columns have disjoint blocks \(B_j\) of size
\[
 \lceil d_*/r\rceil\le\lceil s/h\rceil\le2s/h .
\]
Indeed \(r\lceil s/h\rceil\) is an integer at least both \(r\) and
\(s/\mu\).

Partition the \(L\) rows into \(g=\lfloor L/r\rfloor\) groups of sizes
\(r\le d_i<2r\) by adding the remainder to the first group.
Take a frame \(F_i\) from Lemma~\ref{lem:rect-frame} in each group.
For signs \(\omega_{ij}\in\{-1,1\}\), \(1\le i\le g\),
\(1\le j\le k\), stack the matrices
\[
 U_i(\omega)=\sqrt{d_i/L}\, F_i
   \operatorname{diag}(\omega_{i1},\ldots,\omega_{ik},
                       \underbrace{1,\ldots,1}_{r-k})
\]
to form \(U(\omega)\). Its squared row norms are \(r/L\), and
\(U(\omega)^\top U(\omega)=\sum_i(d_i/L)I_r=I_r\).
Thus \(M_\omega=U(\omega)V^\top\) has the asserted singular values
and incoherence.

The block \(A_{ij}\) for column \(j\) of \(F_i\), indexed within
the full row set, has size at most two. The contribution of
\(\omega_{ij}\) in group \(i\) is the nonzero matrix
\[
 \omega_{ij}\sqrt{d_i/L}\,(F_i e_j)(V e_j)^\top .
\]
Its support is contained in \(A_{ij}\times B_j\). All \(A_{ij}\)
are disjoint, so no other sign can cancel a change there. This proves
distinctness and the rectangle size bound. Finally
\(g\ge L/(2r)\) and \(k\ge r/2\). The construction includes \(r=1\),
when every row carries its own sign and the right unit vector has
constant magnitude on \(\lceil s/\mu\rceil\) coordinates.
\end{proof}

\begin{proof}[Proof of Theorem~\ref{thm:rect-lower}]
Index the rectangles of Lemma~\ref{lem:rect-signs} by \(j=1,\ldots,J\).
Let \(I_j\) indicate that the mask misses rectangle \(j\) and
\(W=\sum_j I_j\). Choose the signs independently and uniformly,
independently of the mask. Given the mask and all signs outside
the missed rectangles, the \(2^W\) remaining choices are equiprobable,
give the same record and yield distinct targets. Under the common
decoder law the probabilities assigned to these targets sum to at
most one. Hence conditional success is at most \(2^{-W}\).
For a random trajectory the events of convergence to the different
targets are Borel, by the countable tests for eventual membership in
balls of radii \(1,1/2,1/3,\ldots\). These events are also disjoint,
giving exactly the same estimate.

For a rectangle of size \(d\) we have \(d\le4s/h\le N/4\), since
\(h\ge1\) and \(L\ge16\). By \eqref{eq:rect-lower-budget},
\(b\le N/2\) and \(b\le hL\log(2L)/128\), using \(\log(2L)\ge1\)
when \(h=s\). Under Bernoulli sampling the miss probability is
\((1-p)^d\ge\exp(-2pd)\). For a uniform subset it is
\[
 \frac{\binom{N-d}{m}}{\binom{N}{m}}
 =\prod_{\ell=0}^{m-1}\left(1-\frac d{N-\ell}\right)
 \ge\exp(-4md/N).
\]
Both estimates use \(1-x\ge e^{-2x}\) for \(0\le x\le1/2\),
which follows from \((1-x)(1+2x)\ge1\). In the product,
\(d/(N-\ell)\le2d/N\le1/2\). Thus under either law
\[
 \Pr\{I_j=1\}\ge e^{-4bd/N}\ge (2L)^{-1/8},
 \qquad a:=\E W\ge \tfrac L4(2L)^{-1/8}=\tfrac18(2L)^{7/8}.
\]

The indicators are independent under Bernoulli sampling. Under
uniform sampling, conditioning on missing a disjoint rectangle of
size \(d'\) replaces \(N\) by \(N-d'\) in the product. Every factor
decreases weakly and remains nonnegative since \(m+d+d'\le N\).
Thus the covariances between distinct indicators are nonpositive,
and in both cases \(\operatorname{Var}(W)\le\sum_j\E I_j=a\).

On \(W<a/2\) we have \(1\le4(W-a)^2/a^2\), and on \(W\ge a/2\)
we have \(2^{-W}\le1/W\le2/a\). The success probability averaged
over signs is therefore at most
\[
 \E[2^{-W}]\le 4\operatorname{Var}(W)/a^2+2/a
 \le 6/a\le 48(2L)^{-7/8}.
\]
At least one sign vector has success probability no larger than
this average. Its matrix depends on the decoder and sampling law
and is fixed before the mask and the decoder's randomness are drawn.
\end{proof}

\begin{corollary}[Minimax order]\label{cor:minimax}
For either observation law let \(\mathcal P\) be the supremum over
randomized decoders of the infimum of their exact success probabilities
over all targets in \eqref{eq:inco} with rank \(r\) and positive
singular values equal to one. For \(L\ge16\),
\[
\begin{aligned}
 b\le\tfrac1{128}\min\{N,\mu rL\log(2L)\}
    &\quad\Longrightarrow\quad \mathcal P\le48(2L)^{-7/8},\\
 b\ge\min\{N,C\mu rL\log(2L)\}
    &\quad\Longrightarrow\quad \mathcal P\ge1-L^{-10}.
\end{aligned}
\]
Both conclusions also hold with the infimum over the full class
of rank \(r\) targets satisfying \eqref{eq:inco}.
\end{corollary}
\begin{proof}
Theorem~\ref{thm:rect-lower} supplies the first inequality. To see
the second, fix the algorithm of Theorem~\ref{thm:nonconvex} once for
all targets. For each record its random trajectory is measurable
since each step uses a finite sequence of rounded blocks.
Take the limit on convergent paths and return zero elsewhere.
The convergence set is Borel by the Cauchy criterion, and the
limit on it is measurable as a pointwise limit. This gives a
single decoder whose probability of exact success is at least
\(1-L^{-10}\) on each fixed target in the full class. The event
certifying this guarantee may depend on the target. This limit
decoder is used to compare statistical experiments. The finite
implementation returns factors at the requested positive tolerance,
or copies the data at full observation.
\end{proof}
\endgroup

\Needspace{10\baselineskip}
\section{Arbitrary success probabilities}\label{sec:delta}

Return to the exact scores in \eqref{eq:scores}. We now allow
\emph{every} \(0<\delta<1\). Orient the matrix so that \(n=L\ge m=s\),
write \(q=1-\delta\) for the required probability of success, and set
\[
 \lambda=-\log q,\quad t=1+\lambda,\quad h=n+m-1,\quad
 \log^+ x=\max\{0,\log x\}.
\]
We retain \(R=nr\), \(N=nm\) and \(D=n+m\). As \(\delta\downarrow0\),
\(\lambda\sim\delta\). As \(\delta\uparrow1\), the two parameters
play different roles. The fixed count depends on \(\lambda\), while
the expected cost of arbitrary masks can decrease proportionally to \(q\).

Use \(T=R(1+\log^+(R/\lambda))\), \(P=\min\{N,R(1+\log^+(r/\lambda))\}\)
and \(J=\min\{N,R\log(r/\delta)\}\) as in Table~\ref{tab:all}.
For rank one let \(F=\max\{1,\lceil h+\log_2q\rceil\}\).

\paragraph{How the budget changes the answer.}
At rank two on an \(n\times n\) matrix, take \(q=1/n\).
An arbitrary random mask then costs order one in expectation.
A fixed-size random mask still costs order \(n\), and a deterministic
mask costs order \(n^2/\log n\). Corollary~\ref{cor:delta-gap} proves the first two rates for rectangles as well.

\subsection{Counting all the missing signs}\label{sec:missing-signs}

For small success probabilities the right side of
\eqref{eq:necessary} can be nonpositive. Keep track of the number
\(Z\) of missed rectangles in Lemma~\ref{lem:family}.
Fix a permutation \(\sigma\) of the columns. Give the designated
signs independent uniform values and fix all other signs.
Conditional on a record and the signs outside the missed rectangles,
the \(2^Z\) choices on those rectangles give identical observations
and distinct targets. Indeed, the rectangles are disjoint and each
flip changes an entry of its own rectangle. Thus the mean probability
of correct recovery is at most \(2^{-Z}\).

We can also rule out recovery from the empty mask. Multiply the entire
finite family by the same positive scalar. This preserves both score
vectors. Each output distribution for an empty record has at most
countably many atoms. There are finitely many records, permutations and
targets, so one can choose the scalar to avoid every such atom.
The plan is common to these inputs. Hence for every permutation,
\begin{equation}\label{eq:payoff}
 q\le \E_{\Omega}\bigl[\mathbf 1_{\{\Omega\ne\varnothing\}}
                         2^{-Z(\Omega,\sigma)}\bigr].
\end{equation}

Assume \(r\ge2\) for the remainder of this subsection.
For a fixed mask of size \(a\le N/32\), draw \(\sigma\) uniformly.
As in Lemma~\ref{lem:perm}, take \(H\ge r/8\) signs from a single
group, each with at most \(8a/n\) columns observed in its row set.
Expose the \(H\) disjoint blocks in turn. Given the previous blocks,
the next miss has probability at least
\(p=(1-16a/N)^{\lceil m/r\rceil}\ge e^{-64a/R}\) by the first
inequality in \eqref{eq:pzero}. Thus each next factor in the product
for \(2^{-Z}\) has conditional mean at most \(1-p/2\).
Discarding the other factors and iterating gives
\begin{equation}\label{eq:survival}
 \E_\sigma 2^{-Z(\Omega,\sigma)}
 \le (1-p/2)^H
 \le \exp\bigl(-(r/16)e^{-64a/R}\bigr).
\end{equation}

\subsection{Arbitrary masks charged in expectation}

\begin{theorem}\label{thm:delta-joint}
For \(2\le r\le m\le n\) and \(0<\delta<1\), let \(B_{\rm joint}\)
be the minimax expected number of observations with arbitrary
randomized masks. With \(J=\min\{N,R\log(r/\delta)\}\),
\[
       2^{-50}qJ\le B_{\rm joint}\le 2^{55}qJ.
\]
For \(r=1\) the exact value is \(qh\).
\end{theorem}

\begin{proof}
We prove the rank-one assertion in Section~\ref{sec:one-delta}.
For \(r\ge2\), Theorem~\ref{thm:main} suffices when
\(\delta\le1/10\), since then \(q\ge9/10\). Otherwise put
\(S=\min\{N,R\log(10r)\}\), so \(J\le S\le16J\).
With probability \(q/(9/10)\) run the joint plan at error \(1/10\).
On the remaining trials take no observations. This gives success
at least \(q\) at cost at most \(2^{50}Sq/(9/10)\).

For the converse we show that the permutation average of the
integrand in \eqref{eq:payoff}, times \(S\), is at most \(2^{50}a\)
for every realized mask size \(a\). At zero the integrand vanishes.
If \(1\le a<n/8\), disjointness implies \(Z\ge n/4-a\ge n/8\).
Thus \(S2^{-Z}\le n^2 2^{-n/8}\le2^{12}a\), using the maximum
of \(x^2 2^{-x/8}\) on the positive axis.

If \(n/8\le a\le S/1024\), we can apply \eqref{eq:survival}.
Here \(p^4\ge e^{-256a/R}\ge1/(10r)\), whence
\[
 \E_\sigma 2^{-Z}\le e^{-rp/16}
 \le \left(\frac{64}{rp}\right)^4
 \le \frac{10\cdot64^4}{r^3}.
\]
Since \(S\le10nr^2\) and \(n\le 8a\), this suffices.
For \(a>S/1024\) use the bound one. Averaging
\eqref{eq:payoff} over the permutations and exchanging the two
finite averages now gives \(qJ\le qS\le2^{50}\E|\Omega|\).
\end{proof}

\subsection{A separation at success probability \texorpdfstring{\(1/n\)}{1/n}}

\begin{corollary}\label{cor:delta-gap}
Let \(r=2\), \(n\ge4\), \(2\le m\le n\) and \(q=1/n\).
For the same class of arbitrary randomized masks the optimal
expected budget \(B_{\rm joint}\) and the optimal fixed count
\(K_{\rm joint}\) satisfy
\[
 2^{-50}\le B_{\rm joint}\le2^{61},\qquad
 n/2\le K_{\rm joint}\le 2^{56} n .
\]
\end{corollary}
\begin{proof}
For \(1/10\le\delta\le1\) we have
\(n\le\min\{N,2n\log(2/\delta)\}\le40n\).
The expected bounds follow from Theorem~\ref{thm:delta-joint}.
For the fixed upper bound take the fixed plan in
Theorem~\ref{thm:main} at error \(1/10\).

For any rank, independently flip all \(n\) rows of a flat target.
Flatness ensures that every row is nonzero, so the \(2^n\) targets
are distinct and have identical scores. With \(k\) observations
there are at most \(2^k\) data vectors for each record. Thus
\(q\le 2^{k-n}\), even for a randomized decoder. At \(q=1/n\)
this forces \(k\ge n-\log_2 n\ge n/2\), since \(n^2\le2^n\)
for integers \(n\ge4\).
\end{proof}

\section{All six models at rank one}\label{sec:one-delta}

\begin{theorem}\label{thm:delta-one}
The rank-one entries in the exact-score block of Table~\ref{tab:all} hold for
every \(0<q<1\). In the independent inclusion row the comparison
constants can be taken to be \(1/2\) and \(2\). In the i.i.d.\ row
for \(h>1\) they can be taken to be \(1/16\) and \(2\).
\end{theorem}

\begin{proof}
At flat scores and a fixed positive singular value there are \(2^h\)
different rank-one matrices. We choose signs for all rows and columns,
modulo simultaneous reversal. Each observed position reveals one
sign product. For any record containing \(k\) distinct positions,
there are at most \(2^k\) possible observation vectors. Summing the
decoder's success probabilities over the targets compatible with
any one vector gives at most one. Choose the singular value to avoid
empty-record atoms as in \eqref{eq:payoff}. For a mask of random size
\(K\) we obtain
\[
 q\le \E f_h(K),\qquad
 f_h(0)=0,\qquad f_h(k)=\min\{1,2^{k-h}\}\quad(k\ge1).
\]

\paragraph{Fixed patterns and expected cost.}
For any score pair, take a row and a column with positive scores.
Their union is a cross of size \(h\). The pivot magnitude determines
the singular value, since \(|X_{ij}|=\sigma\sqrt{u_i v_j}\).
Any \(k\) cross positions containing that pivot, \(1\le k\le h\),
leave at most \(2^{h-k}\) possibilities. The missing cross signs
determine the entire cross and hence the matrix by \eqref{eq:cur}.
Zero coordinates can only shorten this list. Choosing uniformly on
the list attains success at least \(f_h(k)\). The mask can also be
generated by successive draws with positive weights exactly on it.
Thus \(F\) is the least count for all three fixed models of the table
that allow a prescribed mask.

For \(1\le k\le h\), \(2^{h-k}\ge1+h-k\ge h/k\).
It follows that \(f_h(k)\le k/h\) for all \(k\), so \(\E K\ge qh\).
Taking the whole cross with probability \(q\) and the empty mask
otherwise attains equality. This completes Theorem~\ref{thm:delta-joint}.

\paragraph{Independent inclusion.}
Write \(y=2^h q\). For independent indicators with parameters \(p_e\)
and total mean \(B\),
\[
 y\le 2\E(2^K-1)=2\left(\prod_e(1+p_e)-1\right)\le 2(e^B-1).
\]
Thus \(B\ge\log(1+y/2)\ge\tfrac12\log(1+y)\).
For \(y\le2\), include only the pivot with probability \(y/2\).
For \(y>2\), use the prescribed mask of size \(k=\lceil\log_2 y\rceil\).
Both plans attain success at least \(q\) and cost at most
\(2\log(1+y)\). For the second inequality use
\(e^{k/2}\le1+2^{k-1}\), immediate for \(k\le3\) and following
from \(k/2\le(k-1)\log 2\) for \(k\ge4\).

\paragraph{Independent draws with replacement.}
For an upper bound draw uniformly from the positive-score positions
of the cross, meaning those where \(u_i v_j>0\). The first observation
reveals the singular value. After \(k\ge1\) draws, the expected number
of missing active positions is at most \(h e^{-k/h}\). Guessing their
signs independently gives success at least
\(\exp(-h\log(2)e^{-k/h})\) by Jensen's inequality. Rounding the
displayed rate up therefore suffices. For \(h=1\) one observation
is necessary and sufficient.

For a lower bound take \(n>1\). The counting argument already gives
\(k\ge1\) and \(k\ge h-\lambda/\log 2\). With independent fair signs
on just the rows of a flat target, let \(p_i\) be the row masses.
Then
\[
 q\le \prod_i \left(1-\tfrac12(1-p_i)^k\right)
 \le \exp\bigl(-\tfrac n2(1-1/n)^k\bigr).
\]
Indeed, start each row factor at \(1/2\) and set it to one on a hit.
One draw increases at most one factor. The expected new product
from any current factors \(b_i\) is bounded by
\(\prod_i(b_i+p_i(1-b_i))\), by expanding and dropping nonnegative
terms of degree at least two in the increments. The same argument
applies with each factor replaced by \(1-c_i(1-b_i)\) for
\(0\le c_i\le1\). Iterating backwards proves the first inequality.
The second follows by convexity.

Since \(n\ge h/2\), we have \(\lambda\ge(h/4)e^{-4k/h}\).
If \(\lambda\le h/16\), this implies
\(h\log(h\log(2)/\lambda)\le 8k\) by taking logarithms.
Otherwise put \(x=h\log(2)/\lambda\).
For \(x>1\), \(h\log x\le h(x-1)=x(h-\lambda/\log 2)\le16k\).
For \(x\le1\) the bound \(k\ge1\) suffices.
\end{proof}

\section{Fixed budgets at every success level}\label{sec:delta-fixed}

Assume \(n\ge m\ge r\ge2\), with exact row and column leverage
scores \(u,v\). Write \(q=1-\delta\), \(\lambda=-\log q\),
\(N=nm\), \(R=nr\), and \(\log^+ x=\max\{0,\log x\}\).
We consider \(0<q<1\). Let \(K_{\mathrm{joint}}\) be the least fixed number
of distinct observations for an arbitrary randomized mask to achieve
worst-case success at least \(q\), and let \(K_{\mathrm{det}}\) be the
corresponding budget when the scores determine the mask. The decoder
may randomize in both models.

\begin{theorem}\label{thm:delta-fixed}
With absolute comparison constants,
\[
 K_{\mathrm{joint}}\asymp
 \min\bigl\{N,\,R\bigl(1+\log^+(r/\lambda)\bigr)\bigr\}.
\]
For deterministic masks put \(t=1+\lambda\). Then
\[
 K_{\mathrm{det}}\asymp
 \begin{cases}
 \min\bigl\{N,\, N/t+n\bigl(1+\log^+(n/t)\bigr)\bigr\},
       &r=2,\\
 N,    &r\ge3 .
 \end{cases}
\]
\end{theorem}

When \(q\) tends to one, \(\lambda\) is asymptotic to \(\delta\),
in agreement with Theorem~\ref{thm:main} for \(\delta\le1/10\).
Every positive success requirement forces a fixed budget of at least
\(R/8\), and randomized masks attain order \(R\) once \(\lambda\ge r\).
At rank two a
deterministic mask can attain order \(n\) once \(\lambda\) reaches
order \(n\). At higher ranks every sparse deterministic design
leaves infinitely many possibilities on some inputs.

\subsection{A finite counting bound for every positive success probability}

\begin{lemma}\label{lem:delta-grid}
Every fixed-budget plan with worst-case success \(q>0\) has budget
\(k\ge R/8\).
\end{lemma}
\begin{proof}
Consider a finite family \(\mathcal F\) with identical scores on which
each individual entry takes at most \(B\) different values. Conditional
on a fixed record, the family produces at most \(B^k\) observation
vectors. For a common observation vector, the probabilities that the
decoder outputs the various compatible targets sum to at most one.
Since the law of the record is common to the family, the average
success under the uniform distribution on \(\mathcal F\) is at most
\(B^k/|\mathcal F|\). We construct such families for arbitrarily large
integers \(B\). This reasoning requires probabilities only on finite
sets of inputs.

If \(n\le8r\), take a strictly diagonally dominant \(r\times r\) block
padded by zeros. Choose each diagonal entry independently from \(B\)
values in \((2r,3r)\) and each other block entry from \(B\) values in
\((0,1)\). The block is invertible, so both projection matrices are
fixed coordinate projections. There are \(B^{r^2}\) possibilities,
forcing \(k\ge r^2\ge R/8\).

Suppose \(n>8r\) and \(r\ge4\). For an \((n-r)\times r\) array \(A\)
with entries in \(\{1,\dots,B\}\), record the symmetric matrix
\(G=A^\top A\) and the squared norms of all rows of \(A\).
Every recorded integer is at most \(nB^2\), so there are at most
\((nB^2+1)^{n-r+r(r+1)/2}\) such records. Among the \(B^{(n-r)r}\)
arrays at least \(c_{n,r} B^d\) share one record, where
\(c_{n,r}>0\) is independent of \(B\) and
\[
 d=(n-r)(r-2)-r(r+1)\ge R/4 .
\]
Indeed \(n-r\ge7n/8\), \(r-2\ge r/2\), and
\(r(r+1)\le 5R/32\). Choose a common scalar \(\tau\) larger
than the largest eigenvalue of \(G\), and append a common
\(r\times r\) block \(C\) satisfying \(C^\top C=\tau I_r-G\).
The resulting \(n\times r\) matrix has Gram matrix \(\tau I_r\).
After padding by zero columns, its row scores are the squared row
norms divided by \(\tau\) and its column scores are fixed. Consequently
\(q\le c_{n,r}^{-1}B^{k-d}\) for arbitrarily large \(B\), which
forces \(k\ge d\).

Finally suppose \(n>8r\) and \(r\in\{2,3\}\). Put
\(g=\lfloor(n-r+2)/2\rfloor\). In the first two columns stack \(g\)
independent choices of a \(2\times2\) rotation, each from a list of
\(B\) distinct rotations. For \(r=3\) place a single one in the
third column on a fresh row. Fill all other entries with zeros.
The active columns are orthogonal with squared norms \(g,g\) and,
when present, \(1\). Each rotation row has score \(1/g\), and all
remaining scores are fixed as well. There are \(B^g\) matrices, so
\(k\ge g\ge R/8\).
\end{proof}

\subsection{Arbitrary randomized masks of fixed size}

For \(k\le N/32\), averaging \eqref{eq:payoff} over the permutations
and applying \eqref{eq:survival} gives
\[
 q\le \E 2^{-Z}
 \le \exp\bigl(-(r/16)e^{-64k/R}\bigr).
\]
Thus \(\log^+(r/\lambda)\le\log 16+64k/R\).
Lemma~\ref{lem:delta-grid} supplies the term of order \(R\).
If \(k>N/32\) the desired lower bound already holds.

For the upper bound let \(U,V\) be orthonormal bases of the column
and row spaces of the target matrix \(M\). Independently draw \(b\)
row indices with probabilities \(u_i/r\) and \(b\) column indices
with probabilities \(v_j/r\), each with replacement. Observe the
union of these full rows and columns. When the sampled rows of \(U\)
and of \(V\) each span \(\R^r\), the observed intersection has rank
\(r\). An invertible \(r\times r\) minor there, on index sets \(I,J\),
gives the reconstruction
\[
 M=M_{:,J}(M_{I,J})^{-1}M_{I,:}.
\]
This follows by expanding every column in the basis \(M_{:,J}\)
and reading the coefficients on rows \(I\).

On either side the number of dimensions still missing is
stochastically bounded above by the number of unseen coupons after
the same number of uniform draws from \(r\) types. Indeed, for a
current span \(S\) of codimension \(d\), the chance of increasing
the dimension on the row side is at least
\[
 \frac1r\sum_i\|\operatorname{proj}_{S^\perp}U_{i,:}\|_2^2
 =\frac dr,
\]
by \(U^\top U=I_r\). The column side is identical. A uniform coupon
process decreases its missing count from \(d\) with probability \(d/r\).
Couple the decreases by the same uniform random number whenever the
counts agree. A strict gap cannot reverse in one step.

If \(0<\lambda\le1\), take
\(b=\lceil r\log(4r/\lambda)\rceil\). The chance that either span
fails is at most \(2r e^{-b/r}\le\lambda/2\le1-e^{-\lambda}\).
If \(\lambda\ge1\), put \(a=\min\{\lambda,r\}\) and take
\[
 b=\left\lceil16r\bigl(1+\log(r/a)\bigr)\right\rceil .
\]
For a Poisson number \(P\) of uniform coupon draws with mean \(b/2\),
the type counts are independent Poisson variables of mean \(b/(2r)\).
This follows directly by multiplying the Poisson mass by the
conditional multinomial mass. The probability of collecting all types
is therefore
\[
 (1-e^{-b/(2r)})^r\ge (1-a/(8r))^r\ge e^{-a/4}.
\]
Here \(e^{-b/(2r)}\le e^{-8}(a/r)^8\) and
\(\log(1-x)\ge-2x\) on \([0,1/2]\).
By Markov's inequality applied to \(2^P\),
\[
 \Prob(P>b)\le e^{-(\log 2-1/2)b}\le e^{-3r}.
\]
Monotonicity in the draw count shows that the success probability
for \(b\) draws is at least \(e^{-a/4}-e^{-3r}\ge e^{-a/2}\).
For the last inequality use
\(e^{-3r+a/4}\le e^{-11r/4}\le1-e^{-1/4}\) and \(1\le a\le r\).
Independence of the two sides gives success at least \(e^{-a}\ge q\).
In either case padding the mask to \(\min\{N,(n+m)b\}\) distinct
entries gives the claimed fixed budget.

\subsection{Flat scores for deterministic lower bounds}

We use flat scores \(u_i=r/n\), \(v_j=r/m\).
A basic operation on a real matrix is to equalize its squared row
norms by orthogonal row transformations, keeping the column Gram
matrix fixed. Rotate a row below the mean with a row above it.
A quarter turn interchanges their squared norms, so some intermediate
rotation places the first at the mean. Freeze that row and repeat
on the others.

For \(1\le \ell<r\) and any prescribed set \(T\) of
\(b=\lceil \ell m/r\rceil\) column labels, we can make an
\(m\times r\) orthonormal frame \(V\) with flat scores and its first
\(\ell\) columns supported on \(T\). Start those columns on distinct
coordinate vectors in \(T\). Put squared weight
\(\theta=br/m-\ell\in[0,1)\) of the next column on a fresh label
inside \(T\) if \(\theta>0\), and the remaining weight on a fresh
label outside \(T\). Place all further columns on unused coordinate
vectors outside \(T\). There is room since \(b>\ell\) if \(\theta>0\)
and \(m-b\ge r-\ell\). Equalize rows separately on \(T\) and
its complement. Both sets have the required mean squared norm \(r/m\).

\paragraph{Ranks at least three.}
Fix the mask chosen on flat scores and suppose it has \(k<N/16\)
entries. Take the three least observed rows. The union of their
observed column labels has size at most \(3k/n<3m/16\).
Since \(m-\lceil2m/r\rceil\ge\lfloor m/3\rfloor\ge m/5\),
there is a set \(T\) of \(\lceil2m/r\rceil\) labels missed by all
three. Use the preceding construction with \(\ell=2\).

When \(n=r\) or \(n\ge r+2\), prescribe two of the selected rows of
the left frame \(U\) as \(\sqrt{r/n}\,e_1^\top\) and
\(\sqrt{r/n}\,e_2^\top\). The remaining Gram matrix is diagonal with
first two entries \(1-r/n\) and all others one. Its rank is at most
\(n-2\), so realize it on the remaining rows using coordinate vectors
and then equalize their norms. Rotating the two prescribed rows
together preserves all scores, since they are orthogonal with equal
norm. In \(UV^\top\) this changes entries only on those rows inside
\(T\).

When \(n=r+1\), take an orthonormal basis \(U\) of the hyperplane in
\(\R^n\) perpendicular to the all-ones vector. Its row scores are
\(1-1/n=r/n\). Choose its first two columns to span the zero-sum plane
supported on the selected three rows. Rotating these two columns
preserves the projection and changes \(UV^\top\) only on the three
selected rows inside \(T\).

Either rotation gives arbitrarily many distinct targets with the
same data. A randomized decoder cannot have success at least \(q\)
on more than \(1/q\) such targets. Hence \(k\ge N/16\) is necessary,
and observing every entry suffices.

\paragraph{Rank two.}
Suppose a set \(S\) of \(h\le\lfloor n/2\rfloor\) rows misses
a common set \(T\) of \(\lceil m/2\rceil\) columns. Use \(V\) above
with \(\ell=1\). In \(U\) prescribe independently signed copies of
\(\sqrt{2/n}\,e_1^\top\) on \(S\). The remaining Gram matrix
\(\operatorname{diag}(1-2h/n,1)\) fits on the other \(n-h\) rows,
including when \(n=2\) and \(h=1\). Equalize those rows. The \(2^h\)
distinct matrices \(UV^\top\) have identical observations. Consequently
\begin{equation}\label{eq:delta-det-ambiguity}
 \lambda\ge h\log 2 .
\end{equation}

Let \(k\) now denote the worst-case budget. Lemma~\ref{lem:delta-grid}
gives \(k\ge n/4\), and we may assume \(k<N/64\), since otherwise
the lower bound follows at once. In particular \(m>16\).
At least \(\lfloor n/2\rfloor\) rows have at most \(2k/n\)
observations each. Choose \(h=\lfloor N/(8k)\rfloor\) of them,
which is possible since \(N/(8k)\le m/2\). Their combined neighbors
number at most \(m/4\). Thus \eqref{eq:delta-det-ambiguity} applies
with \(h\ge N/(16k)\), giving \(N/t=O(k)\).

Next fix \(\lfloor n/2\rfloor\) such rows and draw \(T\) uniformly
among sets of size \(\lceil m/2\rceil\). A row with
\(d\le2k/n<m/32\) observed labels avoids \(T\) with probability
\[
 \prod_{j=0}^{d-1}\frac{\lfloor m/2\rfloor-j}{m-j}
 \ \ge\ 4^{-d}\ \ge\ \exp\bigl(-2(\log4)k/n\bigr).
\]
Some \(T\) therefore leaves at least
\((n/3)\exp(-2(\log4)k/n)\) of the fixed rows untouched.
Equation~\eqref{eq:delta-det-ambiguity} now implies
\[
 \log^+(n/t)\le \log(3/\log 2)+2(\log4)k/n .
\]
Together with \(k\ge n/4\), this proves the rank-two lower bound.

\subsection{A deterministic design at rank two}

It remains to show that the two rank-two obstructions suffice.
The idea is to reveal one direction of each singular space by a
full row and column. The squared coordinates of the other directions
are then known. A sparse set of additional observations controls
how many sign choices remain possible.

For row and column sets \(A,B\) write \(u(A)=\sum_{i\in A}u_i\)
and \(v(B)=\sum_{j\in B}v_j\). Both score vectors now sum to two.

\begin{lemma}\label{lem:delta-hit}
For any integer \(p\ge1\) there is a bipartite graph \(H\) on the
row and column labels with
\[
 |H|=O\bigl(N/p+n(1+\log^+(n/p))\bigr)
\]
edges meeting every rectangle \(A\times B\) that satisfies at least
one of the following conditions.
\begin{enumerate}
\item \(u(A)\ge1/4\) and \(v(B)\ge1/4\).
\item \(|A|\ge p\) and \(v(B)\ge1/4\).
\item \(u(A)\ge1/4\) and \(|B|\ge p\).
\end{enumerate}
\end{lemma}
\begin{proof}
For the first condition each independent draw from the product of
\(u/2\) and \(v/2\) hits a prescribed rectangle with probability at
least \(1/64\). There are at most \(2^{n+m}\) rectangles, so
\(128(n+m)\) draws suffice by a union bound.

For the second condition assume \(p\le n\), since otherwise it is
vacuous. It suffices to handle row sets of size exactly \(p\).
Draw \(d\) independent columns from \(v/2\) per row, independently
across rows. The probability of some missed rectangle of this type
is at most
\[
 \binom np 2^m e^{-dp/8}
 \le \exp\bigl(p\log(en/p)+m\log 2-dp/8\bigr).
\]
Taking \(d=\lceil16(\log(en/p)+m/p)\rceil\) makes this less than one.
Interchange rows and columns for the third condition. Taking the
union of three successful edge sets proves the claim, since
\(m\le n\). Choose a graph of minimum size satisfying all three
conditions, breaking ties by a fixed ordering.
\end{proof}

We record two consequences when \(u(A),v(B)\ge1/2\). Fewer than
\(p\) rows of the whole matrix have no neighbor in \(B\), and fewer
than \(p\) columns have no neighbor in \(A\). Also the induced graph
\(H[A,B]\) has fewer than \(2p\) connected components containing an
edge. Otherwise take the \(p\) such components of smallest column
mass. Their combined column mass is at most \(v(B)/2\). Their rows,
at least \(p\) in number, have no edge to the remaining columns in
\(B\), of mass at least \(1/4\). This contradicts the second condition.

\begin{lemma}\label{lem:delta-list}
Observe the graph \(H\) of Lemma~\ref{lem:delta-hit}, a full row \(i\)
with \(u_i>0\), and a full column \(j\) with \(v_j>0\).
There are at most \(2^{6p+2}\) rank-two matrices compatible with the observations and scores.
\end{lemma}
\begin{proof}
Write the observed column as \(c a\) and the observed row as
\(d b^\top\), with \(c,d>0\) and \(\|a\|_2=\|b\|_2=1\).
Positive scores ensure that both vectors are nonzero.
For each compatible matrix choose orthonormal bases \([a,x]\)
and \([b,y]\) of its column and row spaces. We know
\[
 x_k^2=u_k-a_k^2,\qquad y_l^2=v_l-b_l^2 .
\]
First fix the signs of \(x_i,y_j\), using at most two bits.
Put \(\beta=M_{ij}\).

\emph{Case \(\beta\ne0\).}
Subtract the known matrix \((cd/\beta)ab^\top\). The residual has
zero row \(i\) and column \(j\), with columns in the span of \(a,x\)
and rows in the span of \(b,y\). Since \(a_i,b_j\ne0\) it has the form
\[
 W=\theta w z^\top,\qquad
 w=x-(x_i/a_i)a,\qquad z=y-(y_j/b_j)b ,
\]
where \(\theta\ne0\) by rank two. Each coordinate of \(w,z\)
has at most two possible values. The support of \(w\) has row mass
at least one, because the squared coordinates of the unit vector
\(w/\|w\|_2\) are bounded by \(u\). Similarly the support of \(z\)
has column mass at least one.

Let \(A,B\) be the row and column endpoints of the observed nonzero
entries of \(W\) on \(H\). These sets are determined by the data.
The part of the support of \(w\) outside \(A\) has mass less
than \(1/4\), since it has no edges to the support of \(z\).
This follows from the first condition of Lemma~\ref{lem:delta-hit}.
The same argument on the other side gives \(u(A),v(B)\ge1/2\).

Every edge in \(H[A,B]\) has nonzero residual. In each component
containing an edge, choose one such edge and fix the two coordinate
signs there. This gives \(w_k,z_l\) and hence
\(\theta=W_{kl}/(w_k z_l)\). Along subsequent edges one known
endpoint determines the other, so at most two bits per component
suffice. Any row outside \(A\) adjacent to \(B\) has \(w_k=0\),
and similarly for columns outside \(B\) adjacent to \(A\).
There are fewer than \(p\) remaining vertices on each side.

\emph{Case \(\beta=0\).}
Now \(a_i=b_j=0\) and \(x_i,y_j\ne0\).
Expansion in the two bases and the observed row and column give
\[
 M=\theta ab^\top+\gamma ay^\top+\zeta xb^\top,\qquad
 \gamma=c/y_j,\qquad \zeta=d/x_i .
\]
Take \(A=\operatorname{supp}a\), \(B=\operatorname{supp}b\), both of
mass at least one. The graph \(H[A,B]\) contains an edge by the
first condition. On its edges,
\[
 \frac{M_{kl}}{a_k b_l}
   =\theta+\gamma\,\frac{y_l}{b_l}+\zeta\,\frac{x_k}{a_k}.
\]
Again two signs on one edge determine \(\theta\), and propagation
determines all coordinates in that component. A row outside \(A\)
with an edge to \(B\) has \(x_k\) determined by
\(M_{kl}=\zeta x_k b_l\). A column outside \(B\) with an edge to \(A\)
is treated in the same way. All vertices still undetermined, including
isolated vertices of \(H[A,B]\), have no neighbor in the opposite
set. There are fewer than \(p\) on each side.

In both cases the initial two bits, two bits for each of fewer than
\(2p\) components, and one bit for each remaining vertex give at
most \(6p+2\) bits. A fixed choice of starting edges and propagation
order can be used throughout. Inconsistent choices yield no matrix.
\end{proof}

For \(\lambda<16\log 2\) the full matrix has cost within an absolute
factor of the claimed expression, since \(t\) is bounded. Otherwise
take \(p=\lfloor\lambda/(8\log 2)\rfloor\). This is a positive
integer comparable to \(t\), and \((6p+2)\log 2\le\lambda\).
Select the pivot row, pivot column and graph deterministically from
the scores. Guess uniformly among all compatible matrices.
Lemma~\ref{lem:delta-list} guarantees success at least
\(2^{-(6p+2)}\ge q\). The row and column add at most \(n+m\)
observations to the graph budget, and the union always contains
at most \(N\) entries. This proves the remaining upper bound in
Theorem~\ref{thm:delta-fixed}.

\section{Entry sampling at small success probabilities}\label{sec:delta-entry}

Let \(n\ge m\ge r\ge2\), \(N=nm\), \(R=nr\), \(D=n+m\),
\(q=1-\delta\in(0,1)\), and \(\lambda=-\log q\). Define
\[
 T_\lambda=R\bigl(1+\log^+(R/\lambda)\bigr),
 \qquad \log^+ x=\max\{0,\log x\}.
\]
The sampler and decoder know the exact leverage scores.
For independent draws the plan specifies a single common law.
Successive draws use fixed weights on the remaining positions.
The Bernoulli model permits arbitrary independent inclusions and
charges the expected number of entries.

\begin{theorem}\label{thm:delta-entry}
With absolute comparison constants, the minimax budgets satisfy
\[
 K_{\mathrm{iid}}\asymp T_\lambda,\qquad
 K_{\mathrm{succ}}\asymp\min\{N,T_\lambda\}.
\]
For \(0<\lambda\le R\), the independent Bernoulli budget also satisfies
\(K_{\mathrm{Bern}}\asymp\min\{N,T_\lambda\}\).
\end{theorem}

For \(0<\delta\le1/10\) these claims follow from Theorem~\ref{thm:main}.
Indeed, \(\delta\le\lambda\le(10/9)\delta\) and \(n\le R\le n^2\).
Below we take \(\lambda\ge\lambda_0=\log(10/9)\).
The main issue in the upper bound is to recover with positive but
possibly very small probability from substantially fewer samples
than would give success \(9/10\). We first produce a finite list,
then use fresh samples to reduce the uncertainty within the list.
This argument is information-theoretic.

\subsection{Spanning the tangent space gives a short list}

For row and column scores \(u_i,v_j\) we use the law
\[
 \pi_{ij}=\frac{u_i+v_j}{rD}.
\]
Write \(T\) for the tangent space at the target \(X\) to the manifold
of rank-\(r\) matrices. For the matrix unit \(E_{ij}\), its projection
satisfies
\[
 \|P_T E_{ij}\|_F^2=u_i+v_j-u_iv_j\le 2R\pi_{ij}.
\]
Indeed, the orthogonal complement projection maps \(Z\) to
\((I-UU^\top)Z(I-VV^\top)\) for a compact SVD \(X=U\Sigma V^\top\).

Suppose the part \(W\subseteq T\) annihilated by all observations
so far has dimension \(a\). Each next observation reduces this
dimension by one if \(P_WE_{ij}\ne0\). Since
\(\sum_{ij}\|P_WE_{ij}\|_F^2=a\), this happens with probability at
least \(a/(2R)\). Also \(\dim T=r(D-r)\le2R\). Thus the time until
the observations are injective on \(T\) is stochastically bounded
above by the time to collect \(2R\) uniform coupon types. Couple
decreases by a common uniform variable whenever the two missing
counts agree. A strict gap cannot reverse in one step.

\begin{lemma}\label{lem:delta-list-entry}
From any record and the given scores one can form a list of at most
\(\exp(3R)\) consistent rank-\(r\) matrices containing every consistent
matrix on whose tangent space the observations are injective.
\end{lemma}
\begin{proof}
Use one chart for each choice \(I\) of \(r\) independent rows.
Write \(X=AB\), where \(A_{I,:}=I_r\) and \(B=X_{I,:}\) has full
row rank. The \(d=r(D-r)\) free coordinates of \(A,B\) enter each
observation equation with degree at most two. The differential
\((\dot A,\dot B)\mapsto\dot A B+A\dot B\) is injective, as restriction
to \(I\) recovers \(\dot B\), and its image is \(T\).
We list the solutions with observation Jacobian of rank \(d\)
and retain only those giving the required scores.

For completeness, any finite collection of such solutions has size
at most \(3^d\). Choose \(d\) linear combinations of the observation
equations with nonsingular Jacobian at every point in the collection.
Each determinant excludes only the zero set of a nonzero polynomial
in the combination coefficients. For sufficiently small nonzero
\(\epsilon\), adding \(\epsilon z_j^3\) to equation \(j\) in the
chart variables \(z\) preserves a distinct nearby real solution
for each point by the implicit function theorem. On the new solution
set every polynomial reduces to a linear combination of monomials
with each exponent at most two, since replacing a cube reduces total
degree. Polynomials interpolate arbitrary values on finitely many
distinct points, for instance by first projecting onto a line where
their images are distinct. Hence there are at most \(3^d\) such
points. Summing over charts gives at most \(2^n3^{2R}\le e^{3R}\).
\end{proof}

\subsection{Entropy contraction for a common score profile}

Let \(H\) denote Shannon entropy in natural units. In this subsection
\(X\) has an arbitrary finite prior supported on rank-\(r\) matrices
with the same two score vectors. Then
\begin{equation}\label{eq:delta-entropy}
 H(X)\le 2r+2R\sum_{ij}\pi_{ij}H(X_{ij}).
\end{equation}
To see this, given \(X\) choose row and column bases \(I,J\)
independently with probabilities \(\det(U_{I,:})^2\) and
\(\det(V_{J,:})^2\), respectively. Cauchy--Binet gives normalization.
Deleting row \(i\) before applying that formula gives
\(\Prob(i\notin I\mid X)=\det(I_r-U_{i,:}^\top U_{i,:})=1-u_i\).
Similarly \(\Prob(j\in J\mid X)=v_j\).

The bases convey at most \(2r\) units of information about \(X\).
Indeed, Hadamard's inequality and \(\sum_i u_i=\sum_j v_j=r\) give
\[
 \Prob(I,J\mid X)\le a_{I,J}:=\prod_{i\in I}u_i\prod_{j\in J}v_j,
 \qquad \sum_{I,J}a_{I,J}\le(r^r/r!)^2\le e^{2r}.
\]
The expected relative entropy of the conditional law against these
normalized weights is at most \(2r\). It equals the mutual information
plus the relative entropy of the marginal basis law against the same
weights.

The sampled cross of rows \(I\) and columns \(J\) determines \(X\),
since \(X_{I,J}\) is invertible. Apply subadditivity to the entropy
of that cross given \(I,J\). For a position \(e=(i,j)\), its
contribution is at most
\(\Prob(e\text{ in cross})H(X_e\mid e\text{ in cross})\) by forgetting
which bases were chosen. The event has probability
\(u_i+v_j-u_iv_j\) given every target, so this term is at most
\((u_i+v_j)H(X_e)\), with zero contribution if the position is never
included. This proves \eqref{eq:delta-entropy}.

A fresh observation at a position drawn from \(\pi\) therefore
reduces entropy in expectation by at least \((H(X)-2r)/(2R)\).
The same inequality applies to every posterior. Starting with a list
of size at most \(e^{3R}\), the conditional entropy after \(b\)
further observations is at most \(2r+3R e^{-b/(2R)}\).
The largest atom of a distribution is at least the exponential
of its negative entropy. Jensen's inequality thus gives Bayes success
at least
\begin{equation}\label{eq:delta-bayes}
 \exp\bigl(-2r-3R e^{-b/(2R)}\bigr).
\end{equation}
For each fixed nonempty list, the targets and possible future records and
values form a finite decision problem. Since this bound holds for
every prior, the finite minimax theorem gives one randomized decoder
attaining it on every listed target. Choose this decoder before seeing
the second batch. On an empty list use an arbitrary output.

\subsection{Upper bounds for the three entry models}

First obtain success at least \(e^{-\lambda/2}\) with
\(k=O(T_\lambda)\) independent draws, taking \(k\ge R\).
When \(\lambda_0\le\lambda<16r\), use the \(19/20\) success bound
of Theorem~\ref{thm:main} with its own sampling law. This suffices since
\(19/20\ge e^{-\lambda_0/2}\) and \(\log D=O(1+\log^+(R/\lambda))\).

For \(\lambda\ge16r\) put \(a=\min\{\lambda,R\}\), \(M=2R\), and
\(b=\lceil16M(1+\log(M/a))\rceil\). Use two independent batches of
\(b\) draws from \(\pi\). For a Poisson number of draws of mean
\(b/2\), the probability of collecting all \(M\) uniform coupon types
is
\[
 (1-e^{-b/(2M)})^M\ge e^{-a/32},
\]
since \(e^{-b/(2M)}\le e^{-8}(a/M)^8\le a/(64M)\).
The probability that the Poisson count exceeds \(b\) is at most
\(e^{-(\log 2-1/2)b}\le e^{-3M}\), by applying Markov's inequality
to two raised to that count. Hence the first batch lists the target
with probability at least \(e^{-a/32}-e^{-3M}\ge e^{-a/8}\).
In the second batch \(2r\le\lambda/8\) and \(3R e^{-b/(2R)}\le a/8\).
Multiplying by \eqref{eq:delta-bayes} proves the required success.

For successive draws take the first \(k\) distinct positions of the
independent sequence. They contain the first \(k\) draws as a set.
If the support has fewer than \(k\) positions, take the whole support
and pad with other positions. This is possible with fixed weights by
assigning positive weight exactly to the padded support. In either
case use \(\min\{k,N\}\) positions. The decoder can simulate the original
record conditional on the resulting mask, using only the known sampling
law and the values on that mask.

For Bernoulli sampling, draw a Poisson number of positions of mean
\(16k\) from the chosen law. The resulting distinct positions have
independent indicators and expected count at most \(\min\{N,16k\}\).
The probability of fewer than \(k\) draws is at most
\(\exp(k-16k(1-e^{-1}))\le e^{-9k}\). Given the mask, simulate the first \(k\) draws
or a failure symbol for a shorter sequence from their conditional law.
This record is finite. Run the original decoder on the draws. Since \(\lambda_0\le\lambda\le R\le k\) and \(R\ge4\),
the success is at least \(e^{-\lambda/2}-e^{-9k}\ge e^{-\lambda}\).

\subsection{Comparison with independent masks for the converse}

Lemma~\ref{lem:delta-grid} gives \(k\ge R/8\) for both fixed-count
experiments. The same finite families show that a Bernoulli plan of
worst-case expected cost \(B\) must satisfy \(B\gtrsim R\) when
\(\lambda\le R\). Indeed, conditional on fewer than \(R/8\) positions,
their counting argument bounds the average success by a quantity
tending to zero as the grid grows. For \(B<R/8\), the probability
of observing at least \(R/8\) positions is at most
\((8eB/R)^{R/8}\) by the exponential Markov bound for independent
indicators. Thus \(e^{-\lambda}\le(8eB/R)^{R/8}\), which suffices.

It remains to consider \(\lambda_0\le\lambda\le R\). To treat all three
laws at once, fix a score profile and couple the actual observations
to an independent Bernoulli mask \(\Omega\) of expected size at most
\(B\). For Bernoulli observations take the actual mask, with \(B\)
the worst-case expected cost. For the fixed-count laws take \(B=64k\).
For independent draws use a Poisson prefix of mean \(64k\).
For successive draws order independent exponential clocks of rates
given by the weights, ignoring zero weights. The order has the desired
law by memorylessness. Take all positions whose clocks have rung by
a fixed time chosen to give mean count \(64k\), or the entire support
if it has at most \(64k\) members. Continuity gives the time in the
former case. In both fixed-count laws the actual observations are
contained in \(\Omega\) except with probability at most
\[
 \eta=e^{-39k}\le q/2.
\]
Indeed, the relevant lower tail is at most
\(\exp(k-64k(1-e^{-1}))\), and \(k\ge R/8\).
For Bernoulli observations put \(\eta=0\).
The coupling depends only on the scores. Any extra record information
can be generated conditionally on the actual mask.

\subsection{Two families of disjoint supports}

In the independent mask write \(p_{ij}\) for the inclusion probabilities.
First suppose \(B\le N/16\). For a family of disjoint rectangles
\(I_\ell\times J_\ell\), permute a common set of \(s\ge m/2\)
column labels containing all the \(J_\ell\). Suppose \(|J_\ell|\le w\)
and at least \(s/2\) labels remain before the last choice in each
block. If the sum of inclusion probabilities in rows \(I_\ell\)
is \(b_\ell\), the mean probability of missing this rectangle over
a uniform permutation is at least
\[
       (1-2b_\ell/s)_+^w,\qquad x_+=\max\{0,x\}.
\]
Indeed, expose its columns one at a time. Given any previous labels,
the mean probability of avoiding the next column on these rows is
at least \(1-2b_\ell/s\) by the union bound. Multiply the conditional
bounds, using independence of distinct columns.

For the first family take the flat-score signs of Lemma~\ref{lem:family}.
There are \(K\ge n/4\) designated signs with disjoint row sets and
column blocks of width at most \(w=\lceil m/r\rceil\).
Take \(s=m\), so \(\sum_\ell b_\ell\le B\).
By convexity some permutation gives expected number of misses
\[
 a\ge K(1-8B/N)^w\ge(n/4)e^{-32B/R}.
\]
For this permutation the miss indicators are independent. With fair
signs, missing \(Z\) rectangles bounds conditional average success
by \(2^{-Z}\), since flipping any subset of missed signs gives distinct
targets with identical data. Thus
\begin{equation}\label{eq:delta-entry-signs}
 q-\eta\le \E 2^{-Z}\le e^{-a/2}.
\end{equation}
Here and below, the exceptional event in the coupling costs at most
\(\eta\) in average success.

For the second family, put \(t'=\max\{n,\lambda\}\) and
\(d=\lceil\sqrt{rt'/n}\rceil\le r\). Let \(w=\lfloor m/r\rfloor\),
\(s=rw\ge m/2\), and take \(V\) to consist of normalized indicators
of \(r\) disjoint blocks of \(w\) out of the first \(s\) column labels.
Every input has the form \(YV^\top\) with \(Y\) of full column rank.
The column scores are constant on these \(s\) labels and zero elsewhere.
Permuting those labels preserves all scores.

When \(n\ge2r\), take \(h=n-r\). The first \(h\) rows of \(Y\)
are an arbitrary \(h\times d\) array of integers in \([A]\), padded
by zero columns. Freeze their Gram matrix on the first \(d\) columns
and their squared row norms. There are at most
\((nA^2+1)^{h+d(d+1)/2}\) such records, so one record leaves at least
\(c_{n,r}A^{hd-\ell}\) arrays, where
\[
 \ell=2h+d(d+1)=O(t').
\]
Indeed \(d^2\le4rt'/n\le4t'\). Append \(d\) common rows on the first
\(d\) coordinates to complete their Gram matrix to \(\tau I_d\)
for a sufficiently large \(\tau\), then \(r-d\) common rows
\(\sqrt{\tau}\,e_j^\top\) on the remaining coordinates.
The Gram matrix of \(Y\) is now \(\tau I_r\), so all left scores
are fixed as well.

When \(n<2r\), use \(h=d=r\) and \(\ell=0\). Take the first \(r\)
rows of \(Y\) to be a strictly diagonally dominant box with \(A\)
choices per entry, as in Lemma~\ref{lem:delta-grid}, and set the other
rows to zero. The left projection is fixed. In either construction,
there are \(H=hd\gtrsim\sqrt{Rt'}\) grid positions in \(Y\), each
observed through its own row times a column block. Each of the
first \(h\) rows occurs \(d\) times, so the mean row cost over
these rectangles is at most \(B/h\le 2B/n\).
The permutation bound and convexity again give a fixed permutation
with expected miss count
\[
 a\ge H(1-8B/N)^w\ge H e^{-32B/R}.
\]
If the independent mask misses \(Z>\ell\) of these rectangles, the
actual record, when contained in the mask, has at most \(A^{hd-Z}\)
possible data vectors. Conditional average success on the finite
family is then at most \(c_{n,r}^{-1}/A\). Since the indicators of
misses in the independent mask are independent,
\[
 q-\eta\le \Prob(Z\le\ell)+c_{n,r}^{-1}/A
       \le \exp\bigl(\ell-(1-e^{-1})a\bigr)+c_{n,r}^{-1}/A .
\]
The lower bound on \(a\) is uniform in the grid size, even though the
scores and the chosen permutation may depend on it. Letting
\(A\to\infty\) gives
\(\sqrt{Rt'}\,e^{-32B/R}\lesssim t'\).
Together with \eqref{eq:delta-entry-signs} and \(q-\eta\ge q/2\),
this yields
\[
 \log(R/t')\lesssim1+B/R,\qquad
 \log^+(n/\lambda)\lesssim1+B/R .
\]
Their sum is \(\log(R/\lambda)\). The base bounds of order \(R\)
therefore give the asserted converse for \(B\le N/16\).

\subsection{Large budgets for independent draws}

For Bernoulli and successive sampling the cap settles the case
\(B>N/16\). For the independent draws, the uncapped logarithm still
matters. Use the same two families with the Poisson prefix of mean
\(B=64k\). For an arbitrary draw law \(\rho\), the probability of
missing a rectangle is \(\exp(-B\rho(I_\ell\times J_\ell))\).
Under a uniform permutation
of the \(s\) active labels its mean mass is at most \(w/s\) times
the total row mass in \(I_\ell\). For the signs this gives average
mass at most \(w/(mK)\le 8/R\). For the grid the average is at most
\(w/(sh)\le2/R\). Jensen's inequality for the exponential therefore
gives fixed permutations with the same two lower bounds on \(a\)
for every \(B\). The preceding proof now applies without a cap.
When \(\lambda>R\), \(T_\lambda=R\), and the fixed-budget lower
bound alone suffices. This proves Theorem~\ref{thm:delta-entry}.

\section{Independent inclusion at very small success}\label{sec:rare}

\begin{theorem}\label{thm:delta-log}
For \(r\ge2\) and \(\lambda\ge R\), the minimum expected cost
\(K_{\rm Bern}(q)\) of independent inclusion satisfies
\[
 \log\!\left(1+\frac{R}{K_{\rm Bern}(q)}\right)\asymp\frac{\lambda}{R}.
\]
\end{theorem}
\begin{proof}
The counting and exponential tail argument in
Section~\ref{sec:delta-entry} gives
\(K_{\rm Bern}(q)\ge (R/(8e))e^{-8\lambda/R}\) for every \(\lambda\).
This bounds the logarithm from above.

For the other direction take the independent inclusion plan at
\(\lambda=R\) from Theorem~\ref{thm:delta-entry}. Its cost is at most
\(CR\) for an absolute \(C\ge1\). If \(K\) is its realized count, then
\(\E e^K\le\exp((e-1)CR)\). Choose \(A=(e-1)C+2\). Thus
\(\Prob(K>AR)\le e^{-2R}\), so the probability of a correct answer
using at most \(AR\) observations is at least \(e^{-R}/2\) for
each target.

For \(\lambda\ge2R\) keep each proposed observation independently
with probability \(\rho=\exp(-(\lambda-2R)/(AR))\). The retained mask
still has independent indicators. The decoder may use the original
finite record as auxiliary randomness, or draw it conditionally on the
retained mask. Run the original rule if every proposal was kept.
The probability of success is at least
\(\rho^{AR}e^{-R}/2\ge e^{-\lambda}\), at cost at most \(CR\rho\).
For \(R\le\lambda\le2R\) the original plan suffices. Together these
give the claimed lower bound on the logarithm, since
\(\log(1+C^{-1}e^x)\ge\log(1+C^{-1})+x/(C+1)\) for \(x\ge0\).
\end{proof}

This comparison puts absolute constants in the exponent. To determine
the budget itself we give a criterion in terms of finite sets and
derive its asymptotics for fixed dimensions. The criterion is a
countable sequence of tests. We give no finite stopping bound.

\subsection{An exact threshold for independent inclusions}\label{sec:delta-rare}

Here \(n\ge m\ge r\ge1\), \(R=nr\), and \(E=[n]\times[m]\) has
size \(N=nm\). Write \(q=1-\delta\in(0,1)\). With exact scores and an expected
budget imposed separately at each score profile, the following
criterion determines whether
a Bernoulli budget \(b\) permits success \(q\). It involves finite
sets of matrices and polynomial inequalities. It also identifies the
leading power of \(q\) and its coefficient as \(q\) tends to zero with
the dimensions and rank fixed.

Let \(\mathcal F\) consist of all finite nonempty sets of distinct
real rank-\(r\) matrices sharing the same pair of score vectors.
The pair may vary from set to set. For \(F\in\mathcal F\) and
\(A\subseteq E\) put
\[
 \pi_A F=\{(X_e)_{e\in A}:X\in F\},\qquad
 c_A(F)=\frac{|\pi_A F|}{|F|}.
\]
In particular \(c_\varnothing(F)=1/|F|\) and \(c_E(F)=1\).
Write
\[
 \mathcal P_b=\left\{p\in[0,1]^E:\sum_{e\in E}p_e\le b\right\},
 \qquad
 w_A(p)=\prod_{e\in A}p_e\prod_{e\notin A}(1-p_e).
\]
Denote the best uniform success probability at mean budget \(b\) by
\(V(b)\), and the corresponding minimum budget at success \(q\) by
\(K_{\mathrm{Bern}}(q)\).

\subsubsection{Eliminating the decoder}

\begin{theorem}\label{thm:delta-finite}
For \(0\le b\le N\),
\begin{equation}\label{eq:delta-finite}
 V(b)=\inf_{F\in\mathcal F}\ \max_{p\in\mathcal P_b}\
 \min_{\varnothing\ne G\subseteq F}
 \sum_{A\subseteq E}w_A(p)c_A(G).
\end{equation}
An optimal success guarantee is attained. In particular, a budget
\(b\) suffices for success \(q\) exactly when every \(F\in\mathcal F\)
admits one \(p\in\mathcal P_b\) for which
\begin{equation}\label{eq:delta-cuts}
 \sum_{A\subseteq E}w_A(p)|\pi_A G|\ \ge\ q|G|
 \qquad(\varnothing\ne G\subseteq F).
\end{equation}
\end{theorem}

\begin{proof}
Fix a score profile. Conditional on the mask, any additional record
has a known distribution independent of the target and can be
simulated by the decoder. For the necessity of
\eqref{eq:delta-cuts}, fix \(A\) and group \(G\) by the observed
values. Within each group the decoder sees identical data, so the
sum of success probabilities is at most one. Average over \(A\).

To prove sufficiency, first fix a finite \(F\) and an inclusion
vector \(p\) satisfying all its inequalities. Make a network with
one vertex per target \(X\in F\) and one per possible observation
\((A,\pi_A X)\), where \(\pi_A X=(X_e)_{e\in A}\).
Edges from the source to the targets have capacity \(q\).
Each target has an edge of capacity \(|F|\) to each of its observations.
The edge from each observation to the sink has capacity \(w_A(p)\).

Every cut has capacity at least \(q|F|\). Indeed, if no target-to-observation
edge crosses the cut, the targets \(G\) on the source side have all
their observations on that side. The capacity is then at least
\[
 q(|F|-|G|)+\sum_A w_A(p)|\pi_A G|\ge q|F|.
\]
For \(G=\varnothing\) this is immediate. By the max-flow min-cut
theorem a flow saturates all source edges. For an observation with
\(w_A(p)>0\), divide each incoming flow by \(w_A(p)\) to obtain the
probability assigned to its target. These probabilities sum to at
most one. Distribute any unused probability arbitrarily and choose
arbitrary outputs on zero-probability masks. Each target has success
at least \(q\).

Now let \(\mathcal X\) be the entire class at the fixed profile.
For each finite nonempty \(F\subseteq\mathcal X\) the constraints
\eqref{eq:delta-cuts} define a closed subset of \(\mathcal P_b\).
Any finitely many such sets have nonempty intersection by applying
the hypothesis to the union of their target sets. Compactness gives
one \(p\) for the whole profile.

For this \(p\), introduce variables \(a_{X,A}\in[0,1]\) for the
probability of outputting \(X\) on observation \((A,\pi_A X)\).
Impose both sets of inequalities
\[
 \begin{aligned}
  \sum_A w_A(p)a_{X,A}&\ge q
     &&(X\in\mathcal X),\\
  \sum_{X\in G}a_{X,A}&\le1
     &&(A\subseteq E,\ G\subseteq\mathcal X\text{ finite},\ |\pi_A G|=1).
 \end{aligned}
\]
These are closed conditions in a product of compact intervals.
Every finite collection is feasible by the finite network argument
on the targets involved. The compactness theorem for products gives
a simultaneous solution. At any given observation only countably
many assigned probabilities can be positive, since at most \(j\)
of them can be at least \(1/j\). Their sum is at most one. Assign
the remaining mass to a single output to obtain a decoder. This uses
only pointwise output probabilities and requires no measurability
assumption on the dependence of the decoder on real input values.

The argument applies separately at each profile. For finite \(F\)
the objective maximized over \(p\) is continuous on a compact set.
Thus even \(q\) equal to the right side of \eqref{eq:delta-finite}
passes all finite tests and is attained.
\end{proof}

\paragraph{A common test for all six models.}
The allocation argument has a useful consequence beyond independent
inclusion. Fix a profile and a law \(w\) on masks. There exists a
decoder attaining success \(q\) on the entire profile if and only if
\begin{equation}\label{eq:law-cuts}
 q|G|\le\sum_{A\subseteq E}w_A|\pi_A G|
 \qquad\text{for every finite family \(G\) at this profile}.
\end{equation}
For necessity, group targets by their observations as above.
For sufficiency, use the network and compactness argument with this
one fixed law. Equivalently, replicate each target
\(\lfloor Lq\rfloor\) times and each observation of mask \(A\)
\(\lceil Lw_A\rceil\) times. For any set of target copies the
inequality for its underlying targets gives Hall's condition.
A matching, divided by \(L\) and passed to a convergent subsequence
on the finite network, gives the required fractional allocation.
This is the construction verified in Lean.

For the five models charged by distinct entries, require a law of the specified
kind at each profile, subject to the prescribed budget and common
count where applicable. For \(k\) i.i.d.\ draws use the mask law of
the distinct positions in the ordered record. Explicitly the right
side of \eqref{eq:law-cuts} becomes
\[
 \sum_{x\in E^k}\left(\prod_{i=1}^k\law_{x_i}\right)
          |\pi_{\{x_1,\ldots,x_k\}}G|.
\]
This retains the charge for repeats. In these tests one law must
pass all finite families on the profile. The extra compactness step
in Theorem~\ref{thm:delta-finite} allows the inclusion vector to be
chosen separately for each finite \(F\), provided it passes every
subset of that \(F\).

\paragraph{Finite polynomial tests.}
For each integer \(h\ge1\), enumerate the finitely many arrays of
signs of \(X_e^a-X_e^b\) for \(1\le a<b\le h\), \(e\in E\), with
zero allowed. Require some nonzero difference for every pair.
Keep only arrays realizable by \(h\) targets with common scores.
This realizability question is itself a finite system of real
polynomial constraints. Use variables
\[
 X^a=U^a C^a(V^a)^\top,\qquad
 (U^a)^\top U^a=(V^a)^\top V^a=I_r,\qquad
 (\det C^a)^2>0,
\]
where the factors have sizes \(n\times r,r\times r,m\times r\),
respectively. Require the squared norms of corresponding rows of
\(U^a\) and of \(V^a\) to agree across \(a\), and impose the specified
signs. These conditions are necessary and sufficient by taking
orthonormal bases of the two spaces.

For a retained array and any subset of labels \(G\), the integer
\(|\pi_A G|\) counts the classes of labels in \(G\) agreeing at
every position of \(A\). Thus the array specifies all the coefficients
in \eqref{eq:delta-cuts}. Test for a single \(p\in\mathcal P_b\)
satisfying those polynomial inequalities for all nonempty \(G\).
The vector may depend on the array at this finite stage. Requiring
the tests at every size enforces a common vector for each profile by
the union argument in the proof.

Let \(B_h(q)\) be the least \(b\in[0,N]\) passing all tests of sizes
at most \(h\). The minimum exists by compactness of the inclusion
vectors and feasibility at \(b=N\). We have the exact threshold
\[
 K_{\mathrm{Bern}}(q)=\sup_{h\ge1}B_h(q).
\]
Indeed the supremum passes all finite tests. The characterization
uses a sequence of finite systems, with no bound asserted on the
size needed to reach the supremum.

\subsection{The power and leading coefficient at small success}

Define the observation counts
\[
 \eta_j=\inf_{F\in\mathcal F}\sum_{|A|=j}c_A(F),
 \qquad
 d=\min\{j\in\{0,\ldots,N\}:\eta_j>0\}.
\]
Arbitrarily many positive multiples of one target share a profile,
so \(\eta_0=0\), while \(\eta_N=1\). Thus \(1\le d\le N\).

\paragraph{The power is a fixed-size threshold.}
In the pointwise model the following identity holds exactly,
\begin{equation}\label{eq:first-positive}
 d=\min\{k:\text{some fixed-size random mask of size \(k\)
 admits positive uniform success}\}.
\end{equation}
Indeed, if such a rule attains success \(q>0\), the unweighted
sum of the size-\(k\) projection ratios dominates its weighted sum,
so \(\eta_k\ge q\) by \eqref{eq:law-cuts}. Conversely the uniform
law on all \(k\)-subsets passes \eqref{eq:law-cuts} with
\(q=\eta_k/\binom Nk\). The decoder can still use the scores.
In particular the least count is unchanged if the sampler must use
the same uniform law at every profile.

\begin{proposition}\label{prop:delta-exponent}
For all \(r\ge1\), \(r^2\le d\le r(n+m-r)\). For \(r\ge2\) also
\(d\ge R/8\). If \(r=1\), then \(d=1\). If \(n,m\le r+1\),
then \(d=r^2\).
\end{proposition}
\begin{proof}
The diagonally dominant \(r\times r\) block in
Lemma~\ref{lem:delta-grid} has \(B^{r^2}\) choices and at most
\(B\) possible values per entry. It works for all dimensions by
padding with zeros. For \(j<r^2\) it gives
\(\eta_j\le\binom Nj B^{j-r^2}\) for every \(B\), hence \(\eta_j=0\).
Likewise, the other families in that lemma have size at least
\(c_{n,r}B^{R/8}\) and at most \(B\) values per entry when \(r\ge2\).
They give the second lower bound.

For the upper bound, a matrix with an invertible minor on \(r\) rows
and \(r\) columns is determined by the union of these rows and columns.
There are \(r(n+m-r)\) entries in this union. Each target has at least
one such minor. Assign each target in \(F\) to one such union \(A\).
If another target agrees on \(A\), it agrees on the minor and
the entire cross through it, so the reconstruction formula of
Section~\ref{sec:delta-fixed} makes the targets identical.
Thus each \(A\) receives at most \(|\pi_A F|\) targets and
\(\eta_{r(n+m-r)}\ge1\).

At rank one choose any position \((i,j)\) with \(u_i v_j>0\).
The observed magnitude there determines the singular value by
division by \(\sqrt{u_i v_j}\). The two unit singular vectors have
known coordinate magnitudes. Orient the left vector to be positive
at \(i\). The observed sign fixes the sign of the right vector at
\(j\), leaving at most \(n+m-2\) binary choices. Therefore
\(c_{\{(i,j)\}}(F)\ge 2^{-(n+m-2)}\) for every such family.

Finally, when both spaces have codimension at most one, the scores
allow at most \(2^{n+m}\) pairs of spaces. In codimension one, the
coordinate squares of the unit normal are one minus the scores,
and codimension zero leaves no choice. Within a largest group having
the same two spaces, choose fixed orthonormal bases \(U,V\). There
are \(r\) rows of each basis giving an invertible square matrix.
The corresponding \(r^2\) entries of \(UCV^\top\) determine \(C\).
This gives \(\eta_{r^2}\ge 2^{-(n+m)}\).
\end{proof}

To specify the coefficient let \(\Delta\) be the simplex of
probability vectors on \(E\). For \(x\in\Delta\) put
\[
 \ell(G)=\sum_{|A|<d}c_A(G),\qquad
 P_x(G)=\sum_{|A|=d}c_A(G)\prod_{e\in A}x_e .
\]
For \(\epsilon>0\) put
\[
 H_\epsilon=\inf_{F\in\mathcal F}\ \max_{x\in\Delta}\
 \min_{\substack{\varnothing\ne G\subseteq F\\ \ell(G)\le\epsilon}}
 P_x(G),
 \qquad
 H_*=\lim_{\epsilon\downarrow0}H_\epsilon ,
\]
where an empty minimum is \(+\infty\).
The same finite sign arrays determine these quantities. The
restriction on \(\ell(G)\) isolates families on which fewer than \(d\)
observations reveal a vanishing fraction of the targets.

\begin{theorem}\label{thm:delta-rare}
The coefficient exists and satisfies
\[
 \frac{\eta_d}{N^d}\le H_*\le \frac1{d!}.
\]
For fixed \(n,m,r\),
\[
 V(b)\sim H_* b^d \quad(b\downarrow0),\qquad
 K_{\mathrm{Bern}}(q)\sim(q/H_*)^{1/d}\quad(q\downarrow0).
\]
For every \(q\in(0,1)\) we also have
\(K_{\mathrm{Bern}}(q)\ge(d!\,q)^{1/d}\).
\end{theorem}
\begin{proof}
Since \(\eta_{d-1}=0\), for each \(\epsilon>0\) some \(F\) satisfies
\(\ell(F)\le\epsilon\). Indeed \(c_A\le c_B\) when \(A\subseteq B\),
so \(\ell(F)\le 2^N\sum_{|B|=d-1}c_B(F)\).
The uniform \(x\) gives \(P_x(G)\ge\eta_d/N^d\).
For all \(x\in\Delta\) the expansion of \((\sum_e x_e)^d\) gives
\(P_x(G)\le1/d!\). This proves both bounds on \(H_\epsilon\),
which increases weakly as \(\epsilon\) decreases.

For any \(p\in\mathcal P_b\), a union bound over \(j\)-element
subsets of the random mask \(\Omega\) gives
\begin{equation}\label{eq:delta-factorial}
 \Prob(|\Omega|\ge j)
 \le\sum_{|A|=j}\prod_{e\in A}p_e\le b^j/j!.
\end{equation}
On a family with \(\ell(F)\le\epsilon\) the average success is at most
\(\epsilon+\Prob(|\Omega|\ge d)\). Letting \(\epsilon\) decrease
to zero proves the bound valid for every \(q\).

For the asymptotic upper bound take \(0<b<1\) and
\(\epsilon=b^{d+1}\). For each \(p\in\mathcal P_b\) choose
\(x\in\Delta\) with \(p_e\le b x_e\) for every \(e\). On any
\(G\) satisfying \(\ell(G)\le\epsilon\), splitting the sum by mask
size and using \eqref{eq:delta-factorial} gives
\[
 \sum_A w_A(p)c_A(G)
 \le b^{d+1}+b^dP_x(G)+\frac{b^{d+1}}{(d+1)!}.
\]
Restricting the minimum in \eqref{eq:delta-finite} to such subsets
and taking the extrema yields
\(V(b)/b^d\le H_{b^{d+1}}+2b\).

For the reverse inequality use \(\epsilon=\sqrt b\) and
\(\tau=b^{1/(4d)}\). Fix \(F\) and choose \(x\in\Delta\) so that
\(P_x(G)\ge H_\epsilon\) for all its nonempty subsets satisfying
\(\ell(G)\le\epsilon\). This is possible by compactness, and any \(x\)
works if there are no such subsets. Give every entry a small share
of the budget by setting
\[
 p_e=b\bigl((1-\tau)x_e+\tau/N\bigr).
\]
For each \(A\), the probability that every position outside \(A\)
is omitted is at least \(1-b\). Consequently
\(w_A(p)\ge(1-b)\prod_{e\in A}p_e\).
When \(\ell(G)\le\epsilon\), the terms of size \(d\) alone give
\[
 b^{-d}\sum_A w_A(p)c_A(G)
 \ge (1-b)(1-\tau)^d H_\epsilon .
\]
When \(\ell(G)>\epsilon\), the terms of size less than \(d\) give
\[
 b^{-d}\sum_A w_A(p)c_A(G)
 \ge (1-b)b^{-d}(b\tau/N)^{d-1}\sqrt b
 =(1-b)N^{1-d}b^{-1/2+(d-1)/(4d)} .
\]
This tends to infinity uniformly in \(F,G\) at the fixed dimensions.
Thus \eqref{eq:delta-finite} gives
\(\liminf_{b\downarrow0} V(b)/b^d\ge H_*\).
The budget asymptotic follows by monotonicity, bounding \(V(b)\)
between \((H_*-\xi)b^d\) and \((H_*+\xi)b^d\) for every fixed
\(0<\xi<H_*\) and sufficiently small \(b\).
\end{proof}

\paragraph{A comparison valid at every success level.}
The exponent already gives two-sided bounds without a limiting
argument. For each fixed shape and rank, some \(C_{n,m,r}<\infty\)
satisfies
\begin{equation}\label{eq:power-all}
 q\,d!\le K_{\rm Bern}(q)^d\le C_{n,m,r}\,q\qquad(0<q\le1).
\end{equation}
The factorial proof above also applies at \(q=1\). For the upper
bound set \(K=K_{\rm Bern}(q)>0\) and \(p=K/(2N)\le1/2\).
With common inclusion probability \(p\), the size-\(d\) masks
alone give success at least \(\eta_d p^d(1-p)^N\) by
\eqref{eq:law-cuts}. The cost is \(K/2\), so this success must
be less than \(q\). One may therefore take
\(C_{n,m,r}=(2N)^d2^N/\eta_d\).
Theorem~\ref{thm:delta-rare} further identifies the leading coefficient.

\paragraph{Two explicit coefficients.}
At rank one we have \(H_*=2^{-(n+m-2)}\).
For the lower bound put all of \(x\) on the positive-score position
in Proposition~\ref{prop:delta-exponent}. For the reverse bound
use flat scores and all \(2^{n+m-1}\) distinct row and column sign
patterns at each of arbitrarily many distinct positive singular
values. For the resulting \(F\), every singleton observation has
ratio \(2^{-(n+m-2)}\) and \(\ell(F)=1/|F|\) tends to zero.
Thus \(K_{\mathrm{Bern}}(q)\sim 2^{n+m-2}q\).

In the square full-rank case \(r=m=n\) we have \(d=N\) and
\(H_*=N^{-N}\), since \(P_x(G)=\prod_e x_e\).
In fact \(K_{\mathrm{Bern}}(q)=Nq^{1/N}\) for every \(q\).
Families with \(\ell(F)\) arbitrarily small force
\(q\le\sup_{p\in\mathcal P_b}\prod_e p_e=(b/N)^N\).
Equal inclusion probabilities attain this guarantee by decoding
on full observation.

\subsection{Borel decoding at a fixed score profile}\label{sec:bor}

The test in \eqref{eq:law-cuts} allows arbitrary dependence on
observed values. We now require the decoder to be a Borel probability
kernel in these values for each fixed profile and record. The
nonadaptive sampling laws are unchanged. Write \(K_{\rm Bor}\)
for the independent-inclusion infimum in this model. We will show
that the dimension left after fixing the scores determines both the
small-budget exponent and the first fixed size allowing positive
uniform success.

For \(r\ge1\), write \(x_+=\max(x,0)\) and put
\begin{equation}\label{eq:score-dimension}
 g(a,r)=(r-1)(a-r-1)_+,\qquad
 D_*=r^2+g(n,r)+g(m,r).
\end{equation}
At rank two this is \(4+(n-3)_++(m-3)_+\), hence \(n+m-2\)
when \(m\ge3\). For all \(r\ge2\), \(R/2\le D_*\le 2R\).
The lower inequality follows already from \(r^2+g(n,r)\).

\begin{theorem}[Borel decoding and rare independent inclusion]\label{thm:bor}
For \(n\ge m\ge r\ge1\), the smallest fixed mask size allowing
positive uniform success with a Borel decoder is \(D_*\). For every
\(0\le q\le1\) the independent-inclusion budget satisfies
\[
 D_*!\,q\le K_{\rm Bor}(q)^{D_*}\le C_{n,m,r}\,q.
\]
For \(r\ge2\) and \(\lambda=-\log q\ge R\), the dimension-uniform
bounds are
\[
 \frac{R}{2e}\,q^{1/D_*}\le K_{\rm Bor}(q)
 \le 4096e^{34}R\,q^{1/D_*}.
\]
In the pointwise model \(K_{\rm Bern}\le K_{\rm Bor}\) and
\(r^2\le d\le D_*\).
At rank two we have
\begin{equation}\label{eq:rank-two-bracket}
 \max\{4,\lfloor n/2\rfloor+\max(2,\lfloor m/2\rfloor)-1\}
 \le d\le 4+(n-3)_++(m-3)_+ .
\end{equation}
\end{theorem}

For example, on an \(n\times n\) matrix of rank two with \(n\ge3\),
the Borel rate for \(\lambda\ge2n\) is \(nq^{1/(2n-2)}\) and
\(\max\{4,2\lfloor n/2\rfloor-1\}\le d\le2n-2\).
For \(n\le r+1\) the two exponents coincide since \(D_*=r^2\).
In the square full-rank case the rule that decodes on full observation
is Borel, so both budgets are exactly \(Nq^{1/N}\).

\begin{proof}
\emph{Counting free directions at a fixed profile.}
For a left orthonormal frame \(U\), choose an ordered set \(I\)
of \(r\) independent rows and let \(S=U_{I,:}\). The dual bases
\(A=US^{-1}\) and \(B=US^\tr\) satisfy
\[
 A_{I,:}=I_r,\qquad B^\tr A=I_r,\qquad
 P=AB^\tr=P^\tr,\qquad \operatorname{diag}P=u .
\]
Here \(P=UU^\tr\). Label a zero row by zero. On the positive-score
indices join \(i\ne j\) when \(P_{ij}\ne0\). Each connected component
has positive rank, so we can label the components by distinct integers
from \(1\) to \(r\). Impose \(P_{ij}=0\) unless \(i,j\) have the
same positive label. On the right use bases \(F,G\) with pivot rows
\(J\) and the analogous equations for \(v\). Write \(X=AHF^\tr\)
with \(H\) invertible.

Linearize these equations at the target. On the left,
\(Q=\dot A B^\tr+A\dot B^\tr\) is symmetric, has zero diagonal,
vanishes off the labeled blocks and satisfies \(PQ+QP=Q\).
Since \(A_{I,:}=I_r\) is fixed, \(Q_{I,:}=\dot B^\tr\).
Differentiating \(PA=A\) gives
\(\dot A=QA-AQ_{I,:}A\), so \(Q\) determines both variations.

On a connected block of size \(a\) and rank \(j\), the symmetric
solutions of \(PQ+QP=Q\) have dimension \(j(a-j)\). Only the two
transposed off-diagonal blocks can vary in the splitting into range
and kernel. The diagonal map on this space has rank \(a-1\).
Its image has trace zero, and for each edge \(i,l\) a skew matrix
\(T\) supported on that edge gives a tangent \(TP-PT\) whose
diagonal is a nonzero multiple of \(e_i-e_l\). Connectivity proves
the claim. Thus a mixed block contributes at most
\((j-1)(a-j-1)\) directions after fixing the diagonal. A full block
is an isolated singleton. The sum is at most \(g(n,r)\), since
\(\sum(j-1)\le r-1\) over nonempty collections of mixed blocks
and \(a-j\le n-r\). The right side contributes at most \(g(m,r)\).

Including the core leaves at most \(D_*\) directions. Their map
to \(\dot X\) is injective. Indeed, the pivot submatrix gives
\(\dot H\), then the pivot columns and rows determine \(\dot A,\dot F\).
If \(\dot A=0\), then \(\dot B^\tr A=0\) by duality, so
\(Q=A\dot B^\tr\) is symmetric and square-zero. Thus \(Q=0\)
and \(\dot B=0\). The right side is identical. The image \(W\) lies
in the rank-\(r\) tangent space of Section~\ref{sec:delta-entry}.

\paragraph{A finite list from \(D_*\) draws.}
Try all ordered pivots and labels. A pivot choice can be encoded
by assigning each row its position in the pivot order or zero.
Together with the component labels this gives at most
\((r+1)^{2(n+m)}\) charts. In each chart keep solutions at which
the equations, including the observations, have a Jacobian of full
column rank. The equations have degree at most three in
\(2r(n+m)+r^2\le5R\) variables. The interpolation argument of
Lemma~\ref{lem:delta-list-entry}, perturbing by fourth powers,
bounds the number of such solutions by \(4^{5R}\) per chart.
Hence the list has size at most \(e^{C_0R}\) with \(C_0=14\).

For fixed scores and record, the relation between observations
and listed matrices is a countable union of compact sets. Indeed,
the equations are closed, the full-rank test is open, and projection
to observations and matrices is continuous. For each ball in a
countable base, the tests for at least one and at least two distinct
members in the ball are Borel. The second test uses two copies of
the relation with equal observations and unequal targets, again
a countable union of compact sets before projection. Where the
ball selects a unique member, that member is a Borel function by
the same test with an additional open restriction. Every member
of a finite set is isolated by some such ball. Enumerate these
choices, discard repetitions and use a fixed fallback for the
empty list. Uniform choice from the list is a Borel kernel.

Draw entries independently from \(\pi_{ij}=(u_i+v_j)/(r(n+m))\).
By Section~\ref{sec:delta-entry}, when \(a\) dimensions of \(W\)
remain unseen, the next observation removes a dimension with
probability at least \(a/(2R)\). Hence \(D_*\) draws suffice to
make the observations injective on \(W\) with probability at least
\[
 \frac{(\dim W)!}{(2R)^{\dim W}}\ \ge\ \frac{D_* !}{(2R)^{D_*}}.
\]
On that event the target has full combined Jacobian rank in its chart.
Uniform guessing on the list succeeds with conditional probability at
least \(e^{-C_0 R}\). Since \(D_*\le r(n+m-r)\le N\), padding the
distinct positions to \(D_*\) gives a fixed-size scheme of positive
uniform success. Extra observations preserve full column rank.
This proves \(d\le D_*\) by \eqref{eq:first-positive}.

To transfer
a fixed-size Borel rule of success \(s>0\) to independent inclusion,
generate its planned mask and independently include each entry with
probability \(p\). Use the rule whenever the included set contains
the planned mask. The joint record is finite and the success is at
least \(sp^{D_*}\). Taking \(p=(q/s)^{1/D_*}\) for \(q\le s\)
and observing everything otherwise proves the fixed-dimensional
upper bound with \(C_{n,m,r}=N^{D_*}/s\).

\paragraph{The independent mask.}
Use a Poisson number of draws of mean \(b\le R\) and retain the
distinct entries. The indicators are independent and cost at most
\(b\) in expectation. Just the event of exactly \(D_*\) draws gives
success at least
\[
 e^{-b-C_0R}\left(\frac{b}{2R}\right)^{D_*}.
\]
For \(r\ge2\) put \(b=e^{34}R q^{1/D_*}\). If \(b\le R\),
this suffices since \(C_0=14\), \(D_*\ge R/2\) and
\((34-\log 2)D_*\ge15R\). If \(b>R\) and \(\lambda\ge R\), it
suffices to spend at most \(4096R\) for success \(e^{-R}\).
For \(n<16\) take all entries. Otherwise use two batches of
\(100R\) draws as in Section~\ref{sec:delta-entry} at
\(\lambda=R\ge16r\). The coupon bound gives first-list coverage
at least \(e^{-R/8}\). With this list the entropy term in
\eqref{eq:delta-bayes} is bounded by \(2r+14R e^{-50}\le R/4\).
Here we may discard candidates outside the profile by a Borel test,
since the profile is a countable union of compact sets by restricting
the nonzero singular values to \([1/j,j]\) in the compact SVD.
The two batches thus give success at least \(e^{-R/2}\).
The Poisson conversion with mean \(16(200R)\) gives the claim.

To see measurability of the second decision, order the first list
by first occurrence. For fixed scores and draw law the finite game
depends only on the list length and which members agree at each
entry. Fix a strategy for each of these finitely many patterns.
Determining the pattern and matching the observed class use only
Borel equality tests. The simulation of the prefix given the mask
is independent of the values. Thus the entire rule is a Borel kernel.

\paragraph{Why a Borel decoder needs \(D_*\) observations.}
Consider the graph coordinates
\[
 X=\begin{pmatrix}I_r\\ A\end{pmatrix}
 C\begin{pmatrix}I_r\\ B\end{pmatrix}^{\!\tr},\qquad
 C\in\mathrm{GL}_r(\R).
\]
These are injective on an open set of dimension \(r(n+m-r)\).
The leading block gives \(C\), and the first \(r\) rows and columns
recover \(B,A\). Scores vary smoothly by the projection formula
\(Z(Z^\tr Z)^{-1}Z^\tr\). On a side of length \(a>r\) omit one
score, determined by the trace. On a side of length \(r\) every
score is one. Near a point of maximum derivative rank the reduced
score map has constant rank. The constant rank theorem therefore
gives a fixed-score slice of dimension at least
\[
 r(n+m-r)-(n-1)\mathbf 1_{\{n>r\}}-(m-1)\mathbf 1_{\{m>r\}}=D_* .
\]
Restrict to an injectively parametrized smooth patch of dimension
\(D_*\) in this slice.

Fix a record with fewer than \(D_*\) entries. The set of parameters
where its decoder has positive success is Borel. Indeed, the success
function integrates the indicator of equality to the moving target
against the kernel evaluated at the observations. We claim that
this set is meager. Otherwise, by the Baire property it is comeager
in a nonempty open subpatch. There take a point of maximum derivative
rank for the observation map and shrink to a constant-rank chart.
Since its rank is less than \(D_*\), we can take a product box in
which observations are independent of one real coordinate.

A comeager set in this box has comeager vertical sections for a
comeager set of base points. To see this, take a countable family
of dense open sets whose intersection it contains. For each such
open set and each basic interval in the last coordinate, project
their intersection in the box to the base. Each projection is open
and dense, and their countable intersection gives the assertion.
Yet on every vertical line the output law is fixed. It has at most
countably many atoms, and the targets are distinct, so only countably
many points can have positive success. This contradicts the Baire
category theorem.

Choose one target outside the exceptional sets for all the finitely
many short records. This rules out smaller fixed counts. For
independent inclusion of expected size at most \(b\),
\eqref{eq:delta-factorial} gives
\[
 q\le\Prob\{|\Omega|\ge D_*\}\le b^{D_*}/D_* !,\qquad
 b\ge (D_*/e)q^{1/D_*}.
\]
The proof uses the Baire property of each positive-success set.
It is here that we need a restriction on the decoder.

\paragraph{A finite obstruction at rank two.}
Write \(g=\lfloor n/2\rfloor\), \(\ell=\lfloor m/2\rfloor\).
Stack \(g\) planar rotation matrices into \(U\) and \(\ell\) into
\(V\), padding odd sides with a zero row. Use angles in a cyclic
group of order \(B\), fixing the first left angle to zero. The
matrices \(UV^\tr\) all have the same scores because the two Gram
matrices are \(gI_2,\ell I_2\). Their blocks reveal all angle
differences and hence all chosen angles. This gives
\(B^{g+\ell-1}\) targets with at most \(B\) values at each position.

When \(m=2\) or \(3\), use only the first two columns. Stack \(g\)
blocks of the form
\[
 \begin{pmatrix}\sqrt{x_i}&-\sqrt{s-x_i}\\
                 \sqrt{s-x_i}&\sqrt{x_i}\end{pmatrix},
 \qquad s\in\{B+1,\ldots,2B\},\quad x_i\in\{1,\ldots,B\},
\]
padding remaining entries with zeros. The common parameter \(s\)
and the \(x_i\) are recoverable. The active column Gram matrix is
\(gsI_2\), so every active row has score \(1/g\) and both active
columns have score one. This gives \(B^{g+1}\) targets with at most
\(2B\) values per position. In either construction, if the number
of targets is \(B^z\), then
\(\eta_k\le\binom Nk(2B)^k/B^z\), which tends to zero for \(k<z\).
Together with \(d\ge4\) from Proposition~\ref{prop:delta-exponent}
this proves \eqref{eq:rank-two-bracket}.
\end{proof}

\providecommand{\dd}{D_*}
\providecommand{\calO}{\mathcal O}
\section{The rank-two exponent with pointwise decoding}\label{sec:exponent}

How much does allowing an arbitrary output law at each observation
reduce the first fixed size with positive uniform success? At rank two
the difference is sublinear and is bounded when the shorter side stays
bounded. Finite sets of planar rotations let us vary many rows of
the two singular frames while keeping the number of possible score
profiles small.

Assume exact scores and put \(n\ge m\ge2\), \(S=n+m\), \(r=2\)
and \(R=2n\). Write \(d\) for the threshold in \eqref{eq:first-positive}
and \(\dd=4+(n-3)_++(m-3)_+\) for the Borel threshold in
\eqref{eq:score-dimension}.

\begin{theorem}\label{thm:near}
There is an absolute constant \(C\) such that
\[
 0\le \dd-d\le C\min\{m,S^{1/3}\}.
\]
In particular \(d/\dd\to1\) as \(n\to\infty\), uniformly in \(m\).
\end{theorem}

\begin{corollary}\label{cor:window}
For independent inclusion with pointwise decoding,
\[
 K_{\rm Bern}(q)\asymp Rq^{1/\dd}
 \qquad\text{when}\qquad
 2n\le\lambda=-\log q\le \frac{S^2}{\min\{m,S^{1/3}\}} .
\]
\end{corollary}
\begin{proof}
Theorems~\ref{thm:delta-rare} and~\ref{thm:bor} give
\[
 (d/e)q^{1/d}\le(d!\,q)^{1/d}\le K_{\rm Bern}(q)
 \le K_{\rm Bor}(q)\le4096e^{34}R q^{1/\dd}.
\]
Here \(d!\ge(d/e)^d\) follows from the degree-\(d\) term of \(e^d\).
By Proposition~\ref{prop:delta-exponent}, \(S\le R\le8d\).
Since \(d\le\dd\), Theorem~\ref{thm:near} gives
\[
 \frac{q^{1/d}}{q^{1/\dd}}
 =\exp\left(-\frac{\lambda(\dd-d)}{d\dd}\right)
 \ge e^{-64C}.\qedhere
\]
\end{proof}

\subsection{A finite test across score profiles}

Fix a size \(k\) admitting some positive uniform success probability.
By \eqref{eq:first-positive} and its proof, there is a law
\(\rho\) on size-\(k\) masks, common to all profiles, and a success
guarantee \(q_0>0\). Both may depend on the dimensions and \(k\).
They remain fixed as the test family grows.

Let \(G\) be a finite set of assignments \(x\). Each specifies a
target \(X_x\) and a parameter \(g(x)\) determining the score
profile. Require the map \(x\mapsto X_x\) to be injective within
each class of \(g\). The finite allocation argument for
\eqref{eq:law-cuts}, applied to each class, gives nonnegative numbers
\(p_\Omega(x)\) satisfying
\begin{equation}\label{eq:fr-capacity}
 \sum_\Omega p_\Omega(x)\ge q_0,\qquad
 \sum_{x\in F}p_\Omega(x)\le \rho(\Omega)
 \quad\text{if \(g(x)\) and \(\pi_\Omega X_x\) are constant on \(F\subseteq G\)}.
\end{equation}
Indeed, \(p_\Omega(x)\) is the probability mass for mask \(\Omega\)
and a correct answer on target \(X_x\). The decoder sees identical
data throughout \(F\) and the correct answers are distinct.

We will use two nonnegative weights. The first, \(w\), has positive
mass \(Z\) on \(G\). The second, \(u\), has finite support on a
possibly larger set of assignments and total mass \(Z'\).
For one mask \(\Omega\), take a finite set \(T\) of modifications,
write \(D_t x\) for a modified assignment and let \(c(x)\) be an
auxiliary code. Suppose the \(D_t x\) are distinct as \(t\) varies
at fixed \(x\), and
\[
 c(x)=c(y),\quad D_t x=D_s y
 \quad\Longrightarrow\quad
 g(x)=g(y),\quad \pi_\Omega X_x=\pi_\Omega X_y .
\]
Grouping by \((c(x),D_t x)\) and applying \eqref{eq:fr-capacity} gives
\begin{equation}\label{eq:wtest}
 \sum_{x\in G}p_\Omega(x)\sum_{t\in T}u(D_t x)
 \le |c(G)|\,\rho(\Omega)\,Z'.
\end{equation}
Within one group each \(x\) occurs at most once. In particular,
the modified assignments need not be admissible targets. If the
left side dominates \(a\sum_x p_\Omega(x)w(x)\) with \(a>0\)
and \(|c(G)|\le A\) for every mask, then summing yields
\(q_0\le AZ'/(aZ)\). The same conclusion holds if the domination
uses an average of two inequalities of the form \eqref{eq:wtest}.

\subsection{An arithmetic supply of rotations}

\paragraph{External arithmetic input.}
We use totally real number fields \(F\) of unbounded degree \(f\)
with uniformly bounded root discriminant
\(\lvert\operatorname{disc} F\rvert^{1/f}\).
For this input see \citet[Lemma~11 and the proof of Lemma~12]{sawin}. Take the prescribed set of primes empty and choose seven
distinct odd primes congruent to \(3\bmod 4\) for the ramification
set \(T_0\). Condition~(9) there reads \(8\le9\). The resulting
totally real fields are unramified at every finite place over the
fixed quadratic field
\(\mathbb Q(\sqrt{\prod_{p\in T_0}p})\), so their root discriminants
are constant.

\paragraph{The field symmetry.}
Adjoin the real cube root of \(2\), then \(i=\sqrt{-1}\), giving
\(K=F(\sqrt[3]{2})\) and \(L=K(i)\). The cubic \(X^3-2\)
is irreducible over \(F\). A root in \(F\) would generate a field
with a nonreal embedding, impossible inside a totally real field.
Each real embedding of \(F\) has one real and two nonreal extensions
to \(K\). Thus \(K\) has a real embedding, \(i\notin K\), and
\([L:\mathbb Q]=6f\).

The root discriminants of \(L\) are uniformly bounded. At each step
we adjoin a root \(\theta\) of a monic polynomial in \(\mathbb Z[X]\)
of degree \(j\) irreducible over the previous field. Multiply an
integral basis of that field by \(1,\theta,\ldots,\theta^{j-1}\).
The embedding matrix
of these products is, up to ordering, the Kronecker product of
the old embedding matrix and the Vandermonde matrix of the roots.
Consequently the absolute discriminant of the resulting order is
the old absolute discriminant to the \(j\)-th power times the
absolute polynomial discriminant to the old field degree. The field
discriminant divides this value. Applying this calculation to
\(X^3-2\) and \(X^2+1\) gives
\(\lvert\operatorname{disc} L\rvert\le B^{6f}\) with absolute \(B\ge1\).

Let \(\tau\) be the automorphism of \(L\) fixing \(K\) and sending
\(i\) to \(-i\). It acts on complex places, meaning embeddings
identified with their complex conjugates. Over each real place of
\(K\) there is one fixed place of \(L\). Over each conjugate pair
of nonreal embeddings of \(K\), the two extensions of one embedding
represent different places of \(L\), exchanged by \(\tau\).
We have \(f\) fixed places and \(f\) exchanged pairs. In Lean,
\texttt{FrUnit.RealTower} states the external input concerning
totally real fields. The theorem \texttt{FrUnit.RealTower.tower}
derives the field family with this symmetry, \texttt{FrUnit.Tower}.

\begin{lemma}\label{lem:units}
For arbitrarily large \(f\) there is an additive subgroup
\(\Lambda\subset\R^f\), finite in bounded boxes, and an injective
homomorphism \(a:\Lambda\to\mathbb C^\times\) with
\[
 |a(x)|=1,\qquad
 |\Lambda\cap[-\Delta,\Delta]^f|\ge 2^f
\]
for an absolute \(\Delta\ge1\). For any \(H\ge1\) and \(s\ge0\)
the number of possible sums \(\sum_{j=1}^s a(x_j)^2\) with
\(\|x_j\|_\infty\le2H\) is at most
\begin{equation}\label{eq:gramcount}
 \exp\bigl(48f(H+\log(s+1))\bigr).
\end{equation}
\end{lemma}
\begin{proof}
At a place \(w\) write \(|b|_w\) for the modulus of the corresponding
embedding of \(b\). We first count algebraic integers \(b\in\calO_L\)
with \(|b|_w\le A\) at every place, for \(A\ge1\).
There are at most \((5A)^{6f}\) such integers. Indeed, partition
each real and imaginary coordinate in \([-A,A]\) into intervals
of length at most \(1/2\), using at most \(\lfloor4A\rfloor+1\)
intervals. Two points in one cell differ by modulus less than one
at every place, so the integer norm of their difference vanishes.

Index each exchanged pair by \(w_j^+,w_j^-\).
Consider the units of \(\calO_L\) with log modulus zero at the fixed
places and opposite log moduli within each pair. Let \(\Lambda\)
be their image under the map recording the \(f\) log moduli at
\(w_j^+\). By finite generation of the unit group, this image is
a finitely generated torsion-free abelian group. Lift a basis to
units and extend multiplicatively, obtaining units \(b(x)\) whose
recorded logs equal \(x\). For a single fixed place choose one
embedding and let \(a(x)\) be the image of \(b(x)\).
Then \(a\) is injective, \(|a(x)|=1\), and every conjugate of
\(b(x)\) has modulus at most \(\exp(\|x\|_\infty)\). The count above
gives finiteness in bounded boxes. Applied to sums of \(s\) squares
with \(A=(s+1)e^{4H}\), it gives \eqref{eq:gramcount}.

It remains to find many short vectors with a bound independent of
\(f\). For \(t\in\{0,\ldots,M-1\}^f\) set
\(z_{w_j^\pm}(t)=\pm4t_j\) and put \(z_w(t)=0\) at fixed places.
Minkowski's convex body theorem gives \(0\ne b_t\in\calO_L\) with
\[
 |b_t|_w < 4B e^{z_w(t)} \quad\text{at all \(3f\) places}.
\]
Indeed, the product of open disks has volume \(\pi^{3f}(4B)^{6f}\)
since \(\sum_w z_w(t)=0\). This exceeds \(2^{6f}\) times the
covolume \(2^{-3f}|\operatorname{disc} L|^{1/2}\) in the ordinary
real and imaginary coordinates. For the embedding and volume formulas
see \href{https://ocw.mit.edu/courses/18-785-number-theory-i-fall-2021/mit18_785f21_lec14.pdf}{MIT 18.785, Lecture~14}.

Group the indices \(t\) by the following three quantities,
\[
 b_t\tau(b_t),\qquad (b_t),\qquad
 \left(\left\lfloor\log(4B)+z_w(t)-\log|b_t|_w\right\rfloor\right)_w .
\]
The number of groups is at most \(C_0^f\) for an absolute integer
\(C_0\) independent of \(M\). First, all conjugates of \(b_t\tau(b_t)\)
have modulus at most \((4B)^2\), so the packing bound applies.
Second, \((b_t)\) divides the principal ideal of this product.
An ideal with \(j\) prime factors counted with multiplicity has
at most \(2^j\) divisors and norm at least \(2^j\). Here the norm
is at most \((4B)^{12f}\). Finally, the integer coordinates in the
third quantity are nonnegative and sum to at most \(3f\log(4B)\),
since \(\prod_w |b_t|_w^2\ge1\).
There are at most \(2^{3f+3f\lceil\log(4B)\rceil}\) such vectors,
by summing the weights \(2^{-\sum_w h_w}\) over all
\(h\in\mathbb Z_{\ge0}^{3f}\).

Take \(M=2C_0+1\) and fix \(s_0\) in a group of size at least \(2^f\).
Within the group \(b_t/b_{s_0}\) is a unit by equality of the ideals.
Equality of the first quantities gives the required log symmetries.
Equality of the integer vectors puts the recorded logs within one
in sup norm of \(4(t-s_0)\). Thus the logs are distinct and lie
in the box of radius \(\Delta=4M+1\).
\end{proof}

\subsection{Paying for symmetric shifts}

A sharp cutoff at the edge of a box would lose too much mass under
translations. Two polynomial weights give a quadratic loss in the
ratio of the shift radius to the box width.

\begin{lemma}\label{lem:weights}
Let \(\Gamma\subset\R^J\) be an additive subgroup finite in bounded
boxes and let \(H\ge\Delta\ge1\). There are nonnegative weights
\(w,u\) on \(\Gamma\) supported in the boxes of radii \(2H,4H\),
respectively, such that
\[
 0<Z=\sum_x w(x),\qquad Z'=\sum_x u(x)
 \le e^{40\Delta^2 J/H^2} Z .
\]
For every \(x,y\in\Gamma\) with \(\|y\|_\infty\le\Delta\),
\[
 2w(x)\le u(x+y)+u(x-y).
\]
\end{lemma}
\begin{proof}
Set \(\epsilon=\Delta/H\), \(r_0(t)=(1-t^2)_+\),
\(b(t)=r_0(t)^2\) and
\[
 b_\epsilon(t)=b(t)+8\epsilon^2\sum_{j=-2}^2 b(t-j).
\]
For \(|t|\le2\) some \(j\) lies within \(1/2\) of \(t\), so
\(b_\epsilon(t)\ge b(t)+4\epsilon^2\).
We claim that for \(|s|\le\epsilon\),
\[
 b(t)^2\le b_\epsilon(t+s)b_\epsilon(t-s).
\]
We may take \(|t|\le1\). Put \(a=r_0(t+s)\), \(c=r_0(t-s)\).
Expanding gives
\[
 (1-(t+s)^2)(1-(t-s)^2)
 =(1-t^2)^2-2(1+t^2)s^2+s^4\ge b(t)-4s^2 .
\]
If at least one factor is nonnegative, taking positive parts
preserves this lower bound. If both are negative, then
\(1-t^2\le s^2\) and \(b(t)\le s^2\). Thus \(b(t)\le ac+4\epsilon^2\)
in both cases. The claim follows from
\((ac+4\epsilon^2)^2\le(a^2+4\epsilon^2)(c^2+4\epsilon^2)\)
and \(|t\pm s|\le2\).

Write \(P(z)=\prod_{\ell=1}^J b(z_\ell)\) and let \(P_\epsilon\)
use \(b_\epsilon\) in place of \(b\). Choose \(z\in[-1,1]^J\)
maximizing \(\sum_{x\in\Gamma}P(x/H+z)\). Over this compact cube
only \(\|x\|_\infty\le2H\) can contribute, so this is a finite
continuous sum. Its maximum is positive by taking \(x=z=0\).
The same maximum controls every translate. Indeed, for any translate
\(z'\) with a nonzero term at \(x_0\), reindex \(x\) by \(x-x_0\)
to obtain the translate \(z'+x_0/H\in[-1,1]^J\).

Take \(w(x)=P(x/H+z)\) and \(u(x)=P_\epsilon(x/H+z)\). Their support
bounds follow from the scalar cutoffs. The product of the scalar
inequalities gives \(w(x)^2\le u(x+y)u(x-y)\), proving the symmetric
bound. Expanding \(P_\epsilon\) into translates of \(P\) gives
nonnegative coefficients summing to \((1+40\epsilon^2)^J\).
Every translate has mass at most \(Z\), so
\(Z'\le(1+40\epsilon^2)^J Z\le e^{40\epsilon^2J}Z\).
\end{proof}

\subsection{Planar frames and the observation graph}

\begin{proof}[Proof of Theorem~\ref{thm:near}]
Theorem~\ref{thm:bor} gives \(d\le\dd\). Use the common mask law
in \eqref{eq:fr-capacity} with \(k=d\). We construct finite tests for
arbitrarily large \(f\) from Lemma~\ref{lem:units}, keeping \(n,m,d\)
and \(q_0>0\) fixed.

Reserve two row vertices and two column vertices as anchors.
At each of the other \(v=S-4\) vertices choose \(x_i\in\Lambda\)
and write \(z_i=a(x_i)\). The row vector at this vertex is
\((\Re z_i,\Im z_i)\). On a side with \(\ell\) free vertices, let
\(\gamma=\sum z_i^2\) over those vertices. Their Gram matrix is
\[
 G_\gamma=\frac12
 \begin{pmatrix}
 \ell+\Re\gamma & \Im\gamma\\
 \Im\gamma & \ell-\Re\gamma
 \end{pmatrix}.
\]

It has trace \(\ell\) and is positive semidefinite. With
\(s_\ell=3\ell+1\), take the two anchor rows from the upper triangular
Cholesky factor \(P\) satisfying \(P^\tr P=s_\ell I_2-G_\gamma\).
It is invertible, including when \(\ell=0\). Let \(A_x,B_x\)
be the two completed frames and put \(X_x=A_xB_x^\tr\).
Dividing their columns by \(\sqrt{s_{n-2}},\sqrt{s_{m-2}}\),
respectively, gives orthonormal frames, with both singular values
of \(X_x\) equal to \(\sqrt{s_{n-2}s_{m-2}}\). The free rows have
unit norm before normalization. Hence the pair \(g(x)\) of values
of \(\gamma\) determines both score vectors. Within a class of
\(g\), reading each free row against the opposite anchors recovers
its complex label and then \(x_i\) by injectivity.

\emph{Both sides varying.}
Apply Lemma~\ref{lem:weights} with \(\Gamma=\Lambda^v\) and \(J=fv\).
Use the box of radius \(2H\) in \(\Gamma\) as \(G\) and take \(c=g\).
By \eqref{eq:gramcount},
\[
 |c(G)|\le
 \exp\bigl(48f[2H+\log(n-1)+\log(m-1)]\bigr).
\]
For a mask \(\Omega\) place one edge at each observed entry in the
bipartite graph, retaining all isolated vertices. Initially \(v\)
components contain no anchor. Each edge reduces this number by
at most one, leaving at least \(h=(v-d)_+\) such components.

Choose \(h\) of them. Independently in each, add the same short
vector of \(\Lambda\cap[-\Delta,\Delta]^f\) at every vertex of that
component. This gives a set \(T\) of at least \(2^{fh}\) distinct
displacements \(y\) in \(\Gamma\). For fixed \(x\) the assignments
\(x+y\) are distinct. Every observed inner product stays unchanged
if the original anchors are retained, since the two incident vectors
are rotated together or both left unchanged. Thus if \(x+y=x'+y'\)
and \(g(x)=g(x')\), the two original observations coincide.
This verifies the condition for \eqref{eq:wtest} even if a translated
assignment changes its Gram values. The same argument works for
the displacements \(-y\).

Average \eqref{eq:wtest} over the two signs. By Lemma~\ref{lem:weights}
the average weight for each \(y\) is at least \(w(x)\).
Summing over masks gives
\[
 q_0\le
 \exp\!\left(f\left[
 48\bigl(2H+\log(n-1)+\log(m-1)\bigr)
 +\frac{40\Delta^2v}{H^2}-h\log 2\right]\right).
\]
The bracket must be nonnegative since \(f\) is unbounded.
Take \(H=40\Delta^2 S^{1/3}\). Then \(v/H^2=O(S^{1/3})\)
and \(\log S\le3S^{1/3}\), so \(h=O(S^{1/3})\).
Since \(\dd\le S\), we obtain \(\dd-d\le4+h=O(S^{1/3})\).

\emph{The rectangular improvement.}
Fix an absolute integer \(b\) large enough that
\(b\log 2>48(\Delta+\log(b+1))\). Suppose \(d+b\le n-2\).
Take \(U=\Lambda\cap[-\Delta,\Delta]^f\), \(G=U^v\), and use
its indicator as both weights. For each mask choose \(b\) free
left vertices incident to no edge. Replace their labels by arbitrary
elements of \(U\), giving \(|U|^b\) distinct modifications at each
assignment. Use as code \(c(x)\) the sum of the squared complex
labels of these \(b\) vertices before modification. If two modified
assignments coincide, the originals agree outside the selected
vertices. Equal codes then give equal Gram values, hence the same
anchor rows. All observations coincide since no selected vertex
is observed. Applying \eqref{eq:wtest} and \eqref{eq:gramcount}
with \(H=\Delta\) gives
\[
 q_0\le
 \frac{\exp(48f(\Delta+\log(b+1)))}{|U|^b}
 \le \exp\bigl(f[48(\Delta+\log(b+1))-b\log 2]\bigr).
\]
This tends to zero, a contradiction. Thus \(d>n-2-b\) and
\(\dd-d\le m+2+b=O(m)\). Combining the two estimates proves the
bound. Finally \(\dd\ge n\) and \(S\le2n\), giving uniform convergence
of the ratio.
\end{proof}

\section{What survives imperfect score information}\label{sec:delta-imperfect}

We return to the two experiments of Section~\ref{sec:envelopes}.
The expected cost of arbitrary masks has a direct extension to
every \(0<q<1\) at ranks at least two. The rank-two saving for
deterministic designs in Theorem~\ref{thm:delta-fixed} is more fragile.
It disappears for any fixed amount of slack, however small.

\begin{theorem}\label{thm:delta-imperfect}
In either experiment put \(\rho=\min\{\alpha r,m\}\),
\(R_\alpha=n\rho\). For all \(0<\delta<1\) we have
\[
 B_{\rm joint}\asymp q\min\{N,R_\alpha\log(r/\delta)\}
       \qquad(r\ge2,\ \alpha\ge1).
\]
For \(\alpha>1\) and \(0\le\delta<1\), the deterministic costs satisfy
\[
 K_{\rm det}\asymp
 \begin{cases}
 n(m-\lceil m/\alpha\rceil+1),& r=1,\\
 N,&r\ge2 .
 \end{cases}
\]
In fact \(K_{\rm det}\ge n(m-\lceil m/(\alpha r)\rceil+1)\) at
every rank. The constants are absolute, including as \(\alpha\downarrow1\).
\end{theorem}

\begin{proof}
As in Theorem~\ref{thm:over}, it suffices to give upper bounds for
supplied overestimates and lower bounds for the incoherent class.
The expected-cost upper bound follows by that theorem and the same
randomization as in Theorem~\ref{thm:delta-joint}. For its lower
bound we need only consider \(\delta>1/10\). Put
\(S_\alpha=\min\{N,R_\alpha\log(10r)\}\).

\paragraph{Expected cost.}
Use the padded short frame of Theorem~\ref{thm:over}. The record law
is independent of the column permutation \(\sigma\). All sign
choices and positive rescalings remain in the class, so
\eqref{eq:payoff} holds. We show for every nonempty mask of size
\(a\) that
\[
 S_\alpha \E_\sigma 2^{-Z}\lesssim a.
\]
We can assume \(a\le S_\alpha/1024\). On \(Z\ge n/8\) the contribution
is at most \(n^2 2^{-n/8}=O(1)\). Otherwise more than \(n/8\)
disjoint rectangles are hit. Let \(D_e\) be the event that a fixed
observed entry \(e\) belongs to some designated rectangle. The row
sets are disjoint and each block has width at most
\(w_\alpha=\lceil m/\rho\rceil\le2m/\rho\), so
\(\Prob_\sigma(D_e)\le 2/\rho\). Consequently
\[
 \E_\sigma[2^{-Z}\mathbf 1_{\{Z<n/8\}}]
 \le \frac8n\sum_{e\in\Omega}\E_\sigma[2^{-Z}\mathbf 1_{D_e}].
\]

For \(r<8\), bounding each expectation by \(2/\rho\) suffices.
For \(r\ge8\), condition on the original label mapped to the column
of \(e\). This decides \(D_e\). The other labels are still uniformly
permuted. Among the \(H=\lfloor r/4\rfloor\) blocks selected as in
Lemma~\ref{lem:perm}, discard the block containing that original
label if present. At least \(H-1\ge r/16\) remain. Throughout their
exposure at least \(m/2\) labels are available at each choice, since
\(Hw_\alpha\le m/2\). Each conditional miss probability is at least
\[
 (1-16a/N)^{w_\alpha}\ge e^{-64a/R_\alpha}
 \ge (10r)^{-1/16}.
\]
As in \eqref{eq:survival} the conditional mean of \(2^{-Z}\) is
at most \(\exp(-r(10r)^{-1/16}/32)=O(1/\log(10r))\).
Substitution gives the claimed bound. Averaging over the mask now
gives \(q S_\alpha\lesssim\E|\Omega|\).

\paragraph{Deterministic masks.}
Suppose \(\alpha>1\) and \(r\ge2\). If the mask has fewer than
\(n(m-\lceil m/(\alpha r)\rceil+1)\) entries, some row \(i\) avoids
a set of \(\lceil m/(\alpha r)\rceil\) columns. The asserted lower bound exceeds
\(N/2\) since \(\alpha r>2\). Take the padded right frame \(V\) from the proof of
Theorem~\ref{thm:over} and permute its coordinates so its first
localized column is supported there. Choose a flat frame \(U\)
and rotate its basis so that its \(i\)-th row points along the first
coordinate. Thus every observed entry of that row of \(UV^\top\)
is zero. Multiply the row by any positive factor sufficiently close
to one. The rank and the row space are unchanged. The column-space
projection varies continuously, by the formula
\(A(A^\top A)^{-1}A^\top\) for the perturbed left factor \(A\).
The left score bounds were strict and the right scores are
unchanged. Infinitely many different targets remain admissible with identical observations. No decoder can give
positive uniform success on them. Full observation proves the upper
bound.

At rank one put \(b_j=\lceil j/\alpha\rceil\) for \(j=n,m\).
Each row must be observed in at least \(m-b_m+1\) columns. Otherwise
put the right unit vector uniformly on \(b_m\) columns missed by
that row, and take a flat left vector. Varying the indicated row
factor as above preserves the column scores and respects the strict
row bounds. This proves the lower bound.

Conversely, observe \(n-b_n+1\) whole rows and \(m-b_m+1\) whole
columns with the largest supplied bounds on the corresponding sides.
To handle general overestimates, note that the sum of the \(b_j-1\)
smallest bounds is at most \(\alpha(b_j-1)/j<1\). Thus the chosen
rows and columns each include a positive score. Their intersection
contains a nonzero entry and the observed cross recovers the matrix.
The cost is at most \(m(n-b_n+1)+n(m-b_m+1)\le3n(m-b_m+1)\),
since \(m\le n\) and \(m-b_m+1\ge\max\{1,m(1-1/\alpha)\}\).
\end{proof}

\subsection{The rank-two transition on square matrices}

Take \(r=2\), \(m=n\) and exact scores. At \(q=9/10\) the three
entry models cost order \(n\log n\), either budget for arbitrary
random masks costs order \(n\), and deterministic masks cost order
\(n^2\). Lowering success to \(1/n\) leaves entry sampling and
fixed-size random masks at their former orders. The expected
random-mask cost falls to order one and the deterministic cost to
order \(n^2/\log n\).

At \(q=e^{-n}\) even deterministic masks attain order \(n\),
as do all three entry models and fixed-size random masks.
At \(q=e^{-n^{5/3}}\), Corollary~\ref{cor:window} still gives
the same order \(n e^{-n^{5/3}/(2n-2)}\) for pointwise and Borel
independent inclusion. At \(q=e^{-n^2}\) independent inclusion falls to
\(n e^{-\Theta(n)}\), or more precisely \(\Theta(n e^{-n^2/(2n-2)})\)
for Borel decoders. The i.i.d., successive, fixed-mask and deterministic costs stay of order \(n\).
An arbitrary mask charged in expectation costs order \(nq\)
throughout. Under either imperfect information model the
deterministic cost stays of order \(n^2\) for every
\(\alpha=\alpha_n>1\), even if the slack tends to zero.

\Needspace{12\baselineskip}
\subsection{Rank one with imperfect scores and an expected budget}\label{sec:imp-one}

An exact rank-one score pair identifies a row and a column with a
nonzero intersection. With imperfect information we may have to
search for that intersection. We can still choose all the positions
before observing a single value.

Write \(B_{\rm inc}\) for the minimax expected size of an arbitrary
randomized mask when the only guarantee is \(u_i\le\alpha/n\),
\(v_j\le\alpha/m\). Write \(B_{\rm over}\) for the analogous cost
when the sampler and decoder receive coordinatewise upper bounds
of total mass at most \(\alpha\) on each side. In this second
experiment the cost bound holds for every admissible pair of upper
vectors. As in Theorem~\ref{thm:over}, the constant upper vectors give
\(B_{\rm inc}\le B_{\rm over}\).

Put \(b=\lceil m/\alpha\rceil\), \(c=m-b+1\) and
\(\gamma=1-1/\alpha\). For \(0<\delta\le1/10\) put
\begin{equation}\label{eq:imp-width}
 W=
 \begin{cases}
  1, & \alpha=1,\\[2pt]
  1+\min\!\left\{m\gamma,\dfrac{\log(2/\delta)}{-\log\gamma}\right\},
       & \alpha>1 .
 \end{cases}
\end{equation}

\begin{theorem}[Rank-one expected budgets]\label{thm:imp-one}
Let \(n\ge m\ge1\), \(\alpha\ge1\), \(q=1-\delta\) and
\(\beta=\min\{\alpha,m\}\). For either \(B=B_{\rm inc}\) or
\(B=B_{\rm over}\),
\[
 \begin{aligned}
 qn\beta/2 &\le B\le 256qn\beta &&(0\le q\le 9/10),\\
 nW/18 &\le B\le 4nW &&(0<\delta\le1/10),\\
 nc &\le B\le 8nc &&(\delta=0).
 \end{aligned}
\]
For \(0<q<1\) both costs equal \(q(n+m-1)\) if \(\alpha=1\)
and \(qnm\) if \(\alpha\ge m\).
\end{theorem}

\begin{proof}
\emph{Upper bounds.}
Independently sample \(k\) whole rows and \(k\) whole columns with
replacement. Use the supplied weights normalized separately on each
side, or uniform weights in the incoherence experiment. Before normalization the upper weights on each active set sum
to at least one. Each draw thus hits its active set with probability
at least \(1/\alpha\).
Failure to find a nonzero pivot has probability at most
\(2\gamma^k\). Once one is found, the observations give the full
cross through it, and \eqref{eq:cur} recovers the matrix.

The cost is at most \(\min\{nm,2nk\}\). For \(0\le q\le9/10\) take
\(k=\lceil\alpha\log 20\rceil\), which gives failure at most
\(2e^{-k/\alpha}\le1/10\). Run this experiment with probability
\(q/(9/10)\) and observe nothing otherwise. This proves the first
upper bound with room to spare.

For high confidence and \(\alpha>1\), take
\(k=\lceil\log(2/\delta)/(-\log\gamma)\rceil\).
Alternatively, the deterministic construction in
Theorem~\ref{thm:delta-imperfect} succeeds with certainty at cost
at most \(3nc\). Since \(c=1+\lfloor m\gamma\rfloor\),
the cheaper plan gives the second upper bound as well as the
zero-error guarantee. For \(\alpha=1\) one pivot cross suffices.

\paragraph{Hidden supports and all-zero data.}
Work in the incoherence experiment. Fix any \(b\)-element set
\(T\subseteq[m]\). Give the \(n\) rows independent fair signs
\(\epsilon_i\) and take
\[
 X_{ij}=\frac{\sigma}{\sqrt{nb}}\,\epsilon_i\,\mathbf1_{\{j\in T\}},
 \qquad \sigma>0 .
\]
The scores are \(1/n\) and \(\mathbf1_{\{j\in T\}}/b\), so all these
matrices qualify. For a realized record let \(S_i\) be the columns
observed in row \(i\), put \(k_i=|S_i|\), and let \(H\) count the rows
with \(S_i\cap T\ne\varnothing\). Conditional on the record, the
\(n-H\) unrevealed signs limit mean success to \(2^{H-n}\).
When \(H=0\) the data consist entirely of zeros, even if the mask
is nonempty. Choose \(\sigma\) so that no target in this finite family
is an atom of any zero-data output law. This is possible as in
\eqref{eq:payoff}. Success on such records is then zero.

For \(H\ge1\) we have \(2^{n-H}\ge 1+n-H\ge n/H\).
Thus \(qn\le\E_\Omega H\) for every \(T\).
Now make \(T\) uniform over all \(b\)-subsets. The law of \(\Omega\)
is unchanged. Each observed entry is in the support with probability
\(b/m\), so the union bound gives
\begin{equation}\label{eq:imp-cost}
 qn\le \E H\le (b/m)\E|\Omega|,
 \qquad \E|\Omega|\ge qnm/b\ge qn\min\{\alpha,m\}/2 .
\end{equation}
For \(\alpha\ge m\) we have \(b=1\). Observing the whole matrix
with probability \(q\) attains equality. At \(\alpha=1\) the supplied
bounds must equal the true scores. The flat family of
Theorem~\ref{thm:delta-one} belongs to the incoherence class, so the
lower bound \(q(n+m-1)\) there and the exact-score upper bound apply.

\paragraph{The high-confidence converse.}
For a fixed row with \(k\) observed columns the probability of missing
the uniform support is hypergeometric. Consequently
\begin{equation}\label{eq:imp-hyper}
 p_k=\frac{\binom{m-k}{b}}{\binom{m}{b}},\qquad
 \E_\Omega\sum_{i=1}^n p_{k_i}\le\delta n .
\end{equation}
At zero error \(k_i\ge c\) in every row of each mask of positive
probability, so the cost is at least \(nc\).

Suppose \(0<\delta\le1/10\) and \(1<\alpha\le m\).
We claim \(p_k\le2\delta\) implies \(W\le9k\). Necessarily
\(k\ge1\). If \(8k>m\gamma\) the cap proves the claim. Otherwise
\(m\gamma\ge8\) and each factor in
\[
 p_k=\prod_{j=0}^{k-1}\frac{m-j-b}{m-j}
\]
is at least \(\gamma^4\). Indeed \(m-j-b\ge 3m\gamma/4\)
since \(b\le m/\alpha+1\). For \(\gamma\le3/4\) this gives
a factor at least \(3\gamma/4\ge\gamma^4\). For \(\gamma\ge3/4\)
we have \(b\le2m/\alpha\) and \(m-j\ge7m/8\), so
\[
 \frac{b}{m-j}\le\frac{16}7(1-\gamma)
 \le (1+\gamma+\gamma^2+\gamma^3)(1-\gamma)=1-\gamma^4.
\]
Thus \(\gamma^{8k}\le p_k^2\le(2\delta)^2\le\delta/2\), giving
\(\log(2/\delta)/(-\log\gamma)\le8k\) as required.

By \eqref{eq:imp-hyper}, a uniform row of a random mask has
\(p_{k_i}\le2\delta\) with probability at least \(1/2\).
Hence \(\E|\Omega|\ge nW/18\). The exact costs imply the same
bound at \(\alpha=1\), where \(W=1\), and at \(\alpha\ge m\),
where \(W\le 1+m\le2m\).
\end{proof}

\paragraph{How the two upper bounds compare.}
The cap in \eqref{eq:imp-width} applies for \(\alpha>1\)
when \(\delta\le 2\gamma^{m\gamma}\). For \(\alpha\ge2\) we have
\(1/\alpha\le-\log\gamma\le2/\alpha\), giving high-confidence cost
\(\Theta(n\min\{m,\alpha\log(1/\delta)\})\).
That simplification loses uniformity near one. For example, with
\(\alpha=1+m^{-1/2}\) and \(\delta=m^{-2}\), the expected cost is
of order \(n\), while a deterministic mask costs order \(n\sqrt m\).
Here a draw misses the active set with probability at most
\(1/(\sqrt m+1)\), so a constant number of draws on each side suffices.
\Needspace{12\baselineskip}
\subsection{Rank one with imperfect scores and a fixed budget}\label{sec:fix-one}

With an expected budget, the sampler can observe the whole matrix
on a small fraction of trials and skip the rest. What can it do if every trial must use the
same number of entries? Let \(K_{\rm inc}\) and \(K_{\rm over}\) be
the least such counts in the two experiments of
Section~\ref{sec:imp-one}. The mask law may depend on the supplied
bounds, but the count is common to all profiles. We count distinct
entries and allow a randomized decoder to see the full sampling record.

For \(d\in\{n,m\}\) put \(\beta_d=\min\{\alpha,d\}\). Define
\begin{equation}\label{eq:fix-rate}
 A=m\beta_n,\qquad B=n\beta_m,\qquad
 K=\max\{n,\,qB,\,\sqrt{qAB}\}.
\end{equation}
Here \(A\le B\). A whole row costs \(m\) entries and a whole column
costs \(n\). The factors \(\beta_n,\beta_m\) account for how many
draws it can take to find an active row and an active column.

\begin{theorem}[Fixed-size rank-one masks]\label{thm:fix-one}
Let \(n\ge m\ge1\), \(\alpha\ge1\), \(0\le q=1-\delta\le1\)
and \(h=n+m-1\). We have \(K_{\rm inc}\le K_{\rm over}\).
Both counts are zero at \(q=0\).
For \(q>0\) and \(\alpha=1\) both equal
\(F=\max\{1,\lceil h+\log_2q\rceil\}\).
For \(\alpha>1\) and \(q>0\), each count
\(k\in\{K_{\rm inc},K_{\rm over}\}\) satisfies \(k\ge h\) and
\[
 \begin{aligned}
 \max\{h,K/4\}&\le k\le18K &&(0<q\le9/10),\\
 nW/18&\le k\le4nW &&(0<\delta\le1/10),\\
 nc&\le k\le8nc &&(\delta=0).
 \end{aligned}
\]
Here \(W\) is given by \eqref{eq:imp-width} and \(c=m-\lceil m/\alpha\rceil+1\).
In particular \(K_{\rm inc}=K_{\rm over}=h\) if \(\alpha>1\)
and \(0<q\le(\beta_n\beta_m)^{-1}\).
\end{theorem}

\paragraph{When the three terms matter.}
Suppose \(\alpha>1\) and \(0<q\le9/10\). If \(A\ge n\), the
dimension term dominates up to \(q=n^2/(AB)\), the square root
from there to \(q=A/B\), and the linear term above \(A/B\).
If \(A<n\), the square root never dominates and \(K=\max\{n,qB\}\).
On a square the formula reduces to \(n\max\{1,\beta_n\sqrt q\}\).

\begin{proof}
The constant upper vectors again give \(K_{\rm inc}\le K_{\rm over}\).
At \(q=0\) we may take the empty mask. At \(\alpha=1\) the supplied
upper bounds are exact and the incoherence class has flat scores.
The flat-sign lower bound and list decoder on a cross in
Theorem~\ref{thm:delta-one} give \(F\), also at \(q=1\).

\paragraph{A cross with unequal draw counts.}
Call a row or column active if its score is positive. On a side of
length \(d\), sample in proportion to the supplied bounds if
\(\alpha\le d\) and uniformly otherwise. In the incoherence experiment
always sample uniformly. Each draw is active with probability at least
\(1/\beta_d\). Indeed the active coordinates carry at least one unit
of upper mass. Under incoherence there are at least \(d/\alpha\)
active coordinates, and in all cases there is at least one.

Independently draw \(k_r\ge1\) rows and \(k_c\ge1\) columns with
replacement. Pad their union to \(\min\{nm,k_rm+k_cn-1\}\) entries
before observing any values. The two sets of lines share at least one entry.
Finding an active line on each side gives a nonzero pivot, so success
is at least
\begin{equation}\label{eq:fix-hit}
 \big[1-(1-1/\beta_n)^{k_r}\big]\big[1-(1-1/\beta_m)^{k_c}\big].
\end{equation}
One draw on each side gives the stated \(h\)-entry upper bound.

For \(0<q\le9/10\) take \(k_r=\lceil8K/m\rceil\) and
\(k_c=\lceil8K/n\rceil\). The cost is at most \(16K+m+n\le18K\).
By concavity on \([0,1]\) and monotonicity beyond one,
\[
 1-e^{-4x}\ge (1-e^{-4})\min\{1,x\}
 \ge \tfrac{19}{20}\min\{1,x\}\qquad(x\ge0).
\]
The first factor of \eqref{eq:fix-hit} is at least
\(1-e^{-8K/A}\), and the second at least \(1-e^{-8K/B}\).
Thus their product is at least
\[
 (19/20)^2 \min\{1,2K/A\}\min\{1,2K/B\}
 \ \ge\ (19/20)^2\min\{1,2q\}\ \ge\ q .
\]
The middle inequality uses \(A\le B\), \(K\ge qB\)
and \(K^2\ge qAB\).

At high confidence the random and deterministic crosses from
Theorem~\ref{thm:imp-one} each have a uniform size bound on every
trial. Pad the cheaper design to that bound, rounded down and capped
at \(nm\). This also works at zero error with the deterministic
cross. Every fixed-size rule pays the same amount in expectation,
so the lower bounds \(nW/18\), \(nc\) and \(qB/2\) in the respective
regimes follow directly from that theorem.

\paragraph{The dimension bound.}
It remains to prove the two new lower bounds. Work in the incoherence
experiment with \(\alpha>1\), \(q>0\) and fixed size \(k\).
Choose \(\varepsilon>0\) with \(e^{2\varepsilon}\le\alpha\).
For each integer \(p\ge1\), use the matrices
\[
 X_{ij}=\exp\!\big(\varepsilon(x_i+y_j)/p\big),
 \qquad x_1=0,\quad x_i,y_j\in\{0,\ldots,p-1\}.
\]
Each factor lies in \([1,e^\varepsilon]\), so normalizing the factors
gives admissible scores. The first row determines all \(y_j\), and
then one column determines every \(x_i\). Hence there are \(p^h\)
different targets. Conditional on any record, each observation takes
at most \(2p\) values. For any given data vector the decoder assigns
total success probability at most one to the corresponding targets.
Averaging first over the grid and then over the record gives
\(qp^h\le(2p)^k\). Letting \(p\) grow forces \(k\ge h\). This also
proves exact optimality of one cross in the stated range.

\paragraph{Simultaneous coverage.}
Suppose \(m\ge2\). Choose support sizes
\[
 a=\max\{2,\lfloor n/\alpha\rfloor+1\},\qquad
 b'=\max\{2,\lfloor m/\alpha\rfloor+1\}.
\]
Thus \(2\le a\le n\), \(2\le b'\le m\), with
\(n<\alpha a\) and \(m<\alpha b'\). Strict slack lets us perturb the factors even when \(n/\alpha\) or \(m/\alpha\)
is an integer. Fix sets \(S,T\) of these sizes. Call a mask
\emph{covering} if its entries in \(S\times T\) meet every row of
\(S\) and every column of \(T\).

Choose independent uniform levels in the same exponential grid on \(S\times T\), now allowing every
active factor to vary, and set all other entries to zero. Take
\[
  1<e^{2\varepsilon}\le
  \min\{\alpha a/n,\alpha b'/m\}.
\]
The largest scores are at most \(e^{2\varepsilon}/a\) and
\(e^{2\varepsilon}/b'\), respectively. If a record misses one active
vertex, fix all levels except its own. Its \(p\) choices give
distinct targets with identical data. The mean success conditional
on the record is therefore at most \(1/p\), even though the full
grid can represent a matrix more than once. The law of the record
is common to all these targets. It follows that
\(q\le\Prob(\text{covering})+1/p\), and hence
\(\Prob(\text{covering})\ge q\) for each \(S,T\).

\paragraph{Counting disjoint pairs.}
For a covering mask choose an observed neighbor \(f(i)\in T\) of
each \(i\in S\), and an observed neighbor \(g(j)\in S\) of each
\(j\in T\). Make the choices agree on one edge. Among the \(ab'\)
ordered pairs of edges
\[
 \big((i,f(i)),(g(j),j)\big),\qquad (i,j)\in S\times T,
\]
exactly \(b'\) share a row and \(a\) share a column. At least one
pair shares both. The pairs are distinct because their first row
and last column recover \(i,j\). Thus a covering mask contains at
least \((a-1)(b'-1)\) ordered pairs sharing neither coordinate.

Choose \(S,T\) independently and uniformly, independently of the
mask. For each realized mask there are at most \(k^2\) candidate
pairs. For one with distinct endpoints, both rows must fall in
\(S\) and both columns in \(T\). Comparing the two counts gives
\begin{equation}\label{eq:fix-pairs}
 q(a-1)(b'-1)\le
 k^2\frac{a(a-1)}{n(n-1)}\frac{b'(b'-1)}{m(m-1)}.
\end{equation}
Cancel the positive factors on the left. We have \(a\beta_n\le2n\)
since \(n/\beta_n\ge\max\{1,n/\alpha\}\), and similarly
\(b'\beta_m\le2m\). Thus
\[
 qAB\le k^2\frac{a\beta_n}{n-1}\frac{b'\beta_m}{m-1}\le16k^2.
\] For \(m=1\), \(A\le B=n\) and the dimension bound
suffices. This proves the final term of \eqref{eq:fix-rate}.
\end{proof}

\begin{corollary}[Three budgets at success \(1/n\)]\label{cor:fix-gap}
On an \(n\times n\) rank-one problem with \(n\ge2\), \(\alpha=n\)
and \(q=1/n\), either information model gives
\[
 B_{\rm joint}=n,\qquad
 \tfrac14 n^{3/2}\le K_{\rm fixed}\le18n^{3/2},\qquad
 K_{\rm det}=n^2 .
\]
\end{corollary}
\begin{proof}
Theorem~\ref{thm:imp-one} gives the first equality. Here \(A=B=n^2\)
and \(K=n^{3/2}\), so Theorem~\ref{thm:fix-one} gives the fixed-size
bounds. In the incoherence experiment any entry missed by a
deterministic mask could be the sole nonzero value.
Varying its magnitude gives arbitrarily many targets with the same
observations. Full observation attains the bound.
\end{proof}

\begin{figure}[!ht]
\centering
\begin{tikzpicture}[x=3.1cm,y=1.12cm,font=\small]
  \foreach \v in {-1,0,1,2}{
    \draw[black!14] (0,\v)--(3,\v);
    \node[left] at (0,\v) {\(\v\)};
  }
  \draw[black!60] (0,2.2)--(0,-1.15)--(3.06,-1.15);
  \foreach \x in {0,1,2,3}{
    \draw[black!60] (\x,-1.15)--(\x,-1.22);
    \node[below] at (\x,-1.22) {\(\x\)};
  }
  \node[below] at (1.5,-1.59) {Success exponent \(\theta\), where \(q=n^{-\theta}\)};
  \node[rotate=90] at (-.42,.5) {Budget exponent};
  \draw[black!45,densely dotted] (1,-1.12)--(1,2.12);
  \draw[ink,thick,dashed] (0,2)--(3,2)
    node[right] {Deterministic};
  \draw[teal,very thick] (0,2)--(2,1)--(3,1)
    node[right] {Fixed size};
  \draw[ochre,thick,dash pattern=on 5pt off 1.5pt on 1pt off 1.5pt] (0,2)--(3,-1)
    node[right] {Expected size};
  \foreach \v/\col in {2/ink,1.5/teal,1/ochre}{
    \fill[\col] (1,\v) circle (1.9pt);
  }
\end{tikzpicture}
\caption{Rank one on a square with \(\alpha=n\). The vertical axis gives
the power of \(n\) in each minimax cost as \(n\to\infty\) at fixed
\(\theta\). The exponents are \(2\), \(\max\{1,2-\theta/2\}\)
and \(2-\theta\). The dots mark Corollary~\ref{cor:fix-gap}.
At \(q=n^{-2}\) one cross is optimal, while the expected
budget is just one entry.}\label{fig:fixed}
\end{figure}
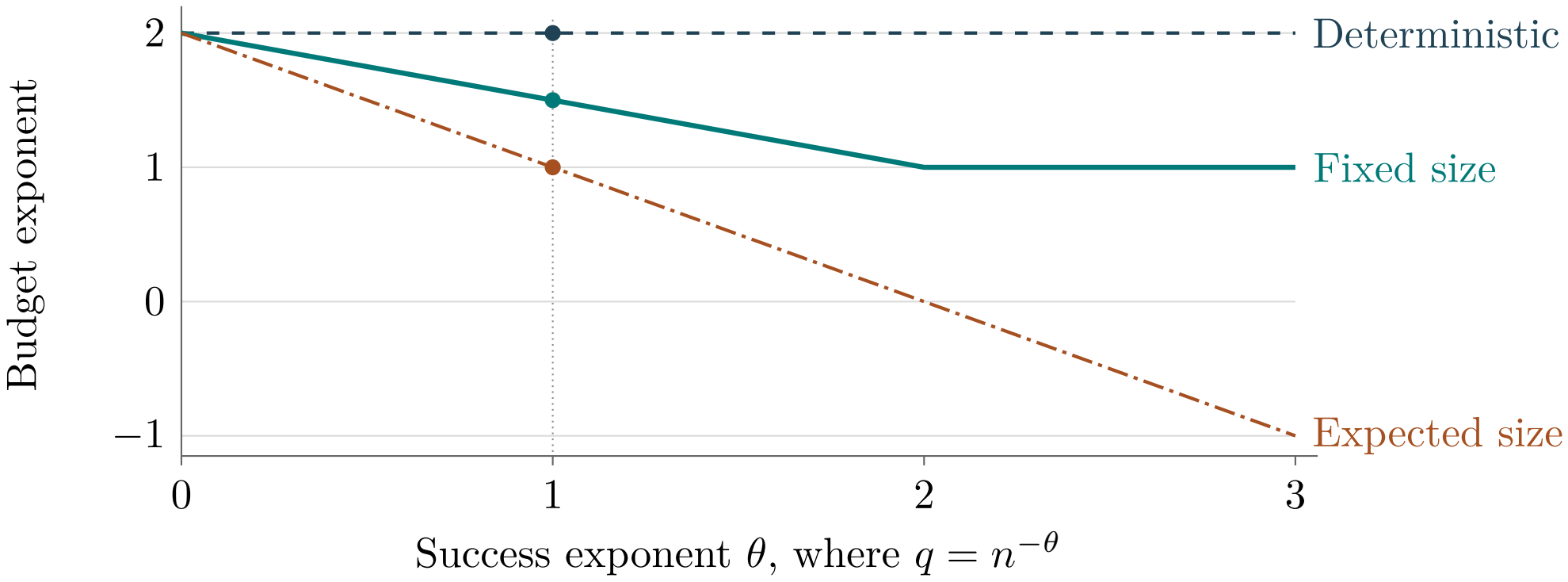

\section{Fixed-size masks under imperfect information}\label{sec:fixed}

Take \(n\ge m\ge r\ge2\), \(\alpha>1\), \(0<q<1\). The sampler
knows either the two score bounds \(\alpha r/n,\alpha r/m\), or
coordinatewise overestimates whose total on each side is at most
\(\alpha r\). Success is required for every compatible target.
Let \(K_{\rm fix}\) be the least common number of distinct positions
in a randomized mask. Put
\[
 \beta_s=\min\{\alpha r,s\},\quad A=m\beta_n,\quad B=n\beta_m,
 \quad R=nr,\quad N=nm,\quad \lambda=-\log q,\quad t=q^{1/r}.
\]
Then \(R\le B\le N\) and \(A\le B\).

\begin{theorem}\label{thm:fixed}
In either model, for pointwise or Borel decoding,
\[
 K_{\rm fix}\asymp
 \begin{cases}
 \min\{N,B(1+\log(r/\lambda))\},&0<\lambda\le r,\\[2pt]
 \max\{R,tB,\sqrt{tAB}\},&\lambda\ge r .
 \end{cases}
\]
The constants are uniform in the rank and in the slack \(\alpha-1>0\).
For \(q=0\) the cost is zero, and for \(q=1\) it is of order \(N\).
\end{theorem}

On an unrestricted square the second rate is
\(\max\{nr,n^2 q^{1/(2r)}\}\).
For \(\alpha=1\) the strict-slack argument below does not apply.
In the overestimate model both vectors must then be exact. In the
incoherence model they must be flat.

\subsection{Spanning by a cross}

For upper bounds, the incoherence case can use constant overestimates.
On the side of length \(s\) normalize the supplied weights by their
total if \(\alpha r\le s\), and use the uniform law otherwise.
If \(p\) is the chosen law, then \(\beta_s p_i\) dominates the true
score at each coordinate. For any current span of frame rows of codimension
\(j\), the next draw increases its dimension with probability
at least \(j/\beta_s\). Indeed the sum of squared lengths of the
projections of the rows onto the orthogonal complement is \(j\),
and each squared length is bounded by its true score.

With \(k\ge r\) draws the span is full with probability at least
\[
 \left(1-e^{-(k-r)/\beta_s}\right)^r .
\]
To verify this bound, for \(j\) missing dimensions and \(l\) draws
left use \(F(l,j)=\prod_{i=0}^{j-1}(1-e^{-(l-i)_+/\beta_s})\).
It decreases in \(j\), has the correct initial values and satisfies
\[
 F(l+1,j)-F(l,j)=(1-e^{-j/\beta_s})(F(l,j-1)-F(l,j))
\]
for \(j\ge1\), by cancelling common factors. Since
\(1-e^{-j/\beta_s}\le j/\beta_s\), induction on the remaining
time proves the estimate.

Draw whole rows and columns independently on the two sides.
If both spans are full, the intersection contains an invertible
\(r\times r\) minor on \(I,J\), and
\(X=X_{:,J}(X_{I,J})^{-1}X_{I,:}\). Choose the first such minor
in a fixed order. This is Borel. Repeated indices only decrease
the cost, and we pad the mask to a common size before seeing values.

If \(\lambda\le r\), take \(\ceil{r+\beta_s\log(4r/\lambda)}\)
draws on each side. The success is at least
\((1-\lambda/(4r))^{2r}\ge e^{-\lambda}\), and the cost is
\(O(B(1+\log(r/\lambda)))\). Full observation supplies the cap.

If \(\lambda\ge r\), put \(K=\max\{R,tB,\sqrt{tAB}\}\).
Draw \(\ceil{r+8K/m}\) rows and \(\ceil{r+8K/n}\) columns,
costing at most \(20K\) before capping. With \(x=K/A,\ y=K/B\)
we have \(x\ge y\ge t,\ xy\ge t\), and \(t\le1/e\).
The success is at least
\[
 \big[(1-e^{-8x})(1-e^{-8y})\big]^r
 \ \ge\ \big[(1-e^{-4})^2\min(1,2x)\min(1,2y)\big]^r
 \ \ge\ t^r=q.
\]
The middle product of minima is at least \(2t\), whether neither,
one or both factors are capped.

\subsection{Grid and block lower bounds}

All lower bounds use the incoherent class, supplying constant
overestimates in the second experiment. The record law is common to
the entire class. In particular the targets can be varied after
fixing this law.

\paragraph{A floor for every positive success.}
A grid of perturbations with one invisible direction per short
mask gives \(q\le\Prob\{|\Omega|\ge R\}\). We prove this together
with the stronger simultaneous coverage requirement in
Section~\ref{sec:impentry}, see \eqref{eq:impentry-floor}.
Thus a fixed count must satisfy \(k\ge R\) even for pointwise decoding.

\paragraph{Two incidence counts.}
It remains to show \(k\gtrsim tB\) and \(k\gtrsim\sqrt{tAB}\).
For \(B\le2R\) both follow from the floor. Otherwise
\(\alpha>2,\ m>2r\), and we may choose disjoint row sets \(S_j\)
of size \(a\) and disjoint column sets \(T_j\) of size \(b\), for
\(1\le j\le r\), where
\[
 a=\max\{2,\lfloor n/(\alpha r)\rfloor+1\},
 \qquad b=\max\{2,\lfloor m/(\alpha r)\rfloor+1\}.
\]
Indeed \(a\le 2n/\beta_n\le n/r\) and \(b\le2m/\beta_m\le m/r\).
Place a rank-one block on each \(S_j\times T_j\), zero elsewhere.
Take all active factors initially one. Their normalized squared
coordinates are \(1/a,1/b\), strictly within the respective bounds.
All active factors can thus vary independently in a small positive
interval. Using independent \(p\)-level grids as above shows that the
mask must meet every active row and column \emph{within its own block}
with probability at least \(q\). A single uncovered active factor
makes its grid level invisible.

Permute the row and column labels independently and uniformly.
Condition first on any mask of size \(k\). On the coverage event,
choosing one observed edge in each block gives at least \(a^r\)
ordered tuples. A specified tuple with distinct row and column
endpoints lands in the prescribed blocks with probability
\((ab)^r/((n)_r(m)_r)\), where \((s)_j=s(s-1)\cdots(s-j+1)\).
Other tuples cannot qualify. Comparing expected counts and using
\((s)_j\ge(s/e)^j\) gives
\[
 q a^r\le k^r\frac{(ab)^r}{(n)_r(m)_r},
 \qquad t\le \frac{e^2 k b}{nm}\le\frac{2e^2k}{B}.
\]
Here and below we average the conditional count over the mask.
The falling factorial inequality follows from the geometric mean
of the largest \(j\) terms in \(s!\).

For the second count choose one incident edge for each active
row and one for each active column in a covered block, making
at least one choice mutual. For the pair indexed by row \(i\)
and column \(l\), the edges are disjoint unless the row chooses
column \(l\) or the column chooses row \(i\). There are at least
\(ab-a-b+1=(a-1)(b-1)\) distinct ordered disjoint pairs.
Using one pair per block now gives
\[
 q((a-1)(b-1))^r\le k^{2r}
      \frac{((a)_2(b)_2)^r}{(n)_{2r}(m)_{2r}},\qquad
 t\le \frac{e^4 k^2 ab}{n^2m^2}\le\frac{4e^4 k^2}{AB}.
\]
This proves the second line and also \(k\gtrsim B\) when
\(\lambda\le r\).

\paragraph{The logarithm.}
Use a right orthonormal frame having
\(\ceil{r/2}\) localized columns supported in disjoint blocks
of width at most \(w=\ceil{m/\beta_m}\), as constructed at the
start of Section~\ref{sec:impentry}. Varying the corresponding
left coefficients independently forces simultaneous hits in
every row of every such block, with probability at least \(q\),
by \eqref{eq:impentry-cover} below.

Fix a mask of size \(k\le N/4\). In one row it sees at most
\(k/n\) positions. Permute the right labels uniformly and expose
\(h=\max\{1,\lfloor r/4\rfloor\}\) of the disjoint blocks in order.
At least \(m/2\) labels are available at each choice, since
\(hw\le m/2\) for \(r\ge4\) and \(w\le\ceil{m/2}\) otherwise.
Whatever the earlier exposures, the conditional probability that
the current block misses this row's observations is at least
\[
 (1-2k/N)^w\ge e^{-8k/B}.
\]
The selected row may depend on the mask, since coverage is required
in \emph{every} row. Thus averaging gives
\(q\le \exp(-h e^{-8k/B})\), whence
\(\log(r/\lambda)\le\log 8+8k/B\). Combine with \(k\gtrsim B\)
or the case \(k>N/4\) to obtain the first line. The same argument
rules out \(k\le N/4\) at certainty. This proves Theorem~\ref{thm:fixed}.

\section{Entry sampling with imperfect information}\label{sec:impentry}

Assume \(n\ge m\ge r\ge2\) and \(\alpha>1\). Both the incoherence
bound and the coordinatewise overestimates are as in Section~\ref{sec:envelopes}. Recall that
\[
 R=nr,\qquad N=nm,\qquad \beta_s=\min\{\alpha r,s\},
 \qquad B=n\beta_m,\qquad R\le B\le N.
\]
Write \(K_{\rm iid}\) for the number of independent draws from one
law, \(K_{\rm succ}\) for the number of successive draws with fixed
weights and \(K_{\rm Bern}\) for the expected number of independent
inclusions. All three are minimax costs at success \(q\). The law or
weights can depend on the supplied bounds. We use \(K_{\rm Bor}\)
for independent inclusion when the decoder must also be a Borel
kernel in the revealed values, separately for every profile and
finite record.

\begin{theorem}\label{thm:impentry}
In either information model, take \(0<q<1\) and \(\lambda=-\log q\).
For \(0<\lambda\le R\), put \(P=B(1+\log(R/\lambda))\). Then
\[
 K_{\rm iid}\asymp P,\qquad
 K_{\rm succ}\asymp K_{\rm Bern}\asymp K_{\rm Bor}
       \asymp\min\{N,P\}.
\]
For \(\lambda\ge R\), put \(V=Bq^{1/R}\) and \(d_0=r(n+m-r)\). Then
\begin{align}
 K_{\rm iid}\asymp K_{\rm succ}&\asymp \max\{R,V\},
       \label{eq:impentry-draws}\\
 V\ \lesssim\ K_{\rm Bern}\ \le\ K_{\rm Bor}
       &\ \lesssim\ \max\{V,\ R(V/R)^{R/d_0}\},
       \label{eq:impentry-inclusion}\\
 Rq^{1/d_0}&\ \lesssim\ K_{\rm Bor}.
       \label{eq:impentry-dimension}
\end{align}
All comparison constants are absolute. The draw bounds hold also
with Borel decoding. The first positive uniform Borel success
for i.i.d.\ draws, successive draws and arbitrary fixed-size masks
occurs at the exact count \(d_0\).
\end{theorem}

In particular, both inclusion costs have order \(V\) whenever
\(\lambda\ge R\) and \(V\ge R\). Throughout \(\lambda\ge R\),
\[
 \log(1+B/K_{\rm Bern})\asymp\log(1+B/K_{\rm Bor})
       \asymp \lambda/R .
\]
Indeed \(R\le d_0\le2R\), so the upper bound in
\eqref{eq:impentry-inclusion} is at most a constant times
\(B e^{-\lambda/(2R)}\), and \(V=B e^{-\lambda/R}\).
More precisely, \(V\le B q^{1/d_0}\) and
\[
 R(V/R)^{R/d_0}
  = R(B/R)^{R/d_0}q^{1/d_0}\le B q^{1/d_0}.
\]
Thus \(Rq^{1/d_0}\lesssim K_{\rm Bor}\lesssim Bq^{1/d_0}\).
For bounded \(B/R\) this identifies the Borel rate up to constants
depending only on that bound. For unbounded \(B/R\)
and \(V<R\) the estimates can leave a multiplicative gap.

The proof uses the slack \(\alpha>1\) in the converse. Each row can
carry independent real coefficients, one for each localized direction
on the column side. For the upper bounds, a large-dimensional family
of possible completions necessarily varies in many positions. This
last fact controls the probability of reducing its dimension even
when all the supplied bounds are uninformative.

\subsection{A simultaneous coverage requirement}

We prove the lower bounds on the incoherent class. Supplying the
constant vectors \(\alpha r/n,\alpha r/m\) gives the same lower
bounds for overestimates. In particular the record law is common
to all targets used below, including all permutations of their
columns.

Fix an \(m\times r\) frame \(W\) with orthonormal columns and
squared row norms at most \(\alpha r/m\). With probability at
least \(q\), the mask \(\Omega\) must make the linear map
\[
 D\longmapsto (DW^\tr)|_\Omega,\qquad D\in\R^{n\times r},
\]
injective. To see this, choose a nonzero kernel vector \(D_M\)
for every mask \(M\) where injectivity fails. Starting with a
flat orthonormal frame \(U_0\), take
\[
 U=U_0+\epsilon\sum_M (x_M/p)D_M,\qquad X=UW^\tr,
\]
where the \(x_M\) are independent and uniform on
\(\{0,\ldots,p-1\}\). For sufficiently small \(\epsilon>0\),
\(U\) has full column rank and the diagonal of
\(U(U^\tr U)^{-1}U^\tr\) stays below \(\alpha r/n\), by continuity
and strict slack at \(U_0\). The right projection stays fixed.
For a record with mask \(M\) in the sum, fixing all other levels
and varying \(x_M\) gives \(p\) distinct targets with identical
observations, since \(D_M W^\tr\ne0\). The conditional average
success is at most \(1/p\). Averaging over records and letting
\(p\) grow proves the claim even for pointwise decoding. In
particular,
\begin{equation}\label{eq:impentry-floor}
 q\le\Prob\{|\Omega|\ge R\}.
\end{equation}

Put \(h=\ceil{r/2}\), \(H=nh\) and \(w=\ceil{m/\beta_m}\).
We can choose \(W\) with its first \(h\) columns supported on
disjoint sets \(T_1,\ldots,T_h\) of size at most \(w\). Use the
frame in the proof of Lemma~\ref{lem:family} on
\(d=\max\{r,\ceil{m/\alpha}\}\) coordinates and pad with zeros
as in Theorem~\ref{thm:over}. Here \(d\le rw\). When \(B>2R\)
we can instead take \(h=r\) and \(H=R\). Indeed \(rw\le
2rm/\beta_m\le m\), so normalized indicators of disjoint sets
of size \(w\) suffice.

For a column permutation \(\sigma\) call the \(H\) disjoint sets
\(C_{ij}=\{i\}\times\sigma(T_j)\) cells. If one is missed, the
corresponding matrix unit in \(\R^{n\times r}\) is in the kernel
for the permuted frame. Thus for every \(\sigma\),
\begin{equation}\label{eq:impentry-cover}
 \Prob\{\Omega\text{ meets every }C_{ij}\}\ge q .
\end{equation}
For any nonnegative array \(a\), write \(a(T)=\sum_{e\in T}a_e\).
Averaging over cyclic shifts of the columns gives one shift with
\[
 \frac1H\sum_{i,j}a(C_{ij})
 \le \frac{w}{N}\sum_e a_e\le\frac{2}{B}\sum_e a_e .
\]
Indeed each position lies in the shifted union for at most \(hw\)
of the \(m\) shifts.

\subsection{Independent draws}

Apply the shift estimate to the draw law. Write \(p_l\) for the
mass of cell \(l\), numbering the cells from 1 to \(H\). The
probability of hitting every cell in \(k\) draws is at most the
product of the individual hit probabilities. We prove this for
every subset \(J\) of cells by induction on \(k\). The assertion
holds at zero. Set \(u_l=1-(1-p_l)^k\). Conditioning on the first
of \(k+1\) draws removes at most one cell from \(J\). By induction
the probability is at most
\[
 \prod_{l\in J}u_l+
 \sum_{l\in J}p_l(1-u_l)\prod_{a\in J\setminus\{l\}}u_a
 \le \prod_{l\in J}\bigl(u_l+p_l(1-u_l)\bigr).
\]
This is the desired product at \(k+1\).

The arithmetic--geometric mean inequality and concavity of
\(1-(1-x)^k\) now give
\begin{equation}\label{eq:impentry-iid}
 q^{1/H}\le 1-(1-2/B)^k
 \le\min\{2k/B,\,1-e^{-4k/B}\},
\end{equation}
since \(B\ge4\). For \(\lambda\le R\) we have \(H\ge R/2\), so
\(2k/B\ge e^{-2}\) and
\(e^{-4k/B}\le1-e^{-\lambda/H}\le2\lambda/R\).
Together these give \(k\gtrsim P\). For \(\lambda\ge R\),
\eqref{eq:impentry-floor} gives \(k\ge R\). If \(B>2R\), take
\(H=R\) in \eqref{eq:impentry-iid} to get \(k\ge V/2\).
Otherwise \(V\le2R\).

\subsection{Independent inclusion and successive draws}

Let \(b\) be the mean number of independent inclusions or the
number \(k\) of successive draws. We first prove
\(Bq^{1/R}\le12b\) for every \(0<q<1\). This estimate must remain
valid even when \(q\) is smaller than the error of an additive
comparison between the two laws.

\paragraph{An exponential moment bound.}
For either law there is a nonnegative array \(a\) with
\(\sum_e a_e\le2b\) such that for every \(f_e\ge0\),
\[
 \E\exp\Bigl(\sum_{e\in\Omega} f_e\Bigr)
 \le \exp\Bigl(\sum_e a_e(e^{f_e}-1)\Bigr).
\]
For independent inclusion take the inclusion probabilities as
\(a_e\) and use \(1+x\le e^x\) in each factor.

For successive sampling let \(J\) consist of the \(k\) heaviest
positions, breaking ties arbitrarily. Normalize the weights
outside \(J\) to an array \(\nu\) supported there, taking
\(\nu=0\) if the remaining mass is zero. Use
\(a=\mathbf 1_J+k\nu\). Before any draw the remaining total
weight is at least the initial mass outside \(J\). Thus for each
\(e\notin J\) the conditional probability of drawing \(e\) is at
most \(\nu_e\), regardless of the earlier draws. Set \(g_e=f_e\)
outside \(J\) and \(g_e=0\) on \(J\). At the next position \(Y\),
\[
 \E[e^{g_Y}\mid\text{earlier draws}]
 \le 1+\sum_e\nu_e(e^{f_e}-1).
\]
Iterate this bound over the \(k\) draws. The positions in \(J\)
contribute at most \(\sum_{e\in J} f_e\le\sum_{e\in J}(e^{f_e}-1)\)
to the exponent, proving the claim.

Suppose \(\Prob\{|\Omega\cap T|\ge R\}\ge q\). Use
\(f=t\mathbf 1_T\) with \(t=1+\lambda/R\). Then
\[
 e^R=q e^{Rt}\le \E e^{t|\Omega\cap T|}
 \le\exp\bigl(a(T)e^t\bigr),
 \qquad Rq^{1/R}\le 3a(T).
\]
If \(B\le2R\), take all positions for \(T\) and apply
\eqref{eq:impentry-floor}. If \(B>2R\), choose \(H=R\) and take
the union of the cells in the shift estimate for \(a\).
By \eqref{eq:impentry-cover} the mask contains at least \(R\)
positions in this union with probability at least \(q\), and
\(a(T)\le4Rb/B\). In both cases \(Bq^{1/R}\le12b\).
For successive draws we also have \(k\ge R\) by
\eqref{eq:impentry-floor}. This proves the required pointwise
lower bounds for \(\lambda\ge R\).

\paragraph{The logarithmic factor.}
Let \(0<\lambda\le R\), so \(b\ge B/(12e)\). We may assume
\(512b\le N\), since otherwise the lower bound with cap \(N\)
already holds. There is an independent mask \(\Omega'\) of
mean size \(b'\le128b\) such that for every increasing event \(E\),
\[
 \Prob(\Omega\in E)\le\Prob(\Omega'\in E)+e^{-48R}.
\]
For independent inclusion use the original mask. For successive
draws use the entire support if it has at most \(128k\) positions.
Otherwise extend the successive sequence to \(16k\) draws and
apply Lemma~\ref{lem:successive} at that count, using \(k\ge R\).

Return to \(h=\ceil{r/2}\). Given \(\Omega'\) with \(s_i\)
observations in row \(i\), a uniform column permutation makes
cell \(C_{ij}\) miss this mask with probability at least
\((1-2s_i/m)_+^w\). Indeed at least \(m/2\) labels remain at
each exposure of the block, since \(w\le\ceil{m/2}\).
By convexity, averaging over the mask and all cells gives a
permutation for which the sum of the individual miss probabilities
is at least
\[
 H(1-2b'/N)^w\ge H e^{-8b'/B}.
\]
Here \(b'\le N/4\) and \(w\le2m/\beta_m\). For this permutation
the misses under \(\Omega'\) are independent. If \(Z\) is their
number and \(p_l\) their individual probabilities, then
\(\Prob(Z=0)\le\E 2^{-Z}=\prod_l(1-p_l/2)
\le\exp(-\sum_l p_l/2)\). By \eqref{eq:impentry-cover} and the
comparison,
\[
 q\le e^{-D}+e^{-48R},\qquad
 D=\frac R4 e^{-1024b/B}.
\]
Since \(1024b/B\le2N/B\le2R\), we have
\((R/4)e^{-2R}\le D\le R\). Hence
\(e^{-48R}\le e^{-D}D/2\), and the last display gives
\(q\le e^{-D/2}\). Thus
\(\log(R/\lambda)\le\log 8+1024b/B\).
Together with \(b\ge B/(12e)\) this yields
\(b\gtrsim\min\{N,P\}\) for both laws.

\subsection{A common draw law and a sparse column basis}

For upper bounds we work with the supplied overestimates, which
include the constant vectors for incoherence. Clip each coordinate
at one to get \(u^*,v^*\). Their sums are at most
\(\beta_n,\beta_m\), and they still dominate the true scores \(u,v\).
Use the single draw law
\begin{equation}\label{eq:impentry-law}
 \pi_{ij}=\frac{1}{2N}
       +\frac{u_i^*+v_j^*}{2(m\sum_i u_i^*+n\sum_j v_j^*)}.
\end{equation}
In particular \(u_i+v_j\le 4B\pi_{ij}\) because \(m\beta_n\le B\).

\begin{lemma}\label{lem:impentry-tree}
For each mask there is a list of at most \(e^{3R}\) matrices,
Borel enumerable in the observations. For each compatible target,
its inclusion is guaranteed when a nonincreasing integer process
starting at most at \(d_0\) reaches zero. At a current level \(d>0\),
conditional on the previous draws, a draw from
\eqref{eq:impentry-law} decreases the level with probability at least
\[
 \max\left\{\frac{d}{4B},\ \frac{(d-R)_+^2}{8R^2}\right\}.
\]
The process may depend on the target. The list does not use its
scores. We may ignore invalid slots or repetitions.
\end{lemma}

\begin{proof}
The key is to choose a basis that reveals when a large part of
the column space is supported on very few rows. We use this basis
to certify that one of a finite collection of polynomial systems
lists the target. The decoder forms the entire list.

\paragraph{Choosing the basis.}
Fix \(X\) of rank \(r\) and write \(X=CY\), with the columns of
\(C\) a basis of the column space chosen to minimize the total
number of nonzero coefficients. Normalize the first nonzero entry
of each column to one. Write \(S_j\) for the support of column \(j\)
and \(p_j\) for its first index. Replacing column \(j\) by a shorter
vector, meaning one with fewer nonzero entries, must destroy the
basis. In particular every column-space vector supported in \(S_j\)
and zero at \(p_j\) vanishes. Indeed, if a nonzero such vector
had a nonzero \(j\)-th basis coefficient we could substitute it.
Otherwise, subtracting a multiple of it from column \(j\) to cancel
one nonzero entry also contradicts minimality. Thus restriction to
\(S_j^c\cup\{p_j\}\) is injective on the column space, giving
\(|S_j|\le n-r+1\).

Consider perturbations \(D,E\) of \(C,Y\), with \(D_{:,j}\)
supported in \(S_j\setminus\{p_j\}\). The map
\[
 (D,E)\longmapsto DY+CE
\]
is injective. Indeed, if the image vanishes then a right inverse of
\(Y\) shows that all columns of \(D\) lie in the column space of \(C\).
They are zero by the restriction property, whence \(E=0\).
The image \(W\) lies in the rank-\(r\) tangent space and
\[
 \dim W\le r(n-r)+rm=d_0.
\]

\paragraph{Counting the candidates.}
Use all \(2^{nr}\) possible support patterns. For each, impose
the fixed zeros and pivots as linear equations on \(C\), and impose
the observations as quadratic equations on \(CY\). List the products
at solutions where the derivative of this entire system is injective.
If restriction to the mask is injective on \(W\), the true parameters
are such a solution in the chosen pattern. No test of minimality is
needed in the decoder.

The regular-solution argument in Section~\ref{sec:bor} applies
with degree strictly less than three and \(nr+rm\) variables.
It gives at most \(3^{nr+rm}\) products per pattern. The total is
at most \(18^R\le e^{3R}\). The observation--product relation is a
finite union of continuous images of intersections of closed sets
(the equations) with open sets (the derivative conditions).
It is therefore a countable union of compact sets and the same
Borel enumeration as in Section~\ref{sec:bor} applies.

\paragraph{Counting the entries that can reduce the dimension.}
After each prefix of draws let \(V'\subset W\) be the subspace
vanishing on all positions seen so far, let \(d=\dim V'\) and
let \(S\) be the union of the supports of its elements. A draw in
\(S\) decreases \(d\). At zero the observations are injective on
\(W\). The tangent-space projection estimate gives
\[
 d\le\sum_{(i,j)\in S}(u_i+v_j-u_iv_j)\le4B\pi(S).
\]

To obtain the other bound let \(z=\sqrt{|S|}\). At most \(z\)
rows contain more than \(z\) positions of \(S\). Call them heavy
and the other rows light. Let \(a\) be the rank of the light
rows of \(C\). The subspace of column-space vectors vanishing on
the light rows has dimension \(r-a\). Every such vector is supported
on at most \(z\) indices. Its expansion can involve only columns
of support size at most \(z\), since it could replace any column with
nonzero coefficient. Hence at least \(r-a\) columns of \(C\) have
support size at most \(z\).

For a motion \(Z=DY+CE\) in \(V'\), this bounds the number of
free coordinates of \(D\) by \(an+(r-a)z\). Choose \(a\)
independent light rows of \(C\) and extend to a row basis by
\(r-a\) heavy rows. Once \(D\) is known, the corresponding rows of
\(Z\) determine \(E\), and they involve at most \(az+(r-a)m\)
positions of \(S\). As \(m\le n\), we obtain
\[
 d\le an+(r-a)z+az+(r-a)m\le R+rz .
\]
The uniform part of \eqref{eq:impentry-law} therefore gives
\(\pi(S)\ge |S|/(2N)\ge(d-R)_+^2/(2R^2)\), which suffices.
\end{proof}

\subsection{Reducing a list under score bounds}

The first batch may leave candidates with different leverage scores.
We first bound the entropy of any distribution on such a list, then
apply the bound to the uniform distribution on each sublist. Put
\(D_1=2r(1+\log n)\). If \(X\) has finite support \(F\) consisting
of rank-\(r\) matrices with scores bounded by \(u^*,v^*\), then
\begin{equation}\label{eq:impentry-entropy}
 H(X)\le D_1+4B\sum_{ij}\pi_{ij} H(X_{ij}).
\end{equation}
All entropies use natural logarithms.

\paragraph{A Kraft inequality for crosses.}
For \(x\in F\), define
\[
 c_{ij}(x)=-\log\Prob\{X_{ij}=x_{ij}\},\qquad
 C(x)=\sum_{ij}(u_i^*+v_j^*)c_{ij}(x).
\]
For ordered \(r\)-tuples of rows \(I\) and columns \(J\), let
\(w_{I,J}(x)\) be zero unless the indicated rows and columns determine
\(x\) uniquely among rank-\(r\) matrices. In the latter case put
\[
 w_{I,J}(x)=
 \exp\left(-\sum_{a=1}^r\sum_j c_{I_a j}(x)
           -\sum_{b=1}^r\sum_i c_{i J_b}(x)\right).
\]
For fixed \(I,J\), the nonzero weights are probabilities of distinct
words under the product of the entry marginals, with a separate
factor for every occurrence of an entry. In particular,
\(\sum_{x\in F}w_{I,J}(x)\le1\).

Fix \(x\), with true scores \(u,v\). To select \(I\), start with
the orthogonal projection \(P\) onto the column space of \(x\).
At trace \(s>0\), pick \(i\) with probability \(P_{ii}/s\) and replace
\(P\) by
\[
 P'=P-P_{:,i}P_{i,:}/P_{ii}.
\]
This projects onto the part of the current subspace vanishing at \(i\),
so the trace decreases by one. The resulting \(r\) rows are independent,
since restriction to their indices is injective on the column space.
For each \(j\),
\[
 \E[P_{jj}-P'_{jj}\mid P]=s^{-1}\sum_i P_{ij}^2=P_{jj}/s .
\]
Thus the expected total number of selections of \(j\) is \(u_j\),
by telescoping. Also each diagonal entry can only decrease, so the
probability of any particular ordered \(I\) is at most
\(\prod_a u_{I_a}/r!\). Select \(J\) independently in the same way
from the row space. The chosen minor is invertible, and
\(x=x_{:,J}(x_{I,J})^{-1}x_{I,:}\). Jensen's inequality and
\(r!\ge(r/e)^r\) give
\[
 e^{-C(x)}
 \le \E_{I,J} w_{I,J}(x)
 \le \frac{e^{2r}}{r^{2r}}\sum_{I,J}
       \left(\prod_a u_{I_a}\prod_b v_{J_b}\right)w_{I,J}(x).
\]
The first inequality uses nonnegativity of the costs and the score
bounds. Each score is at most one. Dropping the score factors and
using \(r^{2r}\ge1\), we can now sum over targets even though their
scores differ. There are \(n^rm^r\le n^{2r}\) ordered pairs of tuples,
so
\[
 \sum_{x\in F}\exp(-D_1-C(x))\le1.
\]
Write \(p(x)=\Prob\{X=x\}\). Jensen's inequality applied to
\(\log(\exp(-D_1-C(X))/p(X))\) gives \(H(X)\le D_1+\E C(X)\).
Since \(u_i^*+v_j^*\le4B\pi_{ij}\),
this proves \eqref{eq:impentry-entropy}.

\paragraph{A common decoder for the list.}
Suppose \(|F|\le e^{3R}\). Take any nonempty \(G\subseteq F\) and
start with a uniform target on \(G\). After each observation the
posterior is uniform on the surviving sublist. If \(h\) is its log
size, the conditional expected decrease of \(h\) on the next draw
is \(\sum_{ij}\pi_{ij}H(X_{ij})\) under this posterior. By
\eqref{eq:impentry-entropy} it is at least \((h-D_1)/(4B)\).
Consequently, with \(\rho=1-1/(4B)\), the log size \(h_\ell\) after
\(\ell\) fresh draws satisfies
\[
 \E h_\ell\le D_1+\rho^\ell(\log|G|-D_1).
\]
Let \(T\) be the mask of these draws and \(G|_T\) the set of distinct
restrictions to \(T\). Each nonempty observation class contributes
\(1/|G|\) to the conditional mean of \(e^{-h_\ell}\) given \(T\).
Hence
\[
 \frac{\E\lvert G|_T\rvert}{|G|}=\E e^{-h_\ell}
 \ge \exp\bigl(-D_1-\rho^\ell(\log|G|-D_1)\bigr)
 \ge p_\ell ,
\]
where the common success guarantee is
\begin{equation}\label{eq:impentry-second}
 p_\ell=\exp(-D_1-3R e^{-\ell/(4B)}).
\end{equation}

Indeed, write \(w\) for the mask law. Give each target demand
\(p_\ell\) and each possible observation \((T,y)\) capacity \(w(T)\),
joining a target to its own restriction for every mask. Every subset \(G\) has neighboring
capacity \(\E\lvert G|_T\rvert\ge p_\ell|G|\). The fractional Hall theorem gives
an allocation meeting all demands. Dividing the allocated amounts by
the mask probability on each positive-probability observation gives
the decoder's output probabilities, with unused mass assigned
arbitrarily.

\paragraph{Measurability.}
Allow repeated slots and padding in the first list. Record which
slots have rank \(r\) and satisfy the score bounds. For each subset
of the grid, record which pairs of slots agree on that subset.
Include the full grid even if the second batch cannot sample it.
The first test is Borel
because the admissible matrices are a countable union of compact
images of singular value decompositions with singular values in
\([1/t,t]\), \(t=1,2,\ldots\). The agreement tests are Borel as well.
For each of the finitely many realizable patterns choose a representative
list and one allocation on its distinct admissible matrices.
The full mask in the pattern identifies duplicate slots. Matching
the second observation to a class and returning the actual slot
corresponding to a sampled representative therefore preserves every
listed target's guarantee. A fixed fallback covers empty or unmatched
classes. These finite choices and the Borel first list give a Borel
kernel in the combined observations.

\subsection{Independent draws through \texorpdfstring{\(\lambda=R\)}{lambda = R}}

For \(0<\lambda\le R\) we will attain success at least
\(e^{-\lambda/2}\) with \(k=O(P)\) independent draws. We choose
\(k\ge R\) large enough that
\begin{equation}\label{eq:impentry-margin}
 1-e^{-9k}\ge e^{-\lambda/2}.
\end{equation}
This margin will pay for the transfer to independent inclusion.

\paragraph{The high-confidence rule.}
For \(\lambda\le8D_1=16r(1+\log n)\), take
\[
 \epsilon=\min\{(1-q)/2,1/20\},\qquad
 k=\ceil{2^{44}B\log((n+m)/\epsilon)} .
\]
The i.i.d.\ construction of Theorem~\ref{thm:over} attains success
\(1-\epsilon\ge(1+q)/2\ge\sqrt q\). Also \(k\ge B\) and
\(e^{-9k}\le\epsilon\), giving \eqref{eq:impentry-margin}.
If \(\epsilon=(1-q)/2\), then \(\lambda\le2(1-q)\), so
\((n+m)/\epsilon\le8R/\lambda\). Otherwise the logarithm in
the count is at most \(\log(40n)\), and
\[
 R/\lambda\ge n/(16(1+\log n))\ge\sqrt n/32.
\]
Thus \(k=O(P)\) in both cases.

The nuclear norm rule here has a Borel implementation. For a fixed
mask, the set of matrices minimizing the nuclear norm on their own
observation fibers is closed. Indeed, for every perturbation vanishing
on the mask, it imposes a closed inequality by continuity of the norm.
The image of this set under restriction to the mask is a countable
union of compact sets. The same holds for the observations with two
distinct minimizers, by considering pairs with equal observations,
bounding their norms and bounding their distance away from zero.
On the difference of these two Borel sets take the unique minimizer.
Its membership in an open set can be tested by projecting the
minimizers in that open set, again a countable union of compact sets.
Output zero elsewhere.

\paragraph{Two batches.}
Suppose \(8D_1\le\lambda\le R\). Use \eqref{eq:impentry-law} for
both batches, each of length
\[
 b=\ceil{32B(1+\log(R/\lambda))}.
\]
To bound the chance of listing the target, consider any nonincreasing
integer process starting at \(d\), with conditional probability at
least \(j/C\) of decreasing at level \(j>0\), where \(C\ge d\).
The probability of reaching zero within \(t\) draws is at least
\[
 F(t,d)=\prod_{i=0}^{d-1}\bigl(1-e^{-(t-i)_+/C}\bigr).
\]
Indeed, \(F(t,0)=1\), \(F(0,j)=0\) for \(j>0\), and \(F\) decreases
in the second argument. For \(j>0\) and \(t\ge j-1\), cancellation
of common factors gives
\[
 F(t+1,j)-F(t,j)
 =(1-e^{-j/C})\bigl(F(t,j-1)-F(t,j)\bigr).
\]
For \(t<j-1\) both differences vanish. Since \(1-e^{-j/C}\le j/C\),
conditioning on the first draw and inducting on the remaining time
proves the bound.

Apply this to Lemma~\ref{lem:impentry-tree} with \(d\le d_0\le2R\)
and \(C=4B\). Here
\[
 x=e^{-(b-2R)/(4B)}\le e^{-7}(\lambda/R)^8\le\lambda/(32R).
\]
Using \(\log(1-x)\ge-2x\) for \(0\le x\le1/2\), the first batch
therefore lists the target with probability at least
\((1-x)^{2R}\ge e^{-\lambda/8}\). Conditional on such a list, the
second batch gives \eqref{eq:impentry-second}. Since
\(D_1\le\lambda/8\) and \(e^{-b/(4B)}\le\lambda/(256R)\), the two
probabilities multiply to at least \(e^{-\lambda/2}\).
The total count \(k=2b\) is \(O(P)\) and satisfies
\eqref{eq:impentry-margin}, as \(\lambda\ge2\) and \(k\ge R\).

\subsection{Independent draws beyond \texorpdfstring{\(\lambda=R\)}{lambda = R}}

Put \(K=\max\{R,V\}\). We will attain success at least \(2q\) with
\(O(K)\) independent draws. For \(R\le\lambda\le10R\) use the
preceding construction at \(\lambda=R\). Then \(B\le e^{10}K\)
and \(e^{-R/2}\ge2q\) since \(R\ge4\).

For \(\lambda\ge10R\) use the list and a uniform guess. In the
first \(d_0-R\) draws lower the allowed dimension from \(d_0\) to
\(R\), one unit per draw. At the step from \(R+s\) to \(R+s-1\),
the next threshold is automatic if the current dimension is already
smaller than \(R+s\). Otherwise Lemma~\ref{lem:impentry-tree} gives
conditional probability at least \(s^2/(8R^2)\). Since \(d_0-R\le R\),
the chance of reaching dimension at most \(R\) is at least
\[
 \prod_{s=1}^R \frac{s^2}{8R^2}\ge(8e^2)^{-R}.
\]
Now give each remaining level \(L\) draws, for an integer \(L\ge1\).
At allowed level \(s\) the conditional probability of reaching at
most \(s-1\) within the block is at least \(1-e^{-Ls/(4B)}\).
The inequality \(1-e^{-x}\ge\frac12\min\{x,1\}\) for \(x\ge0\) gives
\[
 \prod_{s=1}^R(1-e^{-Ls/(4B)})
 \ge \left(\frac{1}{2e}\min\{LR/(4B),1\}\right)^R .
\]
Guessing uniformly among at most \(e^{3R}\) list slots costs one
last factor \(e^{-3R}\). As \(16\le e^3\), the success probability
in \(d_0-R+LR\) draws is at least
\begin{equation}\label{eq:impentry-block}
 e^{-9R}\min\{LR/(4B),1\}^{R}.
\end{equation}
With \(L=\ceil{4e^{10}K/R}\), the minimum is at least
\(e^{10}q^{1/R}\), giving success at least \(e^R q\).
The count is \(O(K)\), and every draw uses the same law.

\subsection{Transfers and the small Bernoulli budget}

A successive plan inherits the success of \(k\) independent draws
at cost \(\min\{k,N\}\). The order of first appearances in the
independent sequence samples proportionally to the remaining
weights. Its first \(k\) distinct entries contain the range of
the first \(k\) draws. If the support has fewer than \(k\) entries,
pad it to size \(\min\{k,N\}\) and assign positive weights exactly
on the padded set. In either case the decoder can simulate the
ordered record conditionally on the larger mask and restrict the
observed values accordingly. This is a finite randomization that
preserves measurability.

For independent inclusion let \(J\) be a Poisson count of mean
\(16k\), independent of the draw sequence. The mask of the first
\(J\) draws has independent indicators of probabilities
\(1-e^{-16k\pi_e}\), where \(\pi\) is the chosen draw law. Its
expected size is at most \(\min\{N,16k\}\). Given this mask, simulate
the first \(k\) draws or a failure symbol if \(J<k\) from their
conditional law. The simulated record is finite. Exponential Markov
gives
\[
 \Prob\{J<k\}\le \exp\bigl(3k-16k(1-e^{-3})\bigr)\le e^{-9k}.
\]
Conditional on \(J\ge k\), the prefix still has its original product
law. Consequently the transfer multiplies success by at least
\(1-e^{-9k}\). For \(\lambda\le R\) use \eqref{eq:impentry-margin}.
For \(\lambda\ge R\) the factor of two in the independent-draw
guarantee suffices. This proves the inclusion upper bound when
\(V\ge R\).

If \(V<R\), put \(y=(V/R)^{R/d_0}\). For \(y\ge e^{-13}\) the
preceding \(O(R)\) budget is \(O(Ry)\). Otherwise use
\eqref{eq:impentry-law} with Poisson mean \(t=e^{13}d_0y\le d_0\).
Decode only on the event of exactly \(d_0\) draws, simulated as
before. This event has probability at least
\(e^{-d_0}(t/d_0)^{d_0}\). Apply \eqref{eq:impentry-block} with
\(L=1\), so the two parts use exactly \(d_0\) draws. The resulting
success is at least
\[
 e^{12d_0} y^{d_0} e^{-9R}(R/(4B))^R
   =e^{12d_0-(9+\log 4)R}q\ge q.
\]
The expected count is at most \(t\le2e^{13}Ry\), proving
\eqref{eq:impentry-inclusion}.

\subsection{The Borel dimension bound}

For \eqref{eq:impentry-dimension}, take a matrix with both scores
flat and use the graph coordinates of Section~\ref{sec:bor},
permuting the rows and columns to put an invertible minor first.
By strict slack and continuity, an open neighborhood of the
\(d_0=r(n+m-r)\) parameters still satisfies the constant upper
bounds. Throughout this neighborhood the record law is fixed.

For each record with fewer than \(d_0\) positions, the parameter
set where its Borel decoder has positive success is meager, by
the argument of Section~\ref{sec:bor}. Indeed, on a constant-rank
subpatch of the observation map, one parameter can vary with
the observations fixed. A fixed output law has at most countably
many atoms along each such slice, ruling out a comeager set of
successes on any open subpatch. There are only finitely many
records, so a common target receives zero success on all short
records. Thus for independent inclusion of expected size \(b\),
\[
 q\le\Prob\{|\Omega|\ge d_0\}
 \le\E\binom{|\Omega|}{d_0}\le b^{d_0}/d_0!.
\]
Since \(d_0!\ge(d_0/e)^{d_0}\) and \(d_0\ge R\), this proves the
claim. The same short-record obstruction and
\eqref{eq:impentry-block} with \(L=1\) show that \(d_0\) is the
first count permitting positive uniform Borel success for independent
draws, successive draws and arbitrary fixed-size masks. Here
\(d_0\le N\), so the successive transfer preserves this count.

\paragraph{Endpoints.}
Success zero costs zero. For certainty the deterministic lower
bound in Theorem~\ref{thm:delta-imperfect} gives cost of order
\(N\) for both distinct-entry laws. Indeed, each mask with positive
probability must meet every cell in \eqref{eq:impentry-cover} for
every column permutation. Any row with at most \(m-w\) observations
would leave room for a missed block. Thus each such mask has at least
\(n(m-w+1)\) entries. Full observation attains certainty. No finite
number of independent draws can do so, since there is positive
probability of repeating a single entry throughout.

\Needspace{14\baselineskip}
\Needspace{25\baselineskip}
\section{What remains open}\label{sec:outlook}

\paragraph{Which entry rules attain one logarithm?}
The product law \eqref{eq:law} and its independent-inclusion
version \eqref{eq:poisson} attain a single dimension logarithm.
Whether the additive leverage rule of \citet{cbsw} with just one
logarithm suffices for ordinary nuclear-norm minimization is open.

\paragraph{Exact scores.}
At rank two, is the pointwise threshold \(d\) always equal to the
Borel dimension \(D_*\)? Theorem~\ref{thm:near} gives an additive
bound. The first open case is \(4\times2\).
Appendix~\ref{sec:smallcase} reduces it to a question about the
multiplicities of \(36\) projections and proves that four observations
can give uniform success at most \(1/12\).
Appendix~\ref{sec:foursearch} reports a finite search.
At general ranks we lack closed formulas for \(d\) and the leading
coefficient \(H_*\), as well as uniform multiplicative Bernoulli
rates beyond the intervals proved here.

\paragraph{Imperfect scores.}
For \(r\ge2\), \(\alpha>1\) and \(\lambda\ge R\), the entry
classification leaves a multiplicative gap for independent
inclusion when \(V<R\). For Borel decoding the gap can grow only
if \(B/R\) is unbounded. For pointwise decoding the first fixed count giving
positive uniform success is bounded here between \(R\) and \(d_0\).
Deciding where it lies when the two differ would sharpen the
rare-success analysis. For \(r\ge2\) and \(\alpha>1\) the certainty rates and the orders
of the fixed-size and draw budgets are settled.
When \(\alpha=1\), overestimates specify the exact scores while
incoherence forces both profiles to be flat. The latter restricted
experiment needs separate lower bounds wherever the exact-score
worst case uses nonflat profiles. With imperfect rank-one information,
Theorem~\ref{thm:over} covers i.i.d.\ draws at high confidence.
An all-confidence comparison of the three entry models at rank one
remains open.

\Needspace{12\baselineskip}
\section{Formal verification}\label{sec:verification}

The \href{https://github.com/ehariri/optimal-sampling-for-matrix-completion/tree/main/v2}{\texttt{v2/} directory on GitHub}
contains the Lean projects \texttt{sampling/} and \texttt{nonconvex/}.
The guide \texttt{NUMBERING.md} maps their original references to this paper.
Corollary~\ref{cor:uniform-design} is proved in \texttt{corollary3/}
by \texttt{Corollary3.uniform\_design}. The proof checks all five minimax rates,
identifies equal-weight successive sampling with a uniform subset,
and verifies the same limit decoder's risk under both uniform laws.

\subsection{Sampling and minimax bounds}\label{sec:sampling-lean}
\begingroup\small\raggedright
Lean uses \(n=L\), \(m=s\) and compact singular value decompositions.
Unless indicated, the declarations below are in
\texttt{MatrixCompletion.Nonadaptive}.

\paragraph{High confidence.}
In the namespace \texttt{MatrixCompletion.Sampling},
\texttt{recovery\_bernoulli} covers uniform inclusion and
\texttt{recovery\_with\_replacement} proves Proposition~\ref{prop:uniform}.
Theorem~\ref{thm:main} is \texttt{classification}. Its upper bounds
include \texttt{iid\_minimax}, \texttt{bern\_upper},
\texttt{successive\_comparison} and \texttt{joint\_feasible}.
Inclusion costs use \texttt{poisson\_cost}. For the cross
see \texttt{cross\_success} and \texttt{fixed\_to\_joint}.
The converses include \texttt{Solves.hits}, \texttt{row\_cost},
\texttt{joint\_necessary}, \texttt{deterministic\_miss},
\texttt{independent\_hit} and \texttt{mask\_lower}.
For Theorem~\ref{thm:over} see \texttt{envelope\_classification},
\texttt{hidden\_iid\_budget\_bounds} and
\texttt{envelope\_iid\_budget\_bounds}.
In \texttt{MatrixCompletion.Leverage}, \texttt{scores\_unique} gives
score invariance. Corollary~\ref{cor:leverage} uses
\texttt{leverage\_upper}, \texttt{leverage\_lower} and
\texttt{leverage\_minimax}. The product construction is
\texttt{productPlan} and its success guarantees are
\texttt{product\_recovery} and \texttt{product\_recovery\_90}.
For \(N>1\) and \(0<\delta\le1/10\) the
exact-score i.i.d.\ interval is \([2^{-11}A_\delta,(2^{44}+2)A_\delta]\).

\paragraph{All success levels with exact scores.}
For \(0<\delta<1\) and \(r\ge2\), \texttt{higher\_classification}
combines the six comparisons of Table~\ref{tab:all}.
Theorem~\ref{thm:delta-joint} uses \texttt{joint\_all\_delta} and
\texttt{joint\_one\_exact}. At rank one see \texttt{one\_fixed\_iff},
\texttt{one\_bern\_all}, \texttt{one\_iid\_all} and
\texttt{one\_iid\_singleton}. Corollary~\ref{cor:delta-gap} is
\texttt{reciprocal\_separation}. Theorem~\ref{thm:delta-fixed}
uses \texttt{higher\_fixed\_all}, \texttt{det\_two\_all} and
\texttt{higher\_det\_all}. Theorem~\ref{thm:delta-entry} combines
\texttt{higher\_entry\_all} and \texttt{higher\_entry\_upper}.
Theorem~\ref{thm:delta-log} is \texttt{bern\_rare}.
For example, the fixed-size comparison is \(P/96\le K_{\rm joint}\le8P\).
The entry bounds in Theorem~\ref{thm:delta-entry} have factors
\(2^{-40}\) and \(2^{60}\). The second batch uses the finite matching
argument on each sublist in \texttt{second\_batch\_exp}.

\paragraph{Exact tests and rare success.}
The equivalence \eqref{eq:law-cuts} is \texttt{solves\_iff\_cuts}.
The six criteria are \texttt{masks\_iff\_cuts} and
\texttt{iid\_iff\_cuts}. The Bernoulli test and attainment use
\texttt{bern\_threshold}, \texttt{bern\_minimum} and
\texttt{bern\_maximum}. The finite-family value and the hierarchy
by family size are \texttt{bernValue\_inf} and \texttt{bernSize\_sup}.
See \texttt{fixed\_positive\_iff}, \texttt{bern\_power},
\texttt{pointwise\_degree} and \texttt{codim\_first} for the exponent.
In Theorem~\ref{thm:delta-rare}, \texttt{bern\_leading\_equiv}
gives both equivalents with coefficient \texttt{leadStar}.
See \texttt{rank\_one\_lead} and \texttt{lead\_square} for its two
explicit values.

\paragraph{Borel rules.}
Theorem~\ref{thm:bor} uses \texttt{bor\_first}, \texttt{bor\_power}
and \texttt{bor\_rare}. A \texttt{BorRule} is a Markov kernel
applied to the observed matrix with unseen entries set to zero.
The converse uses \texttt{bor\_patch} and \texttt{patch\_fixed\_lower}.
The upper bound uses \texttt{bor\_atlas}, \texttt{bor\_poly\_card},
\texttt{bor\_enumerate}, \texttt{bor\_tangent\_lists} and
\texttt{bor\_boundary}. The pointwise rank-two bracket is
\texttt{pointwise\_two}.

\paragraph{Imperfect information.}
Theorem~\ref{thm:delta-imperfect} uses \texttt{higher\_imp\_joint},
\texttt{higher\_imp\_det} and \texttt{higher\_imp\_det\_one}.
Theorems~\ref{thm:imp-one} and~\ref{thm:fix-one} bound
\texttt{blindBudget} and \texttt{envelopeBudget} via
\texttt{imp\_low}, \texttt{imp\_high}, \texttt{imp\_zero},
\texttt{fix\_low}, \texttt{fix\_high} and \texttt{fix\_zero}.
See \texttt{fix\_small}, \texttt{fix\_endpoint} and
\texttt{fix\_error\_one} for exact cases, and
\texttt{fix\_separation} and \texttt{fix\_full\_det}
for Corollary~\ref{cor:fix-gap}.

\paragraph{Pointwise decoding at rank two.}
Theorems \texttt{fr\_exponent\_real},
\texttt{fr\_exponent\_ratio\_real} and \texttt{fr\_window\_real}
give Theorem~\ref{thm:near}, its uniform limit and
Corollary~\ref{cor:window}. Their explicit hypothesis
\texttt{FrUnit.RealTower} is the existence of totally real fields
of unbounded degree with bounded root discriminant. We invoke
Sawin's result in Section~\ref{sec:exponent} for this input.
The formalization starts with that hypothesis, derives the field
symmetry and proves the arithmetic, weight and projection estimates.
There is no such hypothesis in the other sampling bounds.
\par\medskip
\noindent\textbf{Appendix~\ref{sec:smallcase}.}
Theorems \texttt{projective\_padding} and \texttt{projective\_reduction}
cover padding and the two-way scale reduction.
Theorem \texttt{Four.flat\_iff\_sparse} proves the equivalence
with the 38 simultaneous images. Theorem \texttt{fr\_integer\_box}
bounds the integer family. Theorem \texttt{four\_entry\_restriction} proves
Proposition~\ref{prop:rich} and \texttt{four\_sparse\_degree}
gives the implication from simultaneous compression to \(d=5\).

\paragraph{Four observations.}
In the namespace \texttt{Four}, theorems \texttt{mix\_far},
\texttt{label\_pool}, \texttt{balanced\_count} and
\texttt{unbalanced\_count} give the perturbation argument.
Theorems \texttt{balanced\_iff\_four} and \texttt{cores\_iff}
prove Theorem~\ref{thm:balanced}. See \texttt{four\_cores},
\texttt{four\_larger} and \texttt{four\_bern} for the alternatives
and their consequences. Theorems \texttt{column\_fiber} and
\texttt{plane\_fiber} give Proposition~\ref{prop:three}.
The all-profile 38-image test is \texttt{four\_global\_iff}.
Theorems \texttt{Four.symmetry\_mass} and \texttt{Four.star\_mass}
prove Proposition~\ref{prop:fourmass}. Theorems
\texttt{four\_duplicate\_bound}, \texttt{four\_tail\_bound},
\texttt{Four.four\_value\_bound} and \texttt{Four.four\_lead\_bound}
cover Proposition~\ref{prop:twelve}. The sign counts are
\texttt{four\_signs} and \texttt{Four.canonical\_signs}.
The finite search in Appendix~\ref{sec:foursearch} runs separately
in Python. None of these proofs uses the field hypothesis.

\newpage
\paragraph{Strict slack in the scores.}
Theorem \texttt{fr\_fixed\_all} proves Theorem~\ref{thm:fixed}
with factors \(1/8192\) and \(20\). Its lower bound uses
\texttt{fr\_cover\_floor}, \texttt{fr\_block\_lower} and
\texttt{fr\_fixed\_log}. For Theorem~\ref{thm:impentry},
\texttt{fr\_sparse\_geom} certifies the measurable lists,
\texttt{fr\_entry\_plans} supplies all three Borel designs
and \texttt{fr\_entry\_all} includes the pointwise minimax lower
bounds. See \texttt{fr\_bern\_log} and \texttt{fr\_bern\_sharp}
for the logarithmic comparison and the matching regime.
Theorem \texttt{fr\_bor\_band} also gives both Borel bounds
when \(B/R\) is bounded.
Theorems \texttt{fr\_bor\_first} and
\texttt{fr\_bor\_bern\_factorial} give the first positive Borel
count and the factorial bound. The endpoint results include
\texttt{fr\_mask\_zero}, \texttt{fr\_iid\_zero},
\texttt{fr\_bor\_zero\_cost} and \texttt{fr\_bor\_iid\_no\_certainty}.

\paragraph{Reading the statements.}
In the sampling development, \texttt{FrIID} and
\texttt{FrBor} take the required success \(q\) as input.
The budget functions and the predicates \texttt{BlindFeasible}
and \texttt{EnvelopeFeasible} use the error \(\delta=1-q\).
Theorem \texttt{fr\_entry\_all} places the three pointwise
budget comparisons and their Borel upper constructions in one
statement. The two sides for independent inclusion use
\texttt{frBern} and \texttt{frBernUp}, respectively. Their
distinction records exactly where a multiplicative gap can remain.

\paragraph{Reproducing the audit.}
The directory \texttt{sampling/} contains the sampling proofs and the
experiments in Appendix~\ref{sec:foursearch}. From that directory,
with dependencies available, run
\texttt{bash audit/check.sh}. A guide in \texttt{audit/Claims.md}
maps the opening claims to the checked statements and identifies the
external comparisons. The script builds the development,
checks the statements, scans dependencies for axioms and
replays the project declarations in the Lean kernel.
To inspect the hypotheses of the main results, run
\texttt{lake env lean audit/Statements.lean}.
In particular, the field input is visible in the types of the
rank-two results above. An axiom check alone cannot establish
the truth of a theorem's hypotheses.

\paragraph{Scope of the check.}
The Lean~4.24.0 audit replayed 5,507 declarations in 481 modules
over Mathlib, skipping eight runtime helpers. It checked the dependency
closure for axioms beyond \texttt{propext}, \texttt{Classical.choice}
and \texttt{Quot.sound}. The checked statements give the comparisons,
finite-family criteria and limits. Lean works directly with matrix
families. The encoding by sign arrays and the interpretation of rate
ratios are expository. Proofs and numerical constants can differ. The sampling constructions use classical
choice and give no efficiency or stability guarantee.

\par\endgroup

\clearpage
\subsection{Nonconvex recovery and complexity}\label{sec:lean}
\begingroup\small\raggedright
The Lean project proves Theorems~\ref{thm:nonconvex}
and~\ref{thm:rect-lower} in Lean 4.24.0. Names below start with
\texttt{Fast}. In \texttt{Rect.physical\_optimal} one sampling
constant precedes the dimensions, rank, target, compact SVD and
incoherence parameter. The SVD witnesses the hypothesis. The
implementation receives only the dimensions, rank, probability,
observations and an independent stream. A finite run also takes the
tolerance. \texttt{Rect.square} specializes the result to equal sides.

\paragraph{Proof dependencies.}
\texttt{Patterns.matching\_count} and \texttt{NestedTrace.trace}
control the repeated-entry patterns. Both orientations of a cross
entry use one draw. The transfer from finite words to the spectral
filter takes closed convex hulls of functions of the entire mask.
\texttt{Sums.valid} identifies the coefficient recurrence.
\texttt{Sums.failure}, tangent isometry and the adaptive rounded
starts give \texttt{SingleMask.large}. In the sparse case
\texttt{Optimal.joint} proves all fields of
\texttt{Recovery.Run.Event} for the square iteration.

\paragraph{The two reductions.}
\texttt{Rect.pinned\_failure} and \texttt{SharpDet.accepted} give
the individual leverage tests and their deterministic consequences.
\texttt{RectTrajectory.coupled\_physical\_state} identifies both
stored factors at every step. \texttt{RectLaw.transfer} restricts
the mask and the infinite Gaussian stream. \texttt{Rect.Large}
bounds both the Bernoulli average and the uniform average at any
integer physical mean. The same event in \texttt{Rect.Physical}
works for every filling of the unobserved entries, every positive
iterate and every tolerance. \texttt{Rect.Control} bounds squared
coordinates of unit vectors. The theorem \texttt{Rect.Recovers.scores}
deduces \eqref{eq:rectscores} for every compact SVD of each output.

\paragraph{Optimality.}
The lower bound for random paths is
\texttt{LowerBound.convergence\_lower}.
The result \texttt{RectMinimax.minimax\_order} combines this analysis with
a common decoder obtained by taking the measurable limit of the
algorithm, using zero on nonconvergent paths. The minimax result
extends to every class between the unit singular value subclass
and the full incoherent class in \texttt{RectMinimax.class\_order}.

\paragraph{Scope.}
\texttt{RectRuntime.execute\_spec} links the streamed factors or
direct copy to the accuracy guarantee. The arithmetic schedule uses
at most \(24\,002\,400(mr+Lr^2)\log(2L)\log(2r/\varepsilon)\)
operations and \(512(m+Lr)\) words. Verification covers exact reals
and the specified schedule. Compiled instructions, memory allocation,
floating point stability, the principal-angle corollary and the
separate proximal obstruction lie outside the main formal results.
The kernel replay checked \(8\,353\) new declarations over the
imported libraries. The transitive axiom audit found only
\texttt{propext}, \texttt{Classical.choice} and \texttt{Quot.sound}.
The directory \texttt{nonconvex/} contains the Lean project
and audit logs. With the pinned dependencies available, run
\mbox{\texttt{sh audit/check.sh}} from that directory.
\par\endgroup

\Needspace{9\baselineskip}
\subsection*{AI assistance}
\begingroup\small
OpenAI Codex proposed the sampling comparisons and lower bounds,
developed the proofs and Lean formalization, and drafted the sampling manuscript,
including the i.i.d.\ analysis. See \citet{haririExt} for assistance with
uniform recovery and localized frames.
OpenAI Codex assisted in developing the nonconvex algorithm and its analysis,
wrote and checked the Lean formalization, and drafted the nonconvex manuscript. It also assisted in combining the two manuscripts.
\par\endgroup

\clearpage
\appendix
\setcounter{theorem}{0}
\renewcommand{\thetheorem}{\thesection.\arabic{theorem}}
\renewcommand{\theHtheorem}{appendix.\thesection.\arabic{theorem}}
\setcounter{equation}{0}
\renewcommand{\theequation}{\thesection.\arabic{equation}}
\renewcommand{\theHequation}{appendix.\thesection.\arabic{equation}}
\section{Four observations at rank two}\label{sec:smallcase}
Write \(d(n,m,r)\) for the pointwise threshold in
\eqref{eq:first-positive}. At \(n=4\), \(m=r=2\), the square lower
bound and the Borel upper bound leave \(d=4\) or \(5\).
The exact threshold remains open. We first give a three-variable
test on the flat profile. We then reduce the full problem to a
single mask law and a condition on 36 finite projections
(Theorem~\ref{thm:balanced}). Proposition~\ref{prop:twelve}
bounds the success of every four-entry law by \(1/12\).

\begin{proposition}\label{prop:padding}
For \(n\ge r+1\), \(d(n,r+1,r)=d(n,r,r)\).
\end{proposition}
\begin{proof}
Padding the target by a zero column preserves its left scores and
appends zero to its right scores. Observations in that column can be
simulated, and the remaining mask can be enlarged to the desired size.
This gives \(d(n,r,r)\le d(n,r+1,r)\).

Conversely, the right scores of the larger matrix are \(1-v_j^2\)
for a unit normal \(v\) to its row space. Thus there are at most
\(2^{r+1}\) possible row spaces at a given profile. Guess one
uniformly, then choose \(r\) pivot columns giving invertible
coordinate restriction on the guessed space. If the guess is correct,
the resulting \(n\times r\) matrix has the original left scores and
all right scores one. Apply the smaller experiment and extend every
recovered row by the inverse coordinate restriction. All choices of
columns precede the observations. Guessing reduces the success guarantee
by at most a dimension-dependent factor.
\end{proof}

\subsection{Removing the column scales}

Suppose \(m=r\). Independent nonzero column scalings preserve the
column space, and the row space is full. Both score vectors therefore
stay fixed. Represent each projective column by dividing by its first
nonzero coordinate. Use the same convention on a restricted column,
leaving the zero vector unchanged. Write \(\rho_\Omega\) for
restriction followed by this normalization in every column.

Take a nonempty finite set \(T\) of distinct tuples of independent
projective columns with common scores and common support \(S\).
The condition \(\eta_k=0\) is equivalent to the existence of such
sets with
\[
 \frac1{|T|}
 \sum_{\substack{|\Omega|=k\\
           \Omega\text{ meets each column of }S}} |\rho_\Omega T|
 \longrightarrow 0 .
\]
The equivalence also holds with any fixed collection of permitted
profiles and any fixed family of masks, using those same restrictions
in both tests.

For necessity, take a raw family \(F\) with small ratio and keep its
largest support class. This loses a factor of at most \(2^{nr}\).
Let \(T_i\) consist of the projective targets with at least \(i\)
lifts in that class, for \(i\ge1\). Then \(\sum_i|T_i|\) equals the
size of the class. If a mask meets every support, the observations
of all lifts of any one projective target are distinct. Each element
of \(\rho_\Omega T_i\) therefore has at least \(i\) distinct raw
observations above it. Summing in \(i\) bounds
\(\sum_i|\rho_\Omega T_i|\) by the raw observation count. After
summing over masks, some nonempty layer has the desired small ratio.

For the converse we use the following elementary fact. In any infinite
commutative group, for each finite \(C\) there are arbitrarily large
finite \(E\) with \(|CE|\le2|E|\). Start with any large finite
\(S_0\) and take
\[
 E_h=\{s\prod_{c\in C}c^{j_c}:s\in S_0,\ 0\le j_c<h\}.
\]
For \(h\ge1\) these sets contain \(S_0\), satisfy
\(CE_h\subseteq E_{h+1}\), and have size at most
\(|S_0|h^{|C|}\). They cannot more than double at every step.

Apply the fact in \(\R^\times\) with \(C\) the set of all nonzero
entries of the representatives of \(T\). Giving each column a scale
from \(E\) produces \(|T||E|^r\) distinct targets. For a mask meeting
every support, the normalized observation and its first nonzero
observed entry in each column determine the raw observation. There
are at most \((2|E|)^r|\rho_\Omega T|\) possibilities. A mask missing
one support gives at most \(|T||E|^{r-1}\) observations. Divide by
\(|T||E|^r\) and take \(|E|\) as large as needed for each \(T\).

\subsection{A three-variable test on the flat four-row profile}

Suppose all four left scores are \(1/2\). The matrix
\(P=2UU^\tr-I\) is symmetric and orthogonal with zero diagonal,
and \(PX=X\) for the target \(X\). Some off-diagonal entry of
\(P\) must vanish. Indeed, writing \(P_i\) for its \(i\)-th row,
orthogonality gives
\[
 0=P_{13}\langle P_1,P_3\rangle+P_{14}\langle P_1,P_4\rangle
    -P_{12}\langle P_1,P_2\rangle
   =2P_{13}P_{14}P_{34}.
\]
Relabel the rows of \(X\) so the lower-right two-by-two block of
\(P\) vanishes. Its lower-left block is orthogonal, and exchanging
the last two rows if necessary makes this block a rotation. The
relation \(PX=X\) now gives \(X=\binom{C}{R_\theta C}\) in the
new order, with \(C\) invertible.

In a basis rotated through half the angle, the two projective columns
have the form \(p(t,x),p(t,y)\), where
\[
 p(t,x)=[\,x+t:1-tx:x-t:1+tx\,],\qquad x\ne y .
\]
Indeed the first and last two coordinates are opposite rotations of
\((x,1)\), up to scale, with \(t=\tan(\theta/2)\). The omitted
rotation at the pole has a fixed graph, so both pivot rows suffice.
Conversely every such triple gives a rank-two matrix with the stated
flat profile. Its two frame columns before normalization have common
squared length \(2(1+t^2)\), inner product zero, and squared row
lengths \(1+t^2\). The projective column \(p(t,x)\) recovers \(t,x\)
by dividing the difference and sum of coordinates one and three
by the sum of coordinates two and four.

A prescribed zero in one column fixes its projective direction once
the rotation is known. The same holds for an infinite chart coordinate.
Three entries of the other column determine its fourth up to sign by
equality of the squared norms of its two pairs. The nonzero first pair
and its image determine the rotation. Thus observing those three
entries and a nonzero entry of the exceptional column gives bounded
multiplicity. There are only finitely many choices of these exceptional
classes and masks, so they cannot contain a positive fraction of a
family with vanishing four-entry ratios.

Put \(h_{ij}(t,x)=p_i(t,x)/p_j(t,x)\) for \(i<j\). Among triples
with no zero coordinates and \(x\ne y\), consider the 38 maps
\[
 (t,x),\qquad(t,y),\qquad
 \bigl(h_{ij}(t,x),h_{ab}(t,y)\bigr)
       \quad(1\le i<j\le4,\ 1\le a<b\le4).
\]
Vanishing of the four-entry ratio on the flat profile is equivalent
to finding finite nonempty sets of triples \(T\) for which all 38
images have size \(o(|T|)\). Indeed a three-entry projective
restriction determines its direction and rotation up to bounded
multiplicity by the preceding norm argument. A single nonzero
projective coordinate gives just one value. The other 36 maps
correspond exactly to two entries in each column. The finite
choices of row labels can be fixed by passing to a largest
class. The projective reduction now gives both implications.

Such sets would imply \(d(4,2,2)=d(4,3,2)=5\), by
Proposition~\ref{prop:padding} and the Borel upper bound.
To prove \(d=4\), a positive projection bound must hold uniformly
over \emph{all} profiles.

\paragraph{Ordinary integer boxes on the flat profile.}
The number of integer targets on this flat profile with entries of
absolute value at most \(M\) is at most \(7\,464\,960 M^4\).
Fix one of the 24 row orders. Regard the top and bottom pairs of
each column as Gaussian integers, so the top two columns are
\(z,u\) and the corresponding bottom columns are \(w,v\). Rotation
gives \(wu=vz\) and \(|w|=|z|\ne0\). With \(d=\gcd(z,u)\) in
\(\mathbb Z[i]\), write \(z=da,\ u=db\). Choose Gaussian integers
\(r,s\) with \(d=zr+us\) and put \(e=wr+vs\). Then
\(w=ea,\ v=eb\), and \(|e|=|d|\).

Write \(h=\max\{|\Re d|,|\Im d|\}\), so \(1\le h\le2M\). There
are at most \(12h\) choices of \(d\) on this square boundary and
at most \(10h\) choices of \(e\) on its circle, by fixing the real
part of \(e\) and then choosing the sign of its imaginary part.
Each coordinate of \(a,b\) is bounded by \(2M/h\). Consequently
the number for this order is at most
\[
 \sum_{h=1}^{2M}120h^2(6M/h)^4\le311\,040 M^4,
\]
using \(\sum_{h\ge1}h^{-2}\le2\). Summing over orders gives the
claim. A count using just the full interval of entries and more
than order \(M^4\) targets therefore cannot work. This leaves open
the possibility of sparse projection images.

\subsection{A restriction on any four-entry strategy}

\begin{proposition}\label{prop:rich}
In the flat \(4\times2\) problem, consider the positive-probability
masks with two entries in each column. For each column, collect the
row pairs used in it by these masks. Positive uniform success requires
at least three pairs in each collection, with no row common to all
pairs in either collection. There is no restriction on the other
types of four-entry mask.
\end{proposition}
\begin{proof}
Call the restricted column the first one. After permuting rows,
its pairs either all contain row \(1\), or belong to the matching
\(13,24\). Indeed any two intersecting pairs share a row and any
two disjoint pairs can be relabelled as this matching. In each case
we construct triples for which the two coordinate-pair projections
and every permitted paired ratio have arbitrarily small relative
size. Only masks of positive mass enter the necessary inequality
\eqref{eq:law-cuts}, so the restricted projective test then rules
out positive uniform success.

\paragraph{Second column.}
For \(n\ge1\) put \(A_n=\{a/b:1\le a,b\le n,\ a,b\in\mathbb N\}\).
Given \(K>0\) we will produce a finite set \(B\) of pairs \((t,y)\)
and an alphabet \(A=A_n\) such that
\[
 |B|>4K|A|,\qquad |\{t:(t,y)\in B\}|\le |A|,\qquad
 h_{ij}(t,y)\in A\quad(i<j).
\]
All slopes will lie in \(0<t<1/2\), and the second column will have
strictly positive coordinates.

First, for any positive integer \(D\) we can choose \(n>D\) with
\[
 |A_n|\le 8d^2 |A_{\lfloor n/d\rfloor}|\qquad(1\le d\le D).
\]
To see this, put \(g(k)=|A_k|/k^2\in(0,1]\) and \(m=2D+2\).
Some \(n\ge m\) satisfies \(g(n)\le2g(k)\) for all
\(k\le n\le mk\). Otherwise every \(n\ge m\) admits such a smaller
\(k\) with \(g(n)>2g(k)\). Descending to an index below \(m\)
would give \(g(n)\ge 2^h\min_{1\le j\le m}g(j)\) for \(n\ge m^h\),
contradicting boundedness. Taking \(k=\lfloor n/d\rfloor\) gives
the claim since \(n\le 2dk\).

Choose finitely many primes \(v\) with \(\sum_v1/v>6400K\),
using divergence of the sum of the reciprocals of the primes.
Choose \(D\) larger than every \(10v\) and the number of slopes
below. For each such prime take
\[
 t=\frac{u}{2v}\quad(1\le u<v),\qquad
 y=\frac{2z+1}{z+1}\quad(z\in A_{\lfloor n/(10v)\rfloor}).
\]
The slopes are distinct by primality and \(z\mapsto y\) is injective.
There are at most \(n\le |A_n|\) slopes. For \(z=a/b\), multiplication
of \(p(t,y)\) by \(2v(a+b)\) gives the four integers
\[
 2v(2a+b)+u(a+b),\quad 2v(a+b)-u(2a+b),\quad
 2v(2a+b)-u(a+b),\quad 2v(a+b)+u(2a+b).
\]
All lie between \(1\) and \(n\), so all six ratios belong to \(A_n\).
The number of pairs satisfies
\[
 |B|=\sum_v(v-1)|A_{\lfloor n/(10v)\rfloor}|
 \ \ge\ \frac{|A_n|}{1600}\sum_v\frac1v
 \ >\ 4K|A_n|.
\]

\paragraph{First column.}
For a finite collection \(\mathcal L\) of invertible affine maps \(w\mapsto aw+b\)
there are arbitrarily large finite sets \(E\) whose combined image
has size at most \(4|E|\). They can avoid any prescribed finite set.
Indeed, take a finite multiplicative set \(P\subset\R^\times\)
with \(|\bigcup_{(a,b)\in\mathcal L} aP|\le2|P|\), then an arbitrarily large finite
additive set \(Q\subset\R\) with
\(\bigl|\bigcup_{(a,b)\in\mathcal L,\,s\in P}(Q+b/(as))\bigr|\le2|Q|\), where
the union ranges over the prescribed maps and \(s\in P\).
Both choices follow from the group argument above. Put
\(E=\{s(z_0+q):s\in P,q\in Q\}\). Outside finitely many values
of \(z_0\) these points are distinct and avoid the exceptional set.
The formula \(a s(z_0+q)+b=as(z_0+q+b/(as))\) proves the bound.

For pairs through row \(1\), set \(x=w^{-1}-t\). Dividing the other
entries by the first gives the three affine functions
\[
 (1+t^2)w-t,\qquad 1-2tw,\qquad(1-t^2)w+t .
\]
For the matching, set \(x=tw\). Then
\[
 h_{13}=\frac{w+1}{w-1},\qquad
 h_{24}=\frac{1-t^2w}{1+t^2w}.
\]
Use the affine construction for all the displayed affine functions
in the first case and for \(w,t^2w\) in the second, over all slopes
in \(B\). Avoid \(w=0\), zeros of any coordinate and \(x=y\)
for any listed pair. These are finitely many exclusions. Each
permitted first-column ratio thus takes at most \(4|E|\) values,
since inversion or a fixed fractional linear function of the affine
output does not increase its image size.

Choose \(|E|>K\) and form the triples from \(B\times E\). They are
distinct because \(w\mapsto x\) is injective at each slope. Among
the \(|B||E|\) triples there are at most \(|A||E|\) first
slope-direction pairs, \(|B|\) second slope-direction pairs and
\(4|E||A|\) values for any permitted paired ratio. Each count is
strictly smaller than \(|B||E|/K\). As \(K\) is arbitrary, the
restricted projective test proves the proposition.
\end{proof}

\subsection{Two observations per column suffice for the threshold test}
\label{sec:balanced}

Call a mask \emph{balanced} if it observes two entries in each
column. There are \(36\) such masks in the \(4\times2\) problem.
Consider a finite family \(F\) at one profile. Require a common
support and normalize every column as in the projective reduction.
Call such a family \emph{normalized}. For a balanced mask
\(\Omega\), let \(P_\Omega X\) record the two observed projective
pairs, using a separate symbol for a pair of zeros. A fiber consists
of the members of \(F\) giving one particular observation.

\Needspace{16\baselineskip}
\begin{theorem}[Balanced masks and finite fibers]\label{thm:balanced}
At rank two on \(n\times2\), \(n\ge2\), the following are equivalent.
\begin{enumerate}
\item Some nonadaptive four-entry strategy achieves positive
uniform success.
\item Choosing a uniform unordered pair of distinct rows in each
column, independently of the other column and of the profile,
achieves positive uniform success with a suitable pointwise decoder.
\item There is an integer \(K\) such that in every nonempty finite
normalized family at every profile, some balanced mask has a
nonempty fiber of size less than \(K\).
\end{enumerate}
The equivalence also holds on any prescribed collection of profiles.
Changing strategies may decrease the success probability.
\end{theorem}

\Needspace{8\baselineskip}
For \(n=4\) the theorem removes the two complete-direction tests
from the search for an obstruction. In particular,
\begin{equation}\label{eq:fourcore}
 d(4,2,2)=d(4,3,2)=5
 \quad\Longleftrightarrow\quad
 \text{condition \(\mathcal C\) holds},
\end{equation}
where \(\mathcal C\) asks that for each \(K\) some nonempty finite
normalized \(4\times2\) family have every nonempty fiber of every
one of the 36 masks of size at least \(K\).
The profile may vary with \(K\). A construction at one fixed
profile would suffice to rule out four observations.

\begin{proof}
For a normalized family let \(T(F)\) be the sum of the projective
image sizes over the balanced masks meeting both column supports.
Every balanced image, even one missing a support, has size at most
\(T(F)\). In a column where the mask sees two zeros, replace one
of the observed rows by a row known to be active. The original
observation is a function of the modified one since the missing
pair was constant.

\paragraph{Perturbing the columns.}
We first show that a positive four-entry bound forces a positive
balanced bound. Write the columns of \(X\) as \(X_1,X_2\).
For parameters \(w_1,w_2\) replace them by
\[
       w_1X_1+X_2,\qquad w_2X_2+X_1,
\]
and normalize the result. For sufficiently large \(\lvert w_j\rvert\)
the change of basis is invertible, so the exact scores are unchanged.
Each new column has the union of the old supports. Distinct members
of \(F\) give disjoint sets of perturbed targets once the parameters
are large enough. Indeed their projective directions converge to
distinct pairs as \(1/w_1,1/w_2\) tend to zero, and there are only
finitely many targets. For a fixed target each new direction
determines its own parameter by linear independence.

Choose both parameters in a common finite set \(E\), of
arbitrarily large size \(l\). The resulting family \(G\) has
\(\lvert F\rvert l^2\) members. Every unbalanced four-entry mask
has projective image size at most \(\lvert F\rvert l\), since the
column observed at most once carries no projective information
beyond the common support.

\paragraph{The cost of a balanced image.}
In one column let the observed pair be \((a,b)\) and let
\((c,d)\) be the opposite column on the same rows. If \(a\ne0\),
the ratio after mixing satisfies
\[
 \frac{bw+d}{aw+c}-\frac ba
   =\frac{ad-bc}{a^2w+ac}.
\]
For \(ad-bc\ne0\) this is the reciprocal of an invertible affine
function of \(w\). For \(ad-bc=0\) it is zero. Interchange the rows
if \(a=0\) and \(b\ne0\). If \(a=b=0\), the direction of \((c,d)\)
is fixed up to a relative sign by the profile and support. To see
this, write \(X=UD\) with \(U\) orthonormal and \(D\) invertible.
Both corresponding rows of \(U\) lie on the line perpendicular to
the same column of \(D\). Their lengths are given by the square roots
of their scores. This also accounts for rows vanishing entirely.

Apply the affine construction in the preceding proof to the finite
list of all these affine functions, over all rows, columns and
targets. The inputs can satisfy any fixed lower bound \(M\) on
absolute value. Include both translates \(w\mapsto w\pm M\)
in the arguments of the functions and move each input outwards
by \(M\). This preserves distinctness and the common image bound.
The reciprocal differences and the three extra labels \(0,1,-1\)
therefore use at most \(4l+3\le7l\) symbols. For each balanced mask
the original observation and two labels determine the new
observation. Its image size on \(G\) is at most
\(49l^2\lvert P_\Omega F\rvert\).

By the projective reduction, part 1 gives a constant \(c>0\)
such that the sum of four-entry projective image sizes on \(G\)
is at least \(c\lvert G\rvert\), counting only masks meeting both
supports. With \(D=\binom{2n}{4}\), the bounds above yield
\[
 c\lvert F\rvert l^2\le
 D\bigl(\lvert F\rvert l+49l^2 T(F)\bigr).
\]
Letting \(l\) grow gives a positive lower bound on
\(T(F)/\lvert F\rvert\). Applying the projective reduction to the
balanced masks and dividing the resulting raw cut bound by the
number of these masks proves part 2. The finite cut criterion
supplies the decoder. Part 2 implies part 1 directly.

\paragraph{From images to fibers.}
If every nonempty balanced fiber contains at least \(K\) targets,
then every balanced image has size at most \(\lvert F\rvert/K\).
Thus a positive balanced bound gives part 3. Conversely assume
part 3. Repeatedly choose a nonempty fiber of size less than \(K\)
in the remaining family and delete it. Each deletion removes at
least one value from the sum of the balanced image sizes and
adds none. Therefore
\[
 |F|\le K\sum_{\Omega\ {\rm balanced}}|P_\Omega F|
       \le K\binom n2^{\!2} T(F).
\]
This gives the required positive bound, completing the equivalence.
Equation~\eqref{eq:fourcore} follows by Proposition~\ref{prop:padding}
and the two known endpoints.
\end{proof}

\subsection{Three observed coordinates at arbitrary profiles}

The 38 projections have a useful interpretation even away from the
flat profile. Retain the 36 balanced images and the two entire
projective columns. Vanishing relative sizes of these 38 images
suffice for failure of four observations since every unbalanced
observation is determined by one column and the support. Conversely,
if four observations fail, all 38 relative sizes can be made small
on the same normalized family. One proof uses the perturbation above.
Another uses the following uniform completion bound.

\begin{proposition}\label{prop:three}
On any \(4\times2\) rank-two profile, fix three entries of one
column and suppose the omitted row has leverage less than one.
There are at most \(16\) possible completed columns and at most
\(64\) possible pairs of a completed column and a column space.
\end{proposition}
\begin{proof}
Relabel the omitted row as row four and write \(u_i\) for the row
scores. For \(v=(a,b,c,x)^\tr\) the column in question, take an
orthogonal companion \(f\) of the same length in the column space.
Then \(Q=\|v\|^2>0\), \(f_i^2=u_i Q-v_i^2\) and the four numbers
\(v_i f_i\) sum to zero. With \(s_i=v_i^2(u_i Q-v_i^2)\), squaring
the equality between the sums on opposite pairs and eliminating
the signs gives
\[
 \big[(s_1+s_2-s_3-s_4)^2-4s_1s_2-4s_3s_4\big]^2
        -64s_1s_2s_3s_4=0 .
\]
The first three \(s_i\) have degree at most two in \(x\), while
\(s_4\) has degree four with leading coefficient \(u_4-1\).
The polynomial has degree sixteen and leading coefficient
\((1-u_4)^4\). For each root giving a valid column, choose an
index \(i\) with \(v_i\ne0\). Orient \(f\) to be nonnegative
at one other index. Two remaining signs then determine all entries
apart from \(f_i\), which follows from orthogonality. This gives
at most four spaces per column.
\end{proof}

For each column choose a triple containing a known active row
and omitting a row of score below one. This is possible because
the scores sum to two. Normalize at an observed nonzero entry.
Proposition~\ref{prop:three} gives at most \(16\) entire directions
per observed triple. Add one nonzero observation in the opposite
column. Thus the four-entry test already controls the size of each
complete-direction image. The argument permits zeros and uses
no regularity of the decoder.

\subsection{Restrictions on the joint law of the row pairs}

Let \(A,B\) be the rows seen in the two columns, respectively.
The earlier restriction on each collection of pairs leaves open a
strategy that uses all six pairs in both columns but always takes
\(A=B\). The following result excludes this strategy and three
of its variants. Write
\(\mathcal V=\{\mathrm{id},(12)(34),(13)(24),(14)(23)\}\).

\begin{proposition}\label{prop:fourmass}
On the flat profile, every four-entry law attaining success \(q\)
satisfies, for every \(\sigma\in\mathcal V\),
\[
 \Pr\bigl(\Omega\text{ balanced},\ A\ne\sigma(B)\bigr)\ge q .
\]
For each row \(i\) and each column, the probability that the mask
is balanced and misses \(i\) in that column is also at least \(q\).
\end{proposition}
\begin{proof}
Suppose a collection of masks has simultaneous raw projection
ratios tending to zero on a sequence of finite families. The cut
inequality gives \(q\) at most the probability of the complement,
since every ratio is at most one. The star construction in
Proposition~\ref{prop:rich} gives the row assertion.

For the symmetry assertion take the rational set \(B_0\) of pairs
\((t,z)\) from that proof, with all six ratios in an alphabet
\(A_0\) of size \(o(|B_0|)\). We can take \(z\ne0\). The four
maps \(g(z)=z,-1/z,-z,1/z\), in the displayed order of
\(\mathcal V\), send \(p(t,z)\) to the corresponding signed row
permutation up to scale. This follows by substitution. Use the
centers \((t,z,g(z))\), allowing the two directions to coincide.
For \(A=\sigma(B)\), the central ratio in the second column is,
up to sign and inversion, the central ratio in the first. Thus each
allowed paired image has at most \(|A_0|\) values.

Perturb the two directions independently to \(z+1/w\) and
\(g(z)+1/v\). Each ratio is a fractional linear function of the
direction with nonzero determinant for \(0<t<1/2\), so the reciprocal
of its change is affine in the parameter. Apply the affine construction
above to the union of the two families of maps. Use the same \(P,Q\)
for both parameter sets and separate shifts \(z_0\). Each set then
has size \(l=|P||Q|\), with at most \(4l\) possible ratio differences
in each column. Take both shifts sufficiently large to separate
distinct centers and keep all entries nonzero. Avoid the exceptional
shifts above. For the second shift also exclude the finitely many
values at which the parameter sets intersect or the two directions
coincide.
There are \(|B_0|l^2\) distinct triples. Each allowed paired
image has size at most \(16|A_0|l^2\) and either complete-direction
image has size at most \(|B_0|l\). Let both \(l\) and
\(|B_0|/|A_0|\) grow. The projective reduction gives the claimed
raw obstruction on the complement of the event in the statement.
\end{proof}

\subsection{A bound for every mixture}

A small sign example illustrates the role of multiplicity.
Choose the first column arbitrarily in \(\{-1,1\}^4\), and form
the second by changing exactly two signs. The \(96\) resulting
matrices have orthogonal columns and flat scores. Every four-entry
mask has at most \(16\) observations on them. After column
normalization there are \(24\) representatives, and each balanced
mask has at most four images. This last count controls the average
fiber size. Condition \(\mathcal C\) requires a lower bound on
\emph{every} nonempty fiber that can be made arbitrarily large.

\begin{proposition}[Twelve planes]\label{prop:twelve}
For any nonadaptive random mask on the flat \(4\times2\) profile,
a uniform success guarantee \(q\) satisfies
\begin{equation}\label{eq:duptail}
 q\le \frac{\Pr(\Omega\text{ balanced})}{12}
                 +\Pr(|\Omega|\ge5).
\end{equation}
In particular \(q\le1/12\) for every four-entry law. Under
independent inclusion with mean budget \(b\),
\begin{equation}\label{eq:quartic}
 V(b)\le \frac{3}{4096}b^4+\frac{b^5}{120}.
\end{equation}
If \(d(4,2,2)=4\), then \(H_*\le3/4096\) for this shape.
\end{proposition}
\begin{proof}
Take an arbitrarily large symmetric alphabet of \(s\) nonzero
reals. Partition the four rows into two pairs. In each pair
the later row is a signed copy of the earlier row, with the
sign chosen independently for the two pairs. There are three
partitions and four sign choices. The two earlier rows form an
invertible \(2\times2\) matrix over the alphabet. At most \(s^3\)
choices are singular, since the first three entries determine the
last one for a singular matrix.

The corresponding column spaces have orthonormal bases obtained
by placing \(1/\sqrt 2\) and the signed \(1/\sqrt 2\) on each
pair, with disjoint supports. Hence the profile is flat.
Invertibility identifies the paired rows by proportionality,
so the family has at least \(12(s^4-s^3)\) distinct members.
All balanced observations take values in the same alphabet,
giving at most \(s^4\) images per mask. Each unbalanced mask with
at most four entries reads at most three distinct pivot entries
once the partition and signs are fixed. It has at most \(12s^3\)
images. Charge masks with five or more entries the entire family
size. Divide the cut inequality by that size and let \(s\) grow
to obtain \eqref{eq:duptail}.

Let \(b_j\) be the sum of the inclusion probabilities in column
\(j\). The sum of their six pairwise products is at most
\(3b_j^2/8\) by Cauchy--Schwarz. Independence and the union bound
give
\[
 \Pr(\Omega\text{ balanced})\le (3/8)^2 b_1^2 b_2^2
                    \le 9b^4/1024 .
\]
The factorial tail bound gives \(\Pr(|\Omega|\ge5)\le b^5/120\).
Since the flat profile is part of the minimax problem, this proves
\eqref{eq:quartic}. The coefficient bound follows by dividing by
\(b^4\) and using Theorem~\ref{thm:delta-rare}.
\end{proof}

\paragraph{Consequences for larger shapes and small success.}
If \(\mathcal C\) holds, then \(d(n,m,2)\ge5\) for every
\(n\ge4\), \(m\ge2\). Pad a hard family with zero rows and columns.
The new scores just append zeros, and padded observations can be
simulated from the original family. This implication alone gives
no equality with \(D_*\) in larger shapes.
For \(m=2,3\), let \(H_{*,m}\) denote the coefficient for
\(4\times m\). At each of these fixed shapes,
\[
 K_{\rm Bern}(q)\sim (q/H_{*,m})^{1/d},
 \qquad
 d=\begin{cases}5 &\text{if \(\mathcal C\) holds},\\
                 4 &\text{otherwise}.\end{cases}
\]
The two coefficients need not be identified with one another.
The equivalence concerns \(q\downarrow0\) at fixed dimensions.
The dimension-uniform interval of Corollary~\ref{cor:window}
is a separate result.

\clearpage
\section{A finite search for simultaneous collisions}\label{sec:foursearch}

The criterion in Theorem~\ref{thm:balanced} asks for simultaneous
multiplicities on all \(36\) balanced masks. We report a finite
experiment on the flat profile of Appendix~\ref{sec:smallcase}.
It tests only a restricted family of rational triples. In particular,
the computations do not decide whether four observations suffice.

In the flat chart use nonzero reduced rationals with
positive denominators and height \(h(a/b)=\max(|a|,b)\).
At height parameter \(H\) take \(h(t)\le H\), \(t\ne\pm1\).
For each slope choose both directions from
\(h(t)h(x)\le H\), excluding zeros of the four coordinates.
In a second search also allow \(h(t)h(x)\le2H\) when all four
integers in the two fractions \(t,x\) are odd. Impose the same
rule for \(y\) and require \(x\ne y\).

We counted all 38 images using reduced integer fractions.
For each \(K\) we then repeatedly removed every triple in any
fiber of size below \(K\) for the 36 paired ratios alone.
This simultaneous deletion can never remove a member of a
subfamily satisfying the requested multiplicities. The following
counts are computational observations.
\begin{center}
\small
\begin{tabular}{@{}rlrrrr@{}}
\toprule
\(H\)& Directions & Triples & Largest of 38 images &
Survive \(K=2\) & Survive \(K=3\)\\
\midrule
16& Basic    &42\,808&30\,596&3\,264&0\\
16& Odd extension&53\,592&34\,480&3\,936&0\\
32& Basic    &636\,632&471\,164&17\,472&0\\
32& Odd extension&967\,128&591\,976&24\,384&0\\
48& Basic    &3\,496\,664&2\,492\,304&49\,056&0\\
48& Odd extension&5\,319\,064&3\,171\,536&67\,680&0\\
\bottomrule
\end{tabular}
\end{center}
In the largest search, \(54\,848\) triples survived the first
round for \(K=3\), then \(464\), then none. For comparison,
\(67\,680\) survived all rounds for \(K=2\). Thus a universal
argument requiring a singleton paired observation would fail.
The search excludes many rational directions, the degenerate
slopes \(0,\pm1\) and all nonflat profiles. Its negative results
give no universal multiplicity bound. The Lean bundle includes the Python
code and full counts in \texttt{sampling/experiments/}.

\paragraph{Reproducing the deletion.}
The search uses only integer arithmetic for equality tests.
Represent each ratio by a reduced numerator and positive denominator.
For every surviving triple, store the six ratios of each column.
For each ordered pair of indices in these two lists, count the
frequency of each observed pair of ratios. Mark a triple if any of
its \(36\) pairs has frequency less than \(K\). Discard all marked
triples simultaneously and repeat until the set stops changing.
To reproduce the two columns of survivor counts, run the following
commands from \texttt{sampling/} with Python 3.10 or later.
\begin{verbatim}
python3 experiments/projections.py --minimum 2
python3 experiments/projections.py --minimum 3
\end{verbatim}

\clearpage
\setcounter{theorem}{0}
\setcounter{equation}{0}
\begingroup
\allowdisplaybreaks[1]
\section{An obstruction for clipped proximal restarts}\label{sec:prox}
A different approach is to update a dual variable on the observed
entries and recover a primal matrix by singular value soft thresholding.
We examine a scheme in which each restart begins with zero center
and the dual displacement at each trial is capped. For the threshold
and displacement cap below, even exact evaluations of the response
can leave the center unchanged for many trials.

Suppose \(r\mid n\). Let \(M\) be block diagonal with \(r\) blocks
\(\one\one^\top/b\) of size \(b=n/r\). Then \(\mu=1\), the nonzero
singular values are one and \(\|M\|\F=\sqrt r\). At
\(C\log(2n)/b\le p<1\), with high probability
\begin{equation}\label{eq:block}
 \|P_\Omega M\|_{\op}\le2p,\qquad
 \sqrt{pr/2}\le\|P_\Omega M\|\F\le 2\sqrt{pr}.
\end{equation}
Indeed all within-block row and column counts are at most \(2pb\)
by the binomial estimate used above and a union bound. Bound the
operator norm by the geometric mean of the largest absolute row and
column sums. The Frobenius bounds follow from \eqref{eq:rip}.
This works for both sampling models as before.

\begin{proposition}\label{prop:clip}
Fix \(R>0\) and start a restart at zero center and sparse dual variable \(Y_0=0\).
Use singular value soft thresholding at \(16R/\sqrt p\), optionally
after any left orthogonal compression and with rank truncation.
Explicitly, \(X_t=Q\,\mathcal S_{16R/\sqrt p,k}(Q^\top Y_t)\)
for an orthonormal basis \(Q\), where \(\mathcal S_{u,k}\)
keeps the largest \(k\) singular values, subtracts \(u\) from each
and clips at zero.
Update \(Y_t\) in the direction \(P_\Omega(M-X_t)\) with step
displacement of Frobenius norm at most \(R/\sqrt p\), where \(X_t\)
is the response. On \eqref{eq:block}, \(X_t=0\) whenever
\(0\le t\le5\sqrt{r/p}\).
\end{proposition}
\begin{proof}
Until the first nonzero response, \(Y_t\) is a multiple of
\(P_\Omega M\), with norm at most \(tR/\sqrt p\) in Frobenius norm.
Thus
\[
 \|Y_t\|_{\op}\le
 \frac{tR}{\sqrt p}\frac{2p}{\sqrt{pr/2}}
 \le 10\sqrt2\,R/\sqrt p <16R/\sqrt p .
\]
Compression cannot increase this norm, proving the induction.
\end{proof}

All-zero trials give a zero sketch and center. Hence repeated short
restarts of this type make no progress, regardless of the radius
schedule. This includes growing \(r\) and persists with exact responses.

Even for arbitrary supported dual directions with the same displacement
cap, consider a first restart at \(R\) between \(\sqrt r\) and
\(3\sqrt r\) as follows from \eqref{eq:rip} for the initial
radius \(2\|P_\Omega M\|\F/\sqrt p\). Accept \(X_t\) only if
\(\|P_\Omega(X_t-M)\|\F\le32\sqrt p R\), feeding zero otherwise.
This is the acceptance rule at zero center. Writing \(\|\cdot\|_*\)
for nuclear norm, any accepted response satisfies
\[
 \frac{16R}{\sqrt p}\|X_t\|_*+\|X_t\|\F^2
 =\langle Y_t,P_\Omega X_t\rangle
 \le 34\sqrt p R\|Y_t\|\F .
\]
The equality follows in the compressed singular coordinates, also
with truncation. Hence \(\|X_t\|_*\le3t\sqrt p R\).
Consider a streaming sketch that averages the accepted responses
with zero for rejected trials. Its output has nuclear
norm at most the mean of the fed nuclear norms. Indeed each input
\(A=U_A\Sigma_A V_A^\top\) adds the Gram matrix of the stacked
factor \(\binom{U_A}{V_A}\Sigma_A^{1/2}\), of trace \(2\|A\|_*\),
and compression only decreases the trace. The upper right block
of a positive semidefinite Gram matrix has nuclear norm at most
half the trace by factor Cauchy--Schwarz. The sketch averages this
block, truncates singular values and projects on both sides, all
preserving that bound. A center \(Z\) with
\(\|Z-M\|\F\le\sqrt r/2\) must have
\(\|Z\|_*\ge\langle M,Z\rangle\ge r/2\). This requires
\(\Omega(\sqrt{r/p})\) trials. These obstructions concern a
particular threshold, clipping and restart scheme. They do not
give a lower bound for other proximal algorithms.
\endgroup
\clearpage
\urlstyle{same}
\renewcommand{\bibfont}{\fontsize{9.6}{11.1}\selectfont\raggedright}
\setlength{\bibsep}{0.28\baselineskip}

\end{document}